\documentclass[11pt]{article}
\newcommand{\titlestyle}{rules}
\newcommand{\headingpreset}{boldsc}
\newcommand{\greekstyle}{garamond}
\newcommand{\smallcapsfont}{garamond-medium}
\newcommand{\smallcapstracking}{light}
\newcommand{\sansfont}{fira}
\newcommand{\bulletstyle}{diamond}
\newcommand{\figurestyle}{oldstyle}
\newcommand{\mathdigits}{slanted}
\newcommand{\appendixletters}{smallcaps}
\providecommand{\colourmode}{light}

\usepackage[hmargin=1.2in,vmargin=1.2in]{geometry}
\usepackage{amsmath,amsthm,mathtools}
\usepackage{lmodern}
\input{files/style}
\usepackage{booktabs,enumitem,array,longtable}
\usepackage{microtype}
\usepackage[font=small]{caption}
\usepackage{xcolor}

\definecolor{OIblue}{RGB}{0,114,178}
\definecolor{OIvermillion}{RGB}{213,94,0}
\definecolor{OIgreen}{RGB}{0,158,115}
\definecolor{OIorange}{RGB}{230,159,0}
\definecolor{OIskyblue}{RGB}{86,180,233}
\definecolor{OIpurple}{RGB}{204,121,167}
\input{files/colours}

\usepackage{tikz}
\usetikzlibrary{arrows.meta,calc,decorations.pathreplacing}
\usepackage[backref=page]{hyperref}
\hypersetup{colorlinks=true,linkcolor=linkcol,citecolor=citecol,urlcolor=urlcol,
  pdftitle={Quantum Indifferentiability of the Sponge and Duplex Constructions},pdfauthor={Ritam Bhaumik}}

\renewcommand*{\backref}[1]{}
\renewcommand*{\backrefalt}[4]{\ifcase #1\or\ \textit{(Cited on p.~#2.)}\else\ \textit{(Cited on pp.~#2.)}\fi}

\usepackage[capitalise,nameinlink]{cleveref}
\usepackage{thmtools}
\usepackage{braket}
\usepackage{titlesec}
\usepackage{needspace}

\makeatletter
\newcommand{\hd@set}[4]{%
  \def\hdsecstyle{#1}\def\hdsubsecstyle{#2}%
  \def\hdsubsubstyle{#3}\def\hdparstyle{#4}}
\@namedef{hd@preset@smallcaps}{\hd@set{\scshape}{\scshape}{\scshape}{\bfseries}}
\@namedef{hd@preset@llncs}{\hd@set{\bfseries}{\bfseries}{\bfseries}{\itshape}}
\@namedef{hd@preset@boldsc}{\hd@set{\bfseries}{\bfseries}{\bfseries}{\scshape}}
\@namedef{hd@preset@mixed}{\hd@set{\bfseries}{\bfseries}{\scshape}{\itshape}}
\ifdefined\headingpreset
  \ifcsname hd@preset@\headingpreset\endcsname
    \@nameuse{hd@preset@\headingpreset}%
  \else
    \PackageError{headings}{Unknown heading preset `\headingpreset'}%
    {Use smallcaps, llncs, boldsc or mixed in \protect in main.tex.}%
    \@nameuse{hd@preset@smallcaps}%
  \fi
\else
  \PackageError{headings}{No heading preset chosen}%
  {Put \protect (or llncs, boldsc, mixed) in main.tex before \protect.}%
  \@nameuse{hd@preset@smallcaps}%
\fi
\makeatother

\titleformat{\section}{\normalfont\Large\hdsecstyle}{\thesection}{1em}{}
\titleformat{\subsection}{\normalfont\large\hdsubsecstyle}{\thesubsection}{1em}{}
\titleformat{\subsubsection}[runin]{\normalfont\normalsize\hdsubsubstyle\phantomsection}{}{0pt}{}[.]
\titleformat{\paragraph}[runin]{\normalfont\normalsize\hdparstyle\phantomsection}{}{0pt}{}

\titlespacing*{\section}{0pt}{3.5ex plus 1ex minus .2ex}{2.3ex plus .2ex}
\titlespacing*{\subsection}{0pt}{3.25ex plus 1ex minus .2ex}{1.5ex plus .2ex}
\titlespacing*{\subsubsection}{0pt}{2.5ex plus .8ex minus .2ex}{0.6em}
\titlespacing*{\paragraph}{0pt}{1.5ex plus .5ex minus .2ex}{0.6em}

\input{files/titles}
\makeatletter
\@ifundefined{newcounteralias}{}{%
  \renewcommand\thmt@autorefsetup{\@xa\def\csname\thmt@envname autorefname\@xa\endcsname\@xa{\thmt@thmname}}%
}
\makeatother
\declaretheorem{theorem}
\declaretheorem{lemma}
\declaretheorem{proposition}

\declaretheorem[style=definition]{definition}
\declaretheorem[style=definition]{example}
\declaretheorem{fact}
\crefname{fact}{Fact}{Facts}
\Crefname{fact}{Fact}{Facts}
\crefname{figure}{Figure}{Figures}
\declaretheorem[style=remark]{remark}

\newcommand{\CC}{\mathbb C}

\newcommand{\bits}{\{0,1\}}

\newcommand{\defeq}{\coloneqq}
\newcommand{\norm}[1]{\left\lVert #1 \right\rVert}
\newcommand{\abs}[1]{\left\lvert #1 \right\rvert}

\newcommand{\poly}{\mathrm{poly}}

\newcommand{\tracedist}[2]{\tfrac12\norm{#1-#2}_1}

\newcommand{\MSp}{\mathsf{MSp}}
\newcommand{\Sp}{\mathsf{Sp}}
\newcommand{\PAD}{\mathsf{PAD}}
\newcommand{\RO}{\mathsf{RO}}
\newcommand{\Sim}{\mathsc{Sim}}
\newcommand{\Dist}{\mathcal{D}}
\newcommand{\Adv}[2]{\mathbf{Adv}^{\mathrm{#1}}_{#2}}

\newcommand{\Ncap}{N_{\mathrm{cap}}}
\newcommand{\deltasp}{\delta_{\mathrm{sp}}}

\newcommand{\cO}{\mathsf{cO}}
\newcommand{\Dup}{\mathsf{Dup}}
\newcommand{\ORO}{\mathsf{ORO}}
\newcommand{\Hist}{\mathsf{Hist}}
\newcommand{\Vf}{\Pi_{\mathrm{free}}}
\newcommand{\pin}{\mathcal T}
\newcommand{\Rd}{\mathsf{Rd}}
\newcommand{\keepmap}{J^{\mathsf A}}
\newcommand{\erasemap}{J^{\mathsf B}}

\crefname{page}{p.}{pp.}
\tikzset{
  sfig/.style={font=\small,>={Stealth[length=4pt,width=3.4pt]}},
  wire/.style={->,draw=wirecol,line width=0.6pt,rounded corners=2pt},
  line/.style={draw=wirecol,line width=0.6pt,rounded corners=2pt},
  dot/.style={circle,fill=wirecol,inner sep=0pt,minimum size=2.6pt},
  rd/.style={rounded corners=2pt,minimum height=5.8mm,inner sep=2.5pt,align=center},
  perm/.style={rd,fill=skyfill},
  func/.style={rd,fill=orangefill,minimum width=6.5mm},
  ideal/.style={rd,fill=greenfill},
  view/.style={rd,fill=greyfill},
  add/.style={circle,draw=wirecol,fill=pagebg,line width=0.5pt,minimum size=2.7mm,inner sep=0pt},
  panel/.style={fill=panelfill,rounded corners=4pt},
  title/.style={anchor=west,font=\normalsize},
  lab/.style={font=\footnotesize,inner sep=2pt},
  brace/.style={decorate,decoration={brace,amplitude=4pt},draw=wirecol},
}
\newcommand{\plus}{\small$\boldsymbol{+}$}
\tikzset{
  hilite/.style={fill=markfill},
  num/.style={circle,fill=OIvermillion,text=pagebg,inner sep=0pt,minimum size=3.6mm,font=\scriptsize\bfseries},
  ann/.style={font=\footnotesize,inner sep=1pt},
  capnode/.style={circle,fill=greyfill,minimum size=5.5mm,inner sep=1pt,font=\footnotesize},
}
\pgfkeys{/dr/.is family,/dr,
  s/.store in=\drS,k/.store in=\drK,kp/.store in=\drKp,h/.store in=\drH,rho/.store in=\drRho,
  ks/.store in=\drKs,kps/.store in=\drKps,hs/.store in=\drHs,
  nk/.store in=\drNk,nkp/.store in=\drNkp,nh/.store in=\drNh,
  ak/.store in=\drAk,akp/.store in=\drAkp,ah/.store in=\drAh,
  ri/.store in=\drRi,ck/.store in=\drCk,ro/.store in=\drRo,cw/.store in=\drCw,co/.store in=\drCo,rf/.store in=\drRf,
  n/.store in=\drN}
\newcommand{\drlab}[2]{\ifx#1\empty\else\node[lab,above] at (#2) {#1};\fi}
\newcommand{\dround}[2][]{%
  \begin{scope}[shift={#2}]
    \pgfkeys{/dr,s=1,k={$k$},kp={$k'$},h=,rho={$\rho$},ks=,kps=,hs=,nk=,nkp=,nh=,ak=,akp=,ah=,
      ri=,ck=,ro=,cw=,co=,rf=,n=r,#1}%
    \def\yr{1.5}%
    \pgfmathsetmacro\xa{.6*\drS}\pgfmathsetmacro\xb{1.55*\drS}\pgfmathsetmacro\xc{2.5*\drS}%
    \pgfmathsetmacro\xd{3.35*\drS}%
    \ifx\drH\empty\pgfmathsetmacro\xe{3.05*\drS}\else\pgfmathsetmacro\xe{4.0*\drS}\fi
    \node[dot] (\drN-kd) at (\xa,\yr) {};
    \node[func,\drKs] (\drN-k) at (\xa,.75) {\drK};
    \node[add] (\drN-ka) at (\xa,0) {\plus};
    \draw[wire] (\drN-kd) -- (\drN-k);
    \draw[wire] (\drN-k) -- (\drN-ka);
    \node[perm,minimum width=5.5mm,minimum height=21mm,inner sep=0pt] (\drN-rho) at (\xb,.75) {\drRho};
    \draw[wire] (0,\yr) -- (\drN-rho.west|-0,\yr);
    \draw[wire] (0,0) -- (\drN-ka);
    \draw[wire] (\drN-ka) -- (\drN-rho.west|-0,0);
    \node[dot] (\drN-kpd) at (\xc,\yr) {};
    \node[func,\drKps] (\drN-kp) at (\xc,.75) {\drKp};
    \node[add] (\drN-kpa) at (\xc,0) {\plus};
    \draw[wire] (\drN-kpd) -- (\drN-kp);
    \draw[wire] (\drN-kp) -- (\drN-kpa);
    \draw[wire] (\drN-rho.east|-0,0) -- (\drN-kpa);
    \coordinate (\drN-re) at (\xe,\yr);
    \coordinate (\drN-ce) at (\xe,0);
    \ifx\drH\empty
      \draw[line] (\drN-rho.east|-0,\yr) -- (\drN-re);
      \draw[line] (\drN-kpa) -- (\drN-ce);
    \else
      \node[dot] (\drN-hd) at (\xd,0) {};
      \node[func,\drHs] (\drN-h) at (\xd,.75) {\drH};
      \node[add] (\drN-ha) at (\xd,\yr) {\plus};
      \draw[wire] (\drN-hd) -- (\drN-h);
      \draw[wire] (\drN-h) -- (\drN-ha);
      \draw[wire] (\drN-rho.east|-0,\yr) -- (\drN-ha);
      \draw[line] (\drN-ha) -- (\drN-re);
      \draw[line] (\drN-kpa) -- (\drN-ce);
    \fi
    \ifx\drNk\empty\else\node[num] at (\drN-k.north east) {\drNk};\fi
    \ifx\drNkp\empty\else\node[num] at (\drN-kp.north east) {\drNkp};\fi
    \ifx\drNh\empty\else\node[num] at (\drN-h.north east) {\drNh};\fi
    \ifx\drAk\empty\else\node[ann,below=2.6mm] at (\xa,0) {\drAk};\fi
    \ifx\drAkp\empty\else\node[ann,below=2.6mm] at (\xc,0) {\drAkp};\fi
    \ifx\drAh\empty\else\node[ann,below=6.6mm] at (\xd,0) {\drAh};\fi
    \ifx\drRi\empty\else\node[lab,above] at ({(\xa+\xb)/2},\yr) {\drRi};\fi
    \ifx\drCk\empty\else\node[lab,above] at ({(\xa+\xb)/2},0) {\drCk};\fi
    \ifx\drRo\empty\else\node[lab,above] at ({(\xb+\xc)/2+.05},\yr) {\drRo};\fi
    \ifx\drCw\empty\else\node[lab,above] at ({(\xb+\xc)/2+.05},0) {\drCw};\fi
    \ifx\drH\empty\pgfmathsetmacro\xco{(\xc+\xe)/2}\else\pgfmathsetmacro\xco{(\xc+\xd)/2}\fi
    \ifx\drCo\empty\else\node[lab,above] at (\xco,0) {\drCo};\fi
    \ifx\drRf\empty\else\node[lab,above right] at ({\xd+.1},\yr) {\drRf};\fi
  \end{scope}}

\title{Quantum Indifferentiability of the Sponge\\and Duplex Constructions}
\author{Ritam Bhaumik\\[2pt]
{\normalsize TII, Abu Dhabi}\\
{\normalsize\href{mailto:bhaumik.ritam@gmail.com}{\texttt{bhaumik.ritam@gmail.com}}}}
\date{}
\begin{document}
\maketitle
\thispagestyle{empty}
\begin{abstract}
  The sponge construction of Bertoni et al.\ builds a hash function with inputs and outputs of any length from a single public permutation, and it is the basis of the SHA-3 standard. Bertoni et al.\ (Eurocrypt~'08) showed that the sponge on a random permutation is indifferentiable from a random oracle. The closely related but more modular Duplex construction (Bertoni et al., SAC~'11) returns an output after every input block, and is a useful paradigm for permutation-based authenticated encryption. Degabriele et al.\ (Asiacrypt~'23) proved its indifferentiability from an online random oracle, with a bound that charges each Duplex call once. The question of the indifferentiability of Sponge or Duplex against a quantum distinguisher, who can evaluate the public permutation on superpositions of inputs in both directions, was more difficult to settle. Partial progress was made in this direction by Czajkowski et al.,\ who used quantum lazy sampling to prove quantum indifferentiability of the sponge on a random function with no inverse. Eventually, at FOCS~'25, Alagic et al.\ published a proof of quantum indifferentiability up to about $2^{b/18}$ for the sponge with quantum access to a $b$-bit random permutation and its inverse.

  In this paper we revisit the quantum indifferentiability of the sponge and also study the quantum indifferentiability of Duplex. As a first result, we show that the proof of Alagic et al.\ has a gap. Their comparison of the real and ideal states fails for a distinguisher that makes a constant number of queries, and the same failure occurs for every comparison that maps database basis states to basis states. This distinguisher has only a small advantage, so the gap lies in the proof itself. We give a different proof of sponge indifferentiability. We keep the decomposition of the permutation used by Alagic et al., and replace their comparison by one that erases the records along an absorption path coherently. For equal rate and capacity and inputs of polynomial length, our bound guarantees security up to about $2^{b/12}$ queries, higher than the $2^{b/18}$ bound of Alagic et al. It extends to padded inputs with several output blocks.

  For Duplex we consider two models of access. In the first, a single quantum query asks for the outputs at all prefixes of a sequence of blocks. Bertoni et al.\ observed that each Duplex output is a sponge output on a prefix. Extending this observation, we reduce the first model to the sponge and obtain a bound of the same form. The second model is the classical online interface of Degabriele et al., in which the distinguisher interleaves calls to several sessions with quantum queries to the permutation. Here our bound is cubic in the total number of queries, and charges each online call once. Our simulator has coherent access to labels of explicit histories. Whether the dependence of the sponge bound on the input length can be reduced remains open.
\end{abstract}

\clearpage
{\hypersetup{linkcolor=pagefg}\setlength{\parskip}{0pt}\setlength{\baselineskip}{11.6pt}\tableofcontents}
\clearpage
\section{Introduction}\label{sec:intro}
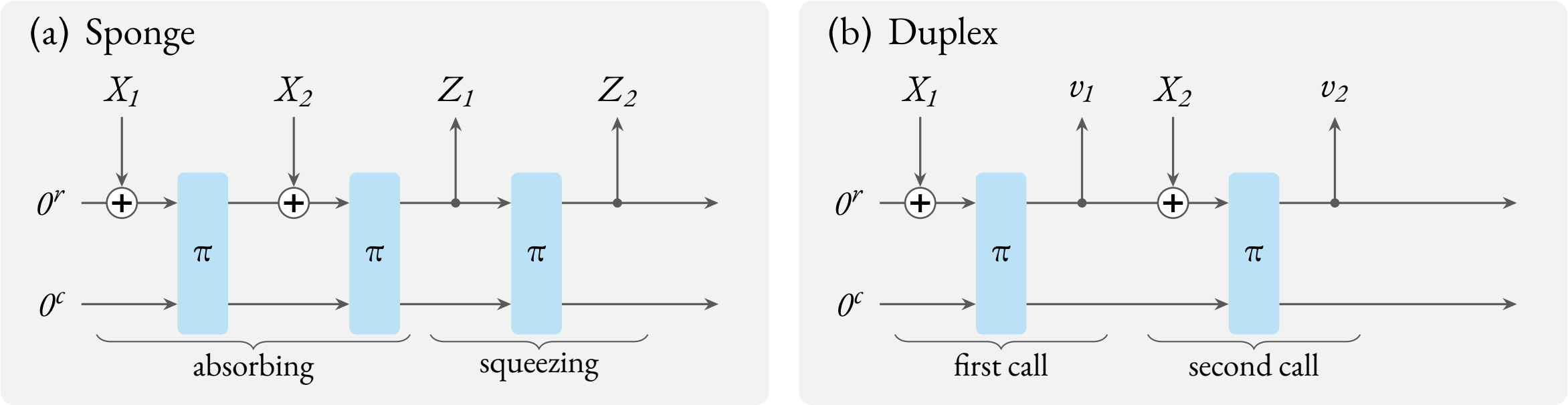
\begin{figure}[htbp]
  \centering
  \begin{tikzpicture}[sfig]
    \path[use as bounding box] (0,-.1) rectangle (\linewidth,3.9);
    \newcommand{\state}[2]{%
      \node[anchor=east] at (.8,1.9) {$0^r$};
      \node[anchor=east] at (.8,.9) {$0^c$};
      \def\from{.8}%
      \foreach \p in {#1}{\draw[wire] (\from,1.9) -- (\p-.25,1.9);
          \draw[wire] (\from,.9) -- (\p-.25,.9);
          \xdef\from{\p+.25}}%
      \draw[wire] (\from,1.9) -- (#2,1.9);
      \draw[wire] (\from,.9) -- (#2,.9);}
    \newcommand{\perm}[1]{\node[perm,minimum width=5mm,minimum height=16mm,inner sep=0pt] at (#1,1.4) {$\pi$};}
    \newcommand{\absorb}[2]{\node[add] (a) at (#1,1.9) {\plus};
      \node at (#1,3) {$#2$};
      \draw[wire] (#1,2.75) -- (a.north);}
    \newcommand{\squeeze}[2]{\node[dot] at (#1,1.9) {};
      \node at (#1,3) {$#2$};
      \draw[wire] (#1,1.9) -- (#1,2.75);}
    \newcommand{\phase}[3]{\draw[brace] (#2,.6) -- (#1,.6) node[midway,lab,below=3pt] {#3};}
    \begin{scope}
      \fill[panel] (0,-.1) rectangle (7.6,3.9);
      \node[title] at (.15,3.55) {(a)\ \ Sponge};
      \state{2.0,3.7,5.3}{7.1}
      \absorb{1.2}{X_1}\perm{2.0}\absorb{2.9}{X_2}\perm{3.7}
      \squeeze{4.5}{Z_1}\perm{5.3}\squeeze{6.1}{Z_2}
      \phase{.95}{4.05}{absorbing}\phase{4.25}{6.4}{squeezing}
    \end{scope}
    \begin{scope}[xshift={\linewidth-7.6cm}]
      \fill[panel] (0,-.1) rectangle (7.6,3.9);
      \node[title] at (.15,3.55) {(b)\ \ Duplex};
      \state{2.0,4.5}{7.1}
      \absorb{1.2}{X_1}\perm{2.0}\squeeze{2.8}{v_1}
      \absorb{3.7}{X_2}\perm{4.5}\squeeze{5.3}{v_2}
      \phase{.95}{3.05}{first call}\phase{3.45}{5.55}{second call}
    \end{scope}
  \end{tikzpicture}
  \caption[Sponge and Duplex on two input blocks]{The sponge and Duplex of \cref{def:sp,def:dup} on two input blocks. The top wire is the rate part and the bottom wire the capacity part. The single-output sponge returns $Z_1=v_2$; the padded XOF also returns further blocks such as $Z_2$. Duplex returns the rate output $v_i$ after each block.}\label{fig:designs}
\end{figure}

The sponge construction of Bertoni et al.~\cite{BDPV07} builds a function with inputs and outputs of any length from a single permutation $\pi$ of $b$-bit strings. Its state of $b=r+c$ bits consists of an $r$-bit \emph{rate part} and a $c$-bit \emph{capacity part}. The user adds input blocks to the rate part and reads output blocks from it. The permutation updates both parts. The sponge is the basis of the SHA-3 standard~\cite{FIPS202}, where $\pi$ is the Keccak permutation. We consider two constructions, both of which start from the all-zero state (\cref{fig:designs}):
\begin{itemize}
  \item the sponge~\cite{BDPV07,BDPV08} adds each input block to the rate part and applies $\pi$; after the last block it returns the rate part, and for more output it applies $\pi$ again between successive output blocks (\cref{fig:designs}a);
  \item the Duplex construction~\cite{Duplex12} keeps its state between calls, and each call absorbs one block in the same way and returns the new rate part at once (\cref{fig:designs}b).
\end{itemize}
For Duplex we use the version of Degabriele et al.~\cite[Fig.~1]{DFG23}, with full $r$-bit inputs and outputs, in which the input leaves the capacity part unchanged.

The security of such constructions is stated as \emph{indifferentiability}~\cite{TCC:MRH04}. A distinguisher has access to the construction and to the underlying primitive, and has to tell them apart from an ideal functionality together with a \emph{simulator}, which imitates the primitive with access to the ideal functionality. If no distinguisher succeeds, the construction can replace the ideal functionality in a large class of protocols~\cite{TCC:MRH04}. For the sponge, the ideal functionality is a random oracle. Bertoni et al.~\cite{BDPV08} showed that the sponge on a random permutation is indifferentiable from a random oracle up to about $2^{c/2}$ queries.

For Duplex, the ideal functionality has to account for the state that a session keeps. Suppose that two sessions absorb the same first block $A$. They return the same first output. If one session then absorbs $B$ and the other $C\ne B$, their second outputs should look like independent random strings. Bertoni et al.~\cite[\S6.4, Lemma~6]{CSF11} showed that each Duplex output is the output of a sponge on a suitable input determined by the history of the session. Evaluating each such history from the start would charge a session of $d$ calls for $d(d+1)/2$ absorption steps. Degabriele et al.~\cite[Fig.~3]{DFG23} defined an ideal functionality that assigns an independent random label to each nonempty input history, and called it an \emph{online random oracle}. Each session has its own position in the tree of histories, and all sessions read the same labels. They proved that Duplex is indifferentiable from an online random oracle with advantage at most $((p+a+1)^2+6pa)/2^c$ for $p$ permutation queries and $a$ Duplex calls, with $p,a<2^{c-2}$~\cite[Theorem~6.1]{DFG23}. So each Duplex call was charged once.

\paragraph{Quantum distinguishers.} To model a public permutation that can be evaluated and inverted coherently, we give the distinguisher quantum oracle access to $\pi$ and $\pi^{-1}$. The construction can then be evaluated on superpositions as well. Indifferentiability against such distinguishers is called \emph{quantum indifferentiability}. The classical proofs do not carry over, since they keep a transcript of the queries of the distinguisher, and retaining a classical copy of a superposed input can change the interference between its components. Zhandry~\cite{C:Zhandry19} showed how to record the queries made to a random function: his \emph{compressed oracle} keeps a database of the queried inputs and their values, in superposition. He used it to study quantum indifferentiability of domain extenders built from random functions. Czajkowski et al.\ studied the post-quantum security of the sponge~\cite{CGHSU18} and the quantum indistinguishability of random sponges~\cite{CHS19}, and proved quantum indifferentiability of the sponge in which $\pi$ is replaced by a random function~\cite{CMSZ19}. A random function has no inverse, so this result does not cover the sponge on a public permutation that the distinguisher can invert.

Recording the queries made to a permutation and its inverse is harder, and it was studied separately~\cite{Unr23,MMW24,Car25,CM26}. Alagic et al.~\cite[\S V and Theorem~VII.22]{ACMT25} wrote a random permutation in terms of three random functions and an auxiliary permutation, and recorded the three functions with compressed oracles. In this way they studied the sponge with quantum access to the permutation and its inverse, and stated the following advantage bound for $q$ queries on inputs of at most $\ell$ blocks, with $m=\min(r,c)$:
\[
  O\bigl(\ell^2\sqrt{q^9 2^{-m}}+\ell^3(q^5 2^{-m})^{1/4}\bigr).
\]
So, the sponge on a public permutation had a stated bound for quantum indifferentiability, and Duplex had a classical bound that charged each call once. In this paper we revisit the first and extend the second to quantum access to the permutation.

\subsection{Our results}\label{sec:results}
We ask first how many quantum queries the sponge bound allows, and then how the answer changes when the caller sees intermediate outputs. We study the sponge and Duplex on a uniformly random permutation $\pi$ of $b$-bit strings, with quantum access to $\pi$ and $\pi^{-1}$. All our bounds are stated in terms of the error scale
\[
  \deltasp=\sqrt{b2^{-c}+2^{-r}}.
\]
The formal statements are in \cref{sec:main-results}, and \cref{tab:results} lists them. In every case the simulator has quantum access to the ideal functionality and does not see the construction queries of the distinguisher. We obtain four results:
\begin{itemize}
  \item \emph{The proof of Alagic et al.\ has a gap} (\cref{sec:acmt}). Their comparison of the real and ideal states fails for a distinguisher that makes a constant number of queries (\cref{prop:acmt-invariant}), and no comparison that maps database basis states to basis states repairs it in the same experiment (\cref{prop:acmt-nogo}). This distinguisher has only a small advantage, so the gap is in the proof and gives no attack. Their argument therefore does not establish the stated bound.
  \item \emph{The sponge is quantum indifferentiable} (\cref{thm:sp-single}). A distinguisher that makes $q$ queries in total, with inputs of at most $\ell$ blocks, has advantage $O(\ell^6q^3\deltasp+2^{-b})$ against the sponge with one output block. For $r=c=b/2$ and inputs of polynomial length, the advantage is exponentially small for $q\le 2^{(1/12-\varepsilon)b}$ for any fixed $0<\varepsilon<1/12$. The corresponding exponent in the bound stated by Alagic et al.\ is $1/18$. Our dependence on the input length is worse. A bound of the same form holds for padded inputs with several output blocks (\cref{thm:sp-xof}).
  \item \emph{Duplex is quantum indifferentiable for transcript queries} (\cref{thm:transcript}). A transcript query asks, in superposition, for the outputs at all prefixes of a sequence of at most $\ell$ blocks. For $p$ permutation queries and $a$ transcript queries, the advantage is $O(\ell^3(p+2\ell a)^3\deltasp+2^{-b})$.
  \item \emph{Duplex is quantum indifferentiable for online calls} (\cref{thm:online}). Here the distinguisher uses the classical session interface of Degabriele et al., and interleaves its calls to several sessions with quantum permutation queries. For $p$ permutation queries and $a$ online calls across all sessions, the advantage is $O((p+a)^3\deltasp+2^{-b})$. As in the classical bound of Degabriele et al., each call is charged once. Our simulator has coherent access to the same labels on explicit histories, not just classical session handles.
\end{itemize}
\begin{table}[htbp]\centering
  \begin{tabular}{@{}llll@{}}\toprule
    Construction & One construction call & Coefficient & Result\\\midrule
    Sponge & Quantum input & $O(\ell^6 q^3)$ & \cref{thm:sp-single}\\
    Padded XOF & Quantum input and length & $O(\bar\ell^6s^3q^3)$ & \cref{thm:sp-xof}\\
    Duplex & Quantum transcript & $O(\ell^3(p+2\ell a)^3)$ & \cref{thm:transcript}\\
    Duplex & Classical online block & $O((p+a)^3)$ & \cref{thm:online}\\\bottomrule
  \end{tabular}
  \caption{Quantum indifferentiability with forward and inverse permutation queries. The columns are explained in \cref{sec:results}.}\label{tab:results}
\end{table}

In \cref{tab:results}, the coefficient in each row multiplies $\deltasp$ in an advantage bound with an additional term $O(2^{-b})$. In the sponge rows, $q$ counts all queries. For the extendable-output function (XOF), $s$ bounds the number of output blocks, and $\bar\ell$ also counts the zero blocks absorbed to produce them. In the Duplex rows, $p$ counts permutation queries, $a$ counts construction queries, and $\ell$ bounds the number of blocks in one transcript.

The two Duplex results answer different questions. A transcript query asks for every output on a path at once, in superposition. An online distinguisher instead chooses each block after seeing the previous output, and may keep arbitrary quantum memory between calls. In the online experiment, the simulator may query the labels of explicit input histories in superposition, but it has no access to the sessions of the distinguisher.

Our sponge proof keeps the decomposition of the permutation and the reduction to an overwrite sponge from Alagic et al. It changes how the simulator selects a path (\cref{def:sp-tail-selection}), and it compares the real and ideal states by a map that does not send basis states to basis states (\cref{def:sp-J}). After the technical overview, \cref{sec:intro-acmt} explains in its notation where their comparison fails and why ours avoids the failure.

\subsection{Technical overview}\label{sec:overview}
We explain the proofs using a sponge on two blocks. After the first round the rate output has three different uses. The sponge adds the next block to it. A Duplex transcript returns it as part of the answer. An online caller can use it to choose the next block. We begin with the sponge and explain how to simulate the permutation queries that occur in the two rounds. We then show what changes in the comparison for each use of Duplex.

\subsubsection{Structure of the proofs}
Consider first a user who asks only for the final output. In the real experiment the user can compute that output in two ways: by querying the sponge or by evaluating the public permutation on the successive blocks. In the ideal experiment a random function answers the first type of query. The simulator has to answer the permutation queries so that the two ways of computing the output still agree, up to a small error. Yet the simulator receives only the permutation queries.

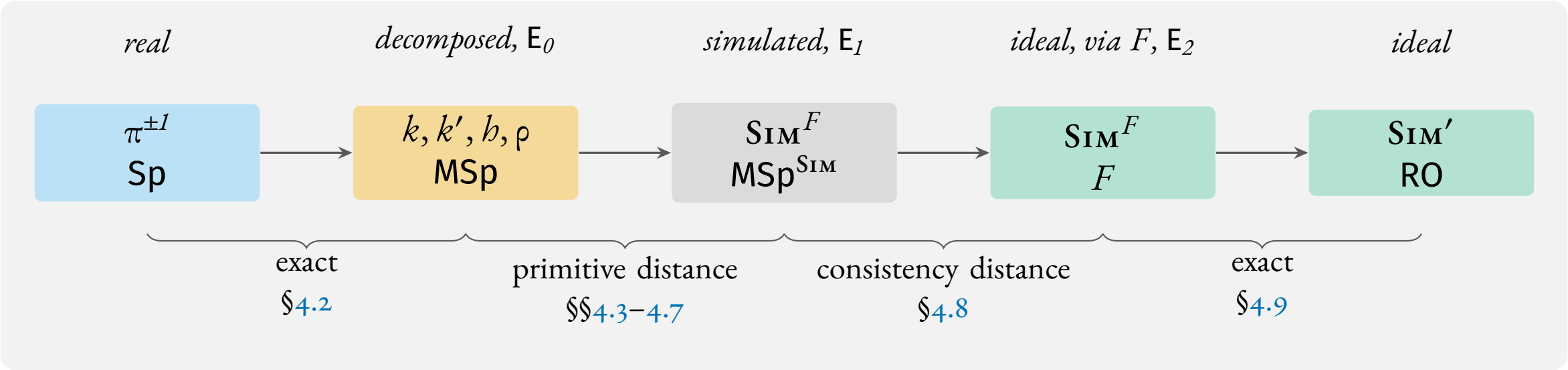
\begin{figure}[htbp]
  \centering
  \begin{tikzpicture}[sfig]
    \path[use as bounding box] (0,-1.4) rectangle (\linewidth,2.25);
    \fill[panel] (0,-1.4) rectangle (\linewidth,2.25);
    \tikzset{exp/.style={rd,text width=2.05cm,minimum height=11mm},
      steplab/.style={lab,below=4pt,align=center,text width=2.9cm}}
    \foreach \i/\x/\t/\s/\c in {1/1.45/real/perm/{$\pi^{\pm1}$\\$\Sp$},
      2/4.6/{decomposed, $\mathsf E_0$}/func/{$k,k',h,\rho$\\$\MSp$},
      3/7.75/{simulated, $\mathsf E_1$}/view/{$\Sim^F$\\$\MSp^{\Sim}$},
      4/10.9/{ideal, via $F$, $\mathsf E_2$}/ideal/{$\Sim^F$\\$F$},
      5/14.05/ideal/ideal/{$\Sim'$\\$\RO$}}{
    \node[exp,\s] (e\i) at (\x,.75) {\c};
    \node[lab,font=\footnotesize\itshape] at (\x,1.85) {\t};}
    \foreach \i/\j/\l in {1/2/{exact\\\S\ref{sec:sp-decomposition}},
    2/3/{primitive distance\\\S\S\ref{sec:sp-tails}--\ref{sec:sp-primitive-section}},
    3/4/{consistency distance\\\S\ref{sec:sp-validity-section}},
    4/5/{exact\\\S\ref{sec:sp-proofs}}}{
    \draw[wire] (e\i) -- (e\j);
    \draw[brace] (e\j.south|-0,-.05) -- (e\i.south|-0,-.05) node[midway,steplab] {\l};}
  \end{tikzpicture}
  \caption[Chain of experiments for the sponge]{The chain of experiments in the proof for the sponge. Each box shows the primitive interface on the top line and the construction on the bottom line. The overwrite sponge $\MSp$ and the simulator $\Sim$ are described in \cref{sec:overview}; $F$ is the ideal overwrite function and $\RO$ the ideal function of the sponge. The middle three experiments are the experiments $\mathsf E_0,\mathsf E_1,\mathsf E_2$ of \cref{fig:ov-experiments}. In them the construction is shown in overwrite coordinates, and the sponge is computed from it by the triangular transformation. The last exact arrow refers to the change of tables only; the efficient replacement of $\rho$ has a separate error. The proofs for Duplex in \cref{sec:transcript,sec:online} follow the same chain with a different construction circuit.}\label{fig:ov-structure}
\end{figure}

\Cref{fig:ov-structure} shows how we separate the two tasks in this simulation. We first express the permutation in terms of three random functions $k,k',h$ and an auxiliary permutation $\rho$. We also change the input blocks so that each new block replaces the rate. We call the resulting construction the \emph{overwrite sponge} $\MSp$. In the middle three experiments of the figure, we first replace the three functions by their simulator, keeping the construction circuit. Then we replace that circuit by a direct query to the ideal overwrite function $F$. We call the changes in acceptance probability the \emph{primitive distance} and the \emph{consistency distance}, respectively. At the end we translate $F$ back to the ideal sponge function $\RO$. The efficient implementation of $\rho$ adds a separate error, absorbed into the main bound (\cref{sec:sp-efficiency}).

For the primitive distance, we have to explain how the simulator finds an input of the overwrite sponge from the records left by primitive queries. This is the first obstacle. The second is that a subsequent query can erase one of those records. We describe how we compare the two experiments when this happens. For the consistency distance we use the same records to check the answer of one complete construction circuit against $F$.

For Duplex the next two obstacles concern the cost of successive outputs. For a transcript, we want to return all the intermediate outputs at the cost of a single path. For an online session, we want to continue the path after the user has made other permutation queries. In this case the primitive comparison still applies, but we need a new consistency argument.

\subsubsection{The decomposition and the overwrite sponge}\label{sec:overview-overwrite}
To see which values enter the next capacity, we separate the operations on the two parts of the state. Following Alagic et al.~\cite[Eq.~(12)]{ACMT25}, we write the permutation as four layers (\cref{def:sp-decomp}). The first layer adds $k(x)$ to the capacity, where $x$ is the current rate. The second applies a uniform permutation $\rho$ of $b$-bit strings. The third adds $k'(x')$ to the capacity, where $x'$ is the new rate. The fourth adds $h(z)$ to the rate, where $z$ is the current capacity. Here $k,k'\colon\bits^r\to\bits^c$ and $h\colon\bits^c\to\bits^r$ are independent random functions. For every choice of $k,k',h$ the composition with a uniform $\rho$ is a uniform permutation, so the four layers realise $\pi$ exactly. We let the distinguisher query $k,k',h$ and $\rho$ separately, which only strengthens it. We fix a permutation $\rho$ with few rate collisions, which fails with probability $O(2^{-b})$ (\cref{lem:sp-perm}), and we implement $k,k',h$ by compressed oracles (\cref{def:cfo}) with databases $K,K',H$.

\begin{figure}[htbp]
  \centering
  \begin{tikzpicture}[sfig]
    \path[use as bounding box] (0,-.45) rectangle (\linewidth,7.05);
    \begin{scope}[yshift=3.85cm]
      \fill[panel] (0,-.45) rectangle (\linewidth,3.2);
      \node[title] at (.15,2.85) {(a)\ \ sponge};
      \node[anchor=east] at (.75,1.5) {$0^r$};
      \node[anchor=east] at (.75,0) {$0^c$};
      \node[add] (a1) at (1.25,1.5) {\plus};
      \node at (1.25,2.35) {$X_1$};
      \draw[wire] (1.25,2.12) -- (a1);
      \draw[wire] (.75,1.5) -- (a1);
      \draw[line] (a1) -- (1.6,1.5);
      \draw[line] (.75,0) -- (1.6,0);
      \dround[s=1.45,h={$h$},n=r1,ri={$\sigma_1$},ro={$x_1$},cw={$w_1$},co={$z_1$},rf={$v_1$}]{(1.6,0)}
      \node[add] (a2) at (7.85,1.5) {\plus};
      \node at (7.85,2.35) {$X_2$};
      \draw[wire] (7.85,2.12) -- (a2);
      \draw[wire] (r1-re) -- (a2);
      \draw[line] (a2) -- (8.2,1.5);
      \draw[line] (r1-ce) -- (8.2,0);
      \dround[s=1.45,h={$h$},n=r2,ri={$\sigma_2$},ro={$x_2$},cw={$w_2$},co={$z_2$},rf={$v_2$}]{(8.2,0)}
      \draw[wire] (r2-re) -- (15.1,1.5);
      \draw[wire] (r2-ce) -- (15.1,0);
    \end{scope}
    \begin{scope}
      \fill[panel] (0,-.45) rectangle (\linewidth,3.2);
      \node[title] at (.15,2.85) {(b)\ \ overwrite sponge};
      \node[anchor=east] at (.75,0) {$0^c$};
      \draw[line] (.75,0) -- (1.6,0);
      \node at (1.25,2.35) {$\sigma_1$};
      \draw[line] (1.25,2.12) |- (1.6,1.5);
      \dround[s=1.45,n=q1,ro={$x_1$},cw={$w_1$},co={$z_1$}]{(1.6,0)}
      \draw[line] (q1-re) -- ++(.4,0) coordinate (e1);
      \draw[line] ($(e1)+(0,-.13)$) -- ($(e1)+(0,.13)$);
      \node[lab,below=3pt] at ($(q1-re)+(.45,0)$) {overwritten};
      \draw[line] (q1-ce) -- (8.2,0);
      \node at (7.85,2.35) {$\sigma_2$};
      \draw[line] (7.85,2.12) |- (8.2,1.5);
      \dround[s=1.45,h={$h$},n=q2,ro={$x_2$},cw={$w_2$},co={$z_2$},rf={$\MSp(\sigma_1\sigma_2)$}]{(8.2,0)}
      \draw[wire] (q2-re) -- (15.1,1.5);
      \draw[wire] (q2-ce) -- (15.1,0);
    \end{scope}
  \end{tikzpicture}
  \caption[Running example in the sponge and the overwrite sponge]{The running example of \cref{sec:overview}, with the rate on the top wire and the capacity on the bottom wire. (a) The sponge on two blocks $X_1X_2$, with each query to $\pi$ written as the four layers $\pi_k$, $\rho$, $\pi_{k'}$, $\pi_h$ of the decomposition. (b) The overwrite sponge on $\sigma_1\sigma_2$. Each block replaces the rate, so the round of $\sigma_1$ does not read $h$. For $\sigma_1=X_1$ and $\sigma_2=X_2\oplus v_1$ the two computations have the same rounds and the same output, $\MSp(\sigma_1\sigma_2)=v_2$.}\label{fig:ov-path}
\end{figure}
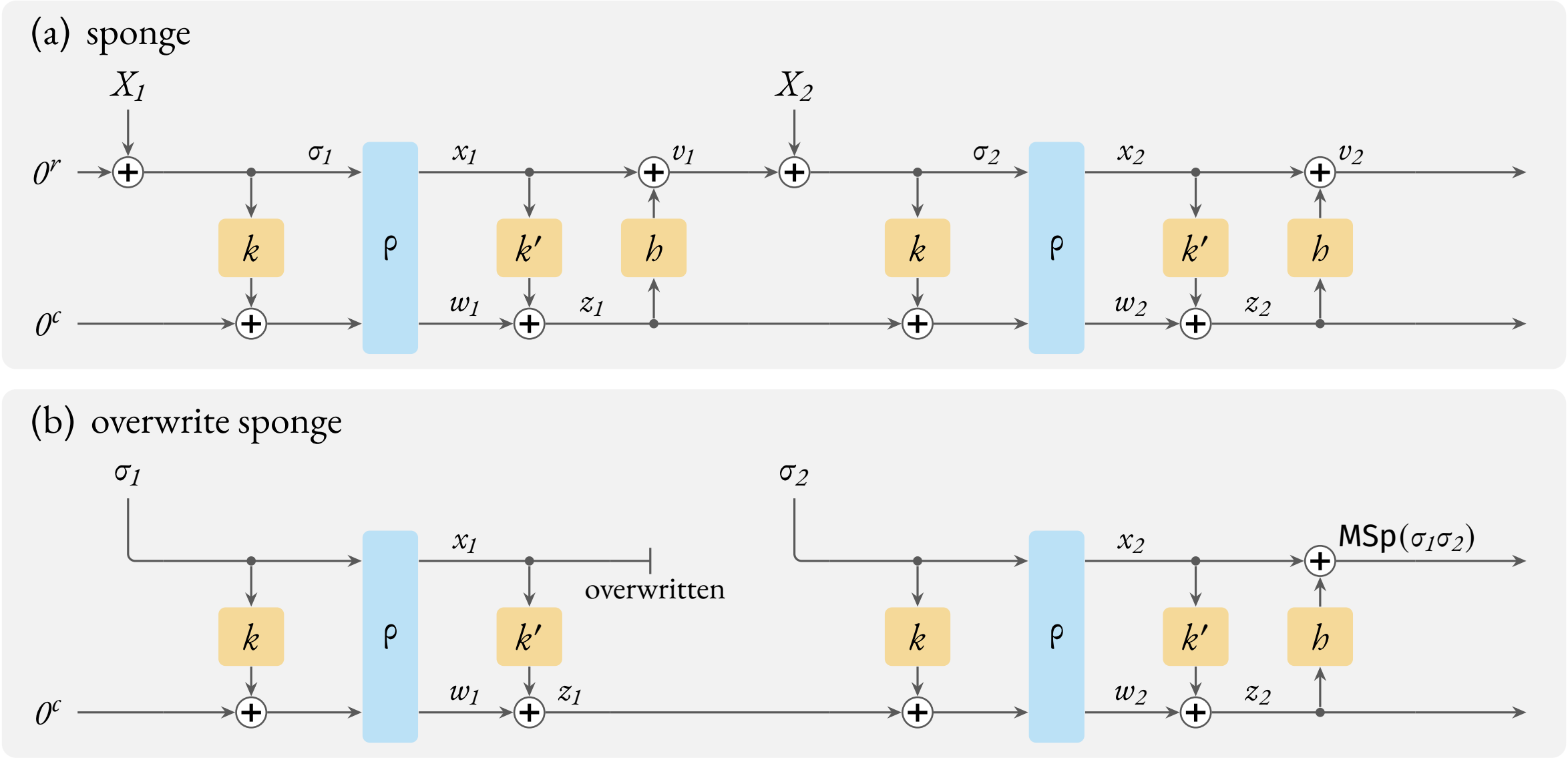

We use the sponge on two blocks $X_1X_2$ as a running example (\cref{fig:ov-path}a). The state starts at $(0^r,0^c)$. The first block is added to the rate, which gives the rate $\sigma_1=X_1$, and the first query to $\pi$ computes
\[
  (x_1,w_1)=\rho(\sigma_1,k(\sigma_1)),\qquad z_1=w_1\oplus k'(x_1),\qquad v_1=x_1\oplus h(z_1).
\]
After this query the rate is $v_1$ and the capacity is $z_1$. The second block is added to the rate, which gives $\sigma_2=X_2\oplus v_1$, and the second query computes
\[
  (x_2,w_2)=\rho(\sigma_2,z_1\oplus k(\sigma_2)),\qquad z_2=w_2\oplus k'(x_2),\qquad v_2=x_2\oplus h(z_2).
\]
The output of the sponge is the final rate $v_2$. In general, the sponge $\Sp$ is the function that maps each nonempty string of $r$-bit blocks, without padding, to its single output block (\cref{def:sp}), and the padded XOF evaluates it on the padded input and obtains each further output block by appending one more zero block (\cref{thm:sp-xof}). Equivalently, $\Sp(X)$ is the last output of a Duplex session that absorbs the blocks of $X$; in the example, $v_1$ and $v_2$ are the two outputs of such a session (\cref{def:dup}).

In the sponge, the second block enters the permutation as $\sigma_2=X_2\oplus x_1\oplus h(z_1)$. So every round reads $h$, and the capacity $z_2$ depends on the earlier answer $h(z_1)$. Alagic et al.\ removed this dependence by writing each block into the rate instead of adding it. This gives the \emph{overwrite sponge} $\MSp$ (\cref{def:sp-msp}). We denote its blocks by $\sigma_1,\sigma_2,\dots$ to distinguish them from the blocks of the sponge. On the input $\sigma_1\sigma_2$ its first round starts from the rate $\sigma_1$ and the capacity $0^c$ and computes
\[
  (x_1,w_1)=\rho(\sigma_1,k(\sigma_1)),\qquad z_1=w_1\oplus k'(x_1).
\]
The rate $x_1$ is then replaced by the block $\sigma_2$, and the second round computes
\[
  (x_2,w_2)=\rho(\sigma_2,z_1\oplus k(\sigma_2)),\qquad z_2=w_2\oplus k'(x_2),\qquad \MSp(\sigma_1\sigma_2)=x_2\oplus h(z_2).
\]
These are the two rounds of \cref{fig:ov-path}b. The capacities $z_1,z_2$ depend only on $k,k',\rho$ and the blocks, and $h$ is read only once, at the final capacity $z_2$.

The sponge can still be computed from the overwrite sponge. If we set $\sigma_1=X_1$ and $\sigma_2=X_2\oplus v_1$, the overwrite sponge on $\sigma_1\sigma_2$ performs the same two rounds as the sponge on $X_1X_2$, and it returns the same value $v_2$. The block $\sigma_2$ contains $v_1=x_1\oplus h(z_1)$, and this is the value $\MSp(\sigma_1)$ that the overwrite sponge returns on the one-block input $\sigma_1$. So the sponge on $X_1X_2$ is computed with two queries to the overwrite sponge. The first query, on $\sigma_1$, returns $v_1$, and the second, on $\sigma_1\sigma_2$, returns the output.

The proof uses this relation for inputs of every length, and also with the ideal function $\RO$ in place of the sponge. We therefore state it for arbitrary functions of sequences of blocks. We call such a function an \emph{ordinary function}, and denote it by $f$, when its inputs are inputs $X=X_1\cdots X_d$ of the sponge. We call it an \emph{overwrite function}, and denote it by $g$, when its inputs are inputs $\sigma=\sigma_1\cdots\sigma_d$ of the overwrite sponge. So the sponge $\Sp$ is an ordinary function and the overwrite sponge $\MSp$ is an overwrite function. Given an overwrite function $g$, we define an ordinary function $f$ by
\[
  f(X_1\cdots X_d)=g(\sigma_1\cdots\sigma_d),\qquad \sigma_1=X_1,\qquad \sigma_j=X_j\oplus g(\sigma_1\cdots\sigma_{j-1})\quad(2\le j\le d).
\]
We call the map $T\colon g\mapsto f$ the \emph{triangular transformation} (\cref{def:sp-triangular}). For two blocks it reads $f(X_1)=g(X_1)$ and $f(X_1X_2)=g(\sigma_1\sigma_2)$ with $\sigma_2=X_2\oplus g(X_1)$, which is the relation of the running example. So the sponge is the triangular transformation of the overwrite sponge. For $g=\MSp$, the block $\sigma_j$ is the block $X_j$ plus the previous output $v_{j-1}$ of the Duplex session on $X$.

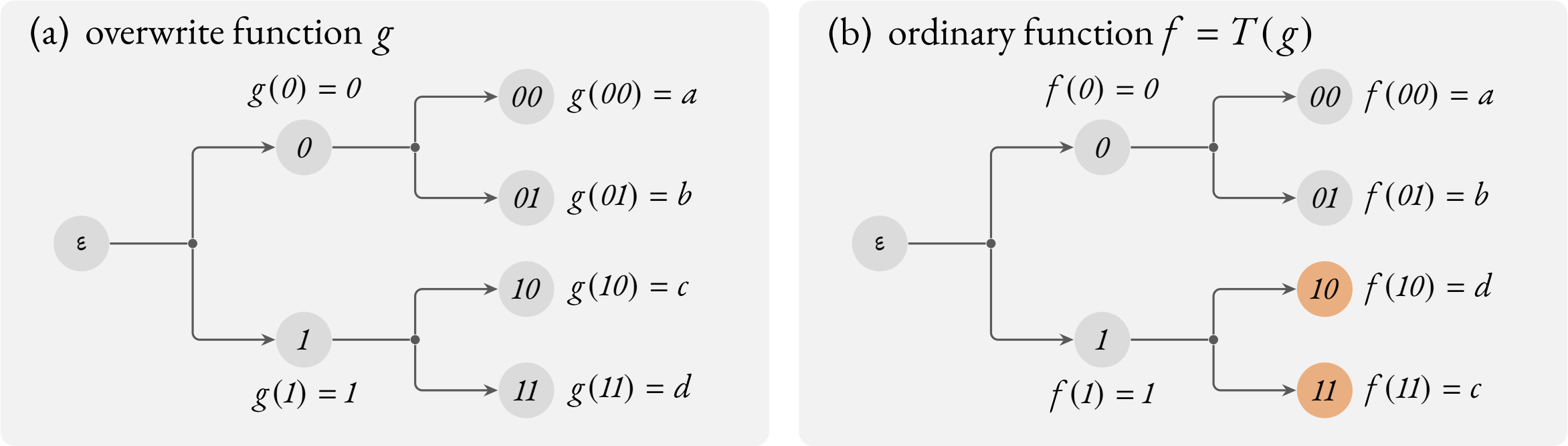
\begin{figure}[htbp]
  \centering
  \begin{tikzpicture}[sfig]
    \path[use as bounding box] (0,-.1) rectangle (\linewidth,4.3);
    \newcommand{\tritree}[4]{%
      \node[capnode] (e) at (.8,1.9) {$\varepsilon$};
      \node[capnode] (n0) at (3.0,2.85) {$0$};
      \node[capnode] (n1) at (3.0,.95) {$1$};
      \node[capnode] (n00) at (5.2,3.35) {$00$};
      \node[capnode] (n01) at (5.2,2.35) {$01$};
      \node[capnode,#4] (n10) at (5.2,1.45) {$10$};
      \node[capnode,#4] (n11) at (5.2,.45) {$11$};
      \node[dot] (fe) at (1.9,1.9) {};
      \node[dot] (f0) at (4.1,2.85) {};
      \node[dot] (f1) at (4.1,.95) {};
      \draw[line] (e) -- (fe);
      \draw[wire] (fe) |- (n0);
      \draw[wire] (fe) |- (n1);
      \draw[line] (n0) -- (f0);
      \draw[wire] (f0) |- (n00);
      \draw[wire] (f0) |- (n01);
      \draw[line] (n1) -- (f1);
      \draw[wire] (f1) |- (n10);
      \draw[wire] (f1) |- (n11);
      \node[lab,above=1pt] at (n0.north) {$#1(0)=0$};
      \node[lab,below=1pt] at (n1.south) {$#1(1)=1$};
      \node[lab,right=1pt] at (n00.east) {$#1(00)=a$};
      \node[lab,right=1pt] at (n01.east) {$#1(01)=b$};
      \node[lab,right=1pt] at (n10.east) {$#1(10)=#2$};
      \node[lab,right=1pt] at (n11.east) {$#1(11)=#3$};}
    \begin{scope}
      \fill[panel] (0,-.1) rectangle (7.6,4.3);
      \node[title] at (.15,3.95) {(a)\ \ overwrite function $g$};
      \tritree{g}{c}{d}{}
    \end{scope}
    \begin{scope}[xshift={\linewidth-7.6cm}]
      \fill[panel] (0,-.1) rectangle (7.6,4.3);
      \node[title] at (.15,3.95) {(b)\ \ ordinary function $f=T(g)$};
      \tritree{f}{d}{c}{hilite}
    \end{scope}
  \end{tikzpicture}
  \caption[Triangular transformation on blocks of one bit]{The triangular transformation of \cref{def:sp-triangular} on blocks of one bit, for inputs of at most two blocks. A node is an input, and the value of the function is written next to it. (a) An overwrite function $g$ with $g(0)=0$ and $g(1)=1$. (b) The ordinary function $f=T(g)$, with $f(X_1)=g(X_1)$ and $f(X_1X_2)=g(\sigma_1\sigma_2)$ for $\sigma_1=X_1$ and $\sigma_2=X_2\oplus g(X_1)$. Below the first block $0$ the values stay in place, since $g(0)=0$. Below the first block $1$ the two values are exchanged (highlighted), since $g(1)=1$. So the values of $f$ on two blocks are the values of $g$ on two blocks in a different order.}\label{fig:ov-triangular}
\end{figure}

The transformation has two properties. First, it can be inverted. Given $f$ and an overwrite input $\sigma_1\cdots\sigma_d$, the blocks of the sponge are recovered in order as
\[
  X_1=\sigma_1,\qquad X_j=\sigma_j\oplus f(X_1\cdots X_{j-1})\quad(2\le j\le d),
\]
and then $g(\sigma_1\cdots\sigma_d)=f(X_1\cdots X_d)$ (\cref{eq:sp-inverse}). In both directions a query on $d$ blocks takes $O(d)$ queries to the other function. Second, $T$ maps a uniform function to a uniform function. \Cref{fig:ov-triangular} shows the reason on blocks of one bit. Once the value $g(X_1)$ is fixed, the map $X_2\mapsto X_2\oplus g(X_1)$ is a permutation of the second blocks. So the values of $f$ on the inputs $X_1X_2$ are the values of $g$ on the inputs $X_1\sigma_2$ in a different order. The values of a uniform $g$ on two blocks are independent of $g(X_1)$, so they stay independent and uniform in the new order. An induction over the number of blocks gives the claim for inputs of every length.

These properties give the exact changes of input coordinates at the two ends of the chain. In the first step the sponge is computed from the overwrite sponge by $T$. A query to the sponge on $\ell$ blocks then takes $O(\ell)$ queries to the overwrite sponge, each of at most $\ell$ blocks. In the last step the ideal function $\RO$ of the sponge is given, and the final simulator obtains its overwrite function $F=T^{-1}(\RO)$ from it. Since $T$ is a bijection that maps a uniform function to a uniform function, $F$ is a uniform overwrite function, and we call it the \emph{ideal overwrite function}. The remaining steps of the chain concern the overwrite sponge, whose inputs we write as $\sigma=\sigma_1\cdots\sigma_d$.

\subsubsection{The simulator and the two distances}
In the ideal experiment of indifferentiability the construction queries are answered by an ideal function, here the ideal overwrite function $F$, and a simulator $\Sim$ answers the queries to the primitive. The answers of the simulator must be consistent with $F$: a distinguisher that computes the overwrite sponge from them should obtain the values of $F$. The simulator answers the queries to $k$ and $k'$ by compressed oracles with databases $K$ and $K'$, exactly as the real functions are implemented. Only the queries to $h$ are answered differently.

The function $h$ is always evaluated on the capacity of the current state (\cref{fig:ov-path}). We therefore call an input $z\in\bits^c$ of $h$ a \emph{capacity}, and we speak of a query to $h$ at the capacity $z$. The overwrite sponge does not output its capacity. Its last operation, however, reads $h$ at its final capacity: on $\sigma_1\sigma_2$ it returns $x_2\oplus h(z_2)$. So the answer to the query at $z_2$ decides the value that the overwrite sponge returns, and consistency with $F$ requires
\[
  h(z_2)=F(\sigma_1\sigma_2)\oplus x_2.
\]
The query to $h$ contains only the capacity $z_2$. To answer in this way our simulator finds the input $\sigma_1\sigma_2$ and the rate $x_2$ that belong to this capacity.
\begin{figure}[htbp]
  \centering
  \begin{tikzpicture}[sfig]
    \path[use as bounding box] (0,-1.35) rectangle (\linewidth,3.55);
    \begin{scope}
      \fill[panel] (0,-1.35) rectangle (11.3,3.55);
      \node[title] at (.15,3.2) {(a)\ \ exactly one tail};
      \node[anchor=east] at (.75,0) {$0^c$};
      \draw[line] (.75,0) -- (1.2,0);
      \node at (.9,2.55) {$\sigma_1$};
      \draw[line] (.9,2.3) |- (1.2,1.5);
      \dround[s=1.15,n=a,ro={$x_1$},co={$z_1$},ak={$K(\sigma_1)$},akp={$K'(x_1)$}]{(1.2,0)}
      \draw[line] (a-re) -- ++(.15,0) coordinate (e1);
      \draw[line] ($(e1)+(0,-.13)$) -- ($(e1)+(0,.13)$);
      \draw[line] (a-ce) -- (5.55,0);
      \node at (5.25,2.55) {$\sigma_2$};
      \draw[line] (5.25,2.3) |- (5.55,1.5);
      \dround[s=1.15,h={$h$},hs=ideal,n=b,ro={$x_2$},co={$z_2$},rf={$F(\sigma_1\sigma_2)$},ak={$K(\sigma_2)$},akp={$K'(x_2)$},ah={answer $F(\sigma_1\sigma_2)\oplus x_2$}]{(5.55,0)}
      \draw[wire] (b-re) -- (11.0,1.5);
      \draw[wire] (b-ce) -- (11.0,0);
    \end{scope}
    \begin{scope}[xshift={\linewidth-3.9cm}]
      \fill[panel] (0,-1.35) rectangle (3.9,3.55);
      \node[title] at (.15,3.2) {(b)\ \ otherwise};
      \node[dot] (hd) at (2.0,0) {};
      \node[func] (h) at (2.0,.75) {$h$};
      \node[add] (ha) at (2.0,1.5) {\plus};
      \draw[wire] (.5,1.5) -- (ha);
      \draw[wire] (ha) -- (3.5,1.5);
      \draw[line] (.5,0) -- (hd);
      \draw[wire] (hd) -- (3.5,0);
      \draw[wire] (hd) -- (h);
      \draw[wire] (h) -- (ha);
      \node[lab,above] at (1.2,0) {$z$};
      \node[ann,below=6.6mm] at (2.0,0) {answer $H(z)$};
    \end{scope}
  \end{tikzpicture}
  \caption[Answer of the simulator to a query to $h$]{The answer of the simulator to a query to $h$ (\cref{def:sp-simulator}). (a) The records $K(\sigma_1)$, $K'(x_1)$, $K(\sigma_2)$ and $K'(x_2)$ make $\sigma_1\sigma_2$ a tail of the queried capacity $z_2$, with head $x_2$. The simulator answers $F(\sigma_1\sigma_2)\oplus x_2$, so that the overwrite sponge returns $F(\sigma_1\sigma_2)$ on $\sigma_1\sigma_2$. (b) If $z$ has no tail or the database fails weak goodness, the simulator answers from its own database $H$.}\label{fig:ov-simulator}
\end{figure}
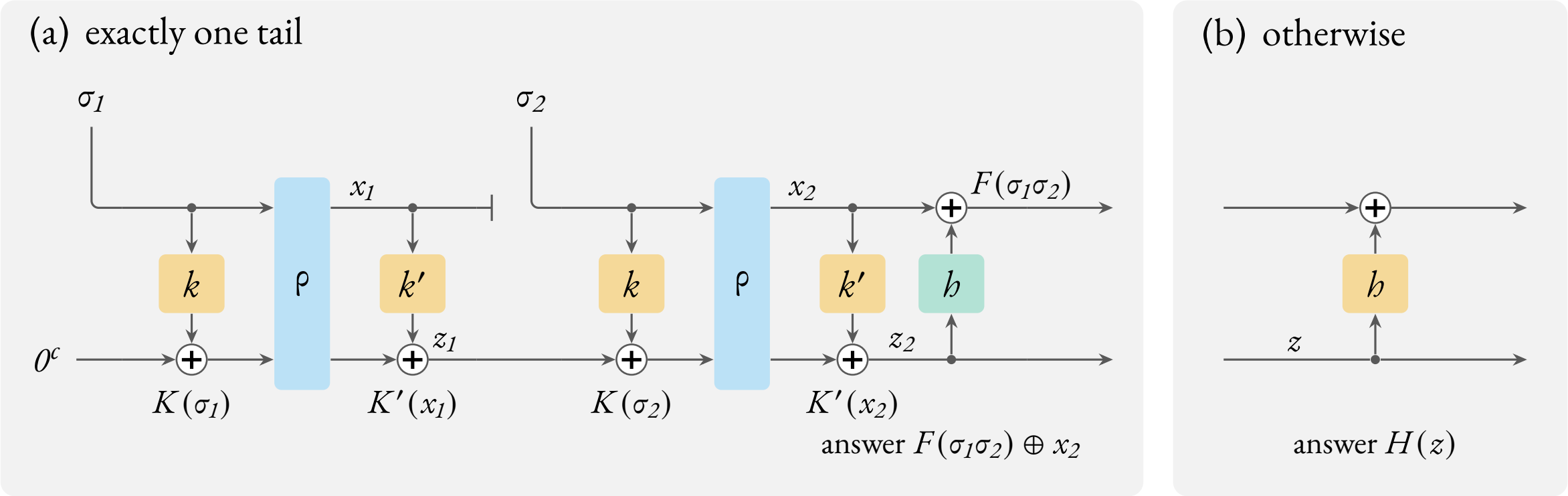

The simulator therefore searches its databases $K$ and $K'$ for an input that leads to the queried capacity $z$. We call an input $\sigma_1\cdots\sigma_d$ of the overwrite sponge a \emph{tail} of $z$ if all its rounds can be computed from $\rho$ and the records of $K$ and $K'$, and its final capacity is $z$. We call the rate $x_d$ of its last round the \emph{head} of the tail (\cref{def:sp-tail}). In \cref{fig:ov-simulator}a the four records $K(\sigma_1),K'(x_1),K(\sigma_2),K'(x_2)$ make $\sigma_1\sigma_2$ a tail of $z_2$, and its head is $x_2$. If the databases pass our weak goodness test (\cref{def:sp-goodness}) and $z$ has a tail $\tau$ with head $\bar x$, the simulator answers $F(\tau)\oplus\bar x$. Otherwise it answers from its own database $H$, as a compressed oracle for $h$ would (\cref{fig:ov-simulator}b, \cref{def:sp-simulator}).

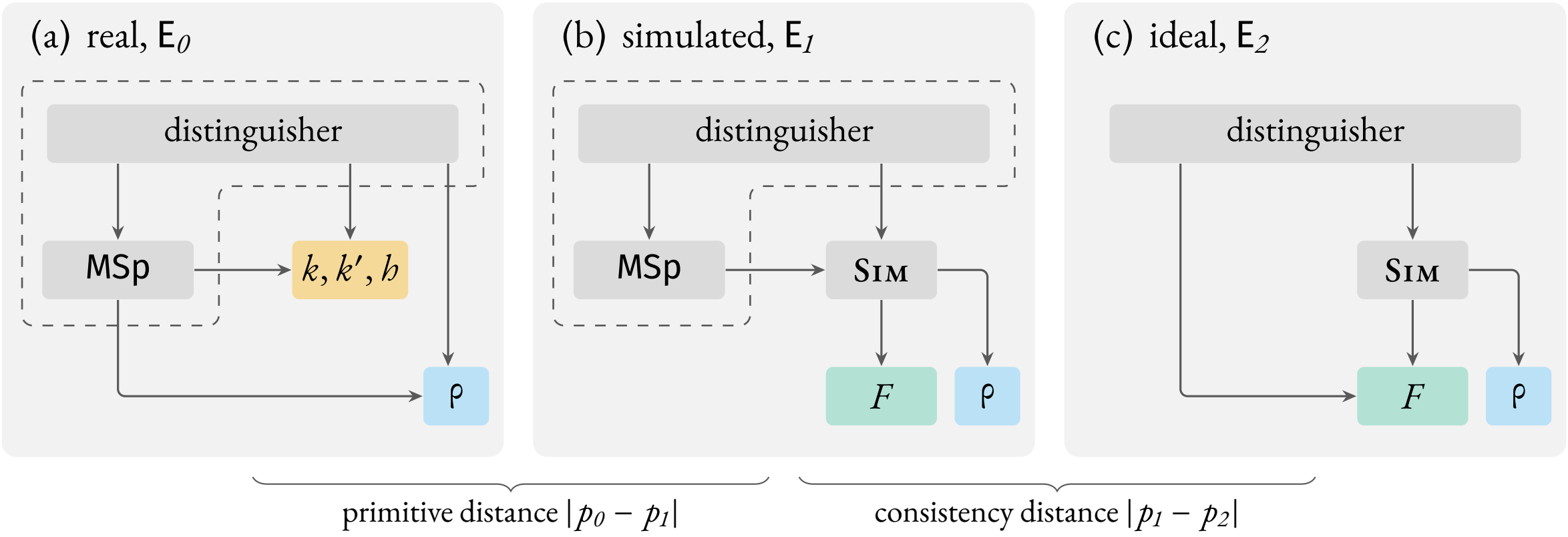
\begin{figure}[htbp]
  \centering
  \begin{tikzpicture}[sfig]
    \path[use as bounding box] (0,-1.05) rectangle (\linewidth,4.5);
    \tikzset{bx/.style={minimum width=15mm},pb/.style={minimum width=11mm},rh/.style={perm,minimum width=6.5mm},
      frame/.style={draw=wirecol,dashed,line width=.5pt,rounded corners=3pt}}
    \newcommand{\dist}{\node[view,text width=3.9cm] (d) at (2.485,3.2) {distinguisher};}
    \newcommand{\encl}{\draw[frame] (.2,3.72) -- (4.77,3.72) -- (4.77,2.68) -- (2.15,2.68) -- (2.15,1.3) -- (.2,1.3) -- cycle;}
    \begin{scope}
      \fill[panel] (0,0) rectangle (4.97,4.5);
      \node[title] at (.15,4.15) {(a)\ \ real, $\mathsf E_0$};
      \dist\encl
      \node[view,bx] (c) at (1.15,1.85) {$\MSp$};
      \node[func,pb] (p) at (3.45,1.85) {$k,k',h$};
      \node[rh] (r) at (4.5,.6) {$\rho$};
      \draw[wire] (c|-d.south) -- (c);
      \draw[wire] (p|-d.south) -- (p);
      \draw[wire] (c) -- (p);
      \draw[wire] (4.42,0|-d.south) -- (4.42,0|-r.north);
      \draw[wire] (c) |- (r);
    \end{scope}
    \begin{scope}[xshift={.5\linewidth-2.485cm}]
      \fill[panel] (0,0) rectangle (4.97,4.5);
      \node[title] at (.15,4.15) {(b)\ \ simulated, $\mathsf E_1$};
      \dist\encl
      \node[view,bx] (c) at (1.15,1.85) {$\MSp$};
      \node[view,pb] (p) at (3.45,1.85) {$\Sim$};
      \node[ideal,pb] (f) at (3.45,.6) {$F$};
      \node[rh] (r) at (4.5,.6) {$\rho$};
      \draw[wire] (c|-d.south) -- (c);
      \draw[wire] (p|-d.south) -- (p);
      \draw[wire] (c) -- (p);
      \draw[wire] (p) -- (f);
      \draw[wire] (p) -| (r);
    \end{scope}
    \begin{scope}[xshift={\linewidth-4.97cm}]
      \fill[panel] (0,0) rectangle (4.97,4.5);
      \node[title] at (.15,4.15) {(c)\ \ ideal, $\mathsf E_2$};
      \dist
      \node[view,pb] (p) at (3.45,1.85) {$\Sim$};
      \node[ideal,pb] (f) at (3.45,.6) {$F$};
      \node[rh] (r) at (4.5,.6) {$\rho$};
      \draw[wire] (p|-d.south) -- (p);
      \draw[wire] (p) -- (f);
      \draw[wire] (p) -| (r);
      \draw[wire] (1.15,0|-d.south) |- (f);
    \end{scope}
    \draw[brace] (.5\linewidth-.15cm,-.2) -- (2.485,-.2) node[midway,lab,below=4pt] {primitive distance $|p_0-p_1|$};
    \draw[brace] (\linewidth-2.485cm,-.2) -- (.5\linewidth+.15cm,-.2) node[midway,lab,below=4pt] {consistency distance $|p_1-p_2|$};
  \end{tikzpicture}
  \caption[Three experiments of the overview]{The three experiments of the overview. In each of them the distinguisher queries a construction interface (left) and a primitive interface (right). The permutation $\rho$ is the same fixed permutation in all three experiments. (a) The real functions and $\rho$ answer the primitive queries, and the circuit of $\MSp$ computes the construction from them. (b) The simulator answers the primitive queries with the help of $F$ and $\rho$, and the circuit of $\MSp$ queries the simulator. (c) The construction queries go to $F$ directly. For the primitive distance, the distinguisher and the circuit of $\MSp$ (dashed frame) form one distinguisher, which queries the primitive interface only. For the consistency distance, the primitive interface is the same in both experiments, and the circuit of $\MSp$ is compared with one query to $F$.}\label{fig:ov-experiments}
\end{figure}

We fix a distinguisher and consider three experiments, which are the middle three boxes of \cref{fig:ov-structure} and are shown in \cref{fig:ov-experiments}. In each of them the distinguisher has a primitive interface for its queries to $k$, $k'$, $h$ and $\rho$, and a construction interface for its queries to the overwrite sponge. The experiments differ in what answers the two interfaces.
\begin{enumerate}[label=$\mathsf E_{\arabic*}$:,start=0]
  \item the \emph{real experiment}, in which the real functions $k,k',h$ and the permutation $\rho$ answer the primitive queries and the overwrite sponge is computed from them;
  \item the \emph{simulated experiment}, in which the simulator answers the queries to $k,k',h$, answers queries to $\rho$ with the same fixed permutation, and the overwrite sponge is computed from the answers of the simulator;
  \item the \emph{ideal experiment}, in which the simulator answers the primitive queries in the same way and $F$ answers the construction queries directly.
\end{enumerate}
\label{sec:overview-distances}
Let $p_0,p_1,p_2$ be the probabilities that the distinguisher returns $1$ in $\mathsf E_0,\mathsf E_1,\mathsf E_2$. We call $|p_0-p_1|$ the \emph{primitive distance}, since $\mathsf E_0$ and $\mathsf E_1$ differ in the primitive. We call $|p_1-p_2|$ the \emph{consistency distance}, since $\mathsf E_1$ and $\mathsf E_2$ differ in whether the construction is computed from the simulator or answered by $F$. The advantage of the distinguisher against the overwrite sponge is $|p_0-p_2|\le|p_0-p_1|+|p_1-p_2|$, so it remains to bound the two distances.

In $\mathsf E_0$ and $\mathsf E_1$ the same circuit computes the answers to the construction queries from the primitive interface. For the primitive distance we therefore include this circuit in the distinguisher (the dashed frame in \cref{fig:ov-experiments}), and the enlarged distinguisher queries only the primitive. If the distinguisher makes at most $q$ calls in total, with construction queries of at most $\ell$ blocks, this gives $n=O(\ell q)$ queries to the primitive. In $\mathsf E_1$ and $\mathsf E_2$ the primitive interface is the same, and only the answer to a construction query differs. For the consistency distance, the construction circuit is therefore exactly what we have to compare with a single query to $F$.

\paragraph{Comparison and defects.} To bound either distance we compare the pure states of its two experiments, including their private registers. In each comparison we call one experiment the \emph{reference} and the other the \emph{target}. For the primitive distance the reference is $\mathsf E_0$ and the target is $\mathsf E_1$. For consistency we use the same estimate to control the loss from filtering each experiment separately, and then compare the two filtered trajectories. We write $\psi_i$ for the state of the target after query $i$. We write $\zeta_i$ for the state of the reference after query $i$, with some parts discarded as described below.

The private registers of the two experiments can be different, so the states cannot always be compared directly. Our aim is to find a \emph{comparison isometry} $J$ from the private registers of the reference to those of the target (\cref{def:comparison-isometry}). It acts as the identity on the registers of the distinguisher, so it does not change what the distinguisher sees. For the primitive distance, $J$ has to turn the real databases $K,K',H$ into the simulator's databases $K,K',H,F$. In the running example the real record $H(z_2)=v$ has to become the record $F(\sigma_1\sigma_2)=v\oplus x_2$, because the simulator answers the query at $z_2$ by $F(\sigma_1\sigma_2)\oplus x_2$. We construct this $J$ in the second obstacle. For consistency we use the same registers, including fresh workspace on both sides, so the comparison of the filtered trajectories needs no change of representation.

We write $M$ for query $i$ in the reference and $O$ for query $i$ in the target, so that $\psi_i=O\psi_{i-1}$. In the reference, selected steps are followed by a goodness test and then a validity projection. We count the vector removed by this ordered product as the discarded part (\cref{def:sp-projected}). The tests remove the databases on which the search of the simulator is ambiguous, for example those in which a capacity has two tails. They play the role of the bad events of a classical proof. If $\theta_i$ denotes the part discarded after query $i$ (zero at an unmarked step), then $M\zeta_{i-1}=\zeta_i+\theta_i$.

\begin{figure}[htbp]
  \centering
  \begin{tikzpicture}[sfig]
    \path[use as bounding box] (0,-.1) rectangle (\linewidth,3.9);
    \tikzset{dfc/.style={draw=OIvermillion,dashed,line width=.6pt},st/.style={inner sep=3pt},
      row/.style={lab,font=\footnotesize\itshape}}
    \begin{scope}
      \fill[panel] (0,-.1) rectangle (7.6,3.9);
      \node[title] at (.15,3.55) {(a)\ \ defect};
      \node[st] (a) at (1.2,2.45) {$\zeta_{i-1}$};
      \node[st] (b) at (6.5,2.45) {$M\zeta_{i-1}$};
      \node[st] (c) at (1.2,.85) {$J\zeta_{i-1}$};
      \node[st] (d1) at (3.7,.85) {$OJ\zeta_{i-1}$};
      \node[st] (d2) at (6.5,.85) {$JM\zeta_{i-1}$};
      \draw[wire] (a) -- node[lab,above]{$M$} (b);
      \draw[wire] (a) -- node[lab,left]{$J$} (c);
      \draw[wire] (c) -- node[lab,above]{$O$} (d1);
      \draw[wire] (b) -- node[lab,right]{$J$} (d2);
      \draw[dfc] (d1) -- node[lab,below=1pt]{defect} (d2);
      \node[row,above=0pt] at (a.north) {reference};
      \node[row,below=0pt] at (c.south) {target};
    \end{scope}
    \begin{scope}[xshift={\linewidth-7.6cm}]
      \fill[panel] (0,-.1) rectangle (7.6,3.9);
      \node[title] at (.15,3.55) {(b)\ \ recurrence};
      \node[dot] (p1) at (1.0,.85) {};
      \node[dot] (p2) at (2.5,2.45) {};
      \node[dot] (p3) at (5.1,2.45) {};
      \node[dot] (p4) at (6.6,.85) {};
      \draw[line] (p1) -- node[lab,above left=-1pt]{$d_{i-1}$} (p2);
      \draw[dfc] (p2) -- node[lab,below=1pt]{defect} (p3);
      \draw[line] (p3) -- node[lab,above right=-1pt]{$\norm{\theta_i}$} (p4);
      \draw[line,dashed] (p1) -- node[lab,below=1pt]{$d_i$} (p4);
      \node[below=2pt] at (p1) {$\psi_i$};
      \node[above=2pt] at (p2) {$OJ\zeta_{i-1}$};
      \node[above=2pt] at (p3) {$JM\zeta_{i-1}$};
      \node[below=2pt] at (p4) {$J\zeta_i$};
    \end{scope}
  \end{tikzpicture}
  \caption[Comparison of one query and the recurrence]{The comparison of one query. (a) The state $\zeta_{i-1}$ of the reference is taken to the target in two ways: by the query $M$ of the reference and then the comparison isometry $J$, or by $J$ and then the query $O$ of the target. The defect is the distance between the two results. (b) The recurrence \eqref{eq:telescope}. The distance $d_i$ between the state $\psi_i$ of the target and $J\zeta_i$ is at most the sum of the previous distance $d_{i-1}$, the defect and the norm of the discarded part $\theta_i$.}\label{fig:ov-defect}
\end{figure}
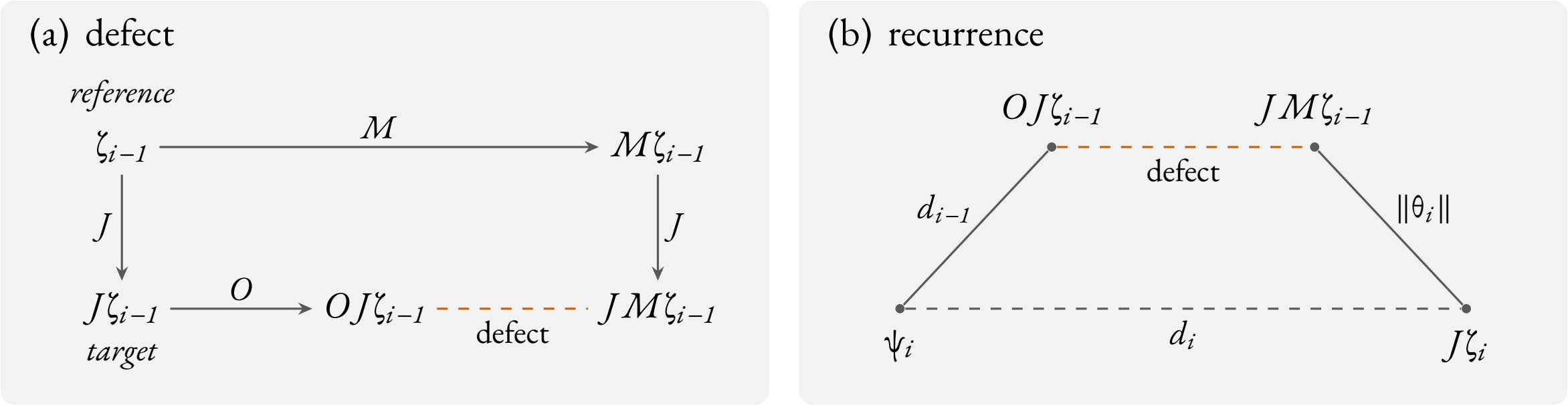

We measure the comparison after query $i$ by the distance $d_i=\norm{\psi_i-J\zeta_i}$, where $d_0=0$. Substituting $\psi_i=O\psi_{i-1}$ and $\zeta_i=M\zeta_{i-1}-\theta_i$, and inserting $OJ\zeta_{i-1}$, we obtain
\[
  \psi_i-J\zeta_i=O(\psi_{i-1}-J\zeta_{i-1})+(OJ-JM)\zeta_{i-1}+J\theta_i.
\]
The operators $O$ and $J$ preserve norms. So the triangle inequality gives the recurrence of \cref{eq:telescope},
\[
  d_i\le d_{i-1}+\norm{(OJ-JM)\zeta_{i-1}}+\norm{\theta_i}.
\]
\Cref{fig:ov-defect}b shows the three terms. We call $\norm{(OJ-JM)\zeta_{i-1}}$ the \emph{defect} of the query. It compares two orders of operation (\cref{fig:ov-defect}a): answer the query in the reference and then change the representation, or change the representation and then answer the query in the target. Since $d_0=0$, the recurrence bounds the distance after the last query by the sum of the defects and of the norms $\norm{\theta_i}$. In the primitive comparison, the last state $\zeta_i$ differs from the true final state of the reference by at most the sum of the norms $\norm{\theta_i}$, because the queries that follow a discarded part preserve its norm. In the consistency comparison we similarly charge the discarded parts on both sides, and add the defects of the construction queries.

It remains to count the steps and to bound each term. \label{sec:overview-steps}We call a query to $k$, $k'$ or $h$, or one step of a construction circuit, an \emph{elementary step}. A query is \emph{external} if the distinguisher makes it and \emph{internal} if a circuit of the experiment makes it. An elementary step adds at most one record to a database, so after $N$ elementary steps every database holds at most $t=O(N)$ records. The cost per elementary step is $O(t^2\deltasp)$, counting a construction query with $d$ blocks as $O(d)$ steps for its consistency estimate. Summing over the $N$ steps gives $O(N^3\deltasp)$, which is the source of the cubic bounds of \cref{tab:results}. For the primitive distance $N$ is the number $n$ of queries to the primitive, and the bound is $O(n^3\deltasp)$ (\cref{prop:sp-primitive}).

\subsubsection{Obstacle \texorpdfstring{$1$}{1}: finding the path at a capacity}
Suppose the simulator receives a query at $z_2$. In the running example it should answer using $F(\sigma_1\sigma_2)$, but the query contains neither block. We first describe how the simulator finds the path to $z_2$. We then consider what can go wrong when another query adds a record, and how to bound the norm of the part of the state on which this happens.

\begin{figure}[htbp]
  \centering
  \begin{tikzpicture}[sfig]
    \path[use as bounding box] (0,0) rectangle (\linewidth,3.3);
    \tikzset{try/.style={wire,dashed},stop/.style={font=\small,text=OIvermillion}}
    \begin{scope}
      \fill[panel] (0,0) rectangle (7.6,3.3);
      \node[title] at (.15,2.95) {(a)\ \ one tail};
      \node[capnode] (r) at (.9,1.6) {$0^c$};
      \node[capnode] (z1) at (3.6,1.6) {$z_1$};
      \node[capnode,hilite] (z2) at (6.4,1.6) {$z_2$};
      \draw[wire] (r) -- node[lab,above]{$\sigma_1$} node[lab,below]{$x_1$} (z1);
      \draw[wire] (z1) -- node[lab,above]{$\sigma_2$} node[lab,below]{$x_2$} (z2);
      \node[stop] (s1) at (2.6,.45) {$\times$};
      \draw[try] (r) |- node[lab,above,pos=.75]{$\sigma_2$} (s1);
      \node[stop] (s2) at (5.3,.45) {$\times$};
      \draw[try] (z1) |- node[lab,above,pos=.75]{$\sigma_1$} (s2);
      \draw[wire] (6.4,2.65) node[above,lab]{query to $h$} -- (z2);
    \end{scope}
    \begin{scope}[xshift={\linewidth-7.6cm}]
      \fill[panel] (0,0) rectangle (7.6,3.3);
      \node[title] at (.15,2.95) {(b)\ \ two tails};
      \node[capnode] (r) at (.9,1.25) {$0^c$};
      \node[capnode] (z1) at (3.6,1.25) {$z_1$};
      \node[capnode,hilite] (z) at (6.4,1.25) {$z$};
      \draw[wire] (r) -- node[lab,above]{$\sigma_1$} (z1);
      \draw[wire] (z1) -- node[lab,above]{$\sigma_2$} (z);
      \draw[wire] (r) |- (3.65,.4) node[lab,below]{$\sigma_3$} -| (z);
      \draw[wire] (6.4,2.4) node[above,lab]{query to $h$} -- (z);
    \end{scope}
  \end{tikzpicture}
  \caption[Tail search of the simulator]{The tail search of \cref{def:sp-tail-selection}. A circle is a capacity, and an arrow labelled $u$ (and $x$) is a round that reads recorded values $K(u)$ and $K'(x)$. (a) From $0^c$ the search tries every recorded block; a try ends ($\times$) when the new rate is not recorded in $K'$. The unique tail of the queried capacity $z_2$ (highlighted) is $\sigma_1\sigma_2$, with head $x_2$. (b) Two tails reach the same capacity $z$, and the simulator answers from $H$.}\label{fig:ov-tails}
\end{figure}
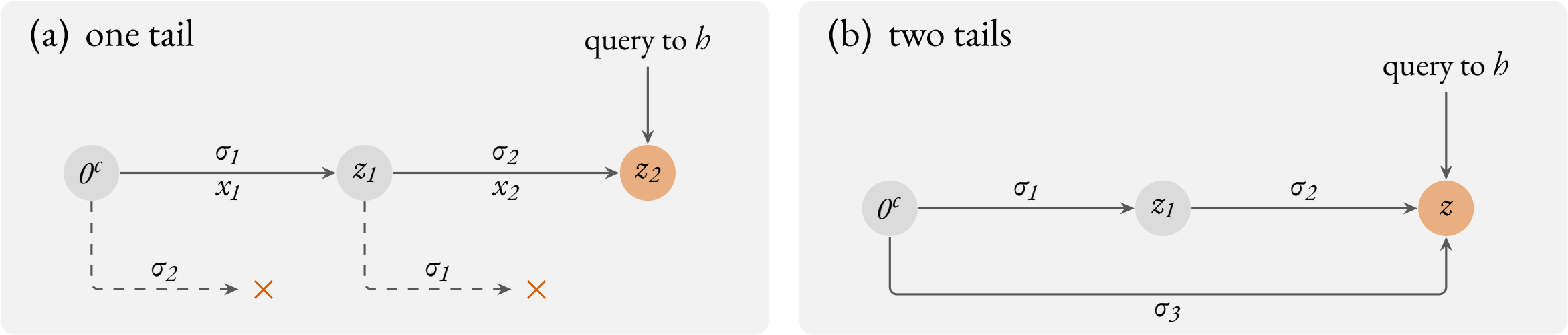

\paragraph{Searching for tails.} The simulator searches forward from the capacity $0^c$ (\cref{fig:ov-tails}). At a capacity $z$ that it has reached, it takes each block $u$ recorded in $K$ and computes the pair $(x,w)=\rho(u,z\oplus K(u))$, which we call an \emph{intermediate pair}. If $K'(x)$ is recorded, the round is complete, and the search has reached the capacity $w\oplus K'(x)$ along the block $u$. Otherwise this try ends. In the running example the records $K(\sigma_1)$ and $K'(x_1)$ lead from $0^c$ to $z_1$, and the records $K(\sigma_2)$ and $K'(x_2)$ lead from $z_1$ to $z_2$. So the search finds the tail $\sigma_1\sigma_2$ of $z_2$, with head $x_2$. The search only reads $K$ and $K'$ and evaluates $\rho$. The simulator runs it on the superposition of databases, answers, and then reverses it, so the search leaves no work behind (\cref{sec:sp-simulator-def}).

\paragraph{Real-good databases.} The answer $F(\tau)\oplus\bar x$ is determined only if the tail $\tau$ is unique. Two kinds of ambiguity can occur. First, two tails can reach the same capacity, as in \cref{fig:ov-tails}b. Second, two intermediate pairs can have the same rate $x$, and then the single record $K'(x)$ completes both rounds. We call a database \emph{real-good} if neither occurs, and \emph{real-bad} otherwise (\cref{def:sp-goodness}). On a real-good database every capacity has at most one tail, so the answer of the simulator is determined. The tests of the reference discard the real-bad part of the state. The simulator itself uses a slightly weaker test, and it answers from $H$ when that test fails (\cref{def:sp-tail-selection}).

\paragraph{Counting exceptional values.} For the primitive distance we first estimate the norm that a query moves from real-good to real-bad databases. The discarded vector $\theta_i$ also includes the effects of earlier residual bad amplitude and of restoring validity. Real-goodness depends on $K$ and $K'$ only, so a query to $h$ moves no norm to real-bad databases. A query to $k$ or $k'$ changes one cell of $K$ or $K'$. We bound the norm that it moves in two steps. We first count the values of the cell that make the database real-bad, and we then turn this count into a norm.

\begin{figure}[htbp]
  \centering
  \begin{tikzpicture}[sfig]
    \path[use as bounding box] (0,0) rectangle (\linewidth,3.1);
    \tikzset{new/.style={wire,dashed},hl/.style={lab,fill=markfill,rounded corners=1pt},
      stop/.style={font=\small,text=OIvermillion}}
    \begin{scope}
      \fill[panel] (0,0) rectangle (4.97,3.1);
      \node[title] at (.15,2.75) {(a)\ \ a recorded rate};
      \node[capnode] (r) at (.55,1.95) {$0^c$};
      \node[capnode] (z1) at (2.45,1.95) {$z_1$};
      \node[capnode] (z2) at (4.35,1.95) {$z_2$};
      \draw[wire] (r) -- node[lab,above]{$\sigma_1$} node[lab,below]{$x_1$} (z1);
      \draw[wire] (z1) -- node[lab,above]{$\sigma_2$} node[hl,below]{$x_2$} (z2);
      \node[capnode] (n) at (4.35,.55) {};
      \draw[new] (z1) |- node[lab,above,pos=.75]{$u$} node[hl,below,pos=.75]{$x_2$} (n);
    \end{scope}
    \begin{scope}[xshift={.5\linewidth-2.485cm}]
      \fill[panel] (0,0) rectangle (4.97,3.1);
      \node[title] at (.15,2.75) {(b)\ \ one rate twice};
      \node[capnode] (r) at (.55,1.95) {$0^c$};
      \node[capnode] (z1) at (2.45,1.95) {$z_1$};
      \draw[wire] (r) -- node[lab,above]{$\sigma_1$} node[lab,below]{$x_1$} (z1);
      \node[stop] (s1) at (1.95,.55) {$\times$};
      \node[stop] (s2) at (3.85,.55) {$\times$};
      \draw[new] (r) |- node[lab,above,pos=.75]{$u$} node[hl,below,pos=.75]{$x$} (s1);
      \draw[new] (z1) |- node[lab,above,pos=.75]{$u$} node[hl,below,pos=.75]{$x$} (s2);
    \end{scope}
    \begin{scope}[xshift={\linewidth-4.97cm}]
      \fill[panel] (0,0) rectangle (4.97,3.1);
      \node[title] at (.15,2.75) {(c)\ \ a second tail};
      \node[capnode] (r) at (.55,1.85) {$0^c$};
      \node[capnode] (z1) at (2.45,1.85) {$z_1$};
      \node[capnode,hilite] (z) at (4.35,1.85) {$z'$};
      \draw[wire] (r) -- node[lab,above]{$\sigma_1$} node[lab,below]{$x_1$} (z1);
      \draw[new] (z1) -- node[lab,above]{$\sigma_2$} node[lab,below]{$x$} (z);
      \draw[wire] (r) |- (2.45,.55) node[lab,below]{$\sigma_3$} -| (z);
    \end{scope}
  \end{tikzpicture}
  \caption[Three kinds of exceptional value]{The three kinds of exceptional value of a new record (\cref{lem:sp-counts}). A circle is a capacity with a tail, and an arrow labelled $u$ and $x$ is a round that reads $K(u)$ and $K'(x)$. Dashed arrows are the rounds that the new record creates, and the coincidence that makes the database real-bad is highlighted. (a) A new record $K(u)$ creates a round out of $z_1$ whose rate $x_2$ is already the rate of a round. (b) A new record $K(u)$ creates rounds out of $0^c$ and $z_1$ with the same rate $x$; neither rate is recorded in $K'$ ($\times$). (c) A new record $K'(x)$ completes the round out of $z_1$ along $\sigma_2$, and the new capacity $z'$ already has the tail $\sigma_3$.}\label{fig:ov-exceptional}
\end{figure}
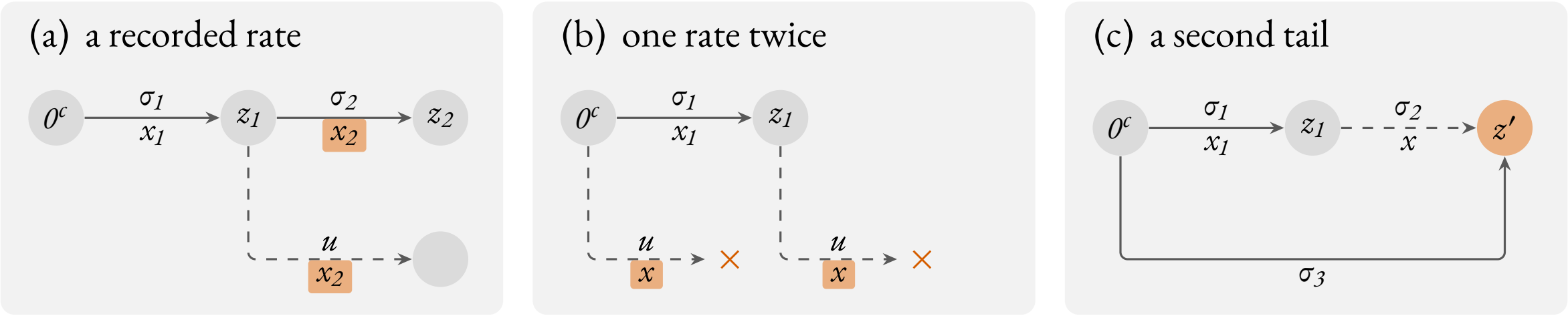

For the transition from good to bad we need only consider blocks of the other cells in which the database without the queried cell is real-good and has at most $t$ records per function. We call the values of the queried cell that make the database real-bad its \emph{exceptional values}, and we write $\mathcal S$ for their set. A new record $K(u)$ creates one new intermediate pair out of each capacity that has a tail, so $O(t)$ new pairs. A new record $K'(x)$ completes the old intermediate pair of rate $x$, if there is one, to a new capacity $z'$, and it creates the $O(t)$ pairs out of $z'$. To cover the exceptional values we exclude three types of coincidence, illustrated in \cref{fig:ov-exceptional}: the rate of a new pair equals the rate of an old pair or an occupied input of $K'$, two new pairs have the same rate, or the new capacity $z'$ already has a tail.

The choice of $\rho$ bounds the number of exceptional values of each kind. We fixed $\rho$ so that its two \emph{collision counts} are small (\cref{def:sp-beta-lambda,lem:sp-perm}). The count $\beta$ bounds the number of capacities that give a new pair a prescribed rate, and the count $\lambda$ bounds the number of capacities that give two new pairs the same rate. Both are $O(\alpha_{\rm sp})$, where $\alpha_{\rm sp}=b+\Ncap/2^r$ and $\Ncap=2^c$. There are $O(t)$ new pairs, $O(t^2)$ old pairs and $O(t)$ capacities with a tail. A new pair and a prescribed rate exclude at most $\beta$ values, two new pairs exclude at most $\lambda$ values, and a capacity with a tail excludes one value of $K'(x)$. So
\[
  |\mathcal S|=O(t^3\beta+t^2\lambda+t)=O(t^3\alpha_{\rm sp})
\]
out of the $\Ncap$ values of the cell (\cref{lem:sp-counts}).

\paragraph{Bounding $\norm{\theta_i}$.} We now turn the count into a norm. Suppose first that the queried cell is blank. The first reflection in the query then fills it with the uniform superposition $\ket\phi=\Ncap^{-1/2}\sum_u\ket u$ of its values (\cref{def:cfo}). The exceptional values carry the squared norm $|\mathcal S|/\Ncap$ in $\ket\phi$. Since $\alpha_{\rm sp}/\Ncap=b2^{-c}+2^{-r}=\deltasp^2$, they carry the norm $\sqrt{|\mathcal S|/\Ncap}=O(t^{3/2}\deltasp)$.

Suppose next that an earlier query has recorded a value in the cell. The cell then holds an arbitrary superposition of values, and the query applies to it the reflection $L$ of the compressed oracle, which acts on a value $u$ by $L\ket u=\ket u+\Ncap^{-1/2}(\ket\bot-\ket\phi)$. So $L$ changes a superposition of values only through its overlap with $\ket\phi$. A vector supported on $\mathcal S$ has overlap at most $\sqrt{|\mathcal S|/\Ncap}$ with $\ket\phi$. By \cref{lem:small-set}, which states this estimate in the presence of other registers, $L$ adds a norm of at most $\sqrt{2|\mathcal S|/\Ncap}=O(t^{3/2}\deltasp)$ to the exceptional values. A query can also delete a record, but deleting a record never creates an ambiguity.

A complete query has two such reflections separated by a plain read, which preserves the exceptional-value test. Applying the estimate twice bounds the transition from real-good to real-bad by $O(t^{3/2}\deltasp)$. The same count shows that all but $O(t^3\alpha_{\rm sp})$ values of a cell leave the tail and the head of a given capacity unchanged (\cref{lem:sp-counts}). The second obstacle uses this fact to bound the defects.

\subsubsection{Obstacle \texorpdfstring{$2$}{2}: erasing a path record}
Finding a path tells the simulator which ideal value to use. It also tells us which real and ideal records should correspond. To bound the primitive distance we have to maintain this correspondence when the distinguisher undoes a query. We first try moving the output record to its ideal address. We then follow the last $k'$ query of our example backwards to see which additional change of representation is needed. These two operations give the comparison isometry $J$ from the real databases $K,K',H$ to the simulator's databases $K,K',H,F$.

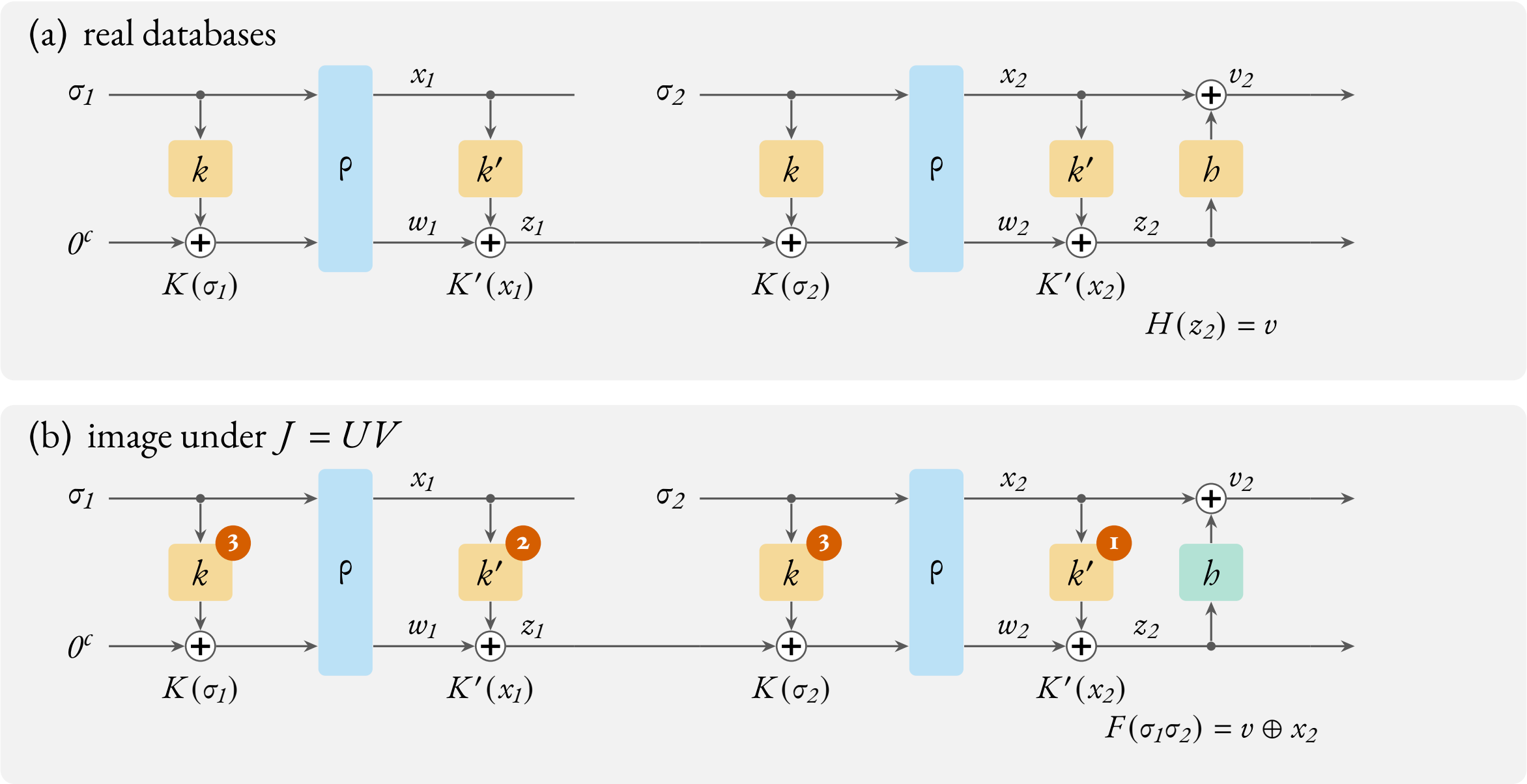
\begin{figure}[!htb]
  \centering
  \begin{tikzpicture}[sfig]
    \path[use as bounding box] (0,-1.4) rectangle (\linewidth,6.55);
    \newcommand{\opath}[3]{%
      \node[anchor=east] at (1.1,1.5) {$\sigma_1$};
      \node[anchor=east] at (1.1,0) {$0^c$};
      \dround[s=1.55,n=a,ro={$x_1$},cw={$w_1$},co={$z_1$},ak={$K(\sigma_1)$},akp={$K'(x_1)$},#2]{(1.1,0)}
      \draw[line] (a-ce) -- (7.1,0);
      \node[anchor=east] at (7.1,1.5) {$\sigma_2$};
      \dround[s=1.55,n=b,h={$h$},ro={$x_2$},cw={$w_2$},co={$z_2$},rf={$v_2$},ak={$K(\sigma_2)$},akp={$K'(x_2)$},#1,#3]{(7.1,0)}
      \draw[wire] (b-re) -- ++(.45,0);
      \draw[wire] (b-ce) -- ++(.45,0);}
    \begin{scope}[yshift=4.1cm]
      \fill[panel] (0,-1.4) rectangle (\linewidth,2.45);
      \node[title] at (.15,2.1) {(a)\ \ real databases};
      \opath{ah={$H(z_2)=v$}}{}{}
    \end{scope}
    \begin{scope}
      \fill[panel] (0,-1.4) rectangle (\linewidth,2.45);
      \node[title] at (.15,2.1) {(b)\ \ image under $J=UV$};
      \opath{hs=ideal,ah={$F(\sigma_1\sigma_2)=v\oplus x_2$}}{nkp=2,nk=3}{nkp=1,nk=3}
    \end{scope}
  \end{tikzpicture}
  \caption[Comparison map on an overwrite path]{The comparison map on the overwrite path $\sigma_1\sigma_2$. The rate $x_1$ is overwritten by the next block $\sigma_2$. (a) The real databases hold the four records $K(\sigma_1),K'(x_1),K(\sigma_2),K'(x_2)$ and the output record $H(z_2)=v$. (b) The relabelling $V$ moves the output record to the input $\sigma_1\sigma_2$ of $F$, where it holds $v\oplus x_2$, so that the simulator's answer $F(\sigma_1\sigma_2)\oplus x_2$ equals $v$. The rotations $U$ then act on the path records in the numbered order: $K'(x_2)$, then $K'(x_1)$, then the $K$ records.}\label{fig:ov-rotation}
\end{figure}

\paragraph{Relabelling the output records.} Following Alagic et al., on real-good inputs the first part moves each record of $H$ at a capacity with a tail to the ideal function. In \cref{fig:ov-rotation}, the real record $H(z_2)=v$ becomes $F(\sigma_1\sigma_2)=v\oplus x_2$. This is the value $v_2=x_2\oplus h(z_2)$ that the overwrite sponge returns on $\sigma_1\sigma_2$, and the simulator's answer $F(\sigma_1\sigma_2)\oplus x_2$ equals $v$. A record of $H$ at a capacity with no tail stays in $H$. We call this map the \emph{relabelling} $V$ (\cref{def:sp-V}). It is an isometry, since $K$ and $K'$ determine the tail and the head.

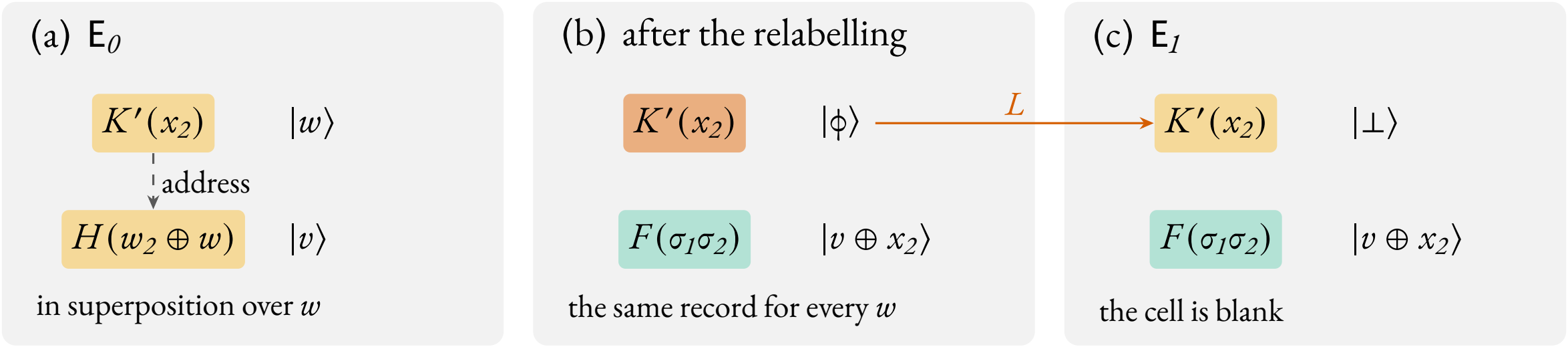
\begin{figure}[!htb]
  \centering
  \begin{tikzpicture}[sfig]
    \path[use as bounding box] (0,0) rectangle (\linewidth,3.4);
    \begin{scope}
      \fill[panel] (0,0) rectangle (4.97,3.4);
      \node[title] at (.15,3.05) {(a)\ \ $\mathsf E_0$};
      \node[func] (ak) at (1.5,2.2) {$K'(x_2)$};
      \node[anchor=west] at (2.7,2.2) {$\ket{w}$};
      \node[func] (ah) at (1.5,1.05) {$H(w_2\oplus w)$};
      \node[anchor=west] at (2.7,1.05) {$\ket{v}$};
      \draw[wire,dashed] (ak) -- node[lab,right]{address} (ah);
      \node[ann,anchor=west] at (.3,.35) {in superposition over $w$};
    \end{scope}
    \begin{scope}[xshift={.5\linewidth-2.485cm}]
      \fill[panel] (0,0) rectangle (4.97,3.4);
      \node[title] at (.15,3.05) {(b)\ \ after the relabelling};
      \node[func,hilite] (bk) at (1.5,2.2) {$K'(x_2)$};
      \node[anchor=west] (bs) at (2.7,2.2) {$\ket{\phi}$};
      \node[ideal] (bf) at (1.5,1.05) {$F(\sigma_1\sigma_2)$};
      \node[anchor=west] at (2.7,1.05) {$\ket{v\oplus x_2}$};
      \node[ann,anchor=west] at (.3,.35) {the same record for every $w$};
    \end{scope}
    \begin{scope}[xshift={\linewidth-4.97cm}]
      \fill[panel] (0,0) rectangle (4.97,3.4);
      \node[title] at (.15,3.05) {(c)\ \ $\mathsf E_1$};
      \node[func] (ck) at (1.5,2.2) {$K'(x_2)$};
      \node[anchor=west] at (2.7,2.2) {$\ket{\bot}$};
      \node[ideal] (cf) at (1.5,1.05) {$F(\sigma_1\sigma_2)$};
      \node[anchor=west] at (2.7,1.05) {$\ket{v\oplus x_2}$};
      \node[ann,anchor=west] at (.3,.35) {the cell is blank};
    \end{scope}
    \draw[wire,draw=OIvermillion] (bs.east) -- node[lab,above,text=OIvermillion]{$L$} (ck.west);
  \end{tikzpicture}
  \caption[Cell $K'(x_2)$ after the second query to $k'$]{The cell $K'(x_2)$ after the second query to $k'$ at $x_2$. The panels show the leading terms for a good path, suppressing the earlier records and the error vectors. (a) In $\mathsf E_0$ the cell holds a value $w$, and the output record sits at the address $w_2\oplus w$, in superposition over $w$. (b) The relabelling moves every output record to the same record of $F$, and the cell is left in the uniform superposition $\ket\phi$. (c) In $\mathsf E_1$ the cell is blank. The reflection $L$ takes the cell of (b) to that of (c).}\label{fig:ov-cell}
\end{figure}

\paragraph{Erasing $K'(x_2)$ after the relabelling.} The relabelling alone can have a large defect at a query to $k'$. To see this, let the distinguisher compute the overwrite sponge on $\sigma_1\sigma_2$ reversibly. We illustrate the leading terms for distinct blocks on a good path, with a fresh last $K'$ cell and no separate copy of its value. We suppress the earlier path registers, the coherent sum over the copied output $v$ and the small corrections due to compression and excluded values. The rigorous one-block calculation is in \cref{sec:acmt-counter}. After its query to $h$ at $z_2$ it queries $k'$ at $x_2$ a second time, to remove $k'(x_2)$ from its capacity register. We compare the cell $K'(x_2)$ after this query in the two experiments (\cref{fig:ov-cell}), writing $\ket{u}_{C}$ for a cell $C$ that holds $u$.

In $\mathsf E_0$ the address of the output record is the capacity $z_2=w_2\oplus K'(x_2)$. If the cell $K'(x_2)$ holds $w$, the output record is $H(w_2\oplus w)=v$. Different values $w$ give different addresses, so the record of $H$ keeps the value of the cell, and the cell stays occupied. Up to a term of small norm, the two records are in the state of \cref{fig:ov-cell}a,
\[
  \Ncap^{-1/2}\sum_w\ket{w}_{K'(x_2)}\ket{v}_{H(w_2\oplus w)}.
\]

For each good completion the relabelling moves the record $H(w_2\oplus w)=v$ of this state to the same record $F(\sigma_1\sigma_2)=v\oplus x_2$. In the schematic leading term, extending the sum back to all $w$ gives
\[
  \Ncap^{-1/2}\sum_w\ket{w}_{K'(x_2)}\ket{v\oplus x_2}_{F(\sigma_1\sigma_2)}=\ket{\phi}_{K'(x_2)}\ket{v\oplus x_2}_{F(\sigma_1\sigma_2)}.
\]
So in this leading term the cell $K'(x_2)$ holds the uniform superposition $\ket\phi$ (\cref{fig:ov-cell}b).

In $\mathsf E_1$ the simulated $h$ call writes the corresponding record directly at $F(\sigma_1\sigma_2)$. Its address does not depend on $K'(x_2)$, because $x_2$ is computed before $K'(x_2)$ is read. With no other copy of $w$, the second query to $k'$ returns the cell close to blank. Up to a term of small norm, the two records are in the state $\ket{\bot}_{K'(x_2)}\ket{v\oplus x_2}_{F(\sigma_1\sigma_2)}$ (\cref{fig:ov-cell}c). The states $\ket\phi$ and $\ket\bot$ of the cell are orthogonal, so after $V$ the two states are at distance close to $\sqrt2$, although the distinguisher has made only a constant number of queries. This is the mechanism behind the failure of the comparison of Alagic et al., which \cref{sec:intro-acmt} explains.

\paragraph{Rotating the path cells.} The reflection $L$ of the compressed oracle exchanges $\ket\bot$ and $\ket\phi$ (\cref{def:cfo}). So we apply $L$ to the cell $K'(x_2)$ after the relabelling, which takes the state of \cref{fig:ov-cell}b to that of \cref{fig:ov-cell}c. The other records on the path, $K'(x_1)$, $K(\sigma_1)$ and $K(\sigma_2)$, are in the same situation when the distinguisher reverses the earlier rounds, so we reflect all four cells. The order matters, because a cell has to be located before it is reflected. The cell $K'(x_2)$ is located by computing $x_2$ from $K(\sigma_1)$, $K'(x_1)$ and $K(\sigma_2)$, and its own value is not needed. So we reflect $K'(x_2)$ first, then $K'(x_1)$, which is located from $K(\sigma_1)$ alone, and finally $K(\sigma_1)$ and $K(\sigma_2)$, whose addresses are the blocks themselves (\cref{fig:ov-rotation}b).

In general, for every occupied input $\tau$ of $F$ and every nonempty prefix $p$ of $\tau$, the \emph{prefix rotation} $R_p$ applies $L$ to the last $K'$ cell of the computation on $p$ (\cref{def:sp-rp}). The \emph{reverse-prefix unitary} $U$ applies the rotations of these prefixes in decreasing length, and then $L$ to the cell of $K$ at each block of an occupied input (\cref{def:sp-J}). A prefix or a block that occurs in several inputs is used once. On a complete input the distinct nonempty prefixes have distinct occupied $K'$ addresses and the distinct blocks are recorded in $K$. Thus there are at most $2t$ rotations (\cref{lem:sp-support}). The comparison isometry is $J=UV$.

\paragraph{Defect at a query to $k$ or $k'$.} Both experiments use the compressed query $Q=L\Rd L$, where $\Rd$ is the plain read. Fix the other cells. For this comparison we exclude the values that make the database real-bad and those for which a path to an occupied $H$ input reads the queried cell. This second test matters: a new tail at an address not recorded in $H$ need not move any record. The first-use count in \cref{app:lem:sp-k-intertwine} bounds the union by $O(t^3\alpha_{\rm sp})$ values.

Outside this set, $J$ agrees with a single isometry $W_0$ which leaves the cell alone and commutes with $Q$. However, $Q$ can move amplitude into the exceptional set. We bound this leakage by the small-set estimate of the first obstacle. On the exceptional part of a real-good input, a moved record uses the cell, so $J$ reflects it once. There $QJ=J\Rd$, since the two adjacent reflections cancel. The difference between $\Rd$ and $Q$ on the exceptional input is small by the same estimate. Adding the two errors gives $O(t^{3/2}\deltasp)$ (\cref{lem:sp-k-intertwine}).

\paragraph{Defect at a query to $h$.} For a query to $h$, the reference $\mathsf E_0$ applies the compressed oracle of $H$ and the target $\mathsf E_1$ applies the rule of the simulator. We take the query at $z_2$ in the running example. On the real-good part with $H$ valid, the relabelling does its part exactly: it turns the query to $H$ at $z_2$ into the query to $F$ at $\sigma_1\sigma_2$ with $x_2$ added to the answer, which is the rule of the simulator. The difficulty is $U$. Its rotations act on the cells $K(\sigma_1),K'(x_1),K(\sigma_2),K'(x_2)$, and these are the cells from which the simulator finds the tail of $z_2$. A rotation can therefore change the tail that the simulator finds.

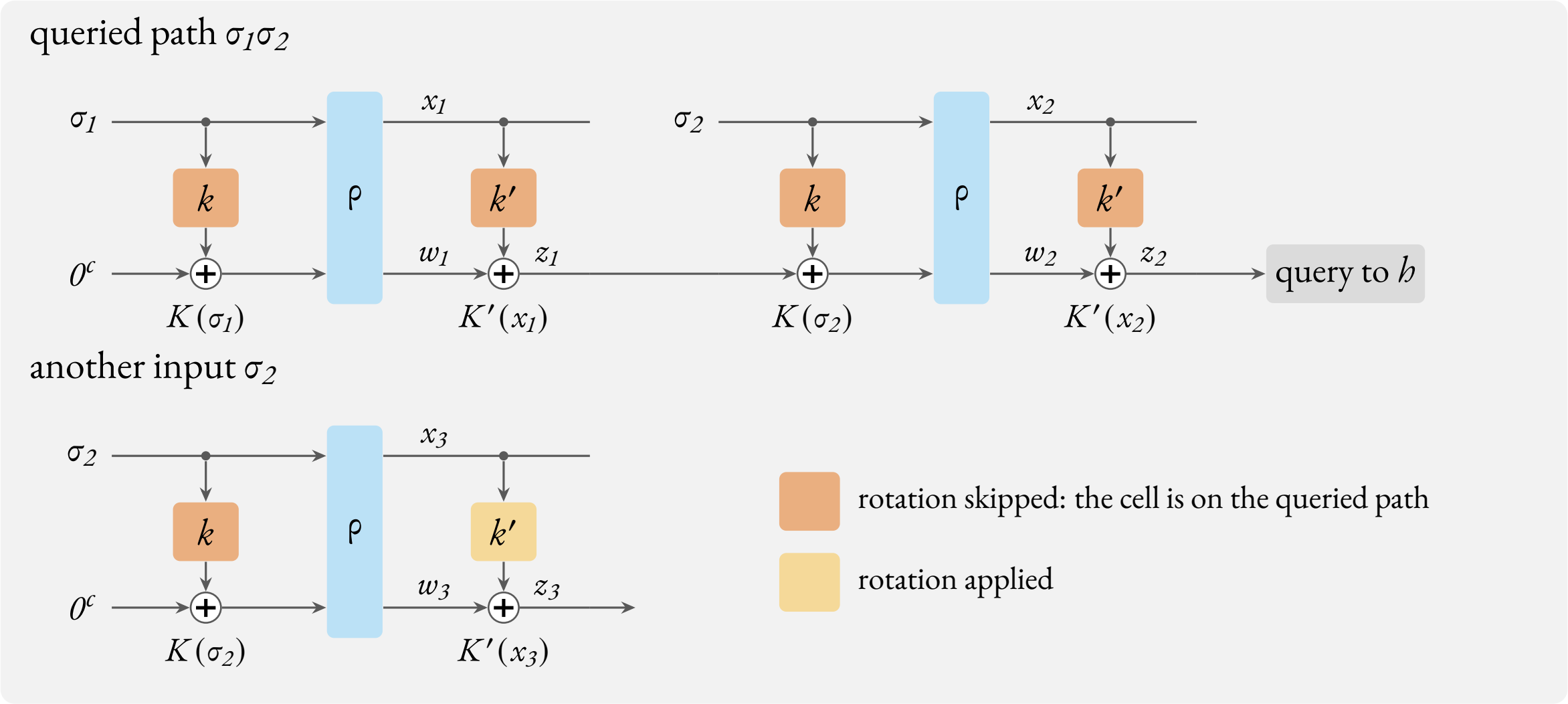
\begin{figure}[htbp]
  \centering
  \begin{tikzpicture}[sfig]
    \path[use as bounding box] (0,-.95) rectangle (\linewidth,6.0);
    \fill[panel] (0,-.95) rectangle (\linewidth,6.0);
    \begin{scope}[yshift=3.3cm]
      \node[title] at (.15,2.35) {queried path $\sigma_1\sigma_2$};
      \node[anchor=east] at (1.1,1.5) {$\sigma_1$};
      \node[anchor=east] at (1.1,0) {$0^c$};
      \dround[s=1.55,n=a,ks=hilite,kps=hilite,ro={$x_1$},cw={$w_1$},co={$z_1$},ak={$K(\sigma_1)$},akp={$K'(x_1)$}]{(1.1,0)}
      \draw[line] (a-ce) -- (7.1,0);
      \node[anchor=east] at (7.1,1.5) {$\sigma_2$};
      \dround[s=1.55,n=b,ks=hilite,kps=hilite,ro={$x_2$},cw={$w_2$},co={$z_2$},ak={$K(\sigma_2)$},akp={$K'(x_2)$}]{(7.1,0)}
      \node[view] (q) at (13.3,0) {query to $h$};
      \draw[wire] (b-ce) -- (q);
    \end{scope}
    \begin{scope}
      \node[title] at (.15,2.35) {another input $\sigma_2$};
      \node[anchor=east] at (1.1,1.5) {$\sigma_2$};
      \node[anchor=east] at (1.1,0) {$0^c$};
      \dround[s=1.55,n=c,ks=hilite,ro={$x_3$},cw={$w_3$},co={$z_3$},ak={$K(\sigma_2)$},akp={$K'(x_3)$}]{(1.1,0)}
      \draw[wire] (c-ce) -- ++(.45,0);
      \node[func,hilite,minimum width=6mm] (l1) at (8.0,1.05) {};
      \node[anchor=west,lab] at (8.4,1.05) {rotation skipped: the cell is on the queried path};
      \node[func,minimum width=6mm] (l2) at (8.0,.25) {};
      \node[anchor=west,lab] at (8.4,.25) {rotation applied};
    \end{scope}
  \end{tikzpicture}
  \caption[Protected product for a query to $h$]{The protected product $A_{z_2}$ for a query to $h$ at $z_2$, when $F$ has the occupied inputs $\sigma_1\sigma_2$ and $\sigma_2$. The rotations of the records on the queried path are skipped, so that the tail $\sigma_1\sigma_2$ of $z_2$ survives. The input $\sigma_2$ starts at $0^c$ and is not a prefix of $\sigma_1\sigma_2$, but it reads the same cell $K(\sigma_2)$, so that rotation is skipped too. The rotation of $K'(x_3)$ is applied.}\label{fig:ov-protect}
\end{figure}

We therefore replace $U$ by an operator that leaves the queried tail in place. It skips the rotations of the cells on the tail of $z_2$, and it keeps only the part of the state on which the tail and the head of $z_2$ are unchanged. We call this operator the \emph{protected product} $A_{z_2}$ (\cref{def:sp-protect,def:sp-Az}). A rotation is skipped according to the cell on which it acts, not according to the input that put it in the list. In \cref{fig:ov-protect}, the input $\sigma_2$ is not a prefix of $\sigma_1\sigma_2$, but it reads the protected cell $K(\sigma_2)$.

The protected product commutes with the rule of the simulator at $z_2$. It leaves the tail of $z_2$ in place, so the simulator finds $\sigma_1\sigma_2$ before and after it. The query can also create or delete the record $F(\sigma_1\sigma_2)$, and this changes the list of rotations of $U$. But it changes the list only by rotations of prefixes and blocks of $\sigma_1\sigma_2$, whose cells lie on the queried tail and are skipped in either case (\cref{lem:sp-occupancy}).

\paragraph{Bounding the cost of $A_{z_2}$.} It remains to bound the cost of replacing $U$ by $A_{z_2}$. A skipped rotation would reflect a cell on the tail of $z_2$. With the other cells fixed, only $O(t^2\alpha_{\rm sp})$ of the $\Ncap$ values of that cell restore a tail at $z_2$, so replacing one rotation costs $O(\sqrt{t^2\alpha_{\rm sp}/\Ncap})=O(t\deltasp)$ (\cref{lem:sp-protect}). The part discarded by a non-skipped rotation also costs $O(t\deltasp)$, by the weak-goodness leakage estimate of \cref{lem:sp-leak}. The list has at most $2t$ rotations, so replacing $U$ costs $2t\cdot O(t\deltasp)=O(t^2\deltasp)$ (\cref{lem:sp-protected-error}). We replace $U$ once before the query and once after it.

At a capacity $z$ with no tail the argument is shorter. Both experiments answer from $H$, and the relabelling leaves the record $H(z)$ in place. The error is at most twice the norm with which the rotations of $U$ create a tail at $z$, and the same count bounds it by $O(t^2\deltasp)$ (\cref{lem:sp-notail}). In both cases the defect of a query to $h$ is $O(t^2\deltasp)$ (\cref{lem:sp-h-intertwine}).

\subsubsection{The bounds for the sponge}
For the primitive distance, the reference follows $\mathsf E_0$. After a query to $k$ or $k'$ we first test real goodness, then project onto valid states. Validity means that each cell has zero component in its uniform defined-value direction (\cref{def:sp-valid}). The two tests need not commute. If the incoming valid vector has real-bad norm $b_*$, the first test discards at most $b_*+\kappa_t$, where $\kappa_t=O(t^{3/2}\deltasp)$. By \cref{lem:sp-valid-good}, the second discards at most $\eta_t(b_*+\kappa_t)$, with $\eta_t=O(t^2\deltasp)$. This is also an upper bound on the bad norm that the second projection can put back. For $\eta_t\le1/4$, induction from the empty databases gives $b_*\le2\eta_t\kappa_t$. Thus the discarded norm is $O(\kappa_t)$ per marked step. Each defect costs $O(t^2\deltasp)$ including the residual bad part. With $t=\max(1,n)$ the total is $O(n^3\deltasp)$ (\cref{prop:sp-primitive}); outside this regime the trivial bound suffices.

For the consistency distance, both experiments use the simulator. We filter both trajectories, testing ideal goodness and then validity after each complete simulator call. Ideal goodness also requires that $H$ have no record at any tailed capacity. Common steps are contractions. At a construction query we compare the two circuits on the same filtered input from $\mathsf E_2$ (\cref{eq:sp-hashdist}). The circuit of $\mathsf E_1$ uses $O(d)$ simulator calls on $\sigma=\sigma_1\cdots\sigma_d$, whereas $\mathsf E_2$ queries $F(\sigma)$ once. We charge separately for the filters inside the first circuit and for the difference of the unfiltered circuits, including their work registers.

The circuit holds the responses $K(\sigma_j)$ and $K'(x_j)$ that it has read until it reverses its computation. Consider the part of the state on which these responses agree with the records of the databases and the database is good. On this part $\sigma$ is the unique tail of the final capacity $z_d$. The simulator therefore answers the last query of the circuit, to $h$ at $z_d$, by $F(\sigma)\oplus x_d$, and the circuit returns $F(\sigma)$, as in $\mathsf E_2$. The part on which a response disagrees with its record has squared norm at most $2/\Ncap$ per read. For bad databases we charge the incoming ideal-bad norm as well as the leakage during this path (\cref{lem:sp-onehash}). With $q$ queries of at most $\ell$ blocks we have $t=O(\ell q)$ records, and the consistency distance is $O(\ell^3q^3\deltasp)$ (\cref{prop:sp-consistency}).

The primitive distance has $n=O(\ell q)$, so it is $O(\ell^3q^3\deltasp)$ as well. Adding the two distances and the probability $O(2^{-b})$ that $\rho$ has too many rate collisions gives the advantage $O(\ell^3q^3\deltasp+2^{-b})$ against the overwrite sponge (\cref{prop:sp-msp}). For the sponge we use the first step of the chain. The triangular transformation computes a query to the sponge on $\ell$ blocks from $O(\ell)$ queries to the overwrite sponge, each of at most $\ell$ blocks. So $q$ queries to the sponge become $O(\ell q)$ queries to the overwrite sponge, and replacing $q$ by $O(\ell q)$ in the bound gives $O(\ell^3(\ell q)^3\deltasp+2^{-b})=O(\ell^6q^3\deltasp+2^{-b})$ (\cref{thm:sp-single}). Several output blocks reduce to single outputs on longer inputs (\cref{thm:sp-xof}).

\subsubsection{Obstacle \texorpdfstring{$3$}{3}: returning the first output}
So far we have used the first rate output $v_1$ only to form the next input $\sigma_2$. In a Duplex transcript query on $X_1X_2$, the caller asks for $v_1$ as well as $v_2$. More generally, the caller asks for the rate output at every prefix of $X_1\cdots X_\ell$. Evaluating the sponge separately at every prefix would repeat the first round $\ell$ times. We can instead use the work registers of the circuit that computes the last answer.

\paragraph{Computing the prefix outputs.} We call the modified circuit the \emph{transcript circuit} (\cref{sec:transcript}). Recall that $v_1=g(\sigma_1)$ with $\sigma_1=X_1$, and $v_2=g(\sigma_1\sigma_2)$ with $\sigma_2=X_2\oplus v_1$. So the computation of $v_2$ already produces $v_1$, because $v_1$ is needed to form $\sigma_2$.

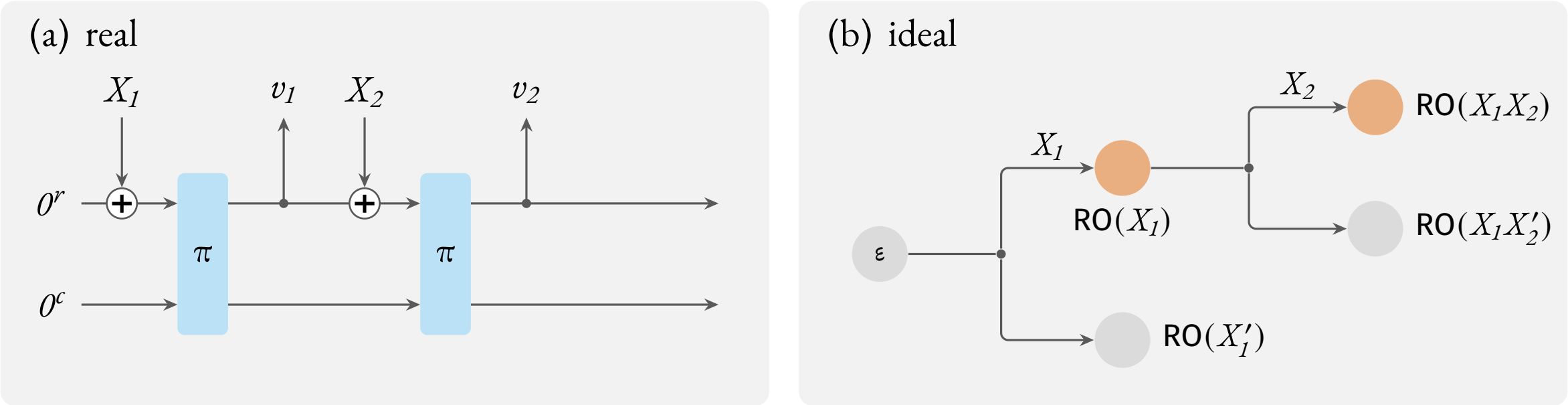
\begin{figure}[htbp]
  \centering
  \begin{tikzpicture}[sfig]
    \path[use as bounding box] (0,-.1) rectangle (\linewidth,3.9);
    \begin{scope}
      \fill[panel] (0,-.1) rectangle (7.6,3.9);
      \node[title] at (.15,3.55) {(a)\ \ real};
      \node[anchor=east] at (.8,1.9) {$0^r$};
      \node[anchor=east] at (.8,.9) {$0^c$};
      \foreach \p/\q in {.8/1.75,2.25/4.15}{\draw[wire] (\p,1.9) -- (\q,1.9);
          \draw[wire] (\p,.9) -- (\q,.9);}
      \draw[wire] (4.65,1.9) -- (7.1,1.9);
      \draw[wire] (4.65,.9) -- (7.1,.9);
      \foreach \x in {2.0,4.4}{\node[perm,minimum width=5mm,minimum height=16mm,inner sep=0pt] at (\x,1.4) {$\pi$};}
      \node[add] (a1) at (1.2,1.9) {\plus};
      \node at (1.2,3) {$X_1$};
      \draw[wire] (1.2,2.75) -- (a1);
      \node[add] (a2) at (3.6,1.9) {\plus};
      \node at (3.6,3) {$X_2$};
      \draw[wire] (3.6,2.75) -- (a2);
      \node[dot] at (2.8,1.9) {};
      \draw[wire] (2.8,1.9) -- (2.8,2.75) node[above] {$v_1$};
      \node[dot] at (5.2,1.9) {};
      \draw[wire] (5.2,1.9) -- (5.2,2.75) node[above] {$v_2$};
    \end{scope}
    \begin{scope}[xshift={\linewidth-7.6cm}]
      \fill[panel] (0,-.1) rectangle (7.6,3.9);
      \node[title] at (.15,3.55) {(b)\ \ ideal};
      \node[capnode] (e) at (.8,1.4) {$\varepsilon$};
      \node[capnode,hilite] (a) at (3.2,2.25) {};
      \node[capnode] (b) at (3.2,.55) {};
      \node[capnode,hilite] (aa) at (5.7,2.85) {};
      \node[capnode] (ab) at (5.7,1.65) {};
      \node[dot] (fe) at (2.0,1.4) {};
      \node[dot] (fa) at (4.45,2.25) {};
      \draw[line] (e) -- (fe);
      \draw[wire] (fe) |- node[lab,above,pos=.75]{$X_1$} (a);
      \draw[wire] (fe) |- (b);
      \draw[line] (a) -- (fa);
      \draw[wire] (fa) |- node[lab,above,pos=.75]{$X_2$} (aa);
      \draw[wire] (fa) |- (ab);
      \node[lab,below=1pt] at (a.south) {$\RO(X_1)$};
      \node[lab,right=1pt] at (aa.east) {$\RO(X_1X_2)$};
      \node[lab,right=1pt] at (ab.east) {$\RO(X_1X'_2)$};
      \node[lab,right=1pt] at (b.east) {$\RO(X'_1)$};
    \end{scope}
  \end{tikzpicture}
  \caption[Transcript query on two blocks]{A transcript query on $X_1X_2$. (a) Duplex adds the rate outputs $v_1$ and $v_2$ to the first and the second response slot. (b) The ideal transcript reads the labels of $\RO$ at the two nodes on the path of $X_1X_2$ (highlighted) in the tree of histories. A history that shares the prefix $X_1$ shares its label.}\label{fig:ov-transcript}
\end{figure}

The circuit for the sponge holds $v_1$ in a work register, adds $v_2$ to the response, and then clears $v_1$ by a second query to $g$ on $\sigma_1$. The transcript circuit also adds $v_1$ to a response slot of its own before it clears the work register (\cref{fig:ov-transcript}a). For $\ell$ blocks it makes one query to compute each $v_i=g(\sigma_1\cdots\sigma_i)$ and one to clear it, so at most $2\ell$ queries in total (\cref{lem:vector}). The values it returns are those of $T(g)$ at all prefixes of the input. For the uniform $g=F$ these are the values of $\RO$ at the nodes $X_1$ and $X_1X_2$ of the \emph{tree of histories}, in which two histories with a common prefix share the label of that prefix (\cref{fig:ov-transcript}b).

So for $p$ permutation queries and $a$ transcript queries we may use a budget of $q=p+2\ell a$ calls, up to the constant cost of implementing the permutation interface, to the primitive or to the overwrite sponge, with inputs of at most $\ell$ blocks. The two distances are those of the overwrite sponge with this budget. In particular the primitive distance includes the transcript circuit in the distinguisher, as in \cref{fig:ov-experiments}, and the consistency distance compares the computation of each $v_i$ with a query to $F$. The bound for the overwrite sponge therefore gives $O(\ell^3(p+2\ell a)^3\deltasp+2^{-b})$ (\cref{thm:transcript}).

\subsubsection{Obstacle \texorpdfstring{$4$}{4}: continuing a session}
In the transcript experiment, the entire input is available before the first round. In an online session, the user can wait for $v_1$, make a permutation query and only then choose $X_2$. So we cannot run the transcript circuit once at the start. We want to keep the work needed for the next call without having to repeat the earlier calls.

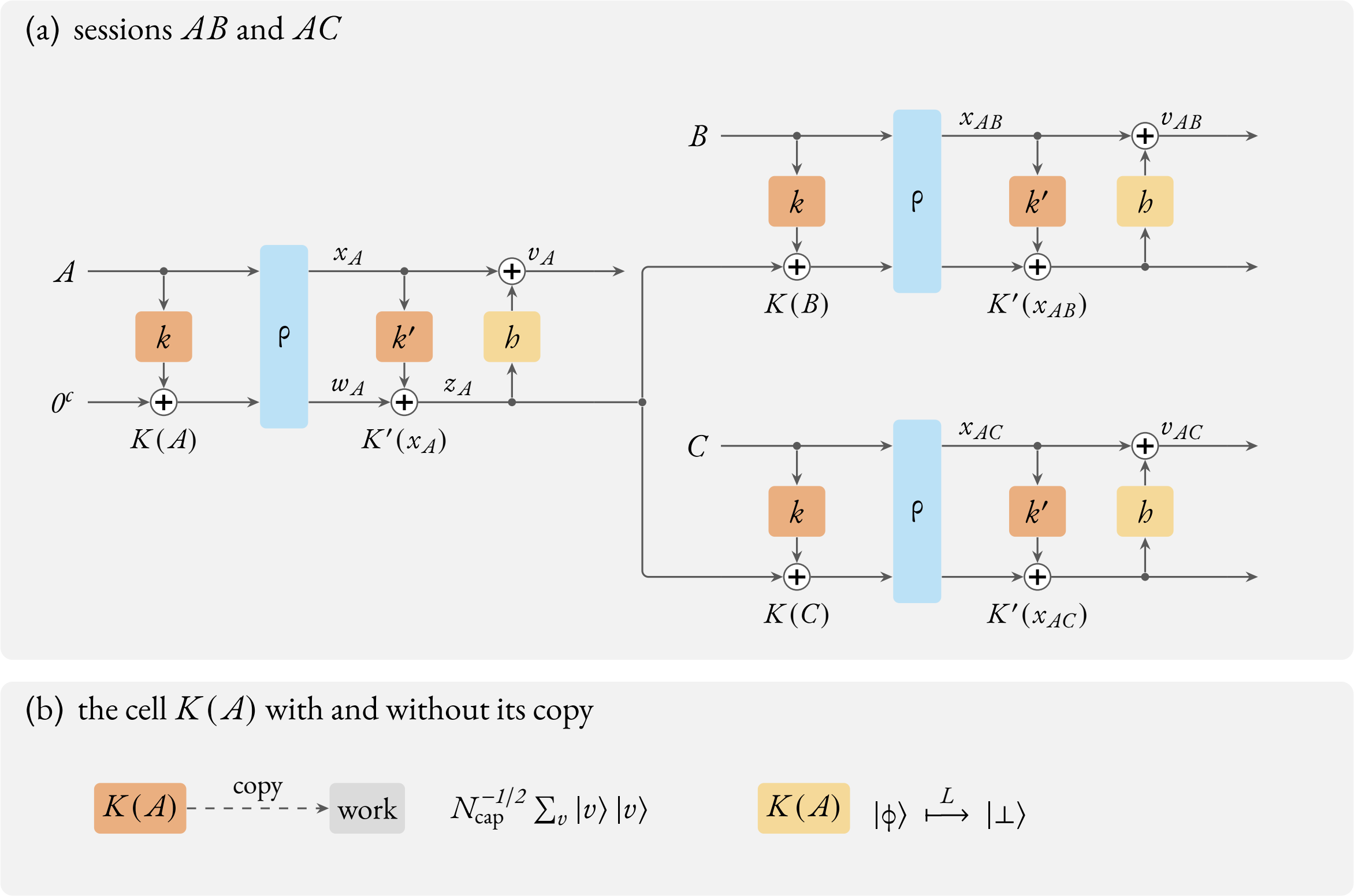
\begin{figure}[!htb]
  \centering
  \begin{tikzpicture}[sfig]
    \path[use as bounding box] (0,-3.65) rectangle (\linewidth,6.6);
    \begin{scope}
      \fill[panel] (0,-.95) rectangle (\linewidth,6.6);
      \node[title] at (.15,6.25) {(a)\ \ sessions $AB$ and $AC$};
      \begin{scope}[yshift=2.0cm]
        \node[anchor=east] at (1.0,1.5) {$A$};
        \node[anchor=east] at (1.0,0) {$0^c$};
        \dround[s=1.45,n=a,h={$h$},ks=hilite,kps=hilite,ro={$x_A$},cw={$w_A$},co={$z_A$},rf={$v_A$},ak={$K(A)$},akp={$K'(x_A)$}]{(1.0,0)}
        \draw[wire] (a-re) -- ++(.35,0);
      \end{scope}
      \node[dot] (f) at (7.35,2.0) {};
      \draw[line] (a-ce) -- (f);
      \draw[line] (f) |- (8.25,3.55);
      \draw[line] (f) |- (8.25,0);
      \begin{scope}[yshift=3.55cm]
        \node[anchor=east] at (8.25,1.5) {$B$};
        \dround[s=1.45,n=b,h={$h$},ks=hilite,kps=hilite,ro={$x_{AB}$},rf={$v_{AB}$},akp={$K'(x_{AB})$},ak={$K(B)$}]{(8.25,0)}
        \draw[wire] (b-re) -- ++(.35,0);
        \draw[wire] (b-ce) -- ++(.35,0);
      \end{scope}
      \node[anchor=east] at (8.25,1.5) {$C$};
      \dround[s=1.45,n=c,h={$h$},ks=hilite,kps=hilite,ro={$x_{AC}$},rf={$v_{AC}$},akp={$K'(x_{AC})$},ak={$K(C)$}]{(8.25,0)}
      \draw[wire] (c-re) -- ++(.35,0);
      \draw[wire] (c-ce) -- ++(.35,0);
    \end{scope}
    \begin{scope}[yshift=-3.65cm]
      \fill[panel] (0,0) rectangle (\linewidth,2.45);
      \node[title] at (.15,2.1) {(b)\ \ the cell $K(A)$ with and without its copy};
      \node[func,hilite] (c1) at (1.6,1.0) {$K(A)$};
      \node[view] (w1) at (4.2,1.0) {work};
      \draw[wire,dashed] (c1) -- node[lab,above]{copy} (w1);
      \node[anchor=west] at (5.0,1.0) {$\Ncap^{-1/2}\sum_v\ket v\ket v$};
      \node[func] (c2) at (9.2,1.0) {$K(A)$};
      \node[anchor=west] at (9.85,1.0) {$\ket\phi\ \overset{L}{\longmapsto}\ \ket\bot$};
    \end{scope}
  \end{tikzpicture}
  \caption[Two online sessions and a pinned cell]{The online comparison. (a) Two sessions in overwrite coordinates. Both read the first round once, and the saved capacity $z_A$ continues into both second rounds. The highlighted cells are pinned (\cref{def:pins}); each counts once, although two sessions read $K(A)$ and $K'(x_A)$. The cells of $h$ are free. (b) While the work register keeps a copy of the value of a pinned cell (left), the compression reflection $L$ moves the state only by $\sqrt{2/\Ncap}$. Once the copy is erased (right), the cell is in the uniform state $\ket\phi$, which $L$ sends to the blank.}\label{fig:ov-sessions}
\end{figure}

Return to the two sessions of \cref{sec:intro}. For this example write $AB$ and $AC$ for their histories in overwrite coordinates (\cref{fig:ov-sessions}a). Both sessions reach capacity $z_A$ after their first block. Instead of recomputing this capacity, each session keeps it together with the preceding rate output. Thus call $i$ needs just one read each of $k$, $k'$ and $h$:
\[
  \sigma_i=X_i\oplus v_{i-1},\qquad (x_i,w_i)=\rho(\sigma_i,z_{i-1}\oplus k(\sigma_i)),\qquad z_i=w_i\oplus k'(x_i),\qquad v_i=x_i\oplus h(z_i).
\]
For the primitive distance this causes no difficulty. The session circuit with its kept state is included in the distinguisher, the enlarged distinguisher makes $O(p+a)$ queries to the primitive, and \cref{prop:sp-primitive} applies.

\paragraph{Experiments $\mathsf A$ and $\mathsf B$.} The consistency distance needs a new comparison. It is the distance between two experiments, which both use the simulator for the primitive (\cref{def:online-worlds}). In experiment $\mathsf A$, each session computes the step above through the simulator and keeps its \emph{path work}, i.e., the addresses, responses and capacities computed so far. In experiment $\mathsf B$, each session keeps only its history $\sigma_1\cdots\sigma_i$ and returns $F(\sigma_1\cdots\sigma_i)$.

For the sponge, the construction circuit read its path and reversed it within one query, so the comparison never had to hold a response across a query of the distinguisher. A session does not reverse its path, and the distinguisher can query the primitive between two calls. Such a query can change or delete a record that a session read earlier, for example $K'(x_A)$. So in $\mathsf A$ the kept path work need not agree with the records when the session continues.

\paragraph{Pinning the cells read by sessions.} We therefore use a reference in which a record that a session has read cannot change. We call it the \emph{mixed reference}, and we write $\zeta_j$ for its state after step $j$ (\cref{def:mixed}). When a session reads a cell of $K$ or $K'$ for the first time, the mixed reference decompresses the cell, copies its value into the path work, and does not compress the cell again. We call such a cell \emph{pinned}, and the other cells \emph{free} (\cref{def:pins}). A later read of a pinned cell, by a session or by the distinguisher, returns the value that the cell holds. An external query to a free cell uses the usual compressed oracle.

Pinned cells are counted once each, however often they are read. In \cref{fig:ov-sessions}a the second session reads the cells $K(A)$ and $K'(x_A)$ that the first session has pinned, so these cells are pinned once. After the four calls that absorb $AB$ and $AC$, the pinned cells are $K(A),K'(x_A),K(B),K'(x_{AB}),K(C),K'(x_{AC})$. At completed calls on weakly good support there is one pinned cell of $K'$ for each distinct nonempty prefix of a history and one pinned cell of $K$ for each distinct block. Even off good support each call pins at most two cells. So after $a$ calls at most $2a$ cells are pinned (\cref{lem:alias}).

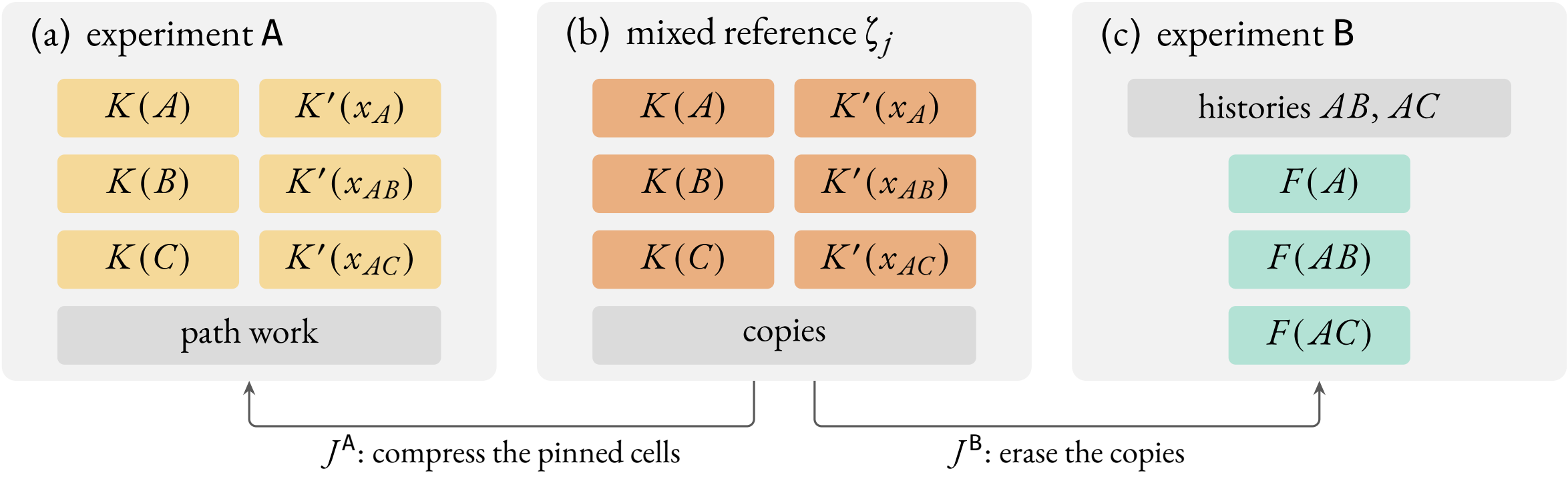
\begin{figure}[htbp]
  \centering
  \begin{tikzpicture}[sfig]
    \path[use as bounding box] (0,-1.0) rectangle (\linewidth,3.75);
    \tikzset{cell/.style={rd,minimum width=18mm,font=\small},wide/.style={rd,minimum width=38mm,font=\small}}
    \newcommand{\col}[2]{\fill[panel] (#1,0) rectangle ({#1+4.9},3.75);
      \node[title] at ({#1+.15},3.4) {#2};}
    \newcommand{\cells}[2]{%
      \node[#2,cell] at ({#1+1.45},2.7) {$K(A)$};
      \node[#2,cell] at ({#1+3.45},2.7) {$K'(x_A)$};
      \node[#2,cell] at ({#1+1.45},1.95) {$K(B)$};
      \node[#2,cell] at ({#1+3.45},1.95) {$K'(x_{AB})$};
      \node[#2,cell] at ({#1+1.45},1.2) {$K(C)$};
      \node[#2,cell] at ({#1+3.45},1.2) {$K'(x_{AC})$};}
    \col{0}{(a)\ \ experiment $\mathsf A$}
    \cells{0}{func}\node[wide,view] at (2.45,.45) {path work};
    \col{5.3}{(b)\ \ mixed reference $\zeta_j$}
    \cells{5.3}{hilite}\node[wide,view] at (7.75,.45) {copies};
    \col{10.6}{(c)\ \ experiment $\mathsf B$}
    \node[wide,view] at (13.05,2.7) {histories $AB$, $AC$};
    \node[cell,ideal] at (13.05,1.95) {$F(A)$};
    \node[cell,ideal] at (13.05,1.2) {$F(AB)$};
    \node[cell,ideal] at (13.05,.45) {$F(AC)$};
    \draw[wire] (7.45,0) |- node[lab,below,pos=.75] {$\keepmap$: compress the pinned cells} (2.45,-.45) -- (2.45,0);
    \draw[wire] (8.05,0) |- node[lab,below,pos=.75] {$\erasemap$: erase the copies} (13.05,-.45) -- (13.05,0);
  \end{tikzpicture}
  \caption[Mixed reference and its images in experiments $\mathsf A$ and $\mathsf B$]{The two comparisons for online Duplex after the four calls of the sessions $AB$ and $AC$ of \cref{fig:ov-sessions}a. (b) The mixed reference has pinned, i.e., decompressed, the six cells that the sessions read, and its path work holds copies of their values. (a) The keeping map $\keepmap$ compresses the pinned cells and keeps the copies as the path work of experiment $\mathsf A$ (\cref{lem:keep}). (c) The erasing map $\erasemap$ erases the copies; experiment $\mathsf B$ keeps only the histories, and its answers are the labels $F(A)$, $F(AB)$ and $F(AC)$ (\cref{lem:erase}). Both maps act on private registers only.}\label{fig:ov-mixed}
\end{figure}

\paragraph{Two changes of representation.} The mixed reference is neither $\mathsf A$ nor $\mathsf B$. Experiment $\mathsf A$ compresses every cell again after a read, and experiment $\mathsf B$ has no path work. We relate the mixed reference to each of them by a change of representation of its own (\cref{def:maps}). The \emph{keeping map} $\keepmap$ keeps the copies and compresses the pinned cells, and the \emph{erasing map} $\erasemap$ erases the copies (\cref{fig:ov-mixed}). A single cell shows why the two maps must differ. Suppose that a pinned cell holds the uniform superposition of its values and that the path work holds the copy,
\[
  \ket\chi=\Ncap^{-1/2}\sum_v\ket v\ket v_{\rm work}.
\]

\paragraph{Keeping the copies for $\mathsf A$.} The keeping map applies the reflection $L$ to each pinned cell, which restores the compression. The copy distinguishes the values of the cell, so $L$ changes the state $\ket\chi$ only by $\norm{(L-I)\chi}=\sqrt{2/\Ncap}$ (\cref{fig:ov-sessions}b, left). So $\keepmap$ is close to the identity on the mixed reference. With at most $2a$ pinned cells, the reads of $K$ and $K'$ have zero defect, and a query to $h$ or a session answer has a defect of $O(t^2\deltasp)$ (\cref{lem:keep}).

\paragraph{Erasing the copies for $\mathsf B$.} The erasing map has three steps. It decompresses all free cells, recomputes the path work from the tables and the classical history of the calls and cancels it against the kept path work, and compresses all cells again. At a free cell the two reflections cancel, and at a pinned cell one reflection remains. In the single-cell example the erased state is $\ket\phi$ with a blank work register, and $L\ket\phi=\ket\bot$ (\cref{fig:ov-sessions}b, right). So the remaining reflection now moves the state by a norm of $\sqrt2$ instead of $\sqrt{2/\Ncap}$.

After the erasure the reflections at the pinned cells are therefore not small corrections. On the good part they are the rotations of the second obstacle: one for each distinct prefix, in decreasing length, and then one for each distinct block (\cref{lem:erase}). In the example these are the rotations of the prefixes $AB$, $AC$ and $A$, followed by the reflections of $K(A)$, $K(B)$ and $K(C)$. The list is now given by the histories of the sessions instead of the records of $F$. The queries to $k$ and $k'$ and the session answers have zero defect. For a query to $h$ we bound, as in the second obstacle, how the product of the at most $2a$ rotations commutes with the rule of the simulator, using the protected product. This gives a defect of $O(t^2\deltasp)$ (\cref{lem:fixed}).

\paragraph{Adding up the two comparisons.} Two different changes of representation are allowed because both act on private registers only. So the two images $\keepmap\zeta_j$ and $\erasemap\zeta_j$ of the mixed reference give the distinguisher the same state, even though the images themselves can be far apart. Each image is close to its own experiment, and the consistency distance is at most the sum of the two comparison errors. For the discarded parts we use the consistency recurrence, testing validity only on free cells (\cref{lem:mixed-loss}).

Each comparison has $O(p+a)$ steps, and each step costs $O(t^2\deltasp)$ with $t=O(p+a)$. Summing gives $O((p+a)^3\deltasp)$, and with the primitive distance and the choice of $\rho$ we obtain the bound $O((p+a)^3\deltasp+2^{-b})$ of \cref{thm:online}. Finally, a session of the ordinary Duplex forms $\sigma_i=X_i\oplus v_{i-1}$ from its previous answer $v_{i-1}$, which it already holds. So the triangular transformation costs no further queries here.

\subsection{The gap in the argument of Alagic et al.}\label{sec:intro-acmt}
Next we describe the gap in the proof of quantum indifferentiability of the sponge by Alagic et al.~\cite{ACMT25}. We begin by describing how they bound the primitive and consistency distances introduced in \cref{sec:overview}. In their argument for the primitive distance, we identify where they pass from an estimate with the output database $H$ fixed to an estimate for superpositions over different $H$. We give a counterexample to the latter estimate and show how the same problem arises in the final comparison after a constant number of queries. We explain what this means for their indifferentiability argument and how our comparison avoids the problem. Finally, we return to the consistency distance to explain why our bound has a smaller exponent of $q$. \Cref{sec:acmt} gives the details.

\paragraph{Proof approach of Alagic et al.} As in the overview, consider first the overwrite sponge. To bound the primitive distance, Alagic et al.\ include the circuit for the overwrite sponge in the distinguisher. The enlarged distinguisher queries the functions $k,k',h$ and the inner permutation $\rho$ and its inverse. Theorem~VII.10 of the FOCS version of~\cite{ACMT25} bounds the change in its acceptance probability when the simulator replaces the three functions. To bound the consistency distance, they keep the simulator in both experiments and replace the circuit for the overwrite sponge by a direct query to the ideal function (Theorem~VII.21). Lemma~III.12 adds the two bounds. The proof of Theorem~VII.22 then passes from the overwrite sponge to the ordinary sponge (\cref{fig:acmt-chain}).

The gap occurs in the first of these two comparisons. Recall from the second obstacle that the real experiment stores an output record in $H$ at a capacity, whereas the simulator can obtain the corresponding output from $F$ at the input that led to that capacity. To compare the states after each query, Alagic et al.\ use an isometry $V$ that moves the record from one database to the other. On real-good databases this is the relabelling part of our map $J=UV$, without the rotations. When there is more than one tail, their simulator uses the lexicographically first one; ours applies the test of \cref{def:sp-tail-selection}.

Consider now a query to $k'$. Both experiments answer it by the same compressed oracle. The proof of Theorem~VII.10 inserts real-good projectors in the real computation and compares successive hybrids. For the $k'$ step, Lemma~VII.8 compares answering the query before and after applying $V$. Its proof invokes Lemma~VII.6, which states that $V$ almost commutes with the reflection $L$ at the queried cell of $K'$. More precisely, on real-good databases with at most $t$ records per function, the stated bound on the norm of $[V,L]$ is $\tilde O(\sqrt{t^3 2^{-\min(r,c)}})$.

\paragraph{Reduction to basis databases.} In the recorded case the proof of Lemma~VII.6 in Appendix~A fixes the queried input, the databases $K$ and $H$, and the records of $K'$ other than the queried cell as basis states. We call such a choice a \emph{block}. Within one block only the value of the queried cell varies. The individual basis inputs used below have small error. To pass from the blocks to all states, the proof uses Lemma~III.7 of Alagic et al. This lemma bounds the norm of an operator by its largest norm on a block, provided that the operator maps states of different blocks to orthogonal states. The proof checks this for $V$, which maps different basis databases to different basis databases. The commutator, however, is the difference of $VL$ and $LV$, and the hypothesis fails for this difference.

The reason is the record that $V$ moves. Take just the first block $\sigma_1$ of the running example, with $K(\sigma_1)$ recorded and the pair $(x_1,w_1)$, and consider the blocks in which $K'(x_1)$ holds $w$ and $H(w_1\oplus w)=v$, for different values $w$. These blocks differ in the address $w_1\oplus w$ of the output record. For the real-good choices specified next, the relabelling moves every one of these records to the same record $F(\sigma_1)=v\oplus x_1$. After $V$ the blocks therefore differ only in the value of the cell $K'(x_1)$. The reflection $L$ connects the values of a cell through its term $\Ncap^{-1/2}(\ket\bot-\ket\phi)$, so $LV$ on one block overlaps $VL$ on another. The mixed inner products in this example are of order $1/\Ncap$, and there are about $\Ncap$ such blocks.

\begin{figure}[htbp]
  \centering
  \begin{tikzpicture}[sfig]
    \path[use as bounding box] (0,-1.3) rectangle (\linewidth,2.6);
    \begin{scope}
      \fill[panel] (0,-1.3) rectangle (7.6,2.6);
      \node[title] at (.15,2.25) {(a)\ \ real, for each $w\in W$};
      \node[anchor=east] at (.9,1.5) {$\sigma_1$};
      \node[anchor=east] at (.9,0) {$0^c$};
      \dround[s=1.45,n=a,h={$h$},ro={$x_1$},cw={$w_1$},ak={$K(\sigma_1)$},akp={$K'(x_1)=w$},ah={$H(w_1\oplus w)=v$}]{(.9,0)}
      \draw[wire] (a-re) -- ++(.35,0);
      \draw[wire] (a-ce) -- ++(.35,0);
    \end{scope}
    \begin{scope}[xshift={\linewidth-7.6cm}]
      \fill[panel] (0,-1.3) rectangle (7.6,2.6);
      \node[title] at (.15,2.25) {(b)\ \ after the relabelling};
      \node[anchor=east] at (.9,1.5) {$\sigma_1$};
      \node[anchor=east] at (.9,0) {$0^c$};
      \dround[s=1.45,n=b,h={$h$},hs=ideal,kps=hilite,ro={$x_1$},cw={$w_1$},ak={$K(\sigma_1)$},akp={$K'(x_1)=w$},ah={$F(\sigma_1)=v\oplus x_1$}]{(.9,0)}
      \draw[wire] (b-re) -- ++(.35,0);
      \draw[wire] (b-ce) -- ++(.35,0);
    \end{scope}
  \end{tikzpicture}
  \caption[Comparison of Alagic et al.\ on one block]{The comparison of Alagic et al.\ on one block. (a) The real databases hold a superposition over $w\in W$: the cell $K'(x_1)$ holds $w$, and the output record sits at the address $w_1\oplus w$, which depends on $w$. (b) A relabelling that maps basis states to basis states moves every output record to the same ideal record $F(\sigma_1)=v\oplus x_1$. The highlighted cell is in $\ket{\phi_W}$. In the corresponding leading term of the final ideal state it is blank.}\label{fig:ov-acmt}
\end{figure}
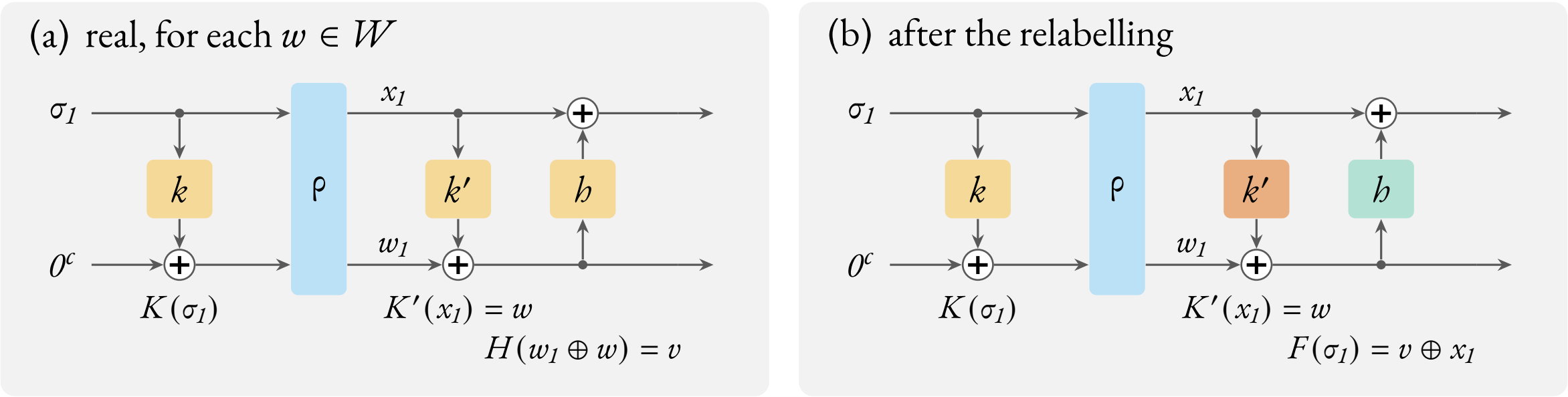

\paragraph{A state with a large commutator.} Let $W$ be the set of values $w$ for which the database of this block is real-good and $w_1\oplus w\ne0^c$. It excludes at most $1+\kappa_\rho$ values, where $\kappa_\rho=O(b+2^{c-r})$ is a property of the fixed $\rho$. Let $\psi$ be the uniform superposition over $w\in W$ of these blocks (\cref{fig:ov-acmt}a). The two orders act on $\psi$ as follows (\cref{fig:orders}):
\begin{itemize}
  \item In the order $LV$, the relabelling first moves the records to $F(\sigma_1)$, and the cell $K'(x_1)$ is left in the state $\ket{\phi_W}=|W|^{-1/2}\sum_{w\in W}\ket w$ (\cref{fig:ov-acmt}b). This state is almost the uniform superposition $\ket\phi$, and $L$ sends $\ket\phi$ to the blank.
  \item In the order $VL$, the reflection acts while the records $H(w_1\oplus w)$ are still present. They distinguish the values of the cell, so, as in the keeping comparison of the fourth obstacle, $L$ changes the state only by a vector of norm $O(\Ncap^{-1/2})$. The leading term after relabelling has cell state $\ket{\phi_W}$.
\end{itemize}
Up to small errors, the cell is blank in one result and uniform in the other. So $\norm{[V,L]\psi}\ge\sqrt2-o(1)$ as $r=c$ grows, at $t=1$, whereas Lemma~VII.6 gives a bound that tends to zero (\cref{prop:acmt-l76}). The corresponding superposition with response $w_1\oplus w$ in the summand indexed by $w$ contradicts Lemma~VII.8 (\cref{prop:acmt-l78}). For the commutator, each individual basis input has error $O(\Ncap^{-1/2})$, and the diagonal terms add to $O(1/\Ncap)$ in the squared norm. The constant comes from the coherent sum of the cross terms between the blocks.

\paragraph{What the distinguisher reaches.} The vector $\psi$ fixes the answers at $K(\sigma_1)$ and $H(w_1\oplus w)$. The actual experiment keeps a coherent sum over these answers. The distinguisher of \cref{fig:acmt-adversary} queries $k$ at $\sigma_1$, copies the response and evaluates $\rho$ to obtain $(x_1,w_1)$. It adds $k'(x_1)$ to a register holding $w_1$, queries $h$ at the resulting address, copies the response $v$ and adds $k'(x_1)$ again. Just before this last query the leading state is a sum of the response-bearing witnesses of \cref{prop:acmt-l78}, with the copies attached. The exact state is valid; an individual witness need not be.

After the last query, in each leading term indexed by the copied answers, the real database is a superposition of $|W|$ distinct basis databases. Its image under $V$ has $\ket{\phi_W}$ in the queried cell. The corresponding ideal term has a single basis database with that cell blank. The squared distances add over the unchanged copies, giving distance $\sqrt2$ for the leading states and at least $\sqrt2-o(1)$ for the exact states as $r=c$ grows. This contradicts the last norm estimate in the proof of Theorem~VII.10 (\cref{prop:acmt-invariant}). For any database-only basis-to-basis isometry, the overlap in each leading term is at most $|W|^{-1/2}$, since at most one image can equal the ideal basis database (\cref{prop:acmt-nogo}).

\paragraph{Consequences.} Within each experiment, different copied-answer pairs have orthogonal database parts in the leading state. Tracing out the databases therefore gives the same mixture in both experiments. The error vectors give at most $O(\sqrt b\,2^{-c/2}+2^{-r/2})$ distinguishing advantage for this strategy. The failed estimate concerns the purifications, not the security statement. The argument does not establish Theorem~VII.10 or, through it, Theorem~VII.22. The collision and preimage arguments in \cite[\S VI]{ACMT25} do not use this comparison.

There is a separate question in the consistency proof. With $\epsilon=2^{-\min(r,c)}$, Equation~(48) bounds the invalid norm by $\tilde O(\sqrt{t^7\epsilon})$. Substituting the estimate of Equation~(47) into Lemma~VII.18 gives an upper bound of this order already for one call on a valid input. We do not see how the stated argument obtains the same order over $O(t)$ calls, whose inputs need not all be valid (\cref{rem:acmt-invalid}). For the analogous $k$-query commutator, we could not determine whether Lemma~VII.5 holds (\cref{rem:acmt-l75}).

\paragraph{Avoiding the gap.} On the one-block example, the prefix rotation at $\sigma_1$ applies $L$ to the queried $K'$ cell after relabelling. Since $L\ket\phi=\ket\bot$, it sends $\ket{\phi_W}$ within $\sqrt{2-2\sqrt{|W|/\Ncap}}$ of blank. For general $k'$ queries we compare with $W_0$ outside the exceptional set and bound both leakage into the set and the error on it, as in the second obstacle. The proof of \cref{lem:sp-k-intertwine} estimates a whole superposition, without assuming that commutator errors from different $H$ databases are orthogonal. In the online proof we likewise use the recorded-value estimate only while the copies are present. After erasure we compare the whole product of rotations with the answer operator (\cref{lem:fixed}).

\paragraph{Comparison of the bounds.} Write $m=\min(r,c)$ and $\epsilon=2^{-m}$. Theorem~VII.22 states $O(\ell^2 q^{9/2}\epsilon^{1/2}+\ell^3 q^{5/4}\epsilon^{1/4})$. For polynomial lengths the two terms reach constant scale at query exponents $m/9$ and $m/5$, respectively, ignoring polynomial factors. Thus the first sets the smaller threshold, although the second can be larger for smaller $q$. Our bound is $O(\ell^6 q^3\deltasp+2^{-b})$, with $\deltasp\le\sqrt{b+1}\,2^{-m/2}$. This gives exponent $m/6$ up to polynomial losses, or $b/12$ instead of $b/18$ at balance. The dependence on $\ell$ is worse.

The $q^{9/2}$ term comes from the consistency calculation. In the proof of Theorem~VII.21, Lemma~VII.20 charges the current ideal-bad and invalid norms at a hash-query step. Substitution of (47) and (48) gives a term $\tilde O(\sqrt{t^7\epsilon})$ in (49). Summing $t^{7/2}$ over $O(q)$ steps gives $O(q^{9/2})$. This describes their calculation, subject to the question about (48).

Our consistency proof bounds a different quantity at each step. After the goodness test the validity projection can reintroduce bad amplitude. If the incoming valid reference has bad norm $b_*$, the new bad norm is at most $\eta_t(\kappa_t+b_*)$ at a cell query and at most $\gamma_t+(1+2\sqrt t)\eta_t b_*$ at a completed selector query (\cref{eq:sp-recK,eq:sp-recH}). In the nontrivial regime both coefficients of $b_*$ are at most $1/2$. Thus the bad norm stays $O(\kappa_t+\gamma_t)=O(t^2\deltasp)$ for a common record cutoff $t$. Discarded norms enter the distance additively. Together with the direct comparison of construction queries, this gives $O(t^3\deltasp)$ for $O(t)$ elementary steps. The rotations address the primitive comparison; the filtering and direct construction comparison account for the change in the consistency estimate.

\subsection{Related work}\label{sec:related}
Our sponge proof builds on the work of Alagic et al.~\cite{ACMT25}. We take from them the decomposition of the permutation, the overwrite sponge, the architecture of the simulator, the triangular transformation and the reduction from several output blocks to one. We change the selection of tails, the comparison isometry and the consistency proof; \cref{sec:acmt} explains why the comparison had to change. For Duplex, the identity between a Duplex output and a sponge output on a suitable input is due to Bertoni et al.~\cite{CSF11}. The online random oracle, with its shared tree of histories, and the classical session interface are due to Degabriele et al.~\cite{DFG23}. Our transcript proof evaluates all prefixes in one reversible computation, and our online proof compares the kept path work of the sessions with a service that returns the labels directly.

Earlier quantum analyses of the sponge concerned other properties or another primitive. Czajkowski et al.\ studied the post-quantum security of the sponge~\cite{CGHSU18} and the quantum indistinguishability of random sponges~\cite{CHS19}, and they proved quantum indifferentiability of the sponge whose internal function is a random function~\cite{CMSZ19}. Unruh~\cite{Unr21,Unr23} worked towards compressed permutation oracles, with the collision resistance of the sponge as an application. Carolan and Poremba~\cite{CP24} and Majenz et al.~\cite{MMW24} studied the one-wayness of the single-round sponge with an invertible permutation. In the classical setting, Lefevre and Mennink~\cite{LM22} proved tight preimage resistance of the sponge. In our experiments the distinguisher can query both directions of the internal permutation in superposition.

Zhandry~\cite{C:Zhandry19} introduced the compressed oracle for random functions, and Chung et al.~\cite{C:ChungEtAl21} developed a framework for its analysis. For random permutations, Majenz et al.~\cite{MMW24} gave permutation superposition oracles for query lower bounds, and Carolan~\cite{Car25} introduced compressed permutation oracles. Carolan and Majenz~\cite{CM26} revisited them and gave an efficient implementation. Ma and Huang~\cite{MaHuang} introduced path recording for random unitaries, and Foxman et al.~\cite{FLMNW26} extended lazy sampling and path recording to any group. Huang et al.~\cite{HHMRS26} gave tools for reprogramming and recording queries to quantum random permutations. In our analysis the inner permutation $\rho$ is fixed, and the three functions $k,k',h$ are compressed. The result of Carolan and Majenz gives an efficient simulation of $\rho$ after the information-theoretic comparison.

Carstens et al.~\cite{CETU18} gave evidence, based on a conjecture from quantum information theory, that the sponge construction and Feistel networks are not indifferentiable in the quantum setting. Czajkowski and Grilo~\cite{CG21} later disproved that conjecture: they gave measurements that commute pairwise on a state but do not permute on it. So the evidence of Carstens et al.\ lost its basis, and it does not conflict with the quantum indifferentiability of the sponge on a random function~\cite{CMSZ19} or with our results. Zhandry~\cite{Zha21} studied reset indifferentiability and showed, among other results, that ideal ciphers imply random oracles under quantum indifferentiability. Carolan et al.~\cite{EPRINT:CPZ24} considered a stronger notion of indifferentiability for distinguishers with pre-computation. For the Merkle--Damg{\aa}rd construction, Zhandry~\cite{C:Zhandry19} applied compressed oracles to quantum indifferentiability. Guo and Guo~\cite{GG26} revisited this analysis and discussed the separation of the comparison of primitives from the consistency of the simulator, which is also the structure of our proofs. Hosoyamada~\cite{EPRINT:Hosoyamada26} showed that the strengthened Merkle--Damg{\aa}rd construction is not publicly indifferentiable from a random oracle against distinguishers with superposition access to an ideal compression function, even when the construction queries are classical.

\subsection{Organisation}
\Cref{sec:prelim} gives the oracle model and the tools, and \cref{sec:main-results} states the results. \Cref{sec:sp-main} proves the two sponge results, \cref{sec:transcript} the result for Duplex transcripts, and \cref{sec:online} the result for online Duplex; the last two use the sponge proof. \Cref{sec:acmt} examines the comparison of Alagic et al., and \cref{sec:conclusions} discusses the results and open questions. After the references, an index of notation and a glossary of terms list the symbols and terms with the places of their definitions, and a list of figures follows them. The appendices contain the mathematical background (\cref{app:background}), the deferred proofs for the sponge (\cref{app:sponge-proofs}) and for online Duplex (\cref{app:online}), and the calculations behind \cref{sec:acmt} (\cref{app:acmt}).

\subsection{AI disclosure and permission}
Different frontier LLMs were used substantially and in various roles during the preparation of this manuscript: for brainstorming and literature surveys, to work out technical details in the proofs, to draft the manuscript, and to carry out technical checks and revisions. At the time of this first public announcement, all technical details have not yet been verified by the author.

We have no objection to a reader uploading this version of the paper to open-weight LLMs (even if hosted by a vendor). As a matter of academic courtesy, we expect readers to only upload this PDF to proprietary, closed-weight LLMs when training/data-retention for model improvement is disabled.

\section{Preliminaries}\label{sec:prelim}
In the transcript experiment we must undo the work used to answer a query. In the online experiment we may keep a copy of each classical call. We first specify what the distinguisher and simulator can query in each case. We then explain how to represent a random function by a quantum state and how to bound the change in the distinguisher's view when the private registers of an experiment change. \Cref{app:background} gives the supporting facts and their proofs.

\subsection{Notation}\label{sec:notation}
We write $\bits^n$ for the set of bit strings of length $n$ and $\oplus$ for bitwise addition. A string of blocks is written $X=X_1\cdots X_d$, its first $i$ blocks are $X_{\le i}$, and $\varepsilon$ is the empty string. A state of the sponge is a pair $(x,z)$ of a \emph{rate} $x\in\bits^r$ and a \emph{capacity} $z\in\bits^c$, and $b=r+c$ is the width of the permutation. In each experiment a finite bound on the number of blocks suffices. We therefore hold an input of variable length in a register of fixed size, together with a length register, and fill the unused positions with zeros.

All state spaces are finite dimensional. We write $\ket\psi$ for a vector, which need not have norm one, and $\norm\psi$ for its Euclidean norm. The norm of an operator is its induced operator norm. We write $I$ for an identity and suppress the tensor factors on which an operator acts as the identity.

\subsection{Oracles and security experiments}\label{sec:model}
A distinguisher accesses a function through its XOR query, which adds the function value to a response register.
\begin{definition}[Quantum query]\label{def:additive-oracle}
  For a function $f$ the XOR query is $O_f\ket{x,y}=\ket{x,y\oplus f(x)}$. We write $\mathsf{Add}_Y^v$ for addition of $v$ to register $Y$. An unused output position is unchanged. For a permutation $\pi$ the forward and inverse functions have separate XOR queries. Each query, including an adjoint, counts once.
\end{definition}
By linearity, a query on a superposition $\sum_x\alpha_x\ket x\ket y$ returns $\sum_x\alpha_x\ket x\ket{y\oplus f(x)}$. The direction of a permutation query may itself be in superposition. An inverse query evaluates $\pi^{-1}$, whereas the adjoint of an XOR query to $\pi$ is the same XOR query to $\pi$, since $O_\pi$ is its own inverse. So the two operations have different meanings. The distinguisher can interleave its queries in any order and keep arbitrary quantum memory between them. Measurements and random choices between queries can be kept in coherent registers without changing the output distribution, so we take the final two-outcome measurement to be the only one. \label{sec:prelim-clean}We call a circuit \emph{clean} if it returns its workspace to zero.

In both experiments below, the ideal function is sampled once for the entire interaction. The simulator can query it in superposition. It sees neither the internal representation of the ideal function nor the construction queries of the distinguisher. In the first experiment both interfaces accept superposition queries.
\begin{definition}[Quantum indifferentiability]\label{def:q2}\label{sec:q2}
  Let $\mathsf C^\pi$ denote the construction, $\RO$ its ideal counterpart and $\Sim^{\RO}$ a simulator for both permutation interfaces. The advantage of a distinguisher $\Dist$ is
  \[
    \left|\Pr[\Dist^{\mathsf C^\pi,\pi^{\pm1}}=1]-\Pr[\Dist^{\RO,\Sim^{\RO}}=1]\right|.
  \]
  In the quantum experiment both interfaces admit superposition queries. For a construction $\mathsf C$ we write $\Adv{qindiff}{\mathsf C}$ for the supremum of this advantage over distinguishers satisfying the displayed budgets, for the simulator of the theorem in question. One simulator, which may depend on the budgets, must work for every such distinguisher. We call a simulator efficient if its running time and storage are polynomial in the budgets, width and permitted input and output lengths.
\end{definition}

A Duplex session keeps its state between calls and receives its input one block at a time. In the second experiment the session calls are classical, while the permutation queries remain quantum. A classical channel lets the service keep a copy of each block that it receives, which is how a real session continues from its last state. A copy of a quantum input would change the channel, so this experiment differs from the first one.
\begin{definition}[Online experiment]\label{def:online-game}
  In the online experiment the distinguisher chooses classically between a session operation and a permutation query. Inputs and replies of session operations are classical, with dephasing in the computational basis. Permutation queries remain quantum. The ideal session service reads labels from $\RO$ and the simulator has a separate XOR interface to this same $\RO$ on explicit histories. The advantage is the absolute difference of decision probabilities as in \cref{def:q2}, with the two session services in place of the construction oracles. We denote the corresponding supremum by $\Adv{online}{\Dup}$. The bounds on calls hold on every execution.
\end{definition}
So in the online experiment the simulator can query the labels of $\RO$ on histories that it writes down itself, in superposition, but it has no access to the sessions of the distinguisher. In the proof we represent each classical operation by an isometry. A classical channel is purified by keeping a copy of its classical symbol in the environment. Tracing out that copy removes all off-diagonal terms between different symbols. For instance, on input $\sum_x\ket x\ket{a_x}$ the copying operation gives $\sum_x\ket x\ket{a_x}\ket x_{\rm env}$, and the partial trace removes exactly the terms indexed by $x\ne x'$. Thus the copy implements the prescribed channel even when the sender keeps an entangled reference. We use this representation for every classical operation in \cref{sec:online}.

\subsection{Purification and trace distance}\label{sec:qtools}
The advantage is a difference of probabilities, but the estimates in the proofs are distances between vectors. To pass from one to the other, we include the choice of the random function in the state of the experiment. For a distribution $\mu$ on functions, prepare $\sum_F\sqrt{\mu(F)}\ket F$ and use the table as a control, leaving it unchanged. Tracing out the table gives exactly the experiment with a classically sampled function (\cref{app:bg-quantum}). We call the table register \emph{private} because the distinguisher has no direct access to it.

Let $\phi$ be the final state of the first experiment and $\psi$ that of the second. An isometry $J$ on the private registers of the first experiment leaves the distinguisher's reduced state unchanged (\cref{fact:isometry-reduced}). We may therefore compare $J\phi$ with $\psi$. By \cref{fact:td-measure,fact:partial-trace,fact:pure-td}, the difference of acceptance probabilities is bounded by the trace distance of the reduced states, which in turn is at most $\norm{\psi-J\phi}$ for unit vectors.

Often we test a condition at each cell of a table. To bound the norm on which at least one test fails, we use the following inequality for commuting projectors $P_i$:
\begin{equation}\label{eq:sp-proj}
  I-\prod_iP_i\le\sum_i(I-P_i),\qquad
  \norm{\Bigl(I-\prod_iP_i\Bigr)\psi}^2\le\sum_i\norm{(I-P_i)\psi}^2.
\end{equation}
It holds pointwise in a common eigenbasis of the projectors.

\subsection{Compressed random functions}\label{sec:sp-representation}\label{sec:sp-functions}\label{sec:prelim:cfo}
\begin{figure}[htbp]
  \centering
  \begin{tikzpicture}[sfig]
    \path[use as bounding box] (0,0) rectangle (\linewidth,4.1);
    \begin{scope}
      \fill[panel] (0,0) rectangle (7.6,4.1);
      \node[title] at (.15,3.75) {(a)\ \ the plane of $\ket\bot$ and $\ket\phi$};
      \coordinate (o) at (3.2,.55);
      \draw[line,dashed] (o) -- ++(2.0,2.0) node[lab,right,align=left] {fixed\\by $L$};
      \draw[wire,line width=.9pt] (o) -- ++(2.3,0) node[right] {$\ket\phi$};
      \draw[wire,line width=.9pt] (o) -- ++(0,2.3) node[above] {$\ket\bot$};
      \draw[wire,line width=.9pt,draw=OIvermillion] (o) -- ++(-1.3,1.3) node[above left=-2pt] {$\ket e$};
      \draw[wire,<->,draw=OIblue] (o)++(2.15,.25) to[out=90,in=0] node[lab,below left=-1pt] {$L$} ($(o)+(.25,2.15)$);
    \end{scope}
    \begin{scope}[xshift={\linewidth-7.6cm}]
      \fill[panel] (0,0) rectangle (7.6,4.1);
      \node[title] at (.15,3.75) {(b)\ \ a defined value $\ket u$ and $L\ket u$};
      \newcommand{\amps}[5]{%
        \draw[line] (#1-.15,1.3) -- (#1+3.05,1.3);
        \draw[line,dotted] (#1+.4,.55) -- (#1+.4,3.0);
        \draw[draw=OIvermillion,line width=1.2pt] (#1+.1,1.3) -- (#1+.1,{1.3+1.5*#2});
        \fill[OIvermillion] (#1+.1,{1.3+1.5*#2}) circle (1.9pt);
        \foreach \k in {0,...,7}{\pgfmathsetmacro\h{ifthenelse(\k==3,#3,#4)}
            \draw[draw=wirecol,line width=1.2pt] ({#1+.7+.3*\k},1.3) -- ({#1+.7+.3*\k},{1.3+1.5*\h});
            \fill[wirecol] ({#1+.7+.3*\k},{1.3+1.5*\h}) circle (1.9pt);}
        \node[lab] at (#1+.1,.7) {$\bot$};
        \node[lab] at (#1+1.75,.7) {values in $Y$};
        \node[lab] at (#1+1.45,3.3) {#5};}
      \amps{.45}{0}{1}{0}{$\ket u$}
      \amps{4.05}{.354}{.875}{-.125}{$L\ket u$}
      \node[lab,right] at (.45+.7+.9+.05,2.8) {$u$};
      \node[lab,right] at (4.05+.7+.9+.05,2.6) {$u$};
      \node[lab,left] at (4.05+.05,1.83) {$M^{-1/2}$};
    \end{scope}
  \end{tikzpicture}
  \caption[Compression reflection $L$]{The compression reflection $L$ of \cref{def:cfo}. (a) In the plane spanned by the blank $\ket\bot$ and the uniform superposition $\ket\phi$, $L$ is the reflection in the dashed line, which exchanges $\ket\bot$ and $\ket\phi$ and reverses $\ket e$; it fixes every vector orthogonal to this plane. (b) The amplitudes of a defined value $\ket u$ and of $L\ket u$, here for $M=8$. The reflection adds $M^{-1/2}$ to the blank and subtracts $1/M$ from every value, so it moves $\ket u$ by $\sqrt{2/M}$, by the same vector for every $u$.}\label{fig:prelim-reflection}
\end{figure}
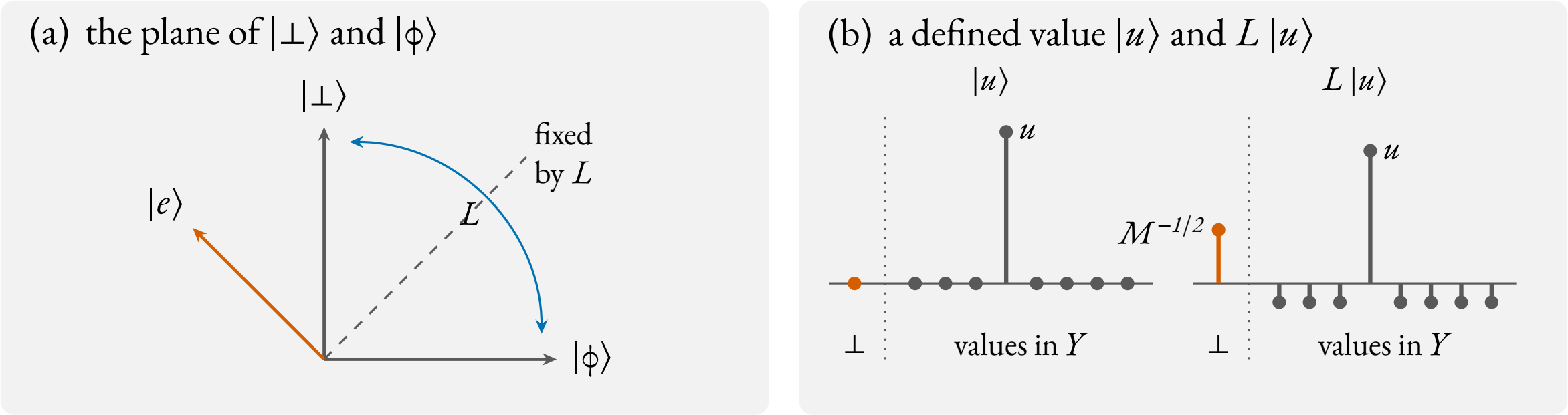

The purified table contains an entry for every possible input. We want a representation in which the number of occupied entries is bounded by the number of queries. Consider a uniformly random function with range $Y$ of size $M$. In its purification, every input has a value register in the uniform superposition of all values, and a query adds the value at the queried input to the response register without changing the table. Zhandry's compressed oracle~\cite{C:Zhandry19} changes the basis of each value register so that the uniform superposition is represented by a new basis vector, the \emph{blank}. So only the value registers of queried inputs can hold anything other than the blank, although a later query may return an occupied cell to the blank. We prove the equivalence of the two representations in \cref{app:bg-cfo}.
\begin{definition}[Compressed function oracle]\label{def:cfo} For a
  function with range $Y$ of size $M$, a value register has basis $Y\cup\{\bot\}$. Put
  \begin{equation}\label{eq:sp-comp-refl}
    \ket\phi\defeq M^{-1/2}\sum_{u\in Y}\ket u,\qquad
    \ket e\defeq\bigl(\ket\bot-\ket\phi\bigr)/\sqrt2,\qquad
    L\defeq I-2\ket e\!\bra e.
  \end{equation}
  Thus $L$ swaps $\ket\bot$ and $\ket\phi$ and fixes their orthogonal complement. For $u\in Y$,
  \begin{equation}\label{eq:sp-comp-action}
    L\ket u=\ket u+M^{-1/2}\bigl(\ket\bot-\ket\phi\bigr).
  \end{equation}
  Let $\Rd_x$ XOR the database value at $x$ into the answer register when that value is defined, and act
  as the identity when it is $\bot$. The compressed query is
  \begin{equation}\label{eq:sp-comp-query}
    \cO_x=L_x\Rd_xL_x.
  \end{equation}
\end{definition}
\Cref{fig:prelim-reflection} shows the two facts about $L$ that we use most. In the plane spanned by $\ket\bot$ and $\ket\phi$, the operator $L$ is the reflection that exchanges the two vectors. A defined value $\ket u$ has overlap $M^{-1/2}$ with $\ket\phi$, so by \eqref{eq:sp-comp-action} the reflection moves it by a vector of norm $\sqrt{2/M}$, and this vector is the same for every $u$. A compressed query therefore acts in three steps: it decompresses the addressed register, reads the value into the response register, and compresses the register again. A register may control $x$ coherently; we call its content the \emph{address} of the query. Full compression $\mathrm{Cmp}=\prod_xL_x$ conjugates the ordinary purified function oracle to $\cO$, and the initial all-$\bot$ database decompresses to the uniform superposition of function tables. Consequently this representation gives exactly a uniformly random function when the database is inaccessible to the distinguisher.

An occupied register need not stay occupied. For instance, two successive queries to the same XOR oracle on the same registers act as the identity, so if the first query created a record, the second must erase it. A separate question is which compressed states still represent ordinary function tables after we test a property of the database. The answer is given by the following local condition.
\begin{definition}[Records and validity]\label{def:sp-valid}\label{def:sp-record}
  In a basis state of a compressed database, an input $x$ is \emph{occupied} if its value register
  holds some $u\in Y$, and the pair $(x,u)$ is then a \emph{record}; an input that is not occupied is \emph{absent}. We call the value register
  of an input its \emph{cell}. The set of occupied inputs of a database $K$ is $\operatorname{dom}(K)$. A state $\psi$
  is \emph{valid} at $x$ if $\bra\phi_x\psi=0$, and \emph{valid} if it is valid at every input. The
  validity projectors are
  \begin{equation}\label{eq:sp-validity}
    \Pi_{\mathrm{val},x}\defeq I-\ket\phi\!\bra\phi_x,\qquad \Pi_{\mathrm{val}}\defeq\prod_x\Pi_{\mathrm{val},x},
  \end{equation}
  where the products range over the relevant function databases.
\end{definition}
Validity means that full decompression produces no blank. Ordinary purified function queries preserve this property, so compressed queries preserve validity. A compressed query changes only its addressed value register, and therefore increases the number of records by at most one. The projector $\Pi_{\mathrm{val}}$ preserves the set of occupied inputs, since every $\Pi_{\mathrm{val},x}$ is block diagonal with respect to $\ket\bot$ and the space of defined values.

We will often know that, with the rest of a database fixed, only a few values of one register have a certain property. These exceptional values can be different in every block of the other registers. Let $L$ act on a value register of size $M+1$, including the blank. Write $D_0$ for a basis label of the other database registers. For each $D_0$ let $\mathcal S_{D_0}\subseteq Y$ be the exceptional set, and let $\Pi_{\mathcal S}$ project onto pairs $(D_0,u)$ with $u\in \mathcal S_{D_0}$. The remaining registers are unrestricted. The following bound makes the second fact of \cref{fig:prelim-reflection} quantitative for superpositions; we prove it in \cref{app:bg-cfo}.
\begin{lemma}\label{lem:small-set}
  Suppose that $|\mathcal S_{D_0}|\le s$ for every $D_0$. Then, for every state $\psi$,
  \[
    \norm{(L-I)\Pi_{\mathcal S}\psi}\le\sqrt{2s/M}\,\norm{\Pi_{\mathcal S}\psi},\qquad
    \norm{\Pi_{\mathcal S}L\psi}\le\norm{\Pi_{\mathcal S}\psi}+\sqrt{2s/M}\,\norm{\psi}.
  \]
  In particular, if $\mathcal S$ is a set of values that does not depend on $D_0$, then $\norm{(L-I)\Pi_{\mathcal S}}\le\sqrt{2|\mathcal S|/M}$.
\end{lemma}
The first bound applies when the value of a register is constrained by the other registers, and the second when a reflection could move a state into an exceptional set.

\subsection{Comparing experiments}\label{sec:prelim:hybrid}
We now want to bound the final distance without computing either final state. Suppose the states have already been compared just before a query. There are two ways to put the next state in the target space: answer in the reference and then change the representation, or change the representation first and answer in the target. The difference between these two results is the new error at this query. We allow the change of representation to depend on the step, since a session can acquire new records between calls.
\begin{definition}[Comparison isometry]\label{def:comparison-isometry}
  At time $i$ a comparison isometry $J_i$ maps one experiment's private space into the other's, acting identically on visible registers. For a reference step $M_i$ and a target step $O_i$ its defect on $\zeta$ is $\norm{(O_iJ_{i-1}-J_iM_i)\zeta}$.
\end{definition}
There is a second cost when we test the databases in the reference. In addition to the defect, we must count the norm of the vector removed by the test. So let $\zeta_i=M_i\zeta_{i-1}-\theta_i$, where $\theta_i$ is the discarded part, and let $\psi_i=O_i\psi_{i-1}$ with $O_i$ an isometry. Put $d_i=\norm{\psi_i-J_i\zeta_i}$. Inserting $O_iJ_{i-1}\zeta_{i-1}$ gives
\[
  \psi_i-J_i\zeta_i=O_i\bigl(\psi_{i-1}-J_{i-1}\zeta_{i-1}\bigr)+\bigl(O_iJ_{i-1}-J_iM_i\bigr)\zeta_{i-1}+J_i\theta_i,
\]
and since $O_i$ and $J_i$ preserve norms,
\begin{equation}\label{eq:telescope}
  d_i\le d_{i-1}+\norm{(O_iJ_{i-1}-J_iM_i)\zeta_{i-1}}+\norm{\theta_i}.
\end{equation}
The coefficient of $d_{i-1}$ is one even when $J_i$ changes. In particular, for equal initial states under $J_0$, the final distance is at most the sum of the defects and of the norms $\norm{\theta_i}$. A change of representation from $J_{i-1}$ to $J_i$ is charged inside the defect, once. With \cref{sec:qtools}, the final distance bounds the advantage.

\subsection{Auxiliary permutations}\label{sec:prelim:compressed}
The simulator also has to evaluate and invert an auxiliary permutation. For the path counts we need a fixed permutation with properties that hold with high probability for a uniform choice. We therefore analyse a true random permutation first. Only after averaging over this choice do we replace it in the ideal experiment by the efficient implementation of Carolan and Majenz~\cite[\S3.3 and Cor.~4.3]{CM26}. We state the guarantee and account for the extra queries in \cref{sec:sp-efficiency}.

\section{Main results}\label{sec:main-results}\label{sec:sp-main-theorems}
All four results use the same absorption step. For the sponge we ask for the rate after the last input block, possibly followed by further output blocks. For Duplex we ask for the rate after each input block. We first state the bounds for a complete input supplied in one quantum query. We then let the caller choose each new block after seeing the previous answer, using the online experiment of \cref{sec:model}.

Let $\pi$ be a uniformly random permutation on $b=r+c$ bits, with $r,c\ge1$. We count forward and inverse permutation queries together. Put $\Ncap=2^c$ and $m=\min(r,c)$. We use the following counting parameter and error scale:
\begin{equation}\label{eq:sp-params}
  \alpha_{\rm sp}=b+\Ncap/2^r,\qquad \deltasp=\sqrt{b2^{-c}+2^{-r}}\le\sqrt{b+1}\,2^{-m/2}.
\end{equation}
The relation $\deltasp^2=\alpha_{\rm sp}/\Ncap$ explains why these quantities occur together. For example, with at most $t$ records per table, if a query has $O(t^3\alpha_{\rm sp})$ exceptional values among $\Ncap$ possibilities, the square root of the corresponding fraction is $O(t^{3/2}\deltasp)$. We use $C$ for an absolute constant that may change between bounds. Each theorem concerns a separate experiment.

\subsection{Sponge}\label{sec:results-sponge}
We first treat the sponge with one output block, as a function of a nonempty string of rate blocks. Further output blocks are obtained from it by appending zero blocks, so we can charge for them separately.
\begin{definition}[Sponge]\label{def:sp}
  For $d\ge1$ and $X=X_1\cdots X_d$, $X_i\in\bits^r$, put $S_0=0^b$ and
  \begin{equation}\label{eq:absorb}
    S_i=\pi(S_{i-1}\oplus(X_i\Vert0^c)),\qquad v_i=\operatorname{pref}_r(S_i),\quad 1\le i\le d.
  \end{equation}
  The single-output sponge $\Sp^\pi(X)$ returns $v_d$. The padded XOF absorbs $\PAD(X)$ and returns successive rate blocks, applying $\pi$ once between them. Its last block may be truncated.
\end{definition}
The ideal single-output oracle assigns an independent uniform rate block to each nonempty block string. The empty string would have a fixed initial output, so we exclude it.
\begin{theorem}\label{thm:sp-single}
  There is a simulator, efficient in the query budget, the block length and $b$, such that for every
  distinguisher making at most $q\ge1$ primitive and construction queries in total, each construction
  input being a nonempty string of at most $\ell\ge1$ rate blocks,
  \begin{equation}\label{eq:sp-single}
    \Adv{qindiff}{\Sp,1}(q,\ell)\le\min\{1,\ C\ell^6q^3\deltasp+C2^{-b}\}.
  \end{equation}
\end{theorem}
To obtain the second output block, the sponge applies $\pi$ to the state that produced the first. This is exactly what absorbing a zero block would do. So to reduce several outputs to one, we need to recover both the original message and the number of appended zero blocks. This explains the injectivity condition in the next theorem. The ideal function assigns an independent stream of bits to each input and returns the requested prefix of that stream.
\begin{theorem}\label{thm:sp-xof}
  Suppose that padding produces nonempty block strings, and that padding, membership in the image of
  the extension map below, and inversion on that image are efficient. Suppose also that the map
  \begin{equation}\label{eq:sp-pad}
    (x,j)\longmapsto\PAD(x)\Vert0^{rj}
  \end{equation}
  is injective. Suppose that each construction query requests at most $s\ge1$ output blocks and that
  every extended input used in \eqref{eq:sp-pad} has at most $\bar\ell$ blocks. Then a simulator as in
  \cref{thm:sp-single} achieves
  \begin{equation}\label{eq:sp-xof}
    \Adv{qindiff}{\Sp}(q,\bar\ell,s)\le\min\{1,\ C\bar\ell^6s^3q^3\deltasp+C2^{-b}\}.
  \end{equation}
\end{theorem}
For balanced parameters $r=c=b/2$ the two bounds are
\begin{equation}\label{eq:sp-balanced}
  O\!\left(\poly(b,\bar\ell,s)\,q^3 2^{-b/4}+2^{-b}\right).
\end{equation}
So the query exponent is $b/12$, up to polynomial factors in the width and in the permitted input and output lengths. For example, for every fixed $\varepsilon>0$ and polynomial $\bar\ell,s$, the advantage is exponentially small whenever $q\le2^{(1/12-\varepsilon)b}$. The bound stated by Alagic et al.\ gives the exponent $b/18$ for the same parameters.

\subsection{Duplex transcripts}\label{sec:results-transcript}
A Duplex output depends on all blocks absorbed so far, and two histories with a common prefix share their outputs up to that prefix. Consider two paths $AB$ and $AC$ with $B\ne C$. A transcript query on $AB$ asks for the two labels at $A$ and $AB$. A second query on $AC$ must give the same first label, followed by the label at $AC$. So a random function that assigned independent \emph{vectors} to the two paths would give the wrong answer. Instead, we assign a random label to each nonempty path and read all the labels on the way to the requested node.
\begin{definition}[Duplex and ideal labels]\label{def:dup}
  For the state update in \eqref{eq:absorb}, $\Dup^\pi(X)$ is the vector $(v_1,\ldots,v_d)$. Let $\RO$ assign independent uniform $r$-bit values to distinct nonempty block strings. Its ideal transcript is $\Hist^{\RO}(X)=(\RO(X_{\le i}))_{i=1}^d$. The query adds the vector to the corresponding response slots. The empty transcript acts as the identity. For a depth bound $\ell$ the answer has $\ell$ slots of $r$ bits. All slots after the end of the input are left unchanged. We take malformed encodings to act as the identity in both experiments.
\end{definition}
\begin{theorem}\label{thm:transcript}
  In \cref{def:q2}, for $p$ quantum permutation queries and $a$ quantum transcript queries of depth at most $\ell\ge1$, an efficient simulator achieves
  \begin{equation}\label{eq:transcript}
    \Adv{qindiff}{\Dup}(p,a,\ell)\le\min\{1,C \ell^3(p+2\ell a)^3\deltasp+C2^{-b}\}.
  \end{equation}
\end{theorem}
The simulator may equivalently be given the ideal transcript oracle instead of $\RO$, at constant overhead. Indeed, a query to $\RO$ is available from a transcript query by evaluating into blank work, copying the last slot and reversing the evaluation.

\subsection{Online Duplex}\label{sec:results-online}
Suppose the caller wants the next input to depend on the answer at $A$. It cannot specify the complete path in advance. Instead it starts a session with $A$, receives the first label and names the session when it submits the next block. An identifier records a position in the tree. Two sessions at the same position see the same label.
\begin{definition}[Sessions]\label{def:sessions}
  Following Degabriele et al.~\cite[Figs.~1 and~3]{DFG23}, $\Dup.\mathsf{init}(X)$ starts at zero, absorbs one $r$-bit block, and returns its rate output and a fresh identifier. The call $\Dup.\mathsf{next}(X,id)$ absorbs one block in the named session and returns the new rate. In $\ORO^{\RO}$ the session stores its history instead. It appends the block and returns the label at the resulting history. Every session uses the same $\RO$. Only the distinguisher that started a session may update it. Identifiers are issued by the same rule, local to the distinguisher, in both experiments. We consider legal calls; equivalently, an invalid identifier or input length returns an error without changing a session. The simulator neither allocates session identifiers nor changes a session cursor.
\end{definition}
\begin{theorem}\label{thm:online}
  In \cref{def:online-game}, for $p$ quantum permutation queries and $a$ classical calls to \cref{def:sessions} across all sessions, $p+a\ge1$, an efficient simulator achieves
  \begin{equation}\label{eq:online}
    \Adv{online}{\Dup}(p,a)\le\min\{1,C(p+a)^3\deltasp+C2^{-b}\}.
  \end{equation}
  It makes $O(p(p+1))$ coherent queries to $\RO$ on explicit histories. It has no access to the distinguisher's sessions.
\end{theorem}
In \cref{thm:online}, $a$ counts individual blocks. An initialisation costs one block, even if another session has already used the same first input. The simulator's independent interface to the common label function is part of the experiment. Classical access to a session cursor alone does not provide that interface.

\subsection{Comparison with known results}\label{sec:results-landscape}
To compare the bounds in \cref{tab:landscape}, we must distinguish access to the construction from access to its primitive. For the sponge, the column of access refers to the permutation; the earlier quantum result of Czajkowski et al.\ replaces it by a random function. For Duplex, it refers to the construction queries, while the permutation queries are classical in the result of Degabriele et al.\ and quantum in ours. A bound of about $2^{e}$ queries means security up to that number of queries, and the exponents are given for $r=c=b/2$ and inputs of polynomial length. The bound of Alagic et al.\ is the stated one; \cref{sec:acmt} shows that its proof is incomplete.
\begin{table}[htbp]\centering
  \begin{tabular}{@{}llll@{}}\toprule
    Construction & Access & Bound & Reference\\\midrule
    Sponge & classical & about $2^{c/2}$ queries & \cite{BDPV08}\\
    Sponge & quantum, random function & quantum indifferentiable & \cite{CMSZ19}\\
    Sponge & quantum & stated, exponent $b/18$ & \cite{ACMT25}\\
    Sponge & quantum & about $2^{b/12}$ queries & \cref{thm:sp-single}\\
    Duplex & classical & $O((p+a)^2/2^c)$ & \cite{DFG23}\\
    Duplex & quantum transcripts & $O(\ell^3(p+2\ell a)^3\deltasp)$ & \cref{thm:transcript}\\
    Duplex & classical online calls & $O((p+a)^3\deltasp)$ & \cref{thm:online}\\\bottomrule
  \end{tabular}
  \caption{Indifferentiability of the sponge and Duplex. The columns are explained in \cref{sec:results-landscape}.}\label{tab:landscape}
\end{table}

The result of Degabriele et al.\ charges each Duplex call once, and so does \cref{thm:online}, with quantum access to the permutation. The bound of \cref{thm:transcript} grows with the depth $\ell$, since one transcript query asks for $\ell$ outputs in superposition. The two Duplex results therefore answer different questions; \cref{sec:conclusions} compares them for a single long session.

\section{Proof for the sponge}\label{sec:sp-main}
To answer the sponge on two blocks, the user of the permutation can compute the first rate output and add the second block to it. The simulator faces the reverse problem. It receives a permutation query during this computation and must decide which ideal sponge value, if any, to use. We first change the input coordinates so that the simulator can recognise the computation without knowing its earlier rate outputs. We then compare the answers one query at a time and return to the original inputs to prove \cref{thm:sp-single,thm:sp-xof}. The detailed lemma proofs are in \cref{app:sponge-proofs}.

\subsection{Structure of the proof}\label{sec:sp-structure}
For the overwrite sponge, changing how the primitive is answered and changing how the construction is answered are separate steps. We bound the first change by the primitive distance and the second by the consistency distance of \cref{sec:overview}. The argument has five parts (\cref{fig:sponge-proof}):
\begin{enumerate}
  \item The decomposition realises a uniform permutation exactly, and the triangular transformation relates the overwrite sponge and the sponge exactly (\cref{sec:sp-decomposition}).
  \item When the selection test succeeds the simulator answers a query to $h$ through the unique \emph{tail} of the queried capacity, i.e., the recorded computation of the overwrite sponge that ends there (\cref{sec:sp-tails}). With the other cells fixed, at most $O(t^3\alpha_{\rm sp})$ values of a new record create an ambiguity, and this costs a norm of $O(t^{3/2}\deltasp)$ per query (\cref{sec:sp-proof-comparison}).
  \item For the primitive distance we compare the two experiments through the \emph{comparison isometry} $J=UV$. Here $V$ moves each output record with a selected tail to the ideal function, and $U$ reflects the records along the recorded paths (\cref{sec:sp-comparison}). Queries to $k$ and $k'$ pass through $J$ with a defect of $O(t^{3/2}\deltasp)$. Queries to $h$ pass through $J$ with a defect of $O(t^2\deltasp)$, because the rotations of the queried tail can be skipped (\cref{sec:sp-pruned}). Summing the defects and the discarded norms bounds the primitive distance (\cref{sec:sp-primitive-section}).
  \item For the consistency distance we compare one construction query, computed through the simulator, with one query to the ideal function (\cref{sec:sp-validity-section}).
  \item The two distances give the bound for the overwrite sponge. Replacing $\rho$ by an efficient implementation and applying the triangular transformation give \cref{thm:sp-single}, and \cref{thm:sp-xof} follows by appending zero blocks (\cref{sec:sp-proofs}).
\end{enumerate}
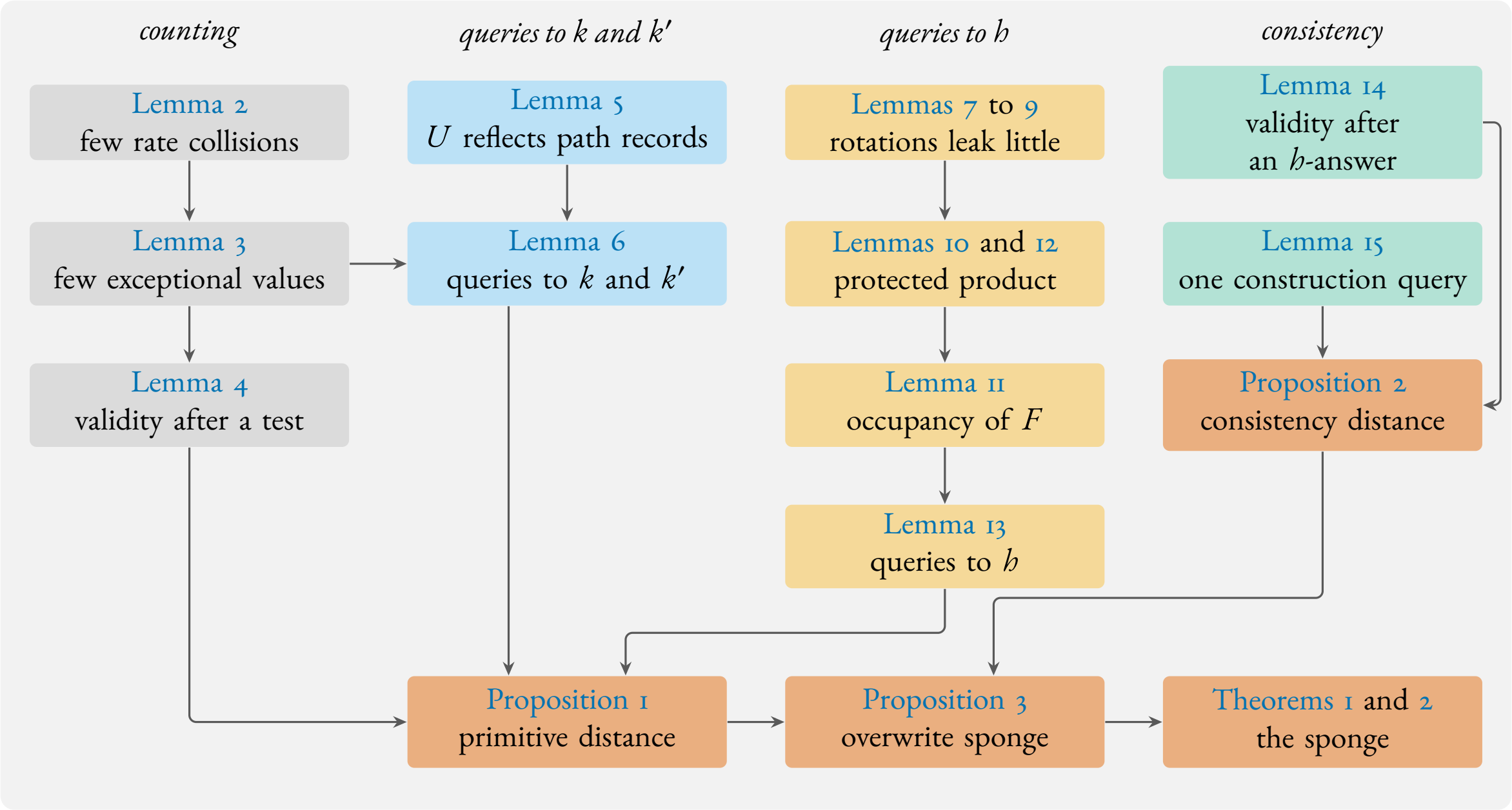
\begin{figure}[t]
  \centering
  \begin{tikzpicture}[sfig,font=\footnotesize]
    \path[use as bounding box] (0,1.25) rectangle (\linewidth,-7.05);
    \fill[panel] (0,1.25) rectangle (\linewidth,-7.05);
    \tikzset{lem/.style={rd,text width=.2\linewidth,minimum height=9.4mm},
      colhead/.style={lab,font=\footnotesize\itshape}}
    \def\xa{.125\linewidth}\def\xb{.375\linewidth}\def\xc{.625\linewidth}\def\xd{.875\linewidth}
    \def\ya{0}\def\yb{-1.45}\def\yc{-2.9}\def\yd{-4.35}\def\ye{-6.15}
    \node[colhead] at (\xa,.9) {counting};
    \node[colhead] at (\xb,.9) {queries to $k$ and $k'$};
    \node[colhead] at (\xc,.9) {queries to $h$};
    \node[colhead] at (\xd,.9) {consistency};
    \node[lem,view] (perm) at (\xa,\ya) {\cref{lem:sp-perm}\\few rate collisions};
    \node[lem,view] (cnt) at (\xa,\yb) {\cref{lem:sp-counts}\\few exceptional values};
    \node[lem,view] (vg) at (\xa,\yc) {\cref{lem:sp-valid-good}\\validity after a test};
    \draw[wire] (perm) -- (cnt);
    \draw[wire] (cnt) -- (vg);
    \node[lem,perm] (sup) at (\xb,\ya) {\cref{lem:sp-support}\\$U$ reflects path records};
    \node[lem,perm] (kq) at (\xb,\yb) {\cref{lem:sp-k-intertwine}\\queries to $k$ and $k'$};
    \draw[wire] (sup) -- (kq);
    \draw[wire] (cnt) -- (kq);
    \node[lem,func] (leak) at (\xc,\ya) {\cref{lem:sp-wcounts,lem:sp-leak,lem:sp-notail}\\rotations leak little};
    \node[lem,func] (prot) at (\xc,\yb) {\cref{lem:sp-protect,lem:sp-protected-error}\\protected product};
    \node[lem,func] (occ) at (\xc,\yc) {\cref{lem:sp-occupancy}\\occupancy of $F$};
    \node[lem,func] (hq) at (\xc,\yd) {\cref{lem:sp-h-intertwine}\\queries to $h$};
    \draw[wire] (leak) -- (prot);
    \draw[wire] (prot) -- (occ);
    \draw[wire] (occ) -- (hq);
    \node[lem,ideal] (hv) at (\xd,\ya) {\cref{lem:sp-h-validity}\\validity after an $h$-answer};
    \node[lem,ideal] (one) at (\xd,\yb) {\cref{lem:sp-onehash}\\one construction query};
    \node[lem,fill=markfill] (cons) at (\xd,\yc) {\cref{prop:sp-consistency}\\consistency distance};
    \draw[wire] (one) -- (cons);
    \draw[wire] (hv.east) -- ++(.18,0) |- (cons.east);
    \node[lem,fill=markfill] (prim) at (\xb,\ye) {\cref{prop:sp-primitive}\\primitive distance};
    \node[lem,fill=markfill] (msp) at (\xc,\ye) {\cref{prop:sp-msp}\\overwrite sponge};
    \node[lem,fill=markfill] (thm) at (\xd,\ye) {\cref{thm:sp-single,thm:sp-xof}\\the sponge};
    \draw[wire] ([xshift=-6mm]kq.south) -- ([xshift=-6mm]prim.north);
    \draw[wire] (hq.south) -- ++(0,-.45) -| ([xshift=6mm]prim.north);
    \draw[wire] (vg.south) |- (prim.west);
    \draw[wire] (cons.south) -- ++(0,-1.5) -| ([xshift=5mm]msp.north);
    \draw[wire] (prim) -- (msp);
    \draw[wire] (msp) -- (thm);
  \end{tikzpicture}
  \caption[Lemmas of the proof for the sponge]{The lemmas of the proof for the sponge. An arrow means that a statement is used in the proof of the next one. The first column counts exceptional values of one record. The second and third columns bound the defects of the comparison isometry $J$ for the three kinds of primitive query. The results are shaded in vermillion. The fourth column compares one construction query with the ideal function. \Cref{lem:sp-valid-good} is also used in the consistency distance, and \cref{lem:sp-perm} in the step from the overwrite sponge to the sponge.}\label{fig:sponge-proof}
\end{figure}

\paragraph{Reading the estimates.} We use $t$ for an upper bound on the number of records in each database. The two distances use different estimates. For the primitive distance, $\kappa_t$ bounds the norm that a query to $k$ or $k'$ moves from good to bad databases, and $\nu_t$ bounds leakage under a single rotation. These are $O(t^{3/2}\deltasp)$ and $O(t\deltasp)$, respectively. A query to $h$ can require $2t$ rotations. This is where a cost of order $t^2\deltasp$ first enters the comparison.

For consistency we must also control validity. We use $\eta_t$ for the factor relating the invalid norm created by a goodness test to the bad norm removed by that test. We use $\gamma_t$ for the fresh contribution to invalidity from a simulator answer. Both are $O(t^2\deltasp)$, but one multiplies an existing error and the other is added to it (\cref{eq:sp-recK,eq:sp-recH}). We will see why the sum of the costs over $O(t)$ steps is $O(t^3\deltasp)$.
\subsection{The decomposition and the overwrite sponge}\label{sec:sp-decomposition}
\begin{figure}[htbp]
  \centering
  \begin{tikzpicture}[sfig]
    \path[use as bounding box] (0,0) rectangle (\linewidth,2.9);
    \fill[panel] (0,0) rectangle (\linewidth,2.9);
    \def\yr{2.2}\def\yc{.7}
    \node[anchor=east] at (1,\yr) {$u$};
    \node[anchor=east] at (1,\yc) {$z$};
    \node[dot] (d1) at (2.6,\yr) {};
    \node[func] (k) at (2.6,1.45) {$k$};
    \node[add] (a1) at (2.6,\yc) {\plus};
    \draw[wire] (1,\yr) -- (5.05,\yr);
    \draw[wire] (1,\yc) -- (a1);
    \draw[wire] (d1) -- (k);
    \draw[wire] (k) -- (a1);
    \draw[wire] (a1) -- node[lab,above]{$z\oplus k(u)$} (5.05,\yc);
    \node[perm,minimum width=6mm,minimum height=22mm] (rho) at (5.35,1.45) {$\rho$};
    \node[dot] (d2) at (8.1,\yr) {};
    \node[func] (kp) at (8.1,1.45) {$k'$};
    \node[add] (a2) at (8.1,\yc) {\plus};
    \draw[wire] (5.65,\yr) -- node[lab,above,pos=.35]{$x'$} (10.6-.14,\yr);
    \draw[wire] (5.65,\yc) -- node[lab,above,pos=.45]{$w'$} (a2);
    \draw[wire] (d2) -- (kp);
    \draw[wire] (kp) -- (a2);
    \node[dot] (d3) at (10.6,\yc) {};
    \node[func] (h) at (10.6,1.45) {$h$};
    \node[add] (a3) at (10.6,\yr) {\plus};
    \draw[wire] (a2) -- (12.6,\yc) node[anchor=west] {$z'$};
    \draw[wire] (d3) -- (h);
    \draw[wire] (h) -- (a3);
    \draw[wire] (a3) -- (12.6,\yr) node[anchor=west] {$x'\oplus h(z')$};
  \end{tikzpicture}
  \caption[One round of the decomposition]{One round of \cref{def:sp-decomp}, with the rate part on the top wire and the capacity part on the bottom wire. The capacity $z'$ is available before the last rate mask is applied.}\label{fig:round}
\end{figure}
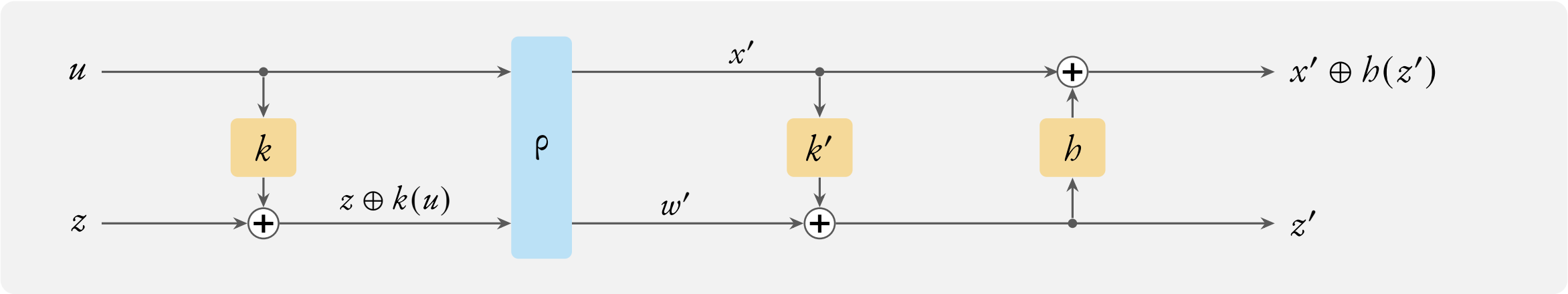

Which part of one round must we retain to compute the next? In \cref{fig:round}, the upper wire carries the rate and the lower wire the capacity. The last function $h$ reads the capacity but changes only the rate. If the next input replaces the rate, we can omit this call to $h$ without affecting the next round. We use the following decomposition to make this observation precise.

\begin{definition}[Permutation decomposition]\label{def:sp-decomp}
  Let $k,k'\colon\{0,1\}^r\to\{0,1\}^c$ and $h\colon\{0,1\}^c\to\{0,1\}^r$ be independent random
  functions, and let $\rho$ be an independent uniform permutation of $\{0,1\}^b$. The layers
  $\pi_k,\pi_{k'},\pi_h$ and the permutation $\pi$ are
  \begin{equation}\label{eq:sp-decomp}
    \begin{aligned}
      \pi_k(x,z)&\defeq(x,z\oplus k(x)), & \pi_{k'}(x,z)&\defeq(x,z\oplus k'(x)),\\
      \pi_h(x,z)&\defeq(x\oplus h(z),z), & \pi&\defeq\pi_h\circ\pi_{k'}\circ\rho\circ\pi_k.
    \end{aligned}
  \end{equation}
\end{definition}

For fixed $h,k,k'$, composition with these bijections maps a uniform $\rho$ to a uniform $\pi$, so
\eqref{eq:sp-decomp} realises a uniform permutation exactly. Conversely, access to
$h,k,k',\rho,\rho^{-1}$ implements $\pi$ and $\pi^{-1}$ with constantly many oracle queries. Giving the
distinguisher these separate interfaces therefore strengthens the original experiment.

\paragraph{One absorb round.} Write a state as $(x,z)$ with rate $x\in\{0,1\}^r$ and capacity
$z\in\{0,1\}^c$. The ordinary sponge absorbs a block $X$ by applying $\pi$ to $(u,z)$ with
$u=x\oplus X$. By \eqref{eq:sp-decomp} the four layers act as
\[
  (u,z)\xmapsto{\ \pi_k\ }(u,z\oplus k(u))\xmapsto{\ \rho\ }(x',w')
  \xmapsto{\ \pi_{k'}\ }(x',z')\xmapsto{\ \pi_h\ }(x'\oplus h(z'),z'),
  \qquad z'=w'\oplus k'(x').
\]
So $k$ is read at the rate entering $\rho$, $k'$ at the rate leaving $\rho$, and $h$ at the new
capacity; the $h$-layer changes only the rate. We call $k,k'$ the \emph{capacity masks} and $h$ the \emph{rate mask}. The overwrite sponge replaces the rate with the next input block instead of adding the block to the rate.

\begin{definition}[Overwrite sponge]\label{def:sp-msp}
  For an input $\sigma=\sigma_1\cdots\sigma_d$ of $d\ge1$ rate blocks, set $z_0=0^c$ and compute, for
  $j=1,\dots,d$,
  \begin{equation}\label{eq:sp-msp}
    (x_j,w_j)=\rho\bigl(\sigma_j,z_{j-1}\oplus k(\sigma_j)\bigr),\qquad z_j=w_j\oplus k'(x_j).
  \end{equation}
  We call the computation for one $j$ a \emph{round}. The \emph{path} of $\sigma$ consists of the cells of $k$ at $\sigma_1,\dots,\sigma_d$ and of $k'$ at $x_1,\dots,x_d$, which the rounds read. The overwrite sponge output is $\MSp(\sigma)\defeq x_d\oplus h(z_d)$. For the auxiliary empty input
  $\varepsilon$, $\MSp(\varepsilon)\defeq h(0^c)$; this private value answers the empty tail at capacity zero. The ordinary sponge has no ideal empty-input label. Intermediate $h$-outputs have no effect on the later state evolution and need
  not be computed.
\end{definition}

\begin{example}\label{ex:sp-two-block}
  For $\sigma=\sigma_1\sigma_2$, \eqref{eq:sp-msp} reads
  \[
    (x_1,w_1)=\rho\bigl(\sigma_1,k(\sigma_1)\bigr),\quad z_1=w_1\oplus k'(x_1),\quad
    (x_2,w_2)=\rho\bigl(\sigma_2,z_1\oplus k(\sigma_2)\bigr),\quad z_2=w_2\oplus k'(x_2),
  \]
  and $\MSp(\sigma)=x_2\oplus h(z_2)$. The evaluation reads $k$ at the blocks $\sigma_1,\sigma_2$, $k'$
  at the intermediate rates $x_1,x_2$, and $h$ only once, at the final capacity $z_2$. The ordinary
  sponge on $X_1X_2$, started from $(0^r,0^c)$, reaches the same capacities when $\sigma_1=X_1$ and
  $\sigma_2=X_2\oplus x_1\oplus h(z_1)$, since its rate after the first round is $x_1\oplus h(z_1)$;
  the triangular transformation at the end of this subsection turns this into an exact transformation of oracles.
\end{example}

\subsubsection{The triangular transformation}\label{sec:sp-triangular-section}

The overwrite sponge lets us omit the intermediate calls to $h$. To use it for the ordinary sponge we have to put back the dependence on the previous rate. For two blocks the second overwritten block is the second ordinary block plus the output on the first block. We can repeat this change at every depth. We also need its inverse, since the simulator is given an ordinary ideal function but must answer on overwritten inputs. Both directions are due to Alagic et al.~\cite[Lemmas~V.6--V.8 and Claim~V.9; full version, Lemmas~5.4--5.6]{ACMT25}.

\begin{definition}[Triangular transformation]\label{def:sp-triangular}
  Let $g$ be a function on nonempty block strings, together with an independent auxiliary value
  $g(\varepsilon)$ if needed. The \emph{triangular transformation} of $g$ is the function $f=T(g)$
  defined on a nonempty ordinary-sponge input $X=X_1\cdots X_d$ by
  \begin{equation}\label{eq:sp-triangular}
    \begin{aligned}
      \sigma_1&\defeq X_1,\\
      \sigma_j&\defeq X_j\oplus g(\sigma_1\cdots \sigma_{j-1})\quad(2\le j\le d),\\
      f(X)&\defeq g(\sigma_1\cdots \sigma_d).
    \end{aligned}
  \end{equation}
\end{definition}
For a concrete permutation, if $g$ is its $\MSp$ function then $f$ is its ordinary sponge function. Indeed, at round $j$ the rate of the ordinary sponge before absorbing is the prefix output $g(\sigma_{<j})$. Adding $X_j$ to it gives the block $\sigma_j$ that the overwrite sponge writes. The capacity and the subsequent evaluation of the permutation are then identical. For $d=2$ this is the computation of \cref{ex:sp-two-block}: $\sigma_2=X_2\oplus\MSp(\sigma_1)$.

The simulator needs the opposite direction: it has access to the ordinary function $f$ and must evaluate $g$ at an overwrite input $\sigma$. The blocks $X_j$ and the value $g(\sigma)$ are obtained as follows:
\begin{equation}\label{eq:sp-inverse}
  \begin{aligned}
    X_1&=\sigma_1,\\
    X_j&=\sigma_j\oplus f(X_1\cdots X_{j-1}),\\
    g(\sigma)&=f(X_1\cdots X_d).
  \end{aligned}
\end{equation}
By induction on the depth, the maps \eqref{eq:sp-triangular} and \eqref{eq:sp-inverse} are inverse to each other. We now show that $T$ maps a uniformly random function to a uniformly random function. On inputs of depth $d$, the relabelling $X\mapsto\sigma$ is a bijection, and it is determined by the values of $g$ at smaller depths. So, conditional on the values at smaller depths, $T$ permutes the independent uniform values of $g$ at depth $d$. By induction on $d$, $T$ is a bijection of function tables and maps a uniformly random function to a uniformly random function. Thus sampling $g$ uniformly and returning $(g,T(g))$ gives the same pair in distribution as sampling $f$ uniformly and returning $(T^{-1}(f),f)$. We need the identity for the pair, because the simulator uses the first coordinate and the construction is the second.

Each transformation is evaluated by a clean circuit with $O(d)$ oracle queries. The circuit stores the successive prefix outputs while it computes the transformed input, queries the final output into the answer register of the distinguisher, and reverses the computation with the same oracle. This implements the ordinary XOR oracle of the transformed function, also on superpositions of inputs and lengths, and it uses neither a measurement nor an irreversible reindexing of tables. When the externally provided $f$ is defined on nonempty inputs only, the auxiliary empty value is set independently and privately. This is possible because none of the proper-prefix evaluations in \eqref{eq:sp-triangular} and \eqref{eq:sp-inverse} uses $\varepsilon$. The $\MSp$ simulator may use that private value to answer the empty-tail branch.

\subsection{The simulator}\label{sec:sp-tails}
The change of input coordinates tells us what function the simulator can query. We next explain how it finds the input to that function. Queries to $k$ and $k'$ use the usual compressed oracles. A query to $h$ supplies only a capacity. To answer it, the simulator looks for a path of recorded cells ending at that capacity.

\subsubsection{Tails and goodness}
How much of a round can the simulator reconstruct from $K,K'$ and $\rho$? In \cref{ex:sp-two-block}, removing $K'(x_2)$ still leaves enough information to compute the intermediate pair $(x_2,w_2)$. It does not leave enough information to recover $z_2$. We distinguish these two parts of a round in the following definitions.

\begin{definition}[Tails and heads]\label{def:sp-tail}
  Let $K,K',H$ denote the compressed databases for $k,k',h$, and $F$ the ideal random-function
  database on block strings. A \emph{tail} of a capacity $z$ is an overwrite input whose computation \eqref{eq:sp-msp} is fully supported by
  the records of $K,K'$ and ends at $z$; the empty tail $\varepsilon$ belongs to $0^c$. The \emph{head}
  of a tail is its last $x_j$, or zero for $\varepsilon$. A capacity is \emph{tailed} if it has a tail,
  and \emph{untailed} otherwise.
\end{definition}

\begin{definition}[Intermediate pairs]\label{def:sp-intermediate}
  An \emph{intermediate pair} is any
  \begin{equation}\label{eq:sp-intermediate}
    \rho\bigl(u,v\oplus K(u)\bigr)
  \end{equation}
  where $v$ has a tail and $u\in\operatorname{dom}(K)$. Its rate part need not lie in
  $\operatorname{dom}(K')$.
\end{definition}

Two recorded paths ending at the same capacity would prescribe two answers to a single query to $h$. There is also a difficulty one step earlier. If two intermediate pairs have the same rate, a single new $K'$ record can complete both paths. For the counting argument we exclude such a coincidence even at an absent input. The simulator itself needs a weaker test, restricted to occupied inputs. \Cref{fig:sp-goodness} shows the two coincidences.
\begin{definition}[Goodness predicates]\label{def:sp-goodness}
  The predicate $G_R$ of \emph{real goodness} requires two conditions:
  \begin{enumerate}[label=(\roman*)]
    \item every capacity has at most one tail;
    \item distinct intermediate pairs have distinct rate parts.
  \end{enumerate}
  The predicate $G_I$ of \emph{ideal goodness} holds if $G_R$ holds and $H$ is undefined at every
  tailed capacity. The weaker predicate $G_W$ of \emph{weak goodness} requires two conditions:
  \begin{enumerate}[label=(\roman*)]
    \item every capacity has at most one tail;
    \item at every \emph{occupied} $K'$ input, at most one intermediate pair has that rate part.
  \end{enumerate}
  A database is real-good, ideal-good or weakly good if the respective predicate holds, and real-bad,
  ideal-bad or weakly bad otherwise.
\end{definition}
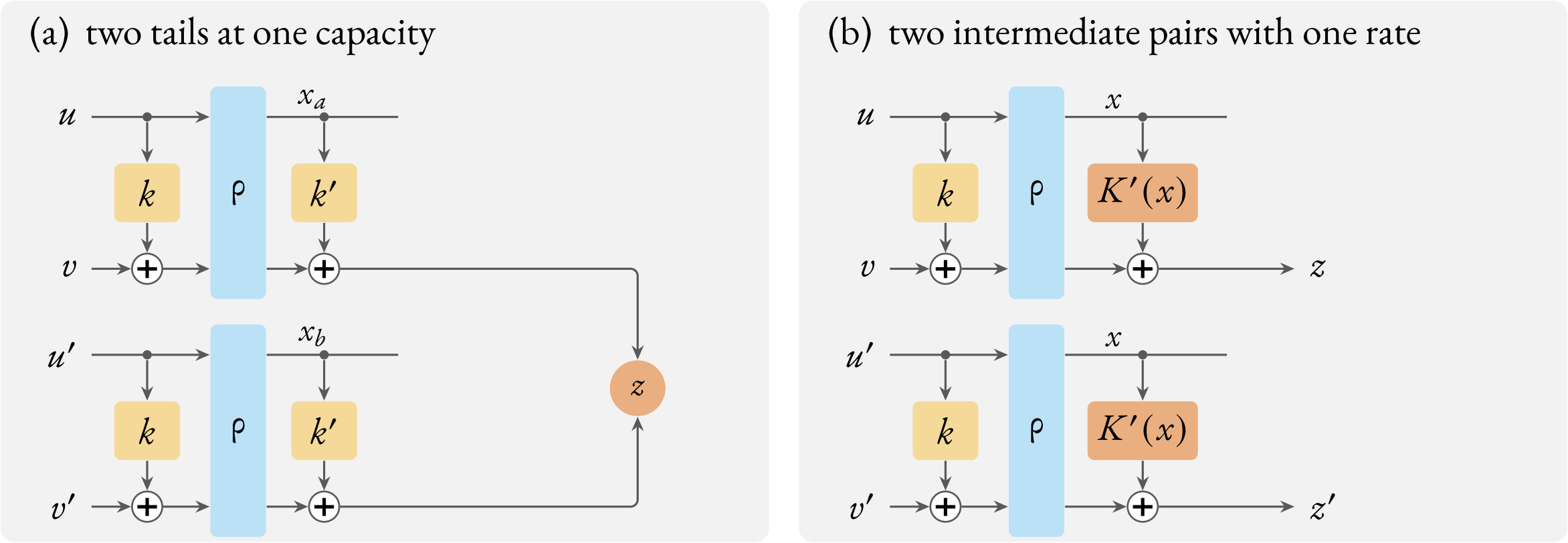
\begin{figure}[htbp]
  \centering
  \begin{tikzpicture}[sfig]
    \path[use as bounding box] (0,-.35) rectangle (\linewidth,5.0);
    \newcommand{\half}[5]{%
      \begin{scope}[shift={#2}]
        \node[anchor=east] at (0,1.5) {$#3$};
        \node[anchor=east] at (0,0) {$#4$};
        \node[dot] (#1kd) at (.55,1.5) {};
        \node[func] (#1k) at (.55,.75) {$k$};
        \node[add] (#1ka) at (.55,0) {\plus};
        \node[perm,minimum width=5.5mm,minimum height=21mm,inner sep=0pt] (#1r) at (1.45,.75) {$\rho$};
        \draw[wire] (0,1.5) -- (#1r.west|-0,1.5);
        \draw[wire] (0,0) -- (#1ka);
        \draw[wire] (#1ka) -- (#1r.west|-0,0);
        \draw[wire] (#1kd) -- (#1k);
        \draw[wire] (#1k) -- (#1ka);
        \coordinate (#1ro) at (#1r.east|-0,1.5);
        \coordinate (#1co) at (#1r.east|-0,0);
      \end{scope}}
    \begin{scope}
      \fill[panel] (0,-.35) rectangle (7.6,5.0);
      \node[title] at (.15,4.65) {(a)\ \ two tails at one capacity};
      \half{a}{(.9,2.35)}{u}{v}{}\half{b}{(.9,0)}{u'}{v'}{}
      \foreach \p/\y in {a/2.35,b/0}{
          \node[dot] (\p kpd) at (3.2,\y+1.5) {};
          \node[func] (\p kp) at (3.2,\y+.75) {$k'$};
          \node[add] (\p kpa) at (3.2,\y) {\plus};
          \draw[line] (\p ro) -- ++(1.3,0) node[lab,above,pos=.35] {$x_\p$};
          \draw[wire] (\p co) -- (\p kpa);
          \draw[wire] (\p kpd) -- (\p kp);
          \draw[wire] (\p kp) -- (\p kpa);}
      \node[capnode,hilite] (z) at (6.3,1.17) {$z$};
      \draw[wire] (akpa) -| (z);
      \draw[wire] (bkpa) -| (z);
    \end{scope}
    \begin{scope}[xshift={\linewidth-7.6cm}]
      \fill[panel] (0,-.35) rectangle (7.6,5.0);
      \node[title] at (.15,4.65) {(b)\ \ two intermediate pairs with one rate};
      \half{c}{(.9,2.35)}{u}{v}{}\half{d}{(.9,0)}{u'}{v'}{}
      \foreach \p/\y/\z in {c/2.35/z,d/0/z'}{
          \node[dot] (\p kpd) at (3.4,\y+1.5) {};
          \node[func,hilite] (\p kp) at (3.4,\y+.75) {$K'(x)$};
          \node[add] (\p kpa) at (3.4,\y) {\plus};
          \draw[line] (\p ro) -- ++(1.6,0) node[lab,above,pos=.3] {$x$};
          \draw[wire] (\p co) -- (\p kpa);
          \draw[wire] (\p kpd) -- (\p kp);
          \draw[wire] (\p kp) -- (\p kpa);
          \draw[wire] (\p kpa) -- ++(1.5,0) node[right] {$\z$};}
    \end{scope}
  \end{tikzpicture}
  \caption[Two conditions of real goodness]{The two conditions of real goodness (\cref{def:sp-goodness}). (a) Rounds from two tailed capacities $v$ and $v'$ reach the same capacity $z$, which then has two tails. (b) Rounds from $v$ and $v'$ produce intermediate pairs with the same rate $x$. The highlighted cell is the same in both rounds: a single record at $K'(x)$ completes both, so one query to $k'$ creates two capacities $z$ and $z'$.}\label{fig:sp-goodness}
\end{figure}

We record the properties of these predicates that are used below. The predicates do not involve $F$. Each of $G_R$, $G_I$ and $G_W$ is preserved by deleting records; equivalently, a bad database stays bad when records are added. Also, $G_R$ implies $G_W$. If $K'$ has at most $t$ records, a weakly good database has at most $t+1$ tailed capacities. Indeed, the last round of a nonempty tail completes an intermediate pair at an occupied $K'$ input, and by condition (ii) of $G_W$ at most one intermediate pair has the rate of that input. So each occupied $K'$ input gives at most one tailed capacity, and the only other one is $0^c$.

On a weakly good database, each $K'$ input read by a tail has a unique prefix and a unique depth. Indeed, suppose that the input is visited twice, by two tails or by one. By condition (ii) the two visits have equal intermediate pairs. Inverting $\rho$ gives the same previous capacity and the same input block, and by condition (i) the previous capacity has a unique tail. So the two visits have equal prefixes. In particular a tail visits a $K'$ input at most once, and every tail has length at most $t$. A cell of $K$ can be read in several rounds, since blocks can repeat. Finally, by \eqref{eq:sp-intermediate} an intermediate pair is determined by a tailed capacity $v$ and an input $u\in\operatorname{dom}(K)$. So a real-good database with at most $t$ records per function has at most $t(t+1)$ intermediate pairs.

\subsubsection{Tail selection}\label{sec:sp-simulator-def}
The query of the simulator must be a unitary. So we define the selection on every basis database, including the weakly bad ones.

\begin{definition}[Tail selection]\label{def:sp-tail-selection}
  On a weakly good database, the \emph{selected tail} of a capacity $z$ is its unique tail, if one exists,
  and the \emph{selected head} is the head of that tail; otherwise $z$ is in the \emph{untailed branch}.
  On a weakly bad database every query is in the untailed branch.
\end{definition}

The simulator implements the selection by a search. It starts a list with the empty path at $0^c$. For each capacity on the list it tries every occupied $K$ input and computes the intermediate pair. If the rate of this pair is absent from $K'$, the search continues with the next input. Otherwise it completes the round and stores the preceding path, the new capacity and the head. If a capacity is reached a second time, it has two tails, which violates condition (i) of $G_W$. If two different intermediate pairs are found at the same occupied $K'$ input, condition (ii) is violated. In either case the simulator returns the untailed answer at every address.

The search is bounded as follows. On a weakly good database with at most $t$ records per function, distinct nonempty paths end at distinct cells of $K'$. So at most $t+1$ capacities are reached, including the root $0^c$, and the search stops and reports failure when it reaches more. If the search finishes, every extension of every reached path has been checked; in particular, a path that returns to the root is detected. The search makes $O(t^2)$ evaluations of $\rho$. To run the search on a superposition of databases, the simulator retains the search decisions, pads the loops to their worst-case lengths, and reverses the search after the controlled answer. This implements the selection without reading out the records.

\begin{definition}[Sponge simulator]\label{def:sp-simulator}
  The simulator answers queries to $k$ and $k'$ by $\cO$ on $K,K'$. For a query to $h$ at $z$ it computes
  the tail-selection result, applies
  \begin{equation}\label{eq:sp-simulator}
    S_z=\Pi_z^{\mathrm{untailed}}\,\cO_{H,z}+\sum_{\tau,\bar x}\Pi_z^{\tau,\bar x}\,\mathsf{Add}_Y^{\bar x}\,\cO_{F,\tau},
  \end{equation}
  and uncomputes its temporary workspace. Here $\Pi_z^{\mathrm{untailed}}$ projects onto the untailed branch,
  $\Pi_z^{\tau,\bar x}$ onto selected tail $\tau$ with selected head $\bar x$, and $\mathsf{Add}_Y^{\bar x}$ XORs the $r$-bit head
  $\bar x$ into the $h$-answer register $Y$. We call $S_z$ the \emph{selector}.
\end{definition}

The projectors $\Pi_z^{\mathrm{untailed}}$ and $\Pi_z^{\tau,\bar x}$ are diagonal in $K,K'$ and sum to the identity. We write $\Pi_z^{\mathrm{tailed}}\defeq\sum_{\tau,\bar x}\Pi_z^{\tau,\bar x}$ for the projector onto the tailed branches. On a tailed branch the answer is $F(\tau)\oplus \bar x$. The completed query is a unitary. It does not change $K,K'$, it preserves validity of $H$ and $F$, and it commutes with both $G_R$ and $G_I$. For $G_I$ we check the commutation on each basis block of $K,K'$. On a real-good block, a tailed query changes only $F$, and an untailed query changes only $H(z)$ at an untailed capacity $z$, on which $G_I$ imposes no condition. On a real-bad block $G_I$ is zero.

The simulator accesses $F$ only through $\cO_F$ in \eqref{eq:sp-simulator}, which in an implementation is an ordinary query to the ideal random function. The compressed database of $F$ is used in the proof only. For example, consider a weakly good database that contains the four records $K(\sigma_1),K(\sigma_2),K'(x_1),K'(x_2)$ of \cref{ex:sp-two-block}. Then $\sigma$ is the tail of $z_2$ with head $x_2$, and the simulator answers a query to $h$ at $z_2$ by $F(\sigma)\oplus x_2$. This is the value of $h(z_2)$ for which $\MSp(\sigma)=F(\sigma)$.

\subsection{Counting exceptional values}\label{sec:sp-proof-comparison}

Suppose the search has found a unique path to a capacity. The next query to $k$ or $k'$ can complete a second path to it. To bound the norm on which this happens, we hold the other cells fixed and count which values at the queried location could cause the change. We first bound two kinds of rate collision under $\rho$. We then use these bounds to count exceptional assignments and convert the counts into norms. The detailed counts are in \cref{app:sponge-proofs}.

\subsubsection{Rate collisions of the auxiliary permutation}

We measure the rate collisions of $\rho$ by two counts. The count $\beta$ bounds the number of capacities $z$ for which $\rho(u,z)$ has a given rate, for a fixed input rate $u$. The count $\lambda$ bounds the number of capacities at which two inputs, the second shifted by $\Delta$ in the capacity, have the same output rate.

\begin{definition}[Collision counts]\label{def:sp-beta-lambda}
  For a permutation $\rho$ of $\{0,1\}^b$, write $\operatorname{rate}(x,z)\defeq x$ and
  \begin{subequations}
    \begin{align}
      \beta(\rho)&\defeq\max_{u,v}\#\{z:\operatorname{rate}(\rho(u,z))=v\},\label{eq:sp-beta}\\
      \lambda(\rho)&\defeq\max_{u,v,\Delta:\,(u\ne v)\lor(\Delta\ne0)}
      \#\{z:\operatorname{rate}(\rho(u,z))=\operatorname{rate}(\rho(v,z\oplus \Delta))\}.\label{eq:sp-lambda}
    \end{align}
  \end{subequations}
\end{definition}

\begin{lemma}\label{lem:sp-perm}
  For uniform $\rho$, except with probability $O(2^{-b})$, both $\beta$ and $\lambda$ are $O(\alpha_{\rm sp})$, where $\alpha_{\rm sp}$ is
  as in \eqref{eq:sp-params}.
\end{lemma}

The proof is in \cref{app:sp-perm-proof}. It uses the threshold $\beta_{\max}=\lceil16(b+\Ncap/2^r)\rceil$. For fixed $u,v$, the count in \eqref{eq:sp-beta} reaches $\beta_{\max}$ with probability at most $2^{-\beta_{\max}}$. For fixed $u,v,\Delta$, the same holds for the number of disjoint colliding pairs counted in \eqref{eq:sp-lambda}. A union bound over the at most $2^{2b}$ choices of $(u,v)$ and of $(u,v,\Delta)$ gives the lemma. From here on we fix a permutation in this event, with $\beta,\lambda\le C_0\alpha_{\rm sp}$ for an absolute constant $C_0$. The argument for a fixed permutation remains valid even if the distinguisher knows the full table of $\rho$. We use this stronger setting in the analysis only; the efficient replacement of $\rho$ in \cref{sec:sp-efficiency} does not use it.

\subsubsection{Assignments at a single cell}
\begin{figure}[htbp]
  \centering
  \begin{tikzpicture}[sfig]
    \path[use as bounding box] (0,-1.0) rectangle (\linewidth,2.75);
    \fill[panel] (0,-1.0) rectangle (\linewidth,2.75);
    \node[anchor=east] at (1.1,1.5) {$u$};
    \node[anchor=east] at (1.1,0) {$v$};
    \dround[s=1.5,n=r,kps=hilite,ak={$K(u)$},akp={$K'(x)=y$},ro={$x$},cw={$w$}]{(1.1,0)}
    \draw[line] (r-ce) -- node[lab,above] {$w\oplus y$} (7.6,0);
    \node[lab,font=\footnotesize\itshape] at (11.2,2.35) {capacities that already have a tail};
    \foreach \i/\x/\y in {1/9.6/1.7,2/10.5/1.25,3/11.5/1.75,4/12.3/1.2,5/13.1/1.7,6/10.9/.45,7/12.0/.4}{\node[capnode] (c\i) at (\x,\y) {};}
    \node[capnode,hilite] (n) at (8.7,-.55) {};
    \node[lab,right=6pt] at (n.east) {a typical value $y$ gives a new capacity};
    \node[dot] at (7.6,0) {};
    \draw[wire,dashed] (7.6,0) -| (c6);
    \node[lab,anchor=south west] at (7.75,.3) {an exceptional $y$};
    \draw[wire] (7.6,0) |- (n);
  \end{tikzpicture}
  \caption[One assignment at a cell]{One assignment in \cref{lem:sp-counts}. The round from the tailed capacity $v$ with block $u$ reaches the intermediate pair $(x,w)$, and the absent cell $K'(x)$ receives a value $y$ from its $\Ncap$ possible values. For most values the new capacity $w\oplus y$ is new. A value is exceptional if $w\oplus y$ already has a tail, or if a round out of $w\oplus y$ meets an existing record; with few rate collisions of $\rho$, there are at most $O(t^3\alpha_{\rm sp})$ exceptional values.}\label{fig:sp-assign}
\end{figure}
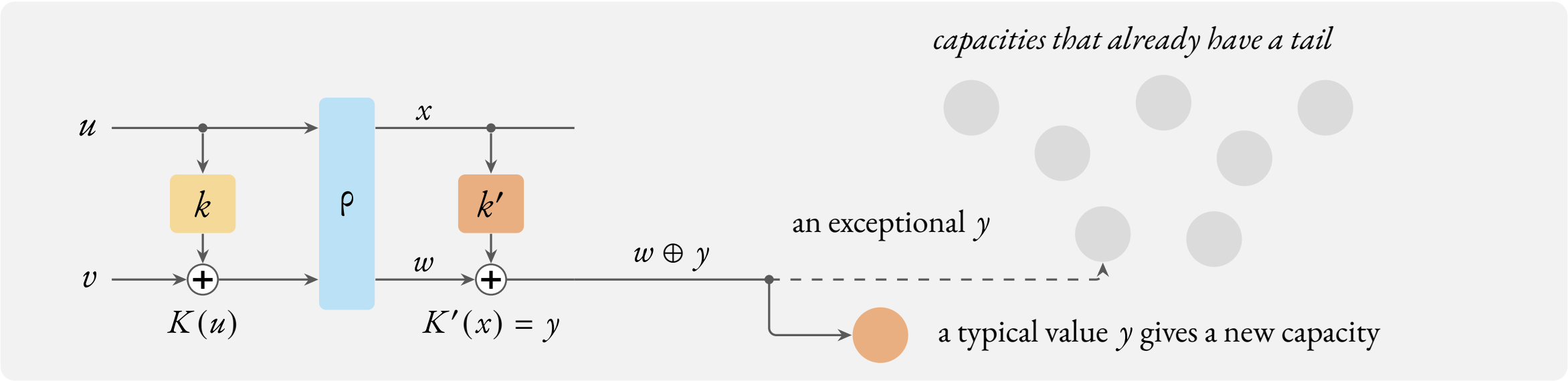

To analyse a query, we hold the other cells fixed and vary the value at the queried cell (\cref{fig:sp-assign}).

\begin{definition}[Deletion databases]\label{def:sp-deletion}
  Let $x$ be an input of $K$, $K'$ or $H$. A \emph{deletion database} at $x$ is a basis database $D_0$ in which $x$ is absent. An
  \emph{assignment} to $x$ is a value $u$ in the range, and it turns $D_0$ into the database with the
  additional record $(x,u)$. The \emph{deletion} at $x$ of a database is the deletion database obtained
  by removing its record at $x$, if any. With $x$ fixed, a basis block of the other registers is a
  deletion database, and it is called good or bad according to the respective predicate.
\end{definition}

\begin{lemma}\label{lem:sp-counts}
  Let $D_0$ be a real-good deletion database with at most $t\ge1$ records per function. The number of
  assignments to one absent $K$ or $K'$ input that make the database real-bad is at most
  \begin{equation}\label{eq:sp-bt}
    n^{\mathrm R}_t\defeq C_1t^3\alpha_{\rm sp}.
  \end{equation}
  If $D_0$ is an ideal-good deletion database with at most $t$ records in $H$, the number of ideal-bad
  assignments is at most $n^{\mathrm I}_t=C_2t^3\alpha_{\rm sp}$. For a real-good deletion database and fixed $z$, the number of assignments changing the selected
  tail or head of $z$ from that of the deletion database is at most $n^{\mathrm{tl}}_t=C_3t^3\alpha_{\rm sp}$. The constants $C_1,C_2,C_3$ can be
  chosen uniformly, and the bounds may exceed $\Ncap$.
\end{lemma}

The proof is in \cref{app:sp-counts-proof}. A new record creates new intermediate pairs. A record of $K$ at $x$ creates one pair out of each old tailed capacity. A record of $K'$ at $x$ completes the old intermediate pair of rate $x$, if there is one, to a new capacity $v$, and it creates the pairs out of $v$. We exclude three kinds of assignments: those for which the rate of a new pair equals the rate of an old intermediate pair or is an occupied input of $K'$, those for which two new pairs have the same rate, and those for which $v$ is already tailed. By \cref{def:sp-beta-lambda} there are at most $\beta$ assignments for each new pair and each old rate, and at most $\lambda$ for each two new pairs. Every assignment outside the excluded ones keeps the database real-good. The number of excluded assignments is $O(t^3\beta+t^2\lambda+t)=O(t^3\alpha_{\rm sp})$, out of $\Ncap$ possible values. The counts for ideal goodness and for the selected tail exclude at most $t+1$ further assignments. This ratio gives the error $O(t^{3/2}\deltasp)$ of a new record in \eqref{eq:sp-kappa}.

\subsubsection{From exceptional values to norms}\label{sec:sp-small-sets}

A count of exceptional values would suffice if we were sampling one new value uniformly. Here a query can also revisit a recorded cell. We use the compression reflection to bound its contribution for both kinds of input. Let $E$ be an exceptional set of size at most $s$ in each block of the other registers, for a function with
range of size $M$. \Cref{lem:small-set}, applied in each such block, gives
\begin{equation}\label{eq:sp-small1}
  \norm{(L-I)\Pi_E\psi}\le\sqrt{2s/M}\,\norm{\Pi_E\psi}.
\end{equation}
For any exceptional set $\mathcal S$ of size at most $s$ in each block,
\begin{equation}\label{eq:sp-small2}
  \norm{\Pi_{\mathcal S}L\psi}\le\norm{\Pi_{\mathcal S}\psi}+\sqrt{2s/M}\,\norm{\psi}.
\end{equation}
To prove \eqref{eq:sp-small2}, we write $\Pi_{\mathcal S}L=\Pi_{\mathcal S}+\Pi_{\mathcal S}(L-I)$. Since $L-I=-2\ket e\bra e$ is self-adjoint, $\norm{\Pi_{\mathcal S}(L-I)}=\norm{(L-I)\Pi_{\mathcal S}}$, and \eqref{eq:sp-small1} bounds this norm by $\sqrt{2s/M}$. The reflection $L$ acts on the selected value register only. So the blocks remain orthogonal, and the bounds for the blocks combine by summing squares. Both bounds hold with arbitrary auxiliary entanglement.

We apply these bounds to a compressed query to $K$ or $K'$. The query maps a good state with at most $t$ records per function to a state whose bad part has norm at most $\kappa_t$ times the norm of the state, where
\begin{equation}\label{eq:sp-kappa}
  \kappa_t\defeq4\sqrt{2n^{\mathrm I}_t/\Ncap}=O(t^{3/2}\deltasp).
\end{equation}
This is the bound for ideal goodness; for real goodness the same holds with $n^{\mathrm R}_t$ in place of $n^{\mathrm I}_t$. To prove it, we fix the queried input and the other database registers. If the deletion database is bad, every assignment is bad, so this block contains no good input. Otherwise, by \cref{lem:sp-counts} the bad values form an exceptional set $\mathcal S$ of size at most $n^{\mathrm I}_t$, and $\Rd$ preserves $\mathcal S$. The query is $L\Rd L$, and a good input has zero component on $\mathcal S$. Applying \eqref{eq:sp-small2} once for each of the two reflections bounds the bad part by $2\sqrt{2n^{\mathrm I}_t/\Ncap}$ times the norm of the input in the block; \eqref{eq:sp-kappa} is a convenient larger bound. The query leaves the blocks unchanged, so summing squares over the blocks gives the bound.

\paragraph{Validity and goodness.}
A test of goodness removes the bad values from a superposition in which the amplitudes of the defined values sum to zero. After the test this sum can be nonzero, i.e., the state can be invalid. The next lemma bounds the invalid part.

\begin{lemma}\label{lem:sp-valid-good}
  For valid $\omega$ with at most $t$ records per function,
  \begin{equation}\label{eq:sp-eta}
    \norm{(I-\Pi_{\mathrm{val}})G_I\omega}\le\eta_t\norm{(I-G_I)\omega},
    \qquad\eta_t\defeq\sqrt{2t\,n^{\mathrm I}_t/\Ncap}=O(t^2\deltasp).
  \end{equation}
  The real-good version holds with $n^{\mathrm R}_t$ in place of $n^{\mathrm I}_t$.
\end{lemma}

So the invalid part that the test creates is proportional to the bad norm that the test removes. The proof is in \cref{app:sp-valid-good-proof}. It treats one cell $x$ at a time, with the other cells fixed. Since $\omega$ is valid at $x$, the amplitudes of its defined values sum to zero. Hence the sum over the good values, which measures the invalidity of $G_I\omega$ at $x$, is minus the sum over the bad values. At a cell of $K$ or $K'$ whose deletion is good there are at most $n^{\mathrm I}_t$ bad values. By the Cauchy--Schwarz inequality, the squared invalidity at $x$ is then at most $n^{\mathrm I}_t/\Ncap$ times the squared bad norm of the block. The other cells contribute nothing. A basis database has at most $2t$ occupied inputs in $K$ and $K'$, and summing over them gives the factor $2t$ in $\eta_t^2$.

\subsection{The comparison isometry}\label{sec:sp-comparison}
The counts tell us how much amplitude can leave the good databases in one query. We still have to compare the answers on the good part. In the real experiment the last value of a path is recorded in $H$ at a capacity. In the simulated experiment it can be recorded in $F$ at a message. For the primitive distance we need a map $J$ that relates these two representations before and after the query. We construct it first and then bound the defect for $k,k'$ here and for $h$ in \cref{sec:sp-pruned}.

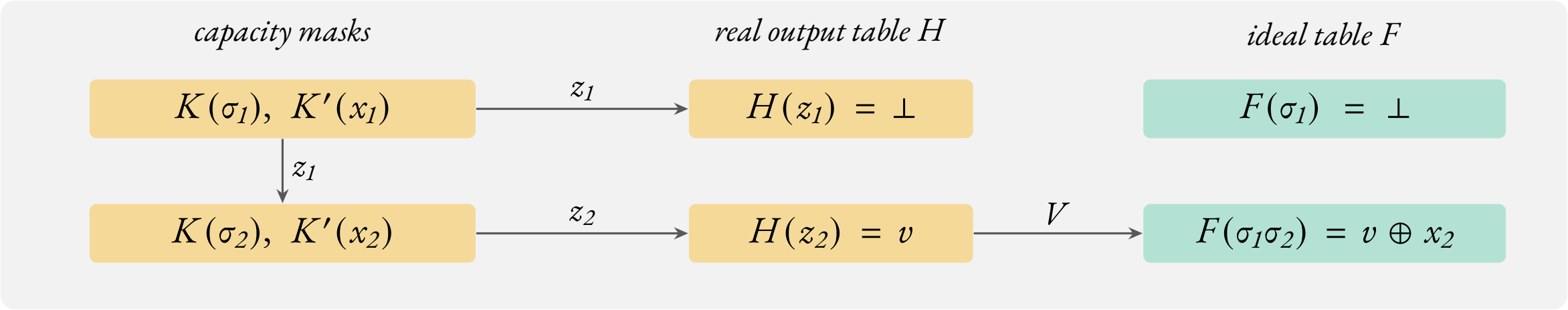
\begin{figure}[htbp]
  \centering
  \begin{tikzpicture}[sfig,x=\linewidth]
    \path[use as bounding box] (0,0) rectangle (1,3.05);
    \fill[panel] (0,0) rectangle (1,3.05);
    \node[lab,font=\footnotesize\itshape] at (.18,2.72) {capacity masks};
    \node[lab,font=\footnotesize\itshape] at (.53,2.72) {real output table $H$};
    \node[lab,font=\footnotesize\itshape] at (.845,2.72) {ideal table $F$};
    \node[func,text width=.235\linewidth] (k1) at (.18,1.98) {$K(\sigma_1),\ K'(x_1)$};
    \node[func,text width=.235\linewidth] (k2) at (.18,.75) {$K(\sigma_2),\ K'(x_2)$};
    \node[func,text width=.17\linewidth] (h1) at (.53,1.98) {$H(z_1)=\bot$};
    \node[func,text width=.17\linewidth] (h2) at (.53,.75) {$H(z_2)=v$};
    \node[ideal,text width=.22\linewidth] (f1) at (.845,1.98) {$F(\sigma_1)=\bot$};
    \node[ideal,text width=.22\linewidth] (f2) at (.845,.75) {$F(\sigma_1\sigma_2)=v\oplus x_2$};
    \draw[wire] (k1) -- node[lab,above]{$z_1$} (h1);
    \draw[wire] (k2) -- node[lab,above]{$z_2$} (h2);
    \draw[wire] (k1.south) -- node[lab,right]{$z_1$} (k2.north);
    \draw[wire] (h2) -- node[lab,above]{$V$} (f2);
  \end{tikzpicture}
  \caption[Relabelling on the path of the running example]{The relabelling in \cref{def:sp-V} for the path of \cref{ex:sp-two-block}. Only the last output is recorded. To locate $x_2$, the rotation in \cref{def:sp-rp} needs the record at $x_1$.}\label{fig:move}
\end{figure}

The isometry has two parts: a relabelling $V$ of the records and a unitary $U$ of rotations along the
recorded paths. \Cref{fig:move} illustrates the first part.
\begin{definition}[Relabelling map]\label{def:sp-V}
  On real basis states, $V$ uses the tail selection of \cref{def:sp-tail-selection}. It retains $K,K'$;
  moves each $H$-record $(z,v)$ with a selected tail $\tau$ and head $\bar x$ into $F(\tau)=v\oplus \bar x$; and
  leaves all other $H$-records in $H^{\mathrm I}$. On weakly bad inputs it retains $H$ and appends an empty
  $F$.
\end{definition}

\begin{definition}[Complete states]\label{def:sp-complete}
  An ideal basis state is \emph{complete} if its $K,K'$ databases are real-good and every occupied
  input of $F$ has a fully recorded path. $\mathcal C$ is the span of the complete states.
\end{definition}

We check that $V$ is injective on basis states. The databases $K,K'$ are retained, and they determine the selected tails and heads. An overwrite input is the tail of one capacity only, namely the capacity at which its path ends. So distinct moved records go to distinct inputs of $F$, and each moved record $(z,v)$ is recovered from its input $\tau$ of $F$ and its head $\bar x$. Thus $V$ extends linearly to an isometry on the full real space. Also, $V$ maps real-good states into $\mathcal C$.

\begin{definition}[Prefix rotations]\label{def:sp-rp}
  For a nonempty prefix $p$ and a $K'$ input $x$, let $\Pi_{p,x}$ be the diagonal test that evaluates $p$
  with $K'(x)$ treated as absent, stopping at the first undefined required record, and succeeds if the
  final intermediate rate is $x$. The \emph{prefix rotation} of $p$ is
  \begin{equation}\label{eq:sp-rp}
    R_p\defeq I+\sum_x\Pi_{p,x}(L_x-I).
  \end{equation}
\end{definition}

The test $\Pi_{p,x}$ does not read the value of the cell $K'(x)$. So it commutes with $L_x$. For different $x$ the projectors $\Pi_{p,x}$ are orthogonal. Indeed, a successful test is the ordinary evaluation of $p$ up to its final intermediate pair, without an earlier visit to $x$, and that pair has one rate. On the range of $\Pi_{p,x}$ we call the cell $K'(x)$ the \emph{active target} of $R_p$, or its target for short. We call the orthogonal complement of these ranges, over all $x$, the \emph{inactive address sector} of $R_p$. So $R_p$ acts as $L_x$ on the range of $\Pi_{p,x}$, for each $x$, and as the identity on the inactive address sector. These subspaces are mutually orthogonal and invariant. In particular $R_p$ is unitary. A bound that holds for each $L_x$ on the range of $\Pi_{p,x}$ therefore holds for $R_p$ with the same constant, since the squared norms on these subspaces add.

\begin{definition}[Comparison isometry]\label{def:sp-J}
  For each set $F_0$ of occupied inputs of $F$, let $\mathcal P(F_0)$ be the set of its distinct nonempty prefixes and
  $\mathcal A(F_0)$ the set of its distinct blocks. On that sector, the \emph{reverse-prefix unitary} $U$ applies the $R_p$, $p\in\mathcal P(F_0)$, in
  decreasing prefix length with lexicographic tie order, and then $L_{K(a)}$ for $a\in\mathcal A(F_0)$ in
  lexicographic order. The \emph{comparison isometry} is
  \begin{equation}\label{eq:sp-j}
    J\defeq UV.
  \end{equation}
\end{definition}

The unitary $U$ is controlled by the set of occupied inputs of $F$ and leaves the database $F$ unchanged. We use $J$ in the comparison only, and only as an isometry. The simulator does not implement $J$, and no register of the distinguisher controls it. We work in a finite domain that contains all path lengths possible under the chosen query budget. Equivalently, we allow every tail length up to the number of inputs of $K'$, which is finite. Outside the reachable support the definitions may be extended in any isometric way.

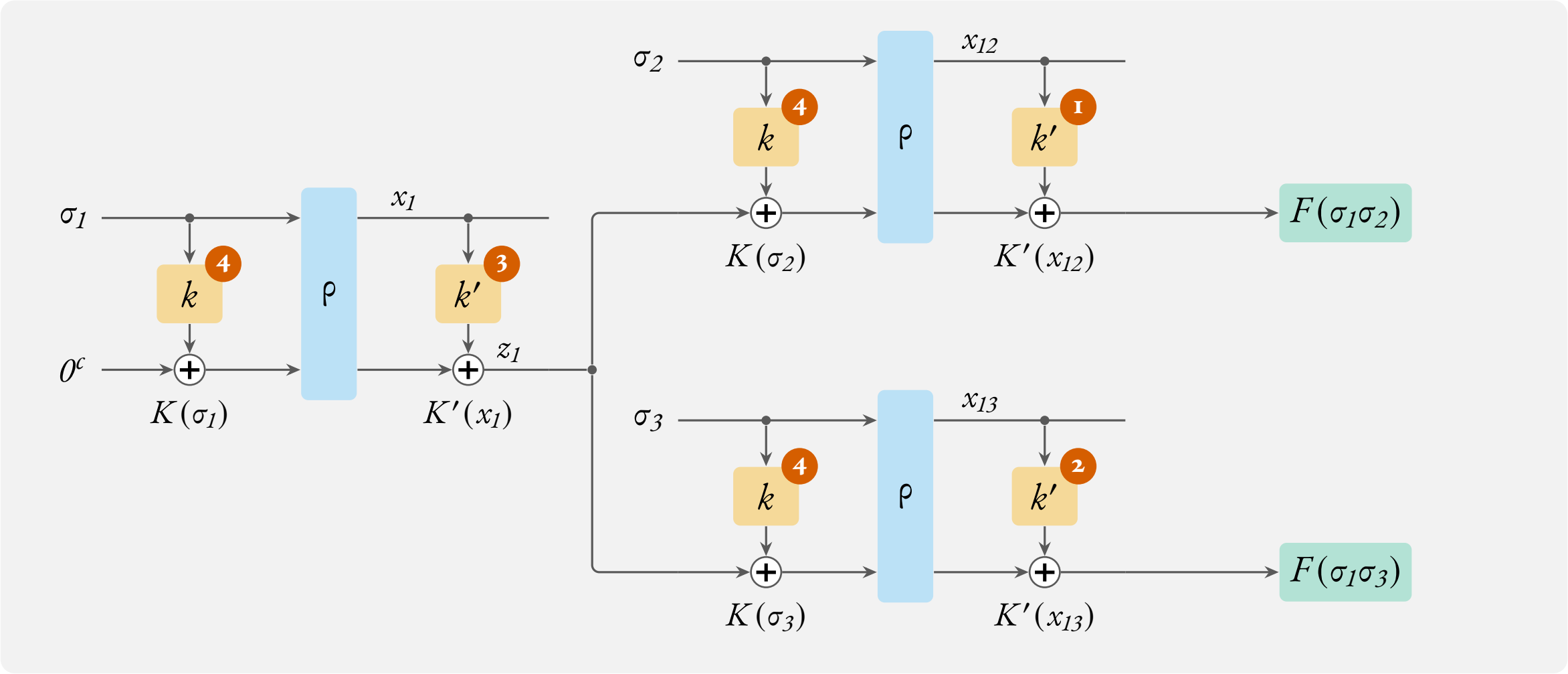
\begin{figure}[htbp]
  \centering
  \begin{tikzpicture}[sfig]
    \path[use as bounding box] (0,-1.0) rectangle (\linewidth,5.65);
    \fill[panel] (0,-1.0) rectangle (\linewidth,5.65);
    \begin{scope}[yshift=2.0cm]
      \node[anchor=east] at (1.0,1.5) {$\sigma_1$};
      \node[anchor=east] at (1.0,0) {$0^c$};
      \dround[s=1.45,n=a,nkp=3,nk=4,ro={$x_1$},co={$z_1$},ak={$K(\sigma_1)$},akp={$K'(x_1)$}]{(1.0,0)}
    \end{scope}
    \node[dot] (f) at (5.85,2.0) {};
    \draw[line] (a-ce) -- (f);
    \draw[line] (f) |- (6.7,3.55);
    \draw[line] (f) |- (6.7,0);
    \begin{scope}[yshift=3.55cm]
      \node[anchor=east] at (6.7,1.5) {$\sigma_2$};
      \dround[s=1.45,n=b,nkp=1,nk=4,ro={$x_{12}$},ak={$K(\sigma_2)$},akp={$K'(x_{12})$}]{(6.7,0)}
      \node[ideal] (fb) at (13.3,0) {$F(\sigma_1\sigma_2)$};
      \draw[wire] (b-ce) -- (fb);
    \end{scope}
    \node[anchor=east] at (6.7,1.5) {$\sigma_3$};
    \dround[s=1.45,n=c,nkp=2,nk=4,ro={$x_{13}$},ak={$K(\sigma_3)$},akp={$K'(x_{13})$}]{(6.7,0)}
    \node[ideal] (fc) at (13.3,0) {$F(\sigma_1\sigma_3)$};
    \draw[wire] (c-ce) -- (fc);
  \end{tikzpicture}
  \caption[Schedule of the reverse-prefix unitary $U$]{The schedule of $U$ (\cref{def:sp-J}) when $F$ has the occupied inputs $\sigma_1\sigma_2$ and $\sigma_1\sigma_3$. The distinct nonempty prefixes are $\sigma_1\sigma_2$, $\sigma_1\sigma_3$ and $\sigma_1$. Their rotations act on the last $K'$ record of each prefix in decreasing length, with lexicographic order between equal lengths, so $K'(x_{12})$, $K'(x_{13})$ and $K'(x_1)$ come first, second and third. Then each distinct block of $K$ is reflected once. The common prefix $\sigma_1$ is rotated once, although two inputs pass through it.}\label{fig:sp-schedule}
\end{figure}

For example, let the only occupied input of $F$ be the two-block input $\sigma_1\sigma_2$ of \cref{ex:sp-two-block}. The schedule of $U$ is $R_{\sigma_1\sigma_2}$ with target $K'(x_2)$, then $R_{\sigma_1}$ with target $K'(x_1)$, then the reflections of $K$ at the distinct blocks among $\sigma_1,\sigma_2$. So $U$ applies one reflection to each record of $K$ and $K'$ on the path. The next lemma states this in general. \Cref{fig:sp-schedule} shows the schedule for two inputs of $F$ with a common prefix. Below, $U$ is applied to a good input, and after a tailed query to $F$, only on the complete subspace $\mathcal C$. On bad inputs we use only that $U$ preserves the norm.

\begin{lemma}\label{lem:sp-support}
  On a complete basis input $D$ with at most $t$ records in $K$ and in $K'$,
  \begin{equation}\label{eq:sp-support}
    U\ket D=\Bigl(\prod_{w\in \mathcal T(D)}L_w\Bigr)\ket D,
  \end{equation}
  where $\mathcal T(D)$ is the set of all $K$ and $K'$ records used by occupied $F$-paths. There are at most $t$
  distinct nonempty $F$-prefixes and $t$ distinct $F$-blocks. If arbitrary diagonal projections or
  diagonally controlled skipped rotations are inserted in this schedule, then every active target is still defined
  at its scheduled step, and every intermediate basis database has at most $t$ records per $K$ or $K'$
  function.
\end{lemma}

The proof is in \cref{app:lem:sp-support}. The schedule treats longer prefixes first. The target of $R_p$ is found by evaluating $p$, and this evaluation reads the $K'$ records of the proper prefixes of $p$, which are targets of rotations scheduled later. By the unique prefix and depth of the $K'$ inputs (\cref{sec:sp-tails}), the target of a rotation scheduled earlier is not read in this evaluation. So each rotation finds its target at the original cell with the original value, and applies $L$ there once. The reflections of $K$ come after all prefix rotations, since the evaluation of a prefix reads $K$. For the last statement of the lemma, a diagonal projection only discards components and a skipped rotation changes nothing. So the remaining rotations still find their original targets.

\subsubsection{Queries to the capacity masks}
We first treat the queries to $K$ and $K'$, whose records determine the rounds of a path. The queried input can be in superposition.

\begin{lemma}\label{lem:sp-k-intertwine}
  For every real-good $\psi$ with at most $t$ records per function and every compressed query $\cO$ to $K$ or $K'$,
  \begin{equation}\label{eq:sp-kbound}
    \norm{(J\cO-\cO J)\psi}\le Ct^{3/2}\deltasp\norm{\psi}.
  \end{equation}
\end{lemma}

The proof is in \cref{app:lem:sp-k-intertwine}. We fix the queried input $x$ and a deletion database at $x$, and we vary the value $u$ of the queried cell. We put aside an exceptional set $\mathcal S$ of $O(t^3\alpha_{\rm sp})$ values: the values that make the database real-bad, and the values for which the tail of an occupied $H$ input reads the queried cell. For $u\notin\mathcal S$, including the blank, no moved record has a path through the queried cell. So $V$ and the rotations of $U$ act on the other cells in the same way for all these $u$, and they leave the queried cell unchanged. On these values $J$ therefore agrees with a single map $W_0$ that commutes with the query. Evaluating $J$ at the blank shows that $W_0$ is an isometry across the deletion databases. So, on the part of $\psi$ outside $\mathcal S$, the defect comes only from the norm that the query moves into $\mathcal S$, which is small by \eqref{eq:sp-small2}.

On the part of $\psi$ inside $\mathcal S$, some occupied path of $F$ reads the queried cell, and by \cref{lem:sp-support} $J$ applies the reflection $L_x$ to this cell once. The query is $L_x\Rd L_x$ and $L_x^2=I$. So the query after $J$ equals $J$ after the plain read $\Rd$. The plain read and the compressed query differ little on a state supported on $\mathcal S$, by \eqref{eq:sp-small1}. We add the bounds for the two parts by the triangle inequality.

\subsection{Queries to the rate mask}\label{sec:sp-pruned}
For $k$ and $k'$ the same compressed query acts on both sides of the comparison. A query to $h$ at $z$ is different: the simulator must decide whether to read $H$ or $F$. This decision uses the very cells that $U$ rotates. If $z$ has no tail we bound the amplitude on which a new tail appears. If it has a tail we compare $U$ with a product that keeps that tail and its head in place.

\subsubsection{Rotation estimates under weak goodness}

The comparison for a query to $h$ follows a state through the rotations of $U$. We need two facts about each rotation: it moves only a small norm out of the weakly good databases, and it moves only a small norm to databases in which a given untailed capacity has a tail. We put
\begin{equation}\label{eq:sp-nu}
  n^{\mathrm W}_t\defeq t+2+t(t+1)\beta=O(t^2\alpha_{\rm sp}),\qquad\nu_t\defeq\sqrt{n^{\mathrm W}_t/\Ncap}=O(t\deltasp).
\end{equation}

\begin{lemma}\label{lem:sp-wcounts}
  Let $D_0$ be weakly good with at most $t$ records per $K$ or $K'$ function. The
  following bounds hold:
  \begin{enumerate}[label=(\roman*)]
    \item At an absent $K$ input, at most $t(t+1)\beta$ assignments can cause failure of $G_W$ or create any new tail.
    \item At an absent $K'$ input $x$ with at most one old intermediate pair of rate $x$, at most
          $(t+1)+t(t+1)\beta$ assignments can cause failure of $G_W$. For a fixed previously untailed $z$, at most $n^{\mathrm W}_t$
          assignments cause failure of $G_W$ or give $z$ a tail.
  \end{enumerate}
\end{lemma}

\begin{lemma}\label{lem:sp-leak}
  Let $\chi$ be supported on $G_W$ with at most $t$ records in each of $K,K'$. Suppose the active target $x$ is defined on this support. Then
  \begin{equation}\label{eq:sp-leakage}
    \norm{(I-G_W)L_x\chi}\le\nu_t\norm{\chi}.
  \end{equation}
  If $z$ is untailed on $\chi$, then also
  \begin{equation}\label{eq:sp-leakage-nt}
    \norm{(I-G_W\Pi_z^{\mathrm{untailed}})L_x\chi}\le\nu_t\norm{\chi}.
  \end{equation}
  The same estimates hold for $R_p$ when every active address is defined. There is no factor for the number of addresses.
\end{lemma}

\begin{lemma}\label{lem:sp-notail}
  For $\varphi\in \mathcal C$ with $z$ untailed and at most $t$ records in $K$ and in $K'$,
  \begin{equation}\label{eq:sp-notail}
    \norm{\Pi_z^{\mathrm{tailed}}U\varphi}\le2t\nu_t\norm{\varphi}.
  \end{equation}
\end{lemma}

The proofs are in \cref{app:sp-rotation-proofs}. \Cref{lem:sp-wcounts} is the analogue of \cref{lem:sp-counts} for the weaker predicate $G_W$. Its count $O(t^2\alpha_{\rm sp})$ is smaller by a factor $t$, because $G_W$ constrains the new intermediate pairs at the occupied $K'$ inputs only. For \cref{lem:sp-leak} we fix the other cells. On a defined value, \eqref{eq:sp-comp-action} gives $L_x-I=(\ket\bot-\ket\phi)\bra\phi$. So the reflection moves to new values only the component of the old value along the uniform state $\ket\phi$. The blank is allowed, and by \cref{lem:sp-wcounts} at most $n^{\mathrm W}_t$ defined values are forbidden. The part of $\ket\phi$ on the forbidden values has norm at most $\nu_t$. For \cref{lem:sp-notail} we write $U$ as a product of at most $2t$ rotations and reflections. After each factor we project onto the weakly good databases in which $z$ is untailed. By \cref{lem:sp-leak} each discarded part has norm at most $\nu_t\norm{\varphi}$, and the retained state has no tail at $z$. Adding the at most $2t$ discarded parts gives \eqref{eq:sp-notail}.

\subsubsection{Protecting the queried tail}\label{sec:sp-protected}
A rotation can remove a record that is needed to answer the current query. To prevent this, we skip the rotation on the part of the state in which its target lies on the path of the queried tail. We say that the cells of this path are \emph{protected}. For example, for a query at $z_2$ in \cref{ex:sp-two-block} the protected cells are $K'(x_1)$, $K'(x_2)$, $K(\sigma_1)$ and $K(\sigma_2)$, with a repeated block counted once. A different path can read one of these cells of $K$ and have no prefix in common with the queried path. So the test for skipping a rotation is whether its target cell lies on the queried path; the prefix $p$ alone does not determine this.

\begin{definition}[Protected rotation]\label{def:sp-protect}
  Fix $z$ and put $P\defeq G_W\Pi_z^{\mathrm{tailed}}$; on $P$ there is a unique tail $\tau(z)$ and head
  $\bar x(z)$. For a scheduled rotation $R_p$, let $Q\le P$ project onto components where its active $K'$
  target belongs to the path of that queried tail, and set $Q=0$ in the inactive address sector. For a
  reflection of $K$ define $Q$ by membership of that $K$ input in the queried path. The \emph{protected
    rotation} of a scheduled rotation $R$ is
  \begin{equation}\label{eq:sp-protect}
    \widehat R\defeq P\bigl[R(P-Q)+Q\bigr]P.
  \end{equation}
\end{definition}

\begin{lemma}\label{lem:sp-protect}
  $\widehat R$ is a contraction and preserves the queried tail and head. On inputs $\chi\in\operatorname{range}(P)$
  with at most $t$ records in each of $K,K'$ and every active target defined,
  \begin{equation}\label{eq:sp-protect-error}
    \norm{(R-\widehat R)\chi}\le(1+\sqrt2)\,\nu_t\norm{\chi}.
  \end{equation}
\end{lemma}

So $\widehat R$ skips the rotation where its target lies on the queried path. Elsewhere it applies the rotation and discards the part of the result that leaves the range of $P$. The proof of \cref{lem:sp-protect} is in \cref{app:sp-protect-proof}. The difference $(R-\widehat R)\chi$ has two parts. The first part is the skipped rotation $(R-I)Q\chi$. Deleting a target on the queried path destroys the tail of $z$, and at most $n^{\mathrm W}_t$ values of the target restore a tail at $z$. So \eqref{eq:sp-small1} bounds this part by $\sqrt2\,\nu_t\norm{Q\chi}$. The second part is the discarded part $(I-P)R(P-Q)\chi$. A rotation whose target is off the queried path keeps the tail of $z$, so this part is supported on weakly bad databases, and \cref{lem:sp-leak} bounds it by $\nu_t\norm{(P-Q)\chi}$.

\begin{definition}[Protected product]\label{def:sp-Az}
  In each $F$-input sector, the \emph{protected product} $A_z$ is the product obtained from $U$ by
  replacing every scheduled rotation by the corresponding $\widehat R$, with an initial projection $P$. For an
  empty schedule $A_z\defeq P$.
\end{definition}

By \cref{lem:sp-protect}, $A_z$ is a contraction and preserves the queried tail and head. It leaves the values of $H^{\mathrm I}$ and $F$ unchanged. By the next lemma, its action is also independent of the $F$-record at the queried tail.

\begin{lemma}\label{lem:sp-occupancy}
  On any fixed tail/head sector of $P$, $A_z$ acts independently of both the value and the occupancy of $F$
  at the input $\tau(z)$. Hence, with
  \[
    B_z=\sum_{\tau,\bar x}\Pi_z^{\tau,\bar x}\mathsf{Add}_Y^{\bar x}\,\cO_{F,\tau}\quad\text{on }\operatorname{range}(P),
  \]
  we have
  \begin{equation}\label{eq:sp-occupancy}
    A_zB_z\chi=B_zA_z\chi=S_zA_z\chi.
  \end{equation}
\end{lemma}

The proof is in \cref{app:lem:sp-occupancy}. The schedule of $A_z$ depends on the set $F_0$ of occupied inputs of $F$. So we compare the schedules for $F_0$ and for $F_0\cup\{\tau\}$, where $\tau=\tau(z)$ and the other occupied inputs of $F$ are fixed. Inserting $\tau$ adds only rotations of prefixes of $\tau$ and reflections of $K$ at blocks of $\tau$. The targets of the added steps lie on the queried path, which every protected step preserves. So each added step is skipped, i.e., it acts as the identity. The steps common to the two schedules keep their relative order. Thus the two products agree on the entire value space of $F(\tau)$, including the blank. The definition of $A_z$ does not read the values of $F$ either. So $A_z$ commutes with $\cO_{F,\tau}$ and with $\mathsf{Add}_Y^{\bar x}$, also when the query creates or erases the record at $\tau$ in superposition.

\begin{lemma}\label{lem:sp-protected-error}
  For $\varphi\in \mathcal C$ with a tail at $z$ and at most $t$ records in $K$ and $K'$,
  \begin{equation}\label{eq:sp-Et}
    \norm{(U-A_z)\varphi}\le2t(1+\sqrt2)\,\nu_t\norm{\varphi}.
  \end{equation}
\end{lemma}

The proof is in \cref{app:lem:sp-protected-error}. We replace the rotations of $U$ by their protected versions one at a time, starting with the first. The protected factors already inserted are contractions, so the state before the next replacement has norm at most $\norm{\varphi}$. The rotations that follow are unitary and preserve the norm of the difference. By \cref{lem:sp-protect}, each of the at most $2t$ replacements costs at most $(1+\sqrt2)\,\nu_t\norm{\varphi}$.

\subsubsection{The defect of a query to \texorpdfstring{$h$}{h}}
We now bound the defect of a query to $h$. On the tailed capacities we use the protected product (\cref{lem:sp-protected-error,lem:sp-occupancy}), and on the untailed capacities the small norm of the part in which $U$ creates a tail (\cref{lem:sp-notail}).

\begin{lemma}\label{lem:sp-h-intertwine}
  Let $\psi$ be real-good with at most $t$ records per function, and valid on every real $H$ register. The
  real compressed query $\cO_H$ to $h$ and the simulator query $S$ satisfy
  \begin{equation}\label{eq:sp-hbound}
    \norm{(J\cO_H-SJ)\psi}\le Ct^2\deltasp\norm{\psi}.
  \end{equation}
\end{lemma}

The proof is in \cref{app:lem:sp-h-intertwine}. We fix the queried capacity $z$ and split $\psi$ into the part in which $z$ is untailed and the part in which $z$ is tailed. On the untailed part, $V$ leaves the record $H(z)$ in place, and the rest of $V$ and $U$ do not read it. So the real query passes through $J$ and becomes the compressed query to $H^{\mathrm I}(z)$. This query differs from $S_z$ only on the component in which $z$ is tailed after $U$, and there the difference has operator norm at most $2$. By \cref{lem:sp-notail} this component has norm at most $2t\nu_t$ times the norm of the untailed part.

On the tailed part, $V$ relabels a defined value $v$ of $H(z)$ as $F(\tau)=v\oplus\bar x$, and it leaves a blank blank. So the real query, conjugated by $V$, agrees with the query to $F(\tau)$ followed by the addition of the head on the defined values, and it differs from it on the blank. After conjugation by the compression reflection, this difference acts only on the component of $F(\tau)$ along the uniform state $\ket\phi$. This component is zero, because $H(z)$ is valid. So $V$ turns the real query into the operator $B_z$ of \cref{lem:sp-occupancy} exactly. To pass $B_z$ through $U$, we replace $U$ by the protected product $A_z$ before and after $B_z$. Each replacement costs at most $2t(1+\sqrt2)\,\nu_t$ by \cref{lem:sp-protected-error}, and $A_zB_z=S_zA_z$ by \cref{lem:sp-occupancy}.

\subsection{The primitive distance}\label{sec:sp-proof-msp}\label{sec:sp-primitive-section}

We have bounded the change of representation for each of the three primitive queries on real-good inputs. The state before the next query need not be real-good. To apply the same estimates repeatedly, we keep a filtered real trajectory alongside the exact simulated computation. We have to account for two costs: the defect of moving each query through $J$, and the part of the real state removed by the filters. \Cref{prop:sp-primitive} bounds their sum.

\begin{definition}[Projected trajectory]\label{def:sp-projected}
  Let an experiment be a product of compressed queries and distinguisher unitaries applied to $\psi_0$,
  let some of its steps be called \emph{projected}, and let $P$ be a contraction. The
  \emph{projected trajectory} is defined by $\zeta_0\defeq\psi_0$ and, at a projected step with exact
  operator $O$, by
  \begin{equation}\label{eq:sp-project}
    \begin{aligned}
      \zeta'&\defeq PO\zeta,\\
      \theta&\defeq(I-P)O\zeta;
    \end{aligned}
  \end{equation}
  at the other steps $\zeta'\defeq O\zeta$ and $\theta\defeq0$. The vector $\theta$ is the \emph{discarded part} of the
  step. A \emph{uniform record bound} is a number $t\ge1$ such that every state of the trajectory has
  at most $t$ records per function. We use the contractions
  \[
    \begin{aligned}
      P_R&\defeq \Pi_{\mathrm{val}}G_R,\\
      P_I&\defeq \Pi_{\mathrm{val}}G_I.
    \end{aligned}
  \]
\end{definition}
In $P_R$ and $P_I$ the test of goodness acts first and the projection onto the valid states second. The projection onto the valid states can create a bad part again, and we bound this part before the next query. The proof of the next proposition has two parts. The first part replaces the real experiment by its projected trajectory for $P_R$, at a cost of $O(\kappa_t)$ per query to $k$ or $k'$. The second part compares the projected trajectory with the state of the simulator through $J$, one query at a time.

\begin{proposition}\label{prop:sp-primitive}
  With a fixed good $\rho$, an $n$-query distinguisher with access to $h,k,k'$ cannot distinguish real random
  functions from the simulator with advantage more than
  \begin{equation}\label{eq:sp-IQ}
    Cn^3\deltasp.
  \end{equation}
\end{proposition}

The proof is in \cref{app:prop:sp-primitive}. It takes the uniform record bound $t=\max(1,n)$, and the projected steps are the queries to $K$ and $K'$. Suppose that the current vector $\zeta$ of the projected trajectory is valid and has real-bad norm $b_*$. After a query to $K$ or $K'$ the real-bad norm is at most $b_*+\kappa_t$ by \eqref{eq:sp-kappa}, and the test of goodness discards this part. By \cref{lem:sp-valid-good}, the projection onto the valid states then discards a further norm of at most $\eta_t(b_*+\kappa_t)$, and the new real-bad norm is at most $\eta_t(b_*+\kappa_t)$. For $\eta_t\le1/4$, induction from the empty database gives $b_*\le2\eta_t\kappa_t$, and each discarded part has norm at most $3\kappa_t$. For $\eta_t>1/4$ the bound \eqref{eq:sp-IQ} is trivial. Each discarded part enters the distance with its own norm, because the later steps are unitary. The discarded parts cost $O(n\kappa_t)$ in total. The comparison through $J$ adds the defects of \cref{lem:sp-k-intertwine,lem:sp-h-intertwine} over the $n$ queries, which is $O(nt^2\deltasp)$. The total is $O(n^3\deltasp)$.

\subsection{The consistency distance}\label{sec:sp-validity-section}

For the consistency distance both experiments use the simulator. The selector $S_z$ does not change the databases $K,K'$, but it can make them invalid. To see this, consider one cell of $K$ or $K'$. Before the query the amplitudes of the defined values at this cell sum to zero, and each amplitude multiplies a vector on the other registers. If different values select different answers, $S_z$ changes these vectors differently, and the sum can become nonzero. The next lemma bounds the invalid part.
\begin{lemma}\label{lem:sp-h-validity}
  If $\psi$ is globally valid with at most $t$ records in $K$ and $K'$, and $b_R=\norm{(I-G_R)\psi}$, then
  \begin{equation}\label{eq:sp-hvalid}
    \norm{(I-\Pi_{\mathrm{val}})S_z\psi}^2\le4tb_R^2+16t\,(n^{\mathrm{tl}}_t/\Ncap)\norm{\psi}^2.
  \end{equation}
  In particular this norm is at most $2\sqrt t\,b_R+\gamma_t\norm{\psi}$, where
  \begin{equation}\label{eq:sp-epsilon}
    \gamma_t=4\sqrt{t\,n^{\mathrm{tl}}_t/\Ncap}=O(t^2\deltasp).
  \end{equation}
  The bound remains true with $b_R$ replaced by the ideal-bad norm, which is larger.
\end{lemma}
The proof is in \cref{app:sp-h-validity-proof}. We fix a cell of $K$ or $K'$ and the deletion database at this cell. Suppose first that the deletion database is real-good. We compare the answer selected at each value with the answer selected at the blank. The latter answer is common to all values, and its contribution cancels from the sum by validity. By \cref{lem:sp-counts}, at most $n^{\mathrm{tl}}_t$ values select a different answer, and they give the second term of \eqref{eq:sp-hvalid}. Suppose now that the deletion database is real-bad. Then the count of \cref{lem:sp-counts} is not available, but the whole database is real-bad, and the contribution is bounded by the real-bad norm $b_R$. This gives the first term.

\subsubsection{Comparing one construction query}

We have bounded the effect of a simulator call on validity. We now compare the two ways of answering a construction query. The first computes a path, adds the answer at its last capacity and reverses the path computation. The second queries the ideal function once. We give both circuits the same workspace so that their distance also counts anything the first circuit fails to erase.

\begin{figure}[htbp]
  \centering
  \begin{tikzpicture}[sfig]
    \path[use as bounding box] (0,-1.0) rectangle (\linewidth,3.85);
    \fill[panel] (0,-1.0) rectangle (\linewidth,3.85);
    \node[anchor=east] at (1.0,3.0) {$Y$};
    \node[anchor=east] at (1.0,1.5) {$\sigma_1$};
    \node[anchor=east] at (1.0,0) {$0^c$};
    \dround[s=1.3,n=a,ro={$x_1$},co={$z_1$},ak={$K(\sigma_1)$},akp={$K'(x_1)$}]{(1.0,0)}
    \draw[line] (a-ce) -- (5.5,0);
    \node[anchor=east] at (5.5,1.5) {$\sigma_2$};
    \dround[s=1.3,n=b,ro={$x_2$},co={$Z$},ak={$K(\sigma_2)$},akp={$K'(x_2)$}]{(5.5,0)}
    \node[view] (s) at (9.9,.75) {$S_Z$};
    \draw[wire] (b-ce) -| (s.south);
    \node[add] (y1) at (9.9,3.0) {\plus};
    \node[add] (y2) at (12.0,3.0) {\plus};
    \draw[wire,preaction={draw=panelfill,line width=3.5pt}] (s.north) -- node[lab,left,pos=.62] {$F(\sigma_1\sigma_2)\oplus x_2$} (y1);
    \draw[wire] (b-re) -| node[lab,left,pos=.8] {$\mathrm{Hd}=x_2$} (y2);
    \node[view,minimum height=40mm,text width=1.15cm] (inv) at (13.5,1.5) {$U_{\rm path}^\dagger$};
    \draw[wire] (1.0,3.0) -- (y1);
    \draw[wire] (y1) -- (y2);
    \draw[wire] (y2) -- (inv.west|-0,3.0);
    \draw[wire] (inv.east|-0,3.0) -- ++(.35,0);
  \end{tikzpicture}
  \caption[Induced construction query on two blocks]{The induced construction query $O_R$ of \cref{def:sp-onehash-ops} on $\sigma_1\sigma_2$. The circuit $U_{\rm path}$ computes the path with queries to $k$ and $k'$ and keeps every response in its workspace. The simulator's query $S_Z$ at the final capacity $Z$ adds $F(\sigma_1\sigma_2)\oplus x_2$ to the answer register $Y$ when $\sigma_1\sigma_2$ is the selected tail of $Z$, and adding the head $x_2$ leaves $F(\sigma_1\sigma_2)$. Then $U_{\rm path}^\dagger$ reverses the path computation.}\label{fig:sp-induced}
\end{figure}
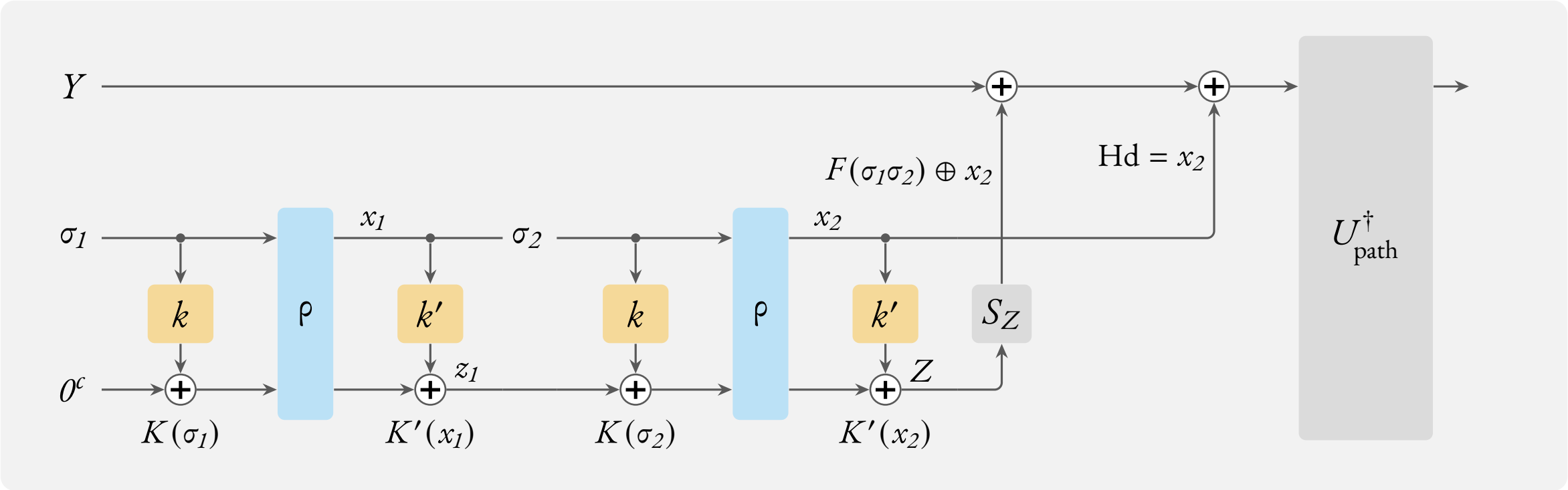

\begin{definition}[Induced construction query]\label{def:sp-onehash-ops}
  Let $U_{\mathrm{path}}$ be a reversible out-of-place circuit that retains the input $X$, all
  responses to its queries to $K$ and $K'$, and all intermediate states in clean workspace; we call this workspace the \emph{path work}. It computes
  \eqref{eq:sp-msp}, including the final capacity $Z$ and the head $\mathrm{Hd}$, with $d\le2\ell$
  compressed queries to $K$ and $K'$, and it never touches $H$, $F$ or $Y$. Let $A$ append the
  workspace. The \emph{induced construction query} $O_R$ and the ideal construction query $O_I$ are
  \begin{equation}\label{eq:sp-onehashops}
    \begin{aligned}
      O_R&\defeq U_{\mathrm{path}}^{\dagger}\mathsf{Add}_Y^{\mathrm{Hd}}S_ZU_{\mathrm{path}}A,\\
      O_I&\defeq\cO_{F,X,Y}A.
    \end{aligned}
  \end{equation}
  Workspace that $O_R$ does not return to zero remains inaccessible to the distinguisher.
\end{definition}
\Cref{fig:sp-induced} shows the induced query on two blocks.
The comparison is made on all registers, including the workspace, which need not return to zero. By the next lemma, the induced construction query agrees with the ideal one up to three terms: the ideal-bad norm of the state, the norm that the $d$ queries of the path move to bad databases, and the norm on which a response retained in the path work differs from the record in the database.

\begin{lemma}\label{lem:sp-onehash}
  For valid $\psi$ with at most $t$ records, ideal-bad norm $b_I$, and $t_{\mathrm{rec}}\ge t+d$,
  \begin{equation}\label{eq:sp-onehashbound}
    \norm{(O_R-O_I)\psi}\le2b_I+2d\kappa_{t_{\mathrm{rec}}}\norm{\psi}+2\sqrt{2d/\Ncap}\,\norm{\psi}.
  \end{equation}
\end{lemma}

The proof is in \cref{app:lem:sp-onehash}. It compares the two answer operators on $\psi'=U_{\mathrm{path}}A\psi$ in three steps. The first step bounds the norm on which a response retained in the path work differs from the record of the same cell. To this end we decompress $K$ and $K'$, so that the path circuit reads ordinary tables. At fixed path work the $k\le d$ distinct cells read by the circuit hold definite values, and a repeated read does not increase $k$. When a cell with value $u$ is compressed again, the amplitude of the record $u$ is $1-1/\Ncap$. So, for a unit input, the squared norm on which at least one response differs from its record is at most
\[
  1-(1-1/\Ncap)^{2k}\le 2d/\Ncap.
\]
States with different path work are orthogonal, so these squared norms add. The second step bounds the ideal-bad norm of $\psi'$ by $b_I+d\kappa_{t_{\mathrm{rec}}}\norm{\psi}$, since each of the $d$ queries of the path moves a norm of at most $\kappa_{t_{\mathrm{rec}}}\norm{\psi}$ to bad databases by \eqref{eq:sp-kappa}. The third step considers the ideal-good part of $\psi'$ on which all responses agree with their records. There the retained path is fully recorded, and goodness makes it the unique tail of the final capacity. So the selector answers through $F$ at the input $X$ with head $\mathrm{Hd}$, and the two answer operators agree. Both operators have norm $1$, so their difference on $\psi'$ is at most twice the sum of the two norms bounded above. Finally, $U_{\mathrm{path}}$ commutes with $\cO_{F,X,Y}$, and applying $U_{\mathrm{path}}^{\dagger}$ to both states preserves their distance, including the norm of any workspace that is not returned to zero.

\subsubsection{The consistency bound}

Let $\mathrm{Cons}(q,\ell)$ be the supremum of the advantage in distinguishing two experiments with the same simulated primitive. In the first experiment each construction query is the induced construction query $O_R$ of \cref{def:sp-onehash-ops}. In the second experiment it is the ideal construction query $O_I$. We compare the projected trajectories of the two experiments for $P_I=\Pi_{\mathrm{val}}G_I$, in which the test of goodness acts first. The estimates below assume
\begin{equation}\label{eq:filter-range}
  \eta_t\le1/4,\qquad (1+2\sqrt t)\eta_t\le1/2.
\end{equation}
If one of these conditions fails, then $t^{5/2}\deltasp$ is bounded below by a positive absolute constant. Since $t$ is a fixed constant times $\ell q$, the bound of the next proposition then holds trivially after increasing $C$.

\begin{proposition}\label{prop:sp-consistency}
  For fixed good $\rho$, the simulator is consistent with the clean $\MSp$ circuit for $q$ external
  queries of length at most $\ell$, with advantage
  \begin{equation}\label{eq:sp-consistency}
    \mathrm{Cons}(q,\ell)\le C\,\ell^3q^3\deltasp.
  \end{equation}
\end{proposition}

The proof is in \cref{app:prop:sp-consistency}. It takes the uniform record bound $t=C_4\ell q$. The projected steps are the ends of the queries to $K$ and $K'$ and the ends of the completed simulated queries to $h$. We apply the test of goodness only after the selector has finished its answer, because the completed query $S_z$ commutes with $G_I$ (\cref{sec:sp-simulator-def}). For a query to $K$ or $K'$ the recurrence is the one in the proof of \cref{prop:sp-primitive}. For a query to $h$, let $\zeta$ be the incoming valid vector, with ideal-bad norm $b_*$. We bound the invalid part of $S_zG_I\zeta$. We set $\xi=\Pi_{\mathrm{val}}G_I\zeta$. By \cref{lem:sp-valid-good}, both $\norm{G_I\zeta-\xi}$ and the ideal-bad norm of $\xi$ are at most $\eta_t b_*$. We apply \cref{lem:sp-h-validity} to $\xi$ and add $\norm{G_I\zeta-\xi}$. This bounds the invalid part by $\gamma_t+(1+2\sqrt t)\eta_t b_*$. By \eqref{eq:filter-range} the coefficient of $b_*$ is at most $1/2$. So, by induction, the retained ideal-bad norm is at most $2(\kappa_t+\gamma_t)$ and each discarded part has norm at most $4(\kappa_t+\gamma_t)$. The discarded parts are added to the distance. At a construction query we add the bound of \cref{lem:sp-onehash} and the discarded parts of the $O(\ell)$ steps of the induced construction query. Summing over all steps gives \eqref{eq:sp-consistency}.

\subsection{Proof of \texorpdfstring{\cref{thm:sp-single,thm:sp-xof}}{Theorems 1 and 2}}\label{sec:sp-proofs}
We now have bounds for the two changes of experiment in \cref{fig:ov-structure}. Adding them gives a bound for the overwrite sponge. To finish the proof we must account for the simulator's auxiliary permutation and the change back to ordinary message blocks. The last step uses the single-output theorem to answer the padded sponge with several output blocks.

\subsubsection{The overwrite sponge}\label{sec:sp-msp-theorem}

\Cref{tab:sp-msp-hybrids} lists the steps of the next proof, for a $q$-query distinguisher with
construction inputs of at most $\ell$ blocks. The simulator answers $\rho^{\pm1}$ with its auxiliary
permutation, which in these experiments is the same $\rho$. The indented rows are the per-step costs
inside a transition, with $t=O(\ell q)$ the uniform record bound; summing them over the at most
$O(\ell q)$ primitive steps and $q$ construction queries gives the cost of the transition.

\begin{proposition}\label{prop:sp-msp}
  In the decomposed-permutation model with random $\rho$,
  \begin{equation}\label{eq:sp-MSp}
    \Adv{qindiff}{\MSp}(q,\ell)\le C\,\ell^3q^3\deltasp+C\,2^{-b}.
  \end{equation}
\end{proposition}

\begin{table}[t]
  \centering\small
  \caption{Steps of the proof of \cref{prop:sp-msp}. The rows are explained in
    \cref{sec:sp-msp-theorem}.}
  \label{tab:sp-msp-hybrids}
  \begin{tabular}{@{}lll@{}}
    \toprule
    Transition & Cost & Bound \\
    \midrule
    fix a good $\rho$ (average over $\rho$ at the end) & $O(2^{-b})$ & \cref{lem:sp-perm} \\
    $(h,k,k',\rho^{\pm1},\MSp)\to(\Sim,\MSp^{\Sim})$, at $n=O(\ell q)$ & $O(\ell^3q^3\deltasp)$ & \cref{prop:sp-primitive} \\
    \quad per query to $k$ or $k'$, through $J$ & $O(t^{3/2}\deltasp)$ & \cref{lem:sp-k-intertwine} \\
    \quad per query to $h$, through $J$ & $O(t^2\deltasp)$ & \cref{lem:sp-h-intertwine} \\
    \quad per application of $P_R=\Pi_{\mathrm{val}}G_R$ & $O(\kappa_t)$ & \eqref{eq:sp-kappa}, \cref{lem:sp-valid-good} \\
    $(\Sim,\MSp^{\Sim})\to(\Sim,F)$ & $\mathrm{Cons}(q,\ell)=O(\ell^3q^3\deltasp)$ & \cref{prop:sp-consistency} \\
    \quad per application of $P_I=\Pi_{\mathrm{val}}G_I$ & $O(\kappa_t+\gamma_t)$ & \cref{lem:sp-valid-good,lem:sp-h-validity} \\
    \quad per construction query & $O(\ell(\kappa_t+\gamma_t)+\sqrt{\ell/\Ncap})$ & \cref{lem:sp-onehash}, \eqref{eq:sp-hashdist} \\
    \bottomrule
  \end{tabular}
\end{table}

\begin{proof}
  We compare the real interfaces $(h,k,k',\rho^{\pm1},\MSp)$ with $(\Sim,\MSp^{\Sim})$, and then $(\Sim,\MSp^{\Sim})$ with $(\Sim,F)$. Here $\Sim$ answers $\rho^{\pm1}$ with its auxiliary permutation, which is the same fixed $\rho$. In the first comparison the distinguisher evaluates each construction query of length $\ell$ through $O(\ell)$ primitive queries, using the exact clean circuit. So \cref{prop:sp-primitive} is applied at $n=O(\ell q)$ in place of $q$, and this costs $O(\ell^3q^3\deltasp)$. The second comparison is \cref{prop:sp-consistency}. The intermediate experiment must be the same in the two comparisons, including the induced circuit and its private workspace. When the primitives are true random functions, that circuit is exactly the ordinary $\MSp$ XOR oracle. With a stateful simulator it is the induced construction circuit of \cref{def:sp-onehash-ops}.

  The bounds hold uniformly for each good fixed $\rho$. Averaging over $\rho$ and adding the
  probability of the bad event from \cref{lem:sp-perm} gives \eqref{eq:sp-MSp}.
\end{proof}

\subsubsection{Efficient simulation of the auxiliary permutation}\label{sec:sp-interfaces}\label{sec:sp-efficiency}

Up to this point the ideal simulator uses a truly random auxiliary permutation $\rho$. Its database
exploration and compressed-function operations are otherwise efficient. For the auxiliary
permutation we use the following implementation guarantee of Carolan and
Majenz~\cite[\S3.3 and Cor.~4.3]{CM26}; see also \cref{sec:prelim:compressed}.

\begin{theorem}\label{thm:sp-cpo}
  There is an efficiently implementable forward/inverse compressed permutation oracle on a domain of
  size $D$ such that an arbitrary quantum algorithm making $p$ queries distinguishes it from a uniform
  permutation with advantage
  \begin{equation}\label{eq:sp-CPO}
    O\bigl(p/\sqrt D+p^2/D\bigr)
  \end{equation}
  in the regime $p=o(\sqrt D)$, with the trivial cap outside that regime. Coherent choices of direction
  are allowed.
\end{theorem}

The bound \eqref{eq:sp-CPO} is the small-query consequence of \cite[Cor.~4.3]{CM26}, and efficiency
is established in \cite[\S3.3]{CM26}. The standard XOR query convention and the permutation-query
convention of \cite{CM26} differ by a constant number of queries.

\paragraph{Replacing the auxiliary permutation.} True $\rho$ is retained throughout the structural
and counting proofs. Only after \eqref{eq:sp-MSp} is proved are the simulator's oracle queries to
$\rho$ and $\rho^{-1}$ replaced by the oracle of \cref{thm:sp-cpo}, with its memory isolated from
the rest of the simulator. In particular, the simulator never interprets this memory as a classical
permutation table.

If the simulator receives $t_{\mathrm{sim}}$ primitive queries, its $K,K'$ databases have size at most
$t_{\mathrm{sim}}$. The reversible exploration in each query to $h$ uses $O(t_{\mathrm{sim}}^2)$
evaluations of $\rho$; a query to $k$ or $k'$ uses none, apart from constantly many queries when a full
$\pi$ interface is implemented. Consequently the total number of auxiliary-permutation queries is
\begin{equation}\label{eq:sp-prho}
  p_\rho=O\bigl((t_{\mathrm{sim}}+1)^3\bigr).
\end{equation}

The replacement is an ordinary exchange of one oracle for another in the ideal experiment that is not conditioned on a
good $\rho$, with the independent random-function ideal oracles treated as side resources. Fixing
those resources, if necessary, gives an arbitrary algorithm as in \eqref{eq:sp-CPO}. The
good-permutation predicate is not transferred to the compressed permutation database, and the
algorithm performing the replacement is given no truth table. At $D=2^b$ the additional error is
\begin{equation}\label{eq:sp-CPOerr}
  O\bigl(t_{\mathrm{sim}}^3 2^{-b/2}+t_{\mathrm{sim}}^6 2^{-b}\bigr).
\end{equation}
Whenever the main bound $t_{\mathrm{sim}}^3\deltasp$ is below a sufficiently small constant,
$t_{\mathrm{sim}}^3\ll2^{b/2}$ and \eqref{eq:sp-CPOerr} is $O(t_{\mathrm{sim}}^3\deltasp)$, since
$\deltasp\ge2^{-m/2}$ and $m\le b$. In the other regime the main bound is capped at $1$. The
efficient implementation therefore does not weaken the exponent.

The database $F$ of the ideal function is inaccessible to the simulator: its queries to $F$ are ordinary
black-box queries. The internal simulation of $K,K',H$ and the reversible exploration run in time and
storage polynomial in $t_{\mathrm{sim}}$, $b$ and the maximum input length. The operators $R_p$,
$A_z$ and $J$ are used only in the comparison and are never computed by the simulator, so the finite
domain cutoffs used for them impose no exponential implementation cost. This establishes efficiency
of the simulator, relative to \cref{thm:sp-cpo}.

\subsubsection{A single output block}\label{sec:sp-hybrid}

For an ordinary input of $\ell$ blocks we pay twice for length. Each ordinary query becomes $O(\ell)$ overwrite queries, and each of these can itself have length $\ell$. \Cref{tab:sp-ordinary-hybrids} separates the two costs. Above the middle rule it reduces a
$q$-query distinguisher with construction inputs of at most $\ell$ blocks against the ordinary sponge
(\cref{thm:sp-single}) to $\MSp$; below it, padded inputs of at most $\bar\ell$ blocks with $s$
output blocks are reduced to single-output queries (\cref{thm:sp-xof}, \cref{sec:sp-squeezing}).

\begin{table}[t]
  \centering\small
  \caption{Reduction from the ordinary sponge to $\MSp$. The rows are explained in
    \cref{sec:sp-hybrid}.}
  \label{tab:sp-ordinary-hybrids}
  \begin{tabular}{@{}lll@{}}
    \toprule
    Transition & Cost & Bound \\
    \midrule
    $(\Sp,\pi^{\pm1})\to$ circuit of \eqref{eq:sp-triangular} on $\MSp$, with $\pi$ as in \eqref{eq:sp-decomp} & exact, $O(\ell q)$ queries & \cref{sec:sp-triangular-section} \\
    real $\MSp$ experiment $\to$ $(\Sim^g,T(g))$ & $O(\ell^6q^3\deltasp+2^{-b})$ & \cref{prop:sp-msp} \\
    $(\Sim^g,T(g))\to(\Sim^{T^{-1}(f)},f)$ & exact & \cref{sec:sp-triangular-section,sec:sp-hybrid} \\
    auxiliary $\rho\to$ compressed permutation oracle & absorbed, $p_\rho=O((\ell^2q)^3)$ & \cref{thm:sp-cpo}, \eqref{eq:sp-CPOerr} \\
    \midrule
    Up to $s$ blocks on $\PAD(x)$ $\to$ $O(s)$ single-output queries & exact, $O(sq)$ queries & \eqref{eq:sp-pad}, \cref{sec:sp-squeezing} \\
    single-output sponge with $q\to O(sq)$, $\ell\to\bar\ell$ & $O(\bar\ell^6s^3q^3\deltasp+2^{-b})$ & \cref{thm:sp-single} \\
    \bottomrule
  \end{tabular}
\end{table}

\begin{proof}[Proof of \cref{thm:sp-single}]
  We begin with a $q$-query distinguisher against the ordinary sponge with inputs of at most $\ell$ blocks. We replace its construction queries by the $O(\ell)$-query circuit of \eqref{eq:sp-triangular} on an $\MSp$ interface. When the primitive is a true permutation this change is exact, by \cref{sec:sp-triangular-section}. The resulting distinguisher makes $O(\ell q)$ primitive and $\MSp$ queries and has maximum $\MSp$ input length $\ell$.

  We apply \eqref{eq:sp-MSp} at this query budget. In the ideal experiment the distinguisher receives the simulator $\Sim^g$ and the construction $T(g)$. We express this joint distribution through $f=T(g)$, which is a uniform random function, and we let the final simulator implement $\Sim^{T^{-1}(f)}$ by the circuit of \eqref{eq:sp-inverse}. By \cref{sec:sp-triangular-section} this is the same ideal experiment, so the change is exact. A simulated query to $h$ may request an input of $g$ longer than the external
  construction length; such a tail has length bounded by the simulator's database size, so this circuit
  remains polynomial-time. These internal ideal-function queries are not queries to $\rho$ and do not
  contribute to \eqref{eq:sp-prho}. With $q$ replaced by $O(\ell q)$, \eqref{eq:sp-MSp} gives
  \begin{equation}\label{eq:sp-ordinary}
    O\bigl(\ell^6q^3\deltasp+2^{-b}\bigr).
  \end{equation}
  Implementing $\pi,\pi^{-1}$ by \eqref{eq:sp-decomp} costs constantly many queries to $h,k,k',\rho$.
  Conversely, the final simulator answers the original interfaces by the same composition, now using
  its simulated functions and auxiliary permutation. For the replacement of \cref{sec:sp-efficiency},
  $p_\rho=O((\ell^2q)^3)$, conservatively, since this bounds all primitive queries in the reduction. The
  resulting error is absorbed by \eqref{eq:sp-ordinary} in the nontrivial regime, and by the cap $1$
  otherwise. This proves \eqref{eq:sp-single}.
\end{proof}

\begin{remark}
  A stateful simulator need not make its $\pi^{-1}$ interface the exact algebraic inverse of its $\pi$
  interface outside the good and valid subspace. The proof compares the prescribed circuits with the
  actual forward and inverse oracles and bounds the discrepancy; it assumes no exact functional
  behaviour of the simulator.
\end{remark}

\subsubsection{Padded inputs and several output blocks}\label{sec:sp-squeezing}

The single-output result lets us ask for the rate after any nonempty sequence of blocks. We use it once for each output block. The question for the simulator is how to recognise which of these sequences represents a padded message followed by squeezing steps. This is where we use the efficient inverse in \cref{thm:sp-xof}. The reduction follows Alagic et al.~\cite[Claim~III.15; full version, Claim~3.15]{ACMT25}.
\begin{proof}[Proof of \cref{thm:sp-xof}]
  For a true permutation, the $j$-th $r$-bit
  squeezing block on padded input $\PAD(x)$, with $j$ starting at $0$, is the single-output sponge on
  $\PAD(x)\Vert0^{rj}$. Appending a zero rate block leaves the rate unchanged before the next
  permutation, exactly as a squeezing step does.

  By injectivity of \eqref{eq:sp-pad}, distinct pairs $(x,j)$ ask for distinct single-output
  ideal-function values. Their independent uniform $r$-bit values therefore form exactly a random
  infinite-output function with consistent prefixes. The usual padding ending in a nonzero final block
  has this property, provided the original padded encoding is injective; efficient decoding of the
  padding gives the required inverse on the image.

  The reduction answers a query for up to $s$ blocks as follows. For a complete block, it queries the corresponding string directly into the appropriate output slot. For a truncated last block, it evaluates into scratch, copies the requested bits and reverses the evaluation. Queries on inactive slots use a uniform XOR target. This gives a fixed schedule of $O(s)$ queries, also for a superposition of lengths. Every active string has at most $\bar\ell$ blocks. Substituting $O(sq)$ and $\bar\ell$ for $q$ and $\ell$ in \cref{thm:sp-single} gives \eqref{eq:sp-xof}.

  To implement the final simulator using only the XOF ideal oracle, expose a virtual single-output $f$
  on block strings. On an input in the image of \eqref{eq:sp-pad}, retrieve the corresponding block of
  the XOF response; on other block strings, use an independent compressed random function. Since the
  image map is injective, this has exactly the required random-function distribution. Membership,
  inversion and the required output length are computable in polynomial time for the specified padding
  and the finite input lengths generated by the simulator. The auxiliary empty input belongs to the
  independently simulated portion. If the ideal output interface is capped, extend the labels beyond the cap independently, retaining the same extension on later queries.
\end{proof}

\section{Proof for Duplex transcripts}\label{sec:transcript}
The sponge circuit of \cref{sec:sp-main} computes the first rate output in order to form the second input. It then erases that output. A Duplex transcript asks us to return it. To prove \cref{thm:transcript}, we show that every intermediate output can be added to the response before the same circuit is reversed. We then check that a common prefix receives the same ideal label in every transcript.

\subsection{Structure of the proof}\label{sec:tr-structure}
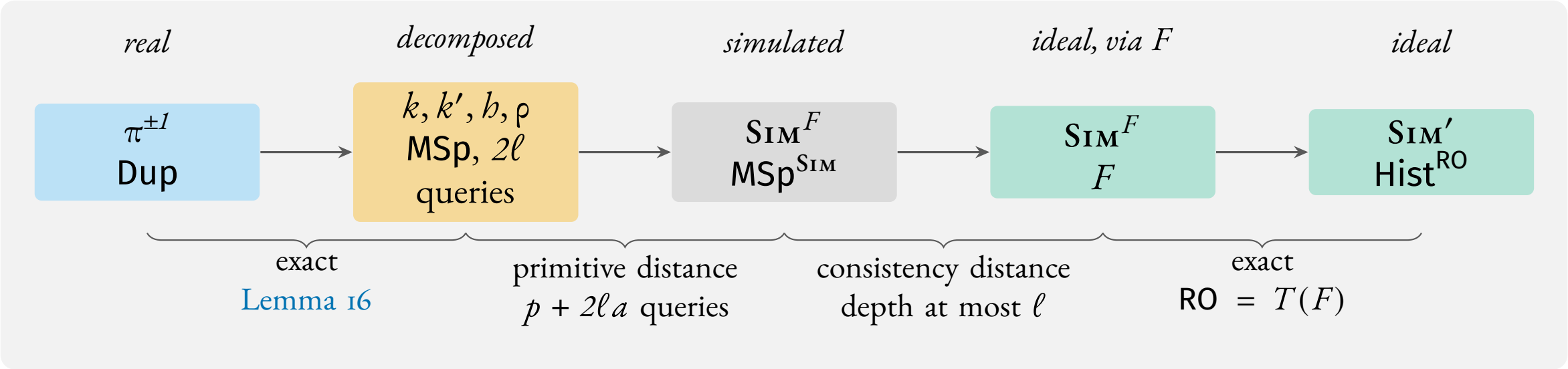
\begin{figure}[htbp]
  \centering
  \begin{tikzpicture}[sfig]
    \path[use as bounding box] (0,-1.4) rectangle (\linewidth,2.25);
    \fill[panel] (0,-1.4) rectangle (\linewidth,2.25);
    \tikzset{exp/.style={rd,text width=2.05cm,minimum height=11mm},
      steplab/.style={lab,below=4pt,align=center,text width=2.9cm}}
    \foreach \i/\x/\t/\s/\c in {1/1.45/real/perm/{$\pi^{\pm1}$\\$\Dup$},
      2/4.6/decomposed/func/{$k,k',h,\rho$\\$\MSp$, $2\ell$ queries},
      3/7.75/simulated/view/{$\Sim^F$\\$\MSp^{\Sim}$},
      4/10.9/{ideal, via $F$}/ideal/{$\Sim^F$\\$F$},
      5/14.05/ideal/ideal/{$\Sim'$\\$\Hist^{\RO}$}}{
    \node[exp,\s] (e\i) at (\x,.75) {\c};
    \node[lab,font=\footnotesize\itshape] at (\x,1.85) {\t};}
    \foreach \i/\j/\l in {1/2/{exact\\\cref{lem:vector}},
    2/3/{primitive distance\\$p+2\ell a$ queries},
      3/4/{consistency distance\\depth at most $\ell$},
    4/5/{exact\\$\RO=T(F)$}}{
    \draw[wire] (e\i) -- (e\j);
    \draw[brace] (e\j.south|-0,-.05) -- (e\i.south|-0,-.05) node[midway,steplab] {\l};}
  \end{tikzpicture}
  \caption[Chain of experiments for transcripts]{The chain of experiments for transcripts. The construction in the middle three experiments is the circuit of \cref{lem:vector} on the overwrite sponge, so the two distances are those of \cref{prop:sp-msp} with $p+2\ell a$ queries of depth at most $\ell$.}\label{fig:tr-structure}
\end{figure}

Only the construction circuit changes in the chain of experiments of \cref{fig:tr-structure}. We use the following three properties of the circuit:
\begin{enumerate}
  \item A circuit with $2\ell$ queries to an overwrite function $g$ returns the outputs of $T(g)$ at all prefixes of a path of depth at most $\ell$ (\cref{lem:vector}). For $g=\MSp^\pi$ it implements the real transcript oracle exactly.
  \item The middle steps of the chain are those of the overwrite sponge, with $p+2\ell a$ queries of depth at most $\ell$ (\cref{prop:sp-msp}). For uniform $g$, the triangular transformation turns $g$ into the uniform tree of labels $\RO=T(g)$, and the simulator uses $g=T^{-1}(\RO)$ (\cref{sec:sp-triangular-section}).
  \item Restricted transcripts, which ask for the last output only, for part of each output, or for inputs of variable length, use the same computation with additional controls (\cref{sec:tr-restrictions}).
\end{enumerate}
Every input is a full rate block, even if it is zero. In the proof for several output blocks we had to distinguish a zero block used for squeezing from a zero block in an input. Here there is only one interpretation: a zero block advances the path by one step.

\subsection{All prefixes in one computation}\label{sec:tr-vector}
For two input blocks the circuit has to keep $v_1$ in order to undo the addition that formed $\sigma_2$. So immediately after computing $v_2$, it still has both $v_1$ and $v_2$ (\cref{fig:transcript}). For a general overwrite function $g$, the same argument applies at every depth. The triangular transformation $T$ of \cref{def:sp-triangular} gives $v_i=g(\sigma_{\le i})$, with $\sigma_1=X_1$ and $\sigma_i=X_i\oplus v_{i-1}$ for $i>1$. We use a separate response slot for each $v_i$ so that the additions leave all these values available for reversal.
\begin{figure}[htbp]
  \centering
  \begin{tikzpicture}[sfig,x=1.25cm]
    \path[use as bounding box] (0,-.95) rectangle (\linewidth,4.75);
    \fill[panel] (0,-.95) rectangle (\linewidth,4.75);
    \foreach \n/\y/\l in {X1/4.2/{$X_1=\sigma_1$},X2/3.6/{$X_2$},v1/2.8/{$v_1$},u2/2.2/{$\sigma_2$},v2/1.6/{$v_2$},s1/.8/{slot $1$},s2/.2/{slot $2$}}{
    \node[anchor=east,lab] at (1.0,\y) {\l};
    \draw[line] (1.0,\y) -- (11.4,\y);
    \coordinate (\n) at (0,\y);}
    \draw[wire] (11.4,.2) -- (11.7,.2);
    \draw[wire] (11.4,.8) -- (11.7,.8);
    \newcommand{\gq}[4]{\foreach \c in {#2}{\node[dot] at (#1,\c) {};}
      \draw[line] (#1,{max(#2)}) -- (#1,#3);
      \node[func,inner sep=1.5pt] at (#1,#3) {#4};}
    \newcommand{\cx}[3]{\node[dot] at (#1,#2) {};
      \draw[line] (#1,#2) -- (#1,#3);
      \node[add] at (#1,#3) {\plus};}
    \gq{2.1}{4.2}{2.8}{$g(\sigma_1)$}
    \cx{3.2}{3.6}{2.2}\cx{3.7}{2.8}{2.2}
    \gq{4.9}{4.2,2.2}{1.6}{$g(\sigma_1\sigma_2)$}
    \cx{6.1}{2.8}{.8}\cx{6.6}{1.6}{.2}
    \gq{7.8}{4.2,2.2}{1.6}{$g(\sigma_1\sigma_2)$}
    \cx{9.0}{2.8}{2.2}\cx{9.5}{3.6}{2.2}
    \gq{10.6}{4.2}{2.8}{$g(\sigma_1)$}
    \draw[brace] (5.4,-.1) -- (1.6,-.1) node[midway,lab,below=3pt] {compute};
    \draw[brace] (6.85,-.1) -- (5.85,-.1) node[midway,lab,below=3pt] {add};
    \draw[brace] (11.1,-.1) -- (7.3,-.1) node[midway,lab,below=3pt] {uncompute};
  \end{tikzpicture}
  \caption[Computation of all prefix outputs as a circuit]{The computation of \cref{lem:vector} for two blocks, as a circuit on its registers. It computes $v_1=g(\sigma_1)$ and $\sigma_2=X_2\oplus v_1$, then $v_2=g(\sigma_1\sigma_2)$, adds both outputs to their response slots, and reverses the computation. A dot marks a register that is read; a box or an adder marks the register that receives the result. The four queries to $g$ are the $2\ell$ queries of the lemma for $\ell=2$.}\label{fig:transcript}
\end{figure}
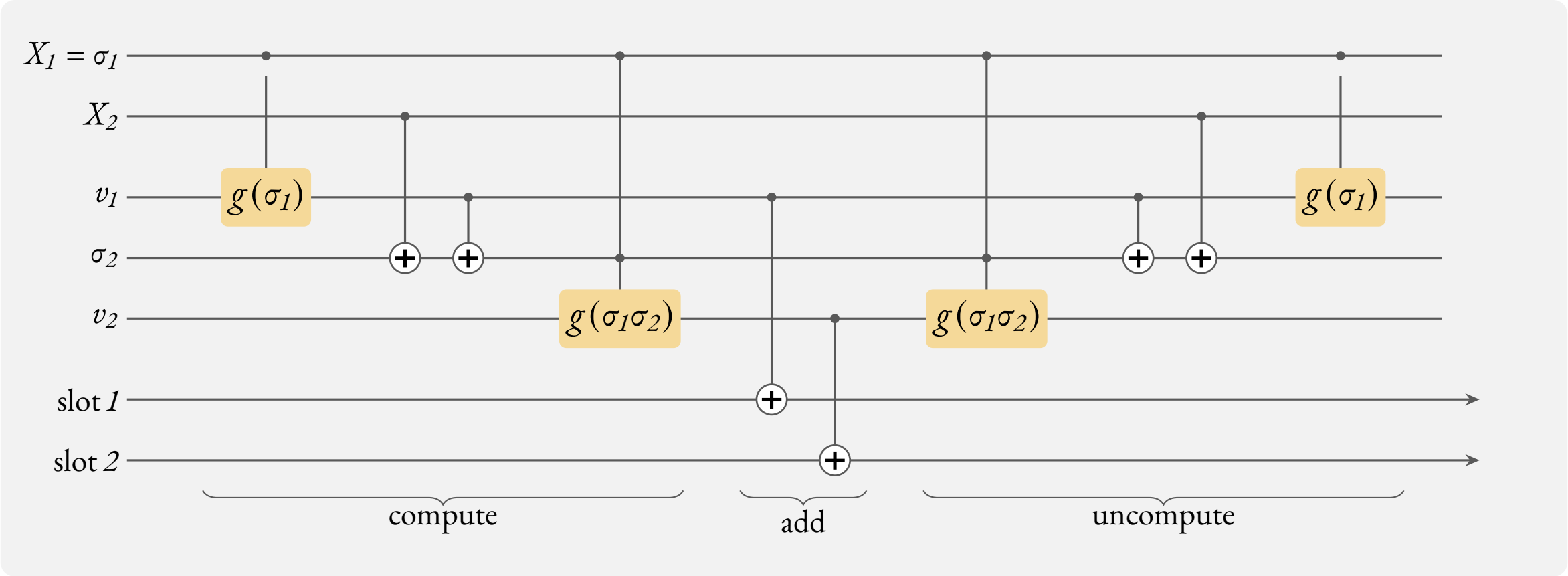
\begin{lemma}\label{lem:vector}
  For a function $g$ on nonempty block strings, $2\ell$ XOR queries to $g$ suffice for a clean XOR query returning all prefixes of $T(g)$ through depth $\ell$.
\end{lemma}
\begin{proof}
  Keep the input unchanged and put $v_0=0^r$. In fresh registers compute $\sigma_i=X_i\oplus v_{i-1}$ and $v_i=g(\sigma_{\le i})$. By \eqref{eq:sp-triangular}, $v_i=T(g)(X_{\le i})$. Add every active $v_i$ to its own response slot. Reverse the computation in decreasing order of $i$, using one query to erase each $v_i$ and then cancelling $\sigma_i$ with the still available $X_i,v_{i-1}$. Inactive slots use a fixed nonempty input and keep the answer until reversal. The length register controls the additions and remains unchanged. All work is blank at the end on every basis input, so the identity also holds with an arbitrary reference system.
\end{proof}

\subsection{Restricted transcripts}\label{sec:tr-restrictions}
Which outputs the caller reads and which outputs the circuit needs are different questions. We can omit an addition to the response without omitting the corresponding absorption step. For an endpoint query add only the last active value. For a query asking for $t_i$ bits at depth $i$, add only the first $t_i$ bits to the corresponding slot. In both cases the computation of $v_{i+1}$ uses the full $v_i$, and even a query with $t_i=0$ advances the path. These controls can be in superposition, because they leave the work to be reversed unchanged.

\begin{figure}[htbp]
  \centering
  \begin{tikzpicture}[sfig]
    \path[use as bounding box] (0,-.3) rectangle (\linewidth,2.35);
    \fill[panel] (0,-.3) rectangle (\linewidth,2.35);
    \newcommand{\seg}[5]{\fill[#4] (#1,#3) rectangle (#2,#3+.55);
      \node[font=\small] at ({(#1+#2)/2},#3+.275) {#5};}
    \node[anchor=east,lab] at (2.7,1.5) {$e(x)$};
    \seg{2.9}{7.3}{1.22}{orangefill}{$x$}\seg{7.35}{7.85}{1.22}{markfill}{$1$}
    \seg{7.9}{12.0}{1.22}{greyfill}{$0^{r-|x|-2}$}\seg{12.05}{12.55}{1.22}{markfill}{$1$}
    \node[anchor=east,lab] at (2.7,.3) {$e(\varepsilon)$};
    \seg{2.9}{3.4}{.02}{markfill}{$1$}\seg{3.45}{12.0}{.02}{greyfill}{$0^{r-2}$}\seg{12.05}{12.55}{.02}{markfill}{$1$}
    \draw[brace] (2.9,1.85) -- (12.55,1.85) node[midway,lab,above=3pt] {$r$ bits};
  \end{tikzpicture}
  \caption[Encoding of a short input into one rate block]{The encoding of an input $x$ of at most $r-2$ bits into one rate block. The final bit is $1$, and the last $1$ before it is the delimiter that ends $x$. The empty input becomes a nonzero block, so it still represents one call.}\label{fig:tr-encoding}
\end{figure}
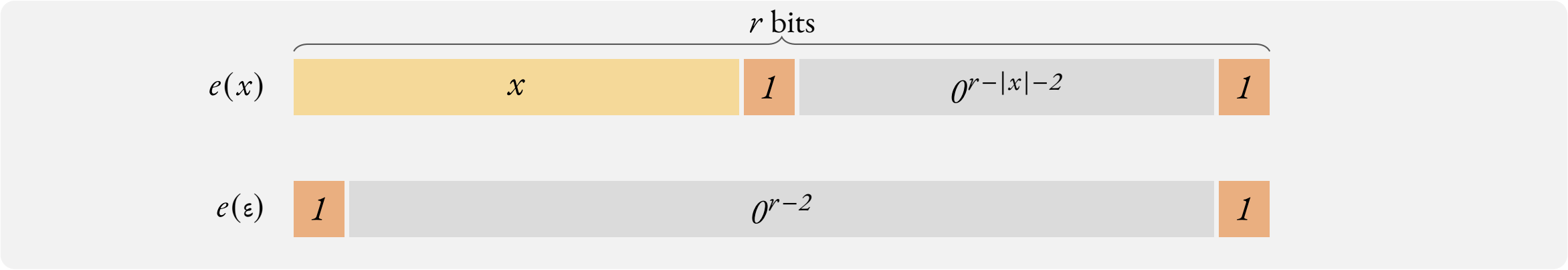

For variable-length inputs of at most $r-2$ bits, $r\ge2$, one may instead use the encoding $e(x)=x\Vert1\Vert0^{r-|x|-2}\Vert1$ (\cref{fig:tr-encoding}). The last $1$ before the final bit locates the delimiter. In particular $e(\varepsilon)$ represents one query and is distinct from an empty history. The map $E$ that concatenates the encoded blocks has an efficient inverse on its image and preserves every prefix.

To apply the theorem on this restricted domain, let $\RO_0$ denote the given tree on variable-length inputs. Set $\RO(E(h))=\RO_0(h)$ and use an independent compressed function on the complement of the image. The two domains are disjoint, so the full table has the required distribution. The simulator computes the membership bit and the decoded path reversibly, routes the response to the corresponding function, giving an unused XOR query a uniform target on which addition acts trivially, and then reverses the routing and decoding. This supplies an ordinary query to $\RO$ even if both types of input occur in the same superposition.

\subsection{Proof of \texorpdfstring{\cref{thm:transcript}}{Theorem 3}}\label{sec:tr-proof}
It remains to check the two choices of the table $g$ in \cref{lem:vector}. The real table must give the prescribed outputs, and a uniform table must give the right joint distribution across transcripts.
\begin{proof}[Proof of \cref{thm:transcript}]
  For $g=\MSp^\pi$, the rate at each prefix is precisely the value computed in \cref{lem:vector}. The circuit therefore implements the real transcript oracle. For each of the $a$ transcript queries use $2\ell$ overwrite queries. The $p$ external permutation queries contribute $O(p)$ component queries to the reduction of \cref{prop:sp-msp}. Every overwrite input has length at most $\ell$. Thus the cost of the comparison is $O(\ell^3(p+2\ell a)^3\deltasp+2^{-b})$. For uniform $g$, the transformation in \cref{sec:sp-triangular-section} gives a single uniform table $\RO=T(g)$. In particular two histories sharing a prefix have the same label there. Implement the ideal simulator with $g=T^{-1}(\RO)$ and replace the auxiliary permutation as in \cref{sec:sp-efficiency}. This proves \eqref{eq:transcript}.
\end{proof}

\section{Proof for online Duplex}\label{sec:online}
In \cref{sec:transcript} the circuit could erase the entire path before the next permutation query. Now suppose the caller asks for the output at $A$, queries the permutation and then extends the session by $B$. Recomputing the path $AB$ would charge $A$ a second time. Keeping the computation at $A$ avoids that cost, but the intervening query can change a database record that the first step used. To prove \cref{thm:online} we must compare the saved computation with an ideal service that remembers only the history.

\subsection{Structure of the proof}\label{sec:on-structure}
\begin{figure}[htbp]
  \centering
  \begin{tikzpicture}[sfig]
    \path[use as bounding box] (0,-1.25) rectangle (\linewidth,3.05);
    \fill[panel] (0,-1.25) rectangle (\linewidth,3.05);
    \tikzset{exp/.style={rd,text width=1.95cm,minimum height=11mm}}
    \foreach \i/\x/\t/\s/\c in {1/1.35/real/perm/{$\pi^{\pm1}$\\$\Dup$},
      2/5.3/experiment $\mathsf A$/view/{$\Sim^F$\\work kept},
      4/10.2/experiment $\mathsf B$/view/{$\Sim^F$\\labels of $F$},
      5/14.15/ideal/ideal/{$\Sim'$\\$\ORO^{\RO}$}}{
    \node[exp,\s] (e\i) at (\x,1.6) {\c};
    \node[lab,font=\footnotesize\itshape] at (\x,2.7) {\t};}
    \draw[<->,draw=wirecol,line width=.6pt,dashed] (e2.east) -- node[lab,above] {consistency distance} (e4.west);
    \node[exp,fill=markfill,text width=2.25cm] (m) at (7.75,-.35) {mixed\\reference $\zeta_j$};
    \draw[wire] (e1) -- node[lab,above,align=center] {primitive\\distance} (e2);
    \draw[wire] (e4) -- node[lab,above,align=center] {exact\\$\RO=T(F)$} (e5);
    \draw[wire] (m.west) -| node[lab,left,pos=.8,align=right] {$\keepmap_j$\\\cref{lem:keep}} (e2.south);
    \draw[wire] (m.east) -| node[lab,right,pos=.8,align=left] {$\erasemap_j$\\\cref{lem:erase,lem:fixed}} (e4.south);
  \end{tikzpicture}
  \caption[Structure of the proof for online Duplex]{The structure of the proof for online Duplex. The primitive distance is that of the sponge, with the session circuit as part of the distinguisher. For the consistency distance, experiments $\mathsf A$ and $\mathsf B$ are both compared with the mixed reference, through two different maps on the private registers.}\label{fig:on-structure}
\end{figure}
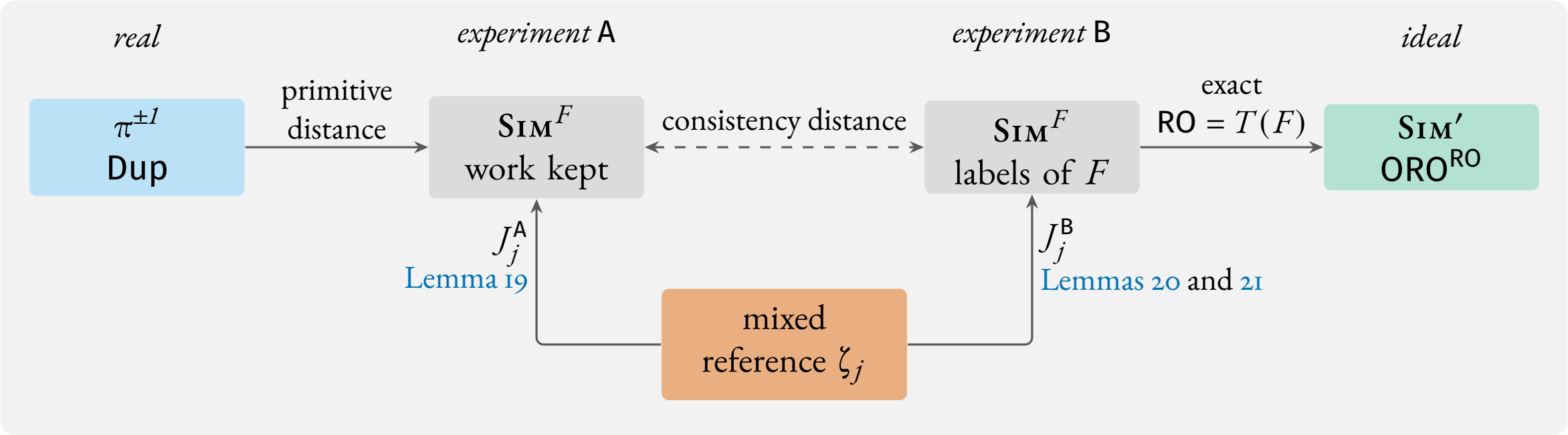

We begin by identifying what a session needs from the previous call. The rate output supplies the mask for the new input, and the capacity supplies the starting point of the next path extension. In a new session both are zero: $v_0=0^r$ and $z_0=0^c$. Given $X_i$, the session computes
\begin{equation}\label{eq:online-step}
  \begin{aligned}
    \sigma_i&=X_i\oplus v_{i-1}, & (x_i,w_i)&=\rho(\sigma_i,z_{i-1}\oplus k(\sigma_i)),\\
    z_i&=w_i\oplus k'(x_i), &v_i&=x_i\oplus h(z_i).
  \end{aligned}
\end{equation}
The session returns $v_i$. By \cref{def:sp-decomp} this computes \eqref{eq:absorb}. Each update reads $k,k',h$ once each. We fix a good $\rho$ as in \cref{lem:sp-perm}. We put $q=p+a$ and take a common bound $t=C_0'(q+1)$ on the number of records per function, where $C_0'$ is a sufficiently large absolute constant.
To separate the primitive distance from the consistency distance, we change the session service in two steps. First we keep \eqref{eq:online-step} and simulate its component queries. Then we replace the computation of the answer by a single ideal label.
\begin{definition}[Online experiments]\label{def:online-worlds}
  In experiment $\mathsf A$ the public permutation is implemented by the simulator of \cref{def:sp-simulator} and $\rho$, and the session circuit uses these same simulated components in \eqref{eq:online-step}. It retains its intermediate path work. Experiment $\mathsf B$ uses the same simulator. It stores the overwritten history $\sigma_{\le i}$ and returns $F(\sigma_{\le i})$, where $F$ is the simulator's ideal overwrite function. We use $F$ also for its database. Both experiments return classical answers.
\end{definition}
The primitive distance from the real service to $\mathsf A$ follows from \cref{prop:sp-primitive}. This comparison treats the entire session circuit, including its retained responses, as part of the distinguisher. The circuit costs a constant number of primitive queries per new block. We keep the same circuit in $\mathsf A$, even if a subsequent external query changes a cell that the circuit read earlier. For the consistency distance from $\mathsf A$ to $\mathsf B$, we use a common sequence of vectors $\zeta_j$, called the \emph{mixed reference}. We keep its intermediate responses in one comparison and erase them in the other (\cref{fig:on-structure}). The argument has four parts:
\begin{enumerate}
  \item The cells read by the sessions are counted once per distinct prefix and once per distinct block, at most $2a$ in all (\cref{sec:on-paths}, \cref{lem:alias}).
  \item The mixed reference leaves these cells decompressed and keeps copies of their values; its projections discard $O(\kappa_t+\gamma_t)$ per step (\cref{sec:on-mixed}, \cref{lem:mixed-loss}).
  \item Keeping the copies compares the mixed reference with $\mathsf A$, and erasing them compares it with $\mathsf B$. The erasure turns into the rotations of \cref{sec:sp-comparison}, scheduled by the histories of the sessions (\cref{sec:on-maps}, \cref{lem:keep,lem:erase,lem:fixed}).
  \item Each step costs $O(t^2\deltasp)$ in both comparisons, which gives \cref{thm:online} after $O(p+a)$ steps (\cref{sec:on-proof}).
\end{enumerate}
\subsection{Paths of concurrent sessions}\label{sec:on-paths}
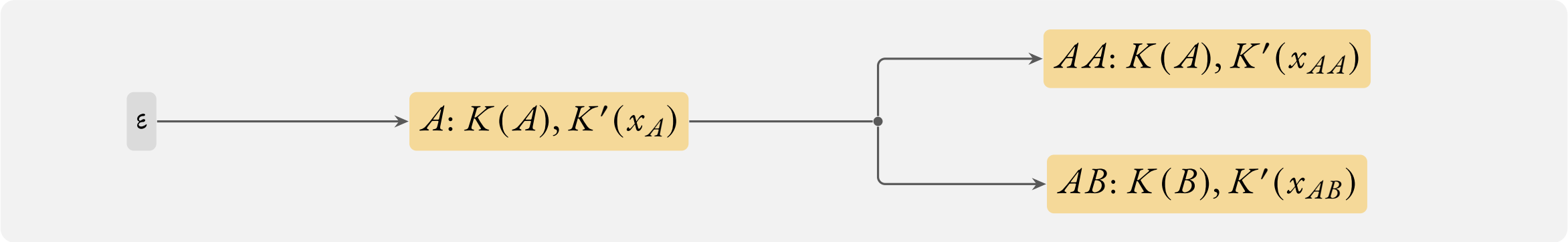
\begin{figure}[htbp]
  \centering
  \begin{tikzpicture}[sfig,x=\linewidth]
    \path[use as bounding box] (0,0) rectangle (1,2.4);
    \fill[panel] (0,0) rectangle (1,2.4);
    \node[view] (root) at (.09,1.2) {$\varepsilon$};
    \node[func] (a) at (.35,1.2) {$A$: $K(A),K'(x_A)$};
    \node[func] (b) at (.77,1.82) {$AA$: $K(A),K'(x_{AA})$};
    \node[func] (c) at (.77,.58) {$AB$: $K(B),K'(x_{AB})$};
    \node[dot] (s) at (.56,1.2) {};
    \draw[wire] (root) -- (a);
    \draw[line] (a) -- (s);
    \draw[wire] (s) |- (b);
    \draw[wire] (s) |- (c);
  \end{tikzpicture}
  \caption[Distinct overwritten prefixes of three sessions]{Distinct overwritten prefixes of three sessions. The cells in \cref{def:pins} count once even when the visit repeats.}\label{fig:prefixes}
\end{figure}

Suppose two sessions both start with the same overwritten block $A$. To reconstruct the two calls we need both visits in their original order. To change the representation of $K(A)$ we need just one cell. If the next overwritten block of the first session is again $A$, the computation reads $K(A)$ a third time, now from a different predecessor capacity on a good database. We therefore distinguish the log of calls, the work retained from those calls and the set of distinct cells read.
\begin{definition}[Session log and path work]\label{def:log}
  The private log $\Lambda$ retains classical calls in order, their session identifiers, inputs, overwritten blocks and returned answers. It includes the step reached by an unfinished operation. The path work $w$ consists of the addresses, responses of $K,K'$, intermediate pairs and capacities computed so far. It uses separate slots for different visits. At fixed log and fixed tables this work is a deterministic function of $K,K'$ and $\rho$. The returned rates are in the log, outside $w$.
\end{definition}
\begin{definition}[Pinned cells]\label{def:pins}
  Write $\pin(w)$ for the set of distinct pairs of table name and address already read by the session path computations. We call them \emph{pinned} and all remaining cells \emph{free}. We call the work consistent if each pinned cell contains a defined value equal to every recorded response at that cell and all the intervening arithmetic agrees with \eqref{eq:online-step} for the logged overwrite inputs. All unfilled slots are blank. Cells of $H,F$ are free.
\end{definition}
For example, consider sessions with overwrite inputs $AA,AB,AA$. The six visits read the two distinct $K$ cells at $A,B$. The distinct nonempty prefixes are $A,AA,AB$. On weakly good databases the corresponding three $K'$ cells are distinct. The two occurrences of $AA$ use the same cells. Altogether there are $12$ reads but only $5$ distinct cells. The path work retains the $12$ responses. The change of representation acts on the $5$ cells once each. \Cref{fig:prefixes} gives the addresses.
\begin{lemma}\label{lem:alias}
  At a completed call with consistent work on $G_W$, two nonempty visited prefixes use the same last $K'$ cell exactly when the prefixes agree. For the sets $\mathcal P_\Lambda$ of distinct nonempty prefixes and $\mathcal A_\Lambda$ of distinct overwritten blocks, $|\pin(w)|=|\mathcal P_\Lambda|+|\mathcal A_\Lambda|\le2a$. The upper bound holds even off $G_W$.
\end{lemma}
The proof is in \cref{app:paths}. Suppose that two visited prefixes use the same last $K'$ cell $x$. This cell is occupied, and on $G_W$ only one intermediate pair has the rate $x$. Inverting $\rho$ on this pair gives the last block and the preceding capacity, which are therefore the same for the two prefixes. On $G_W$ the preceding capacity has a unique tail, so the two prefixes agree. Thus the pinned cells of $K'$ correspond to the distinct nonempty prefixes, and the pinned cells of $K$ to the distinct blocks. Each call adds at most one prefix and at most one block, which gives the bound $2a$. Outside $G_W$ the bound holds because each call reads two cells. We use the equality in \cref{lem:alias} only at the end of a completed call and on $G_W$. Within a call, after the first read of a new block, the $K$ cell can already be pinned while the corresponding $K'$ cell has not yet been read. At such a step we use the set of actual visits.
\subsection{The mixed reference}\label{sec:on-mixed}
\begin{figure}[htbp]
  \centering
  \begin{tikzpicture}[sfig]
    \path[use as bounding box] (0,-.25) rectangle (\linewidth,4.55);
    \fill[panel] (0,-.25) rectangle (\linewidth,4.55);
    \tikzset{op/.style={rd,minimum width=14mm,minimum height=5.2mm,inner sep=1pt,font=\footnotesize},
      pin/.style={op,fill=markfill},free/.style={op,fill=greyfill},hd/.style={lab,align=center}}
    \def\xs{{0,3.6,6.0,8.4,10.8,13.2}}
    \foreach \i/\t in {1/{session 1\\$\mathsf{init}(A)$},2/{external\\query $k'(x_A)$},3/{external\\query $k(u)$},4/{session 2\\$\mathsf{init}(A)$},5/{session 1\\$\mathsf{next}(B)$}}{
      \pgfmathsetmacro\x{\xs[\i]}\node[hd] at (\x,3.85) {\t};}
      \foreach \r/\y/\l in {1/3.0/{$K(A)$},2/2.35/{$K'(x_A)$},3/1.7/{$K(B)$},4/1.05/{$K'(x_{AB})$},5/.4/{$K(u)$}}{
    \node[anchor=east,lab] at (2.3,\y) {\l};
    \draw[line,dotted] (2.45,\y) -- (14.2,\y);}
    \node[pin] at (3.6,3.0) {$\Rd\,L$};
    \node[pin] at (3.6,2.35) {$\Rd\,L$};
    \node[pin] at (6.0,2.35) {$\Rd$};
    \node[free] at (8.4,.4) {$L\,\Rd\,L$};
    \node[pin] at (10.8,3.0) {$\Rd$};
    \node[pin] at (10.8,2.35) {$\Rd$};
    \node[pin] at (13.2,1.7) {$\Rd\,L$};
    \node[pin] at (13.2,1.05) {$\Rd\,L$};
  \end{tikzpicture}
  \caption[Mixed reference on five calls]{The mixed reference of \cref{def:mixed} on five calls, read from left to right. A row is a cell and a column is a call; an entry shows the operation that the call applies to the cell. The first read of a cell by a session decompresses it and reads it ($\Rd\,L$), and the cell is then pinned (vermillion). A later read of a pinned cell, by a session or by an external query, is a plain read ($\Rd$); the second session does not pin $K(A)$ again. An external query at a free cell is a compressed query ($L\,\Rd\,L$, grey).}\label{fig:online-timeline}
\end{figure}
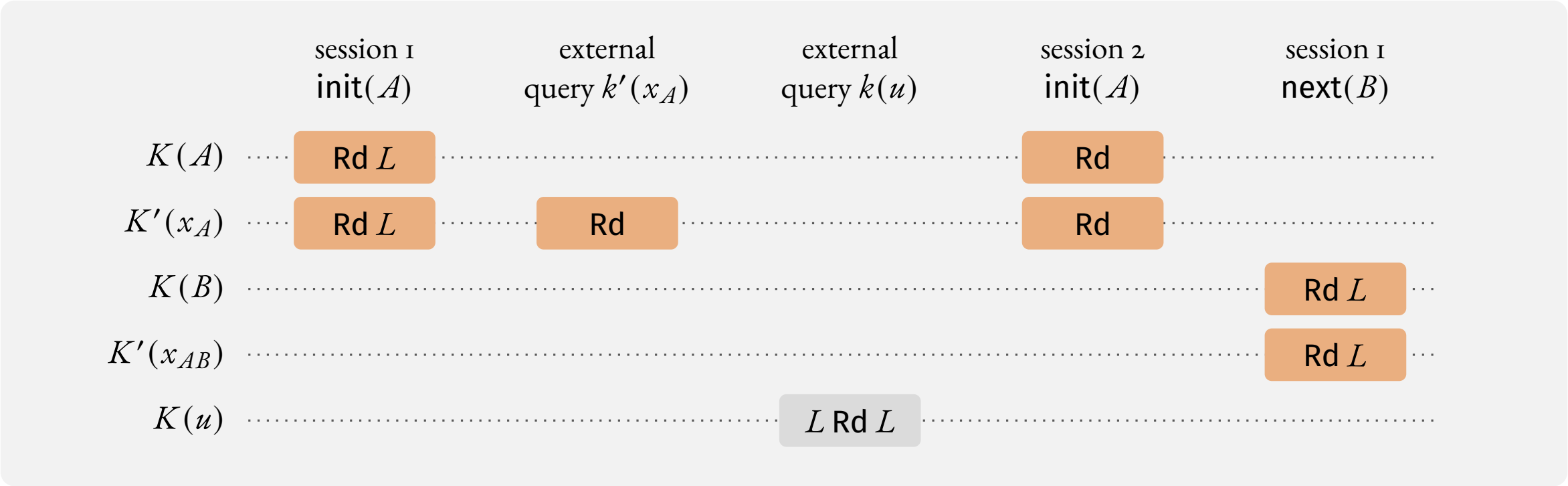

In the example of \cref{sec:on-paths}, the first visit to $K(A)$ stores a copy of its value. We want the second visit to agree with that copy even if a public query has intervened. In the mixed reference we therefore leave the cell decompressed after the first visit and use a plain read on subsequent visits. The first visit is decided by the preceding path work. A cell occupied by an earlier public query can still be free.
\begin{definition}[Mixed reference]\label{def:mixed}
  Start with the empty databases. At $x$ let $\Rd_x$ denote the plain XOR read of \cref{def:cfo}. On a first path read use $\Rd_xL_x$, on a repeated path read use $\Rd_x$. On an external component read use $\Rd_x$ at a pin and $L_x\Rd_xL_x$ at a free cell. An external query to $h$ applies the selector $S_z$ of \eqref{eq:sp-simulator} in the basis of the mixed reference. A session answer uses $F(\sigma_{\le i})$ directly. Retain all path work, including work of sessions that are no longer used.

  At a projected step with operation $M_j$ use the free mask after the step and set
  \begin{equation}\label{eq:mixed}
    \begin{aligned}
      \Vf&=\sum_w\ket w\!\bra w\otimes\prod_{x\notin\pin(w)}\Pi_{\mathrm{val},x}, &\omega_j&=M_j\zeta_{j-1},\\
      \zeta_j&=\Vf G_I \omega_j, &\theta_j&=\omega_j-\zeta_j.
    \end{aligned}
  \end{equation}
  The projected steps are every completed external query to $K,K',h$ and each read of a path cell. At the other steps $\zeta_j=\omega_j$ and $\theta_j=0$. We use the same letters $G_I,G_R,G_W$ for the database tests in the basis of the mixed reference.
\end{definition}
\Cref{fig:online-timeline} shows these operations on five calls.
The vector $\zeta_j$ is used in the comparison only. It can have norm less than one, and the two experiments do not carry out the tests. In \eqref{eq:mixed} the projection $\Vf$ uses the set of free cells after the step. So a cell that the step reads for the first time is no longer tested for validity. We explain why. The first read of a blank cell leaves $\Ncap^{-1/2}\sum_v\ket v\ket v$ in the cell and the response slot. The validity test at this cell would remove from this state a component in which both registers are uniform. After that, the cell and the response slot would no longer hold equal values on every basis term, and the work would not be consistent.
\begin{lemma}\label{lem:mixed-loss}
  Under \eqref{eq:filter-range}, the reference has consistent work and is valid on the free cells after every projected step. It satisfies $\norm{(I-G_I)\zeta_j}\le2(\kappa_t+\gamma_t)$ and $\norm{\theta_j}\le4(\kappa_t+\gamma_t)$.
\end{lemma}
The proof in \cref{app:free} adapts the consistency argument of \cref{prop:sp-consistency} to the changing set of free cells. We fix the path work $w$, which determines the free cells. The estimates of \cref{lem:sp-valid-good,lem:sp-h-validity} sum over cells, and here the sum is restricted to the free cells. This gives $\norm{(I-\Vf)G_I\omega}\le\eta_t\norm{(I-G_I)\omega}$ for a state $\omega$ that is valid on the free cells, and the bound of \cref{lem:sp-h-validity} with $\Vf$ in place of $\Pi_{\mathrm{val}}$. The path work is retained, so states with different path work are orthogonal and the squared bounds add.

A first read of a path cell is $\Rd_xL_x$, with one reflection, and an external read of a free cell is $L_x\Rd_xL_x$, with two. So by \eqref{eq:sp-small2} each of them moves a norm of at most $\kappa_t$ from good to bad databases. With these three bounds, the recurrences for the ideal-bad norm and for the discarded part have the form of those in the proof of \cref{prop:sp-consistency}, and \eqref{eq:filter-range} gives the stated constants. The work stays consistent for two reasons. A first read copies a defined value into the response slot, because the incoming state is valid at the cell. A later change of a free cell does not affect an earlier read. The argument bounds vectors and does not condition on the classical answers.
\subsection{Keeping and erasing the work}\label{sec:on-maps}
The two comparisons need different estimates, and a single pinned cell shows the difference. Consider the joint state of the cell and a retained response,
\[
  \ket\chi=\Ncap^{-1/2}\sum_v\ket v\ket v_{\rm work}.
\]
While the response is retained, \eqref{eq:sp-comp-action} gives $\norm{(L-I)\chi}=\sqrt{2/\Ncap}$, because the response registers make the terms orthogonal. Suppose instead that we first erase the response by subtracting the value of the cell. Then the cell is in the state $\ket\phi$. Since $L\ket\phi=\ket\bot$, the reflection now changes the state by a vector of norm $\sqrt2$. So the estimate for the retained work does not hold after the work is erased.

\begin{figure}[htbp]
  \centering
  \begin{tikzpicture}[sfig]
    \path[use as bounding box] (0,0) rectangle (\linewidth,3.75);
    \tikzset{cell/.style={rd,minimum width=18mm,font=\small}}
    \newcommand{\col}[2]{\fill[panel] (#1,0) rectangle ({#1+4.9},3.75);
      \node[title] at ({#1+.15},3.4) {#2};}
    \col{0}{(a)\ \ experiment $\mathsf A$}
    \node[cell,func] at (2.45,2.55) {$K(A)$};
    \node[cell,func] at (2.45,1.75) {$K'(x_A)$};
    \node[cell,view] at (2.45,.8) {responses};
    \col{5.3}{(b)\ \ mixed reference $\zeta_j$}
    \node[cell,hilite] (b1) at (7.75,2.55) {$K(A)$};
    \node[cell,hilite] (b2) at (7.75,1.75) {$K'(x_A)$};
    \node[cell,view] (b3) at (7.75,.8) {copies};
    \col{10.6}{(c)\ \ experiment $\mathsf B$}
    \node[cell,view] at (13.05,2.15) {history $A$};
    \node[cell,ideal] at (13.05,1.2) {$F(A)$};
    \draw[wire] (b1.west) ++(-.15,0) -- node[lab,above] {$\keepmap_j$} (4.5,2.55);
    \draw[wire] (b1.east) ++(.15,0) -- node[lab,above] {$\erasemap_j$} (11.0,2.55);
  \end{tikzpicture}
  \caption[Two comparisons of the online proof after one call]{The two comparisons of the online proof after a call $\mathsf{init}(A)$. (b) In the mixed reference the session cells are pinned, i.e., decompressed, and the work keeps copies of their values. (a) For experiment $\mathsf A$, $\keepmap_j$ compresses the pinned cells and keeps the copies as the session's responses (\cref{lem:keep}). (c) For experiment $\mathsf B$, $\erasemap_j$ erases the copies; the session keeps only its history and its answer is the label $F(A)$ (\cref{lem:erase}). Both maps act on private registers only.}\label{fig:two-maps}
\end{figure}
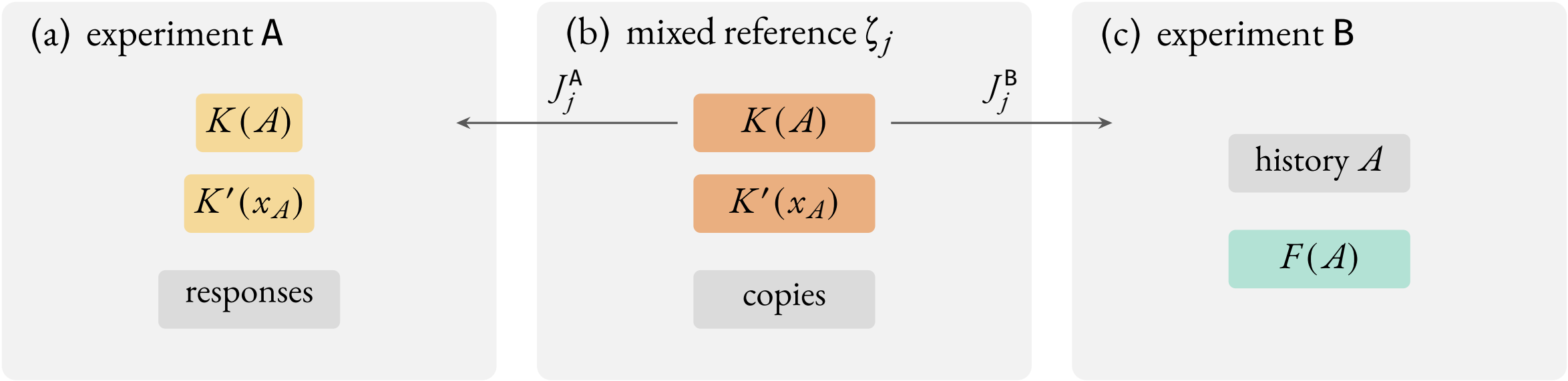

We therefore use a different change of representation in each comparison (\cref{fig:two-maps}). For a set $\mathcal T$ of $K,K'$ cells let $L_{\mathcal T}=\prod_{x\in\mathcal T}L_x$. We write $L_{\rm all}$ for the product over all cells of $K$ and $K'$, and $L_{\rm free}$ for the product over their free cells, controlled by the path work before the erasure. These products are used in the proof only.
\begin{definition}[Keeping and erasing path work]\label{def:maps}
  At a fixed log $\Lambda$ let $C_\Lambda$ XOR the path work computed from decompressed tables into the work register, using a fixed convention for absent values. Define the two changes of representation, the \emph{keeping map} $\keepmap$ and the \emph{erasing map} $\erasemap$, by
  \[
    \keepmap=\sum_w\ket w\!\bra w\otimes L_{\pin(w)},\qquad
    \erasemap=L_{\rm all} C_\Lambda^\dagger L_{\rm free}.
  \]
  Each map is controlled on the private copy of the log and extended unitarily to unused slots. The step index $j$ specifies the filled slots, including within a call.
\end{definition}

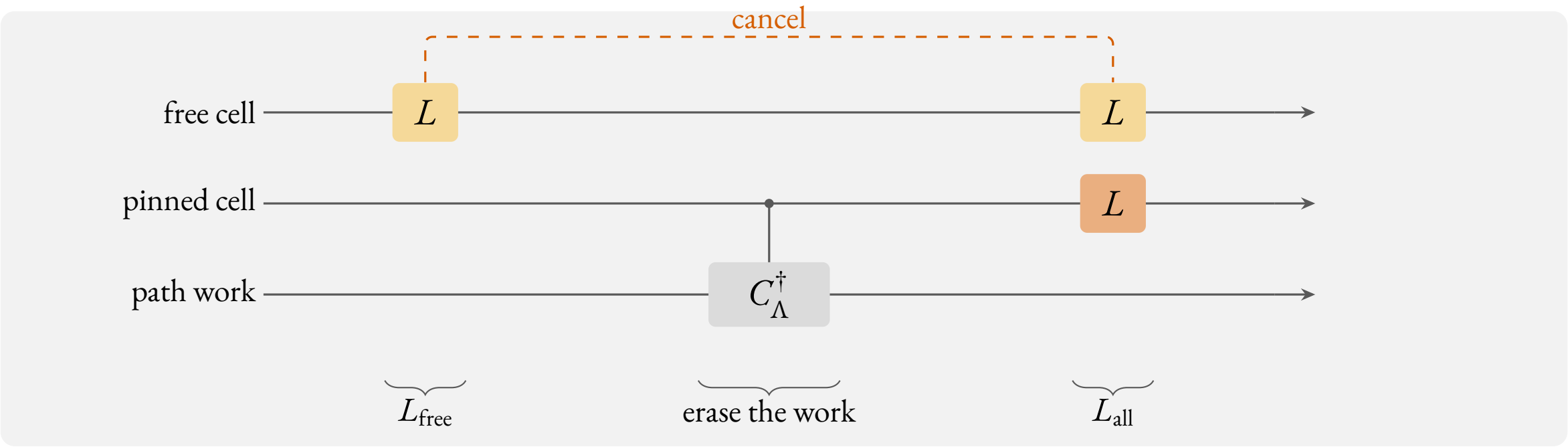
\begin{figure}[htbp]
  \centering
  \begin{tikzpicture}[sfig]
    \path[use as bounding box] (0,-.9) rectangle (\linewidth,3.4);
    \fill[panel] (0,-.9) rectangle (\linewidth,3.4);
    \foreach \y/\l in {2.4/{free cell},1.5/{pinned cell},.6/{path work}}{
    \node[anchor=east,lab] at (2.6,\y) {\l};
    \draw[line] (2.6,\y) -- (12.6,\y);}
    \draw[wire] (12.6,2.4) -- (13.0,2.4);
    \draw[wire] (12.6,1.5) -- (13.0,1.5);
    \draw[wire] (12.6,.6) -- (13.0,.6);
    \node[func] (l1) at (4.2,2.4) {$L$};
    \node[dot] at (7.6,1.5) {};
    \draw[line] (7.6,1.5) -- (7.6,.6);
    \node[view,minimum width=12mm] at (7.6,.6) {$C_\Lambda^\dagger$};
    \node[func] (l2) at (11.0,2.4) {$L$};
    \node[func,hilite] at (11.0,1.5) {$L$};
    \draw[brace] (4.6,-.25) -- (3.8,-.25) node[midway,lab,below=3pt] {$L_{\rm free}$};
    \draw[brace] (8.3,-.25) -- (6.9,-.25) node[midway,lab,below=3pt] {erase the work};
    \draw[brace] (11.4,-.25) -- (10.6,-.25) node[midway,lab,below=3pt] {$L_{\rm all}$};
    \draw[line,dashed,draw=OIvermillion] (l1.north) -- ++(0,.45) -| node[lab,above,pos=.25,text=OIvermillion] {cancel} (l2.north);
  \end{tikzpicture}
  \caption[Erasure map on a free and a pinned cell]{The erasure map of \cref{def:maps} on one free and one pinned cell. It decompresses the free cells, erases the path work using the decompressed tables and the classical log, and compresses all cells. On consistent work the erased work does not depend on the free cells, so the two reflections at a free cell cancel. What remains is one reflection at each pinned cell (highlighted), as in \cref{lem:erase}.}\label{fig:online-erase}
\end{figure}

\begin{lemma}\label{lem:keep}
  For experiment $\mathsf A$ and $\keepmap$, the defect of an external or path $K,K'$ read is zero. The defect of an external query to $h$ or a session answer is at most $4(\kappa_t+\gamma_t)+2\sqrt{4a/\Ncap}$ on the reference before that step.
\end{lemma}
The proof is in \cref{app:keeper}. For a read of $K$ or $K'$ the identities are exact. At a first path read, the new reflection in $\keepmap$ turns $\Rd_xL_x$ into the compressed query $L_x\Rd_xL_x$. At a repeated path read and at an external read of a pinned cell, $(L_x\Rd_xL_x)L_x=L_x\Rd_x$. An external read of a free cell commutes with the reflections of the pinned cells. For the other two kinds of step we use that $\keepmap$ is close to the identity on the reference. At fixed path work $w$ the $k\le2a$ pinned cells hold the recorded values, and $\braket{v|L|v}=1-1/\Ncap$ for every defined value $v$. So the squared change on this part of the state is $2(1-(1-1/\Ncap)^k)\le4a/\Ncap$ times its squared norm, and summing over $w$ gives $\norm{(\keepmap-I)\zeta}\le\sqrt{4a/\Ncap}$. We replace $\keepmap$ by the identity before and after the step, which gives the term $2\sqrt{4a/\Ncap}$. An external query to $h$ is then the same operator in the two experiments. For a session answer, on $G_I$ the selected tail is the stored overwrite history $\sigma_{\le i}$ with head $x_i$, so the answer of $\mathsf A$ equals $F(\sigma_{\le i})$. The part of the reference outside $G_I$ contributes at most $4(\kappa_t+\gamma_t)$.
\begin{lemma}\label{lem:erase}
  On consistent work the erasure map clears the work exactly. In the comparison with $\mathsf B$ it has zero defect for external queries to $K,K'$, path extensions and session answers. At a completed call boundary on $G_I$ it acts, after removal of the deterministic work labels, by the rotations of \cref{def:sp-rp} for the prefixes $\mathcal P_\Lambda$ in decreasing length, followed by one reflection per block of $\mathcal A_\Lambda$.
\end{lemma}
The proof is in \cref{app:eraser}, and \cref{fig:online-erase} shows the three factors of $\erasemap$. The first factor $L_{\rm free}$ decompresses the free cells. This does not change the path work that the databases determine. To see this, let two databases agree on the pinned cells, and suppose that they give different work. The first response that differs is read at a cell that the earlier, equal responses determine. This cell is pinned, so the two responses are equal, a contradiction. Thus every term of $L_{\rm free}\ket{D,w}$ computes the same work $w$, and the second factor $C_\Lambda^\dagger$ clears the work register. The third factor $L_{\rm all}$ cancels the reflections of the free cells, and the reflections of the pinned cells remain: $\erasemap\ket{D,w}=L_{\pin(w)}\ket D\ket0$. In the decompressed databases an external query to $K$ or $K'$ is a plain read, and it commutes with the erasure of the work. For a path extension, the erasure map after the step also cancels the new read. A session answer queries $F$ at an input in the log and does not depend on the work. At the end of a completed call on $G_I$, \cref{lem:alias} shows that the pinned cells of $K'$ are the targets of the distinct visited prefixes. The rotations in decreasing length find these targets, as in \cref{lem:sp-support}, and the reflections at the distinct blocks follow.
\begin{lemma}\label{lem:fixed}
  Let $U_\Lambda$ be the fixed list of $n\le2a$ rotations in \cref{lem:erase}. For $\chi$ supported on $G_W$ with all scheduled paths recorded and at most $t$ records per function, the completed simulator query $S$ satisfies
  \[
    \norm{(U_\Lambda S-SU_\Lambda)\chi}\le 2n\sqrt{1+(1+\sqrt2)^2}\,\nu_t\norm\chi.
  \]
  Consequently, the external $h$ defect of $\erasemap$ is $O(t^2\deltasp)$ on the reference.
\end{lemma}
The proof is in \cref{app:fixed}. It follows the proof of \cref{lem:sp-h-intertwine}, with the fixed list $U_\Lambda$ in place of $U$. We fix the log and the queried capacity $z$, and we split $\chi$ into the part in which $z$ is untailed and the part in which $z$ is tailed. On the untailed part, $S_z$ is the query to $H(z)$, which commutes with $U_\Lambda$. After each rotation we project onto the weakly good databases in which $z$ is untailed. By \cref{lem:sp-leak} each projection discards a norm of at most $\nu_t$ times the norm of the untailed part. As in \cref{lem:sp-notail}, the commutator on this part is then at most $2n\nu_t$ times its norm. On the tailed part we replace $U_\Lambda$ by the protected product $A_z$ of \cref{def:sp-protect} in the same schedule, which skips every target on the queried path. For example, if the tail of $z$ shares a cell of $K$ with a logged history, the reflection at this cell is skipped. The schedule and the tests of $A_z$ read $K,K'$ only, and every retained term keeps the tail and the head of $z$. The schedule is determined by the log and does not depend on the occupied inputs of $F$. So $A_z$ commutes with $S_z$ on this part, also when the query changes the occupancy of its input of $F$. By \cref{lem:sp-protect} the replacement costs $n(1+\sqrt2)\,\nu_t$ times the norm of the tailed part, once before and once after $S_z$.

The bounds for the two parts combine by the Cauchy--Schwarz inequality to the constant in the lemma. For a superposition of capacities, both $U_\Lambda S$ and $SU_\Lambda$ preserve the capacity register, so the squared defects for different $z$ add. At one capacity, different databases can select different tails, and the proof does not use orthogonality between the corresponding errors. For the last statement of the lemma, \cref{lem:erase} identifies $\erasemap$ with $U_\Lambda$ on the ideal-good part of the reference before and after the query, and the remaining part costs at most $4(\kappa_t+\gamma_t)$. Since $n\le2a$ and $\nu_t=O(t\deltasp)$, the defect is $O(t^2\deltasp)$.
\subsection{Proof of \texorpdfstring{\cref{thm:online}}{Theorem 4}}\label{sec:on-proof}
We now compare the two experiments of \cref{def:online-worlds} with the same mixed reference. The two maps need not give nearby vectors. What we use is that they give the same state on the distinguisher's registers. This lets us add the two comparison errors before counting the calls.
\begin{proof}[Proof of \cref{thm:online}]
  In the real experiment the path work is deterministic for fixed tables and classical histories. Keeping it privately gives the same visible state by \cref{fact:isometry-reduced}, or directly by tracing out the table and log. We include the online distinguisher and the session circuit in the distinguisher of \cref{prop:sp-primitive}. Each external permutation query is evaluated by the four layers of \cref{def:sp-decomp}, an XOR of the result into the response and the reverse evaluation. The inverse uses the layers in reverse order and $\rho^{-1}$. A session block needs only the three function reads of \eqref{eq:online-step}. Thus the primitive budget is $O(p+a)$ even when the session has already absorbed $a-1$ blocks. So the comparison of the real experiment with $\mathsf A$ costs $O(q^3\deltasp)$. We keep the induced circuit in $\mathsf A$ even if its private records no longer agree.

  For the consistency distance we compare $\mathsf A$ with $\keepmap_j\zeta_j$ and $\mathsf B$ with $\erasemap_j\zeta_j$. Both distances start at zero. By \cref{lem:mixed-loss,lem:keep,lem:erase,lem:fixed} each step of \eqref{eq:telescope} adds $O(t^2\deltasp)$, including the discarded part. \Cref{app:transport} shows how the classical transcript is carried across calls and gives the trace distance calculation. There are $O(q)$ steps, so the cost is $O(qt^2\deltasp)=O(q^3\deltasp)$. If \eqref{eq:filter-range} fails, then $t^{5/2}\deltasp$ is at least a positive constant. Since $t=C_0'(q+1)$ and $q\ge1$, the trivial bound then suffices. Averaging over $\rho$ costs a further $O(2^{-b})$ by \cref{lem:sp-perm}.

  In $\mathsf B$, the previous answer supplies $v_{i-1}$ at no further query cost. Thus one ordinary input becomes one overwrite input. The table change of \cref{def:sp-triangular} gives $(F,T(F))$ the same distribution as $(T^{-1}(\RO),\RO)$. We use the latter pair for the simulator and the session service, respectively. This is an identity of the joint tables: fixing corresponding tables gives the same answers to every adaptive sequence of calls, including repeated histories in different sessions. The inverse transformation is used only by the simulator. Finally, we replace the unconditioned auxiliary permutation by \cref{thm:sp-cpo}. The cost and the number of queries to $\RO$ are calculated in \cref{app:online-efficiency}. This proves \eqref{eq:online}.
\end{proof}

\section{Comparison in Alagic et al.}\label{sec:acmt}

In \cref{sec:sp-main} we moved each selected output record to the ideal database and then rotated the cells on its path. What goes wrong if we stop after moving the output records? Alagic et al.~\cite{ACMT25} compared the two experiments by moving the output records alone. We first identify the estimate used for a query to $k'$. We then give a counterexample to the estimate and follow an actual sequence of queries through the two experiments. Finally, we explain which part of the proof of indifferentiability depends on the comparison.

\subsection{Structure of the argument}\label{sec:acmt-structure}
\begin{figure}[htbp]
  \centering
  \begin{tikzpicture}[sfig,font=\footnotesize]
    \path[use as bounding box] (0,-1.7) rectangle (\linewidth,2.6);
    \fill[panel] (0,-1.7) rectangle (\linewidth,2.6);
    \tikzset{st/.style={rd,minimum height=9.4mm},bad/.style={st,fill=markfill},ok/.style={st,fill=greyfill},
      why/.style={lab,font=\scriptsize,text=linkcol,align=center}}
    \node[bad,text width=2.32cm] (l6) at (1.5,1.5) {Lemma VII.6\\$k'$ compression};
    \node[ok,text width=2.32cm] (l579) at (1.5,0) {Lemmas VII.5, VII.7, VII.9};
    \node[bad,text width=2.12cm] (l8) at (4.525,1.5) {Lemma VII.8\\one $k'$ query};
    \node[bad,text width=1.92cm] (inv) at (7.35,.75) {final distance\\\eqref{eq:acmt-invariant}};
    \node[bad,text width=2.62cm] (t10) at (10.425,.75) {Theorem VII.10\\indistinguishability};
    \node[ok,text width=2.62cm] (t21) at (10.425,-.85) {Theorem VII.21\\consistency};
    \node[bad,text width=2.62cm] (t22) at (13.85,.75) {Theorem VII.22\\indifferentiability};
    \draw[wire] (l6) -- (l8);
    \draw[wire] (l8.east) -- (5.99,1.5) |- ([yshift=2mm]inv.west);
    \draw[wire] (l579.east) -- (5.99,0) |- ([yshift=-2mm]inv.west);
    \draw[wire] (inv) -- (t10);
    \draw[wire] (t10) -- (t22);
    \draw[wire] (t21.east) -| (t22.south);
    \node[why] at (1.5,2.25) {\cref{prop:acmt-l76}};
    \node[why] at (4.525,2.25) {\cref{prop:acmt-l78}};
    \node[why] at (7.35,1.6) {\cref{prop:acmt-invariant,prop:acmt-nogo}};
    \node[why] at (1.5,-.75) {\cref{rem:acmt-l75}};
    \node[why] at (10.425,-1.45) {\cref{rem:acmt-invalid}};
  \end{tikzpicture}
  \caption[Argument of Alagic et al.\ for the sponge]{The argument of Alagic et al.\ for the sponge, as used in \cref{sec:acmt}. Arrows indicate dependencies, including indirect ones. The highlighted lemmas and final distance estimate fail. The highlighted theorems depend on that estimate; we do not claim they are false. The labels point to the corresponding counterexamples and remarks.}\label{fig:acmt-chain}
\end{figure}
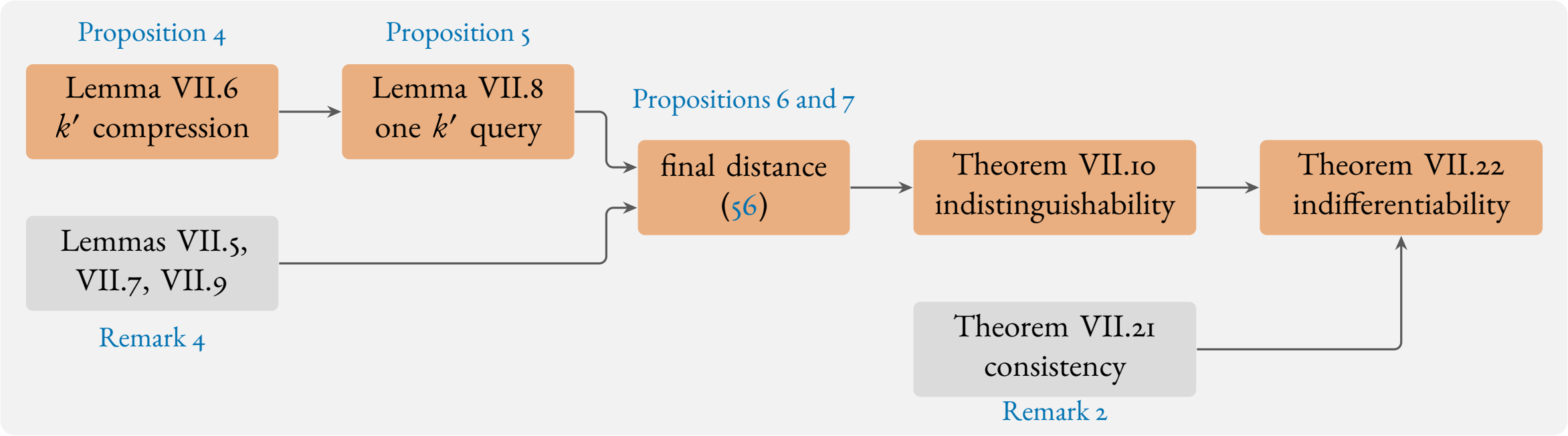

Alagic et al.\ first compare the real functions with their simulator. They then compare the construction evaluated through the simulator with the ideal function. These are the indistinguishability and consistency results, respectively, of Theorems~VII.10 and~VII.21 in the FOCS version of~\cite{ACMT25}.\footnote{We use the proceedings numbering throughout this section. In the full version (arXiv:2504.16887v2, $13$ May $2025$), Lemma~III.7 is Lemma~3.7, Lemmas~VII.5--VII.9 are Lemmas~7.5--7.9, Theorems~VII.10, VII.21 and VII.22 are Theorems~7.10, 7.21 and 7.22, and Equations~(47)--(49) are Equations~(36)--(38).} Our objection concerns the first comparison. To bound the distance between the final states, the authors compare the effect of one query at a time, using a different lemma for each of the three functions. \Cref{fig:acmt-chain} shows where the estimate for $k'$ enters.

A failure of a one-query estimate would leave open the possibility that the offending states never arise in the proof. We therefore distinguish the operator estimates from the comparison on reachable states. Our conclusions are as follows:
\begin{enumerate}
  \item the compression estimate of Lemma~VII.6 fails on a superposition with one record in each of the three databases (\cref{prop:acmt-l76}), and so does the step estimate of Lemma~VII.8 (\cref{prop:acmt-l78});
  \item a distinguisher with a constant number of queries reaches a state for which the final comparison of the two experiments fails (\cref{prop:acmt-invariant});
  \item in that experiment, every isometry that sends basis databases to basis databases fails in the same way (\cref{prop:acmt-nogo});
  \item consequently the argument does not establish Theorem~VII.10 or the indifferentiability bound of Theorem~VII.22 (\cref{sec:acmt-effect}).
\end{enumerate}
These results concern the proof of indistinguishability and its use in the proof of indifferentiability. The distinguisher in our example sees nearly the same state in the two experiments, so the example does not disprove the security theorems of Alagic et al. Our proof in \cref{sec:sp-main} uses neither of the disputed estimates. The last subsection records a separate question about the consistency proof and two smaller points (\cref{sec:acmt-minor}).

\subsection{Setting}\label{sec:acmt-setting}

For a query to $k'$, both experiments read the same compressed table. The question is whether moving the output records before the read gives nearly the same state as moving them afterwards. To state this precisely we recall which records the map moves and on which inputs the estimate is asserted.

Here $V$ denotes the isometry of Alagic et al. It agrees with our relabelling on real-good databases. We write $b$ for their width $n$. We use the notation of \cref{def:sp-decomp}: $\rho$ is the inner permutation, called $\pi$ in \cite{ACMT25}, and $k,k',h$ are the random functions of the decomposition. We write $K,K',H,F$ both for the database registers of $k,k',h$ and of the ideal function $f$, and for basis databases. The local compression $L_{XK'}$ of \cite[Def.~IV.1 and Eq.~(11)]{ACMT25} applies, controlled on an input register $X$ holding $x$, the reflection $L$ of \cref{def:cfo} to the value register of $x$ in $K'$; on a recorded value $u$,
\begin{equation}\label{eq:acmt-L}
  L\ket u=\ket u+\Ncap^{-1/2}\bigl(\ket\bot-\ket\phi\bigr),\qquad L\ket\phi=\ket\bot.
\end{equation}
In this section only, $\Pi^t$ and $\Pi^{\mathrm{rg}}$ denote the projectors of \cite{ACMT25}, onto databases with at most $t$ records per function and onto real-good databases, respectively. We use the per-function convention made explicit in Lemma~VII.7 (the words \emph{in each}). If the cutoff instead counts all three tables together, the same two examples use $t=3$. We recall the definitions of \cite[Defs.~V.10--V.13 and VII.3]{ACMT25} that the counterexamples depend on:
\begin{itemize}
  \item $\rho$ is \emph{good} if, for all $x_1,x_2\in\{0,1\}^r$, at most $\kappa_\rho=O(b+2^{c-r})$ values $z\in\{0,1\}^c$ make $\rho(x_1\Vert z)$ begin with $x_2$; a fraction $1-O(2^{-b})$ of permutations are good, and the proofs fix a good $\rho$;
  \item $0^c$ has the empty tail, and $z$ has the tail $\tau x_p$ if some $z_p$ with tail $\tau$, some $x_p\in\operatorname{dom}K$ and some $x_i\in\operatorname{dom}K'$ give $x_i\Vert z_i=\rho(x_p\Vert z_p\oplus K(x_p))$ and $z=z_i\oplus K'(x_i)$; the head of this tail is $x_i$;
  \item $(K,K')$ is real-good if every capacity has at most one tail and the intermediate pairs $\rho(x_p\Vert z_p\oplus K(x_p))$, over $x_p\in\operatorname{dom}K$ and tailed $z_p$, have distinct rates.
\end{itemize}
The simulator of \cite[\S VII-A, Def.~VII.1 and the following procedure]{ACMT25} answers queries to $k$ and $k'$ with compressed oracles. It answers a query to $h$ at $z$ by computing the lexicographically first tail of $z$; if there is one, it queries $f$ at the tail and adds the head, and otherwise it answers from $H$ with a compressed oracle. Here is the definition of the comparison map from \cite[\S VII-C]{ACMT25}, with the cases written inline. We use the convention that masking an absent record leaves it absent. We grant the stated isometric extension on all other inputs; the estimates below require only its norm preservation there. The example uses only unique nonempty tails for the moved records.

\begin{quote}\small
  We first define an isometry $V\colon\mathcal H_{HKK'}\to\mathcal H_{HKK'F}$ which will map three function databases to four function databases. $V$ will map computational basis vectors to computational basis vectors, so it is easiest to define $V$ in terms of an injective function $V_c$ on such databases \dots{} $V_c(D_h^R,D_k^R,D_{k'}^R)=(D_h^I,D_k^I,D_{k'}^I,D_f^I)$ such that $D_k^I(x)=D_k^R(x)$, $D_{k'}^I(x)=D_{k'}^R(x)$, $D_h^I(z)=D_h^R(z)$ if $z$ has no tail in $D_k^R,D_{k'}^R$ and $\bot$ otherwise, $D_f^I(x_1\dots x_m)=D_h^R(z)\oplus\mathsf{head}(z)$ if $z$'s first tail is $x_1\dots x_m$ and $\bot$ otherwise.
\end{quote}

\noindent The indistinguishability theorem is \cite[Thm.~VII.10]{ACMT25}, in which $\pi$ is our $\rho$:

\begin{quote}\small
  \textbf{Theorem VII.10.} \emph{The simulator defined in Section VII-A is indistinguishable. In particular, for a $q$-query distinguisher we have}
  \[
    \bigl|\Pr[\mathcal A^{\pi,\pi^{-1},h,k,k'}()=1]-\Pr[\mathcal A^{\pi,\pi^{-1},\mathcal S^f}()=1]\bigr|=\tilde O\Bigl(\sqrt{q^52^{-\min(r,c)}}\Bigr).
  \]
\end{quote}

\noindent The proof fixes a good $\pi$ and even gives its table to the distinguisher. It arranges the function queries in the order $k,k',h$ at constant overhead. It first compares the real state with a real trajectory filtered for goodness. The hybrids replace successive initial segments of the simulated queries by projected real queries followed by $V$. Applying Lemmas~VII.7--VII.9 at the transition and then the triangle inequality, the last display in the proof of Theorem~VII.10 gives
\begin{equation}\label{eq:acmt-invariant}
  \bigl\|\ket{\psi^I}-V_{KK'H}\ket{\psi^R}\bigr\|\le\tilde O\Bigl(\sqrt{q^52^{-\min(r,c)}}\Bigr),
\end{equation}
which would imply the theorem by \cite[Lem.~III.6]{ACMT25}. We reproduce the bounds of \cite[Lemmas~VII.6 and~VII.8]{ACMT25} below. The proof of Lemma~VII.8 proceeds ``similarly to that of Lemma VII.7, except with Lemma VII.6 taking the place of Lemma VII.5'':

\begin{quote}\small
  \textbf{Lemma VII.6.} \emph{The commutator between the isometry $V$ and the local compression operators on $K'$ almost commutes on the good subspace:}
  \[
    \bigl\|[V_{KK'H},L_{XK'}]\Pi^t_{KK'H}\Pi^{\mathrm{rg}}_{KK'}\bigr\|\le\tilde O\Bigl(\sqrt{t^32^{-\min(r,c)}}\Bigr).
  \]
  \textbf{Lemma VII.8.} \emph{Let $\mathcal S^{k'}$ denote the action of the simulator on a $k'$ query. Consider the following two operators,
  $O^I=\mathcal S^{k'}_{AHKK'F}V_{HKK'}\Pi^{\mathrm{rg}}_{HKK'}$, $O^R=V_{HKK'}\Pi^{\mathrm{rg}}_{KK'}\mathsf{cO}_{AK'}\Pi^{\mathrm{rg}}_{KK'}$,
  and let $\Pi^t_{HKK'}$ be the projector onto databases with at most $t$ query points. Then we have
  $\|(O^I-O^R)\Pi^t\|\le O\bigl(\sqrt{t^32^{-\min(r,c)}}\bigr)$.}
\end{quote}

\noindent The proof of Lemma~VII.6 \cite[App.~A]{ACMT25} splits on whether the queried input $x$ is recorded in $K'$. In the recorded case it states: ``By Lemma III.7, it suffices to fix $x,D_k,D_{k'},D_h$ as computational basis states with good databases of size at most $t$ and where $x\notin D_{k'}$'', and then considers superpositions $\sum_z\alpha_z\ket{D_{k'}[x\to z]}$ over the value $z$ of the record of $x$, with $D_k$, $D_h$ and the base database $D_{k'}$, which does not contain that record, fixed.

Under the usual unit-vector convention, \cite[Lemma~III.7, Eq.~(9)]{ACMT25} bounds $\|O\|$ by $\max_i\epsilon_i$ when $\|O\ket{x_i}\|\le\epsilon_i$ for $\ket{x_i}$ in orthogonal subspaces $S_i$ that span the space, under the hypothesis $\braket{x_i|O^\dagger O|x_j}=0$ for $\ket{x_i}\in S_i$, $\ket{x_j}\in S_j$ and $i\ne j$.

The proof seeks to justify this hypothesis for $O=[V,L_{XK'}]$ and the subspaces of fixed $D_h$ by noting that ``on distinct databases the images of $V$ are orthogonal''. That is true of $V$, and also of $VL_{XK'}$ and of $L_{XK'}V$ separately, because both compositions are isometries. The hypothesis, however, concerns the difference of the two orderings:
\[
  O^\dagger O=2I-(VL_{XK'})^\dagger(L_{XK'}V)-(L_{XK'}V)^\dagger(VL_{XK'}),
\]
and the mixed terms compare $VL_{XK'}$ on one block with $L_{XK'}V$ on another. By \eqref{eq:acmt-L}, $L$ spreads a recorded value over all values through its $\ket\phi$ term. When two blocks with different $H$-records have images under $V$ that differ only in the value of the $K'$-record of $x$, as happens when $V$ moves the $H$-record into $F$, this term makes $L_{XK'}V$ on one block overlap $VL_{XK'}$ on the other. Each overlap is only of order $1/\Ncap$, but on a uniform superposition of about $\Ncap$ such blocks the overlaps add coherently to a constant, while every single $\|O\ket{x_i}\|$ is $O(\Ncap^{-1/2})$. \Cref{prop:acmt-l76} exhibits this.

\subsection{Counterexamples}\label{sec:acmt-counter}

We want the output record to distinguish the different values of one $K'$ cell before the move, but to have the same address and value afterwards. A single round suffices. We fix the input and the first mask so that the intermediate pair is fixed. Varying the second mask then changes the capacity, and hence the address in $H$, without changing the input that will index $F$.

Here $W$ denotes a set of values, distinct from the weak goodness projector $G_W$ of \cref{def:sp-goodness}. Fix a good $\rho$, an input $x_p\in\{0,1\}^r$, a value $z_0\in\{0,1\}^c$ and an output $v\in\{0,1\}^r$, and put $x_i\Vert z_i\defeq\rho(x_p\Vert z_0)$. Let
\[
  E\defeq\{z_i\}\cup\bigl\{w:\rho(x_p\Vert z_0\oplus z_i\oplus w)\text{ begins with }x_i\bigr\},\qquad
  W\defeq\{0,1\}^c\setminus E,
\]
The excluded set has size at most $1+\kappa_\rho$. We assume $1+\kappa_\rho<\Ncap$, so that $W$ is nonempty. For the asymptotic contradictions it suffices to take $r=c$ tending to infinity. For $w\in W$ put
\[
  K\defeq\{(x_p,z_0)\},\qquad K'_w\defeq\{(x_i,w)\},\qquad H_w\defeq\{(z_i\oplus w,v)\},\qquad F_0\defeq\{(x_p,v\oplus x_i)\},
\]
and let $\ket{\phi_W}\defeq|W|^{-1/2}\sum_{w\in W}\ket w$ and $\alpha\defeq\braket{\phi|\phi_W}=(|W|/\Ncap)^{1/2}$, so that $\alpha\ge1-|E|/\Ncap$.

For every $w\in W$, the pair $(K,K'_w)$ is real-good, and its tailed capacities are $0^c$, with the empty tail, and $z_i\oplus w$, with the unique tail $x_p$ and head $x_i$. Indeed, the intermediate pair of $x_p$ from $0^c$ is $(x_i,z_i)$, which gives the tail of $z_i\oplus w$. The intermediate pair of $x_p$ from $z_i\oplus w$ is $\rho(x_p\Vert z_0\oplus z_i\oplus w)$, whose rate is not $x_i$ because $w\notin E$. It is therefore not in $\operatorname{dom}K'_w$, creates no further tail, and the two intermediate pairs have distinct rates. Finally $z_i\oplus w\ne0^c$ because $w\ne z_i$. So $V$ moves the record of $H_w$ into $F$:
\begin{equation}\label{eq:acmt-V}
  V\ket{K,K'_w,H_w}=\ket{K,K'_w,\emptyset,F_0}\qquad(w\in W),
\end{equation}
where the $F$-record is the value $v$ plus the head $x_i$, at the tail $x_p$. The $F$ record is common to all branches. Their $K'$ values still distinguish them.

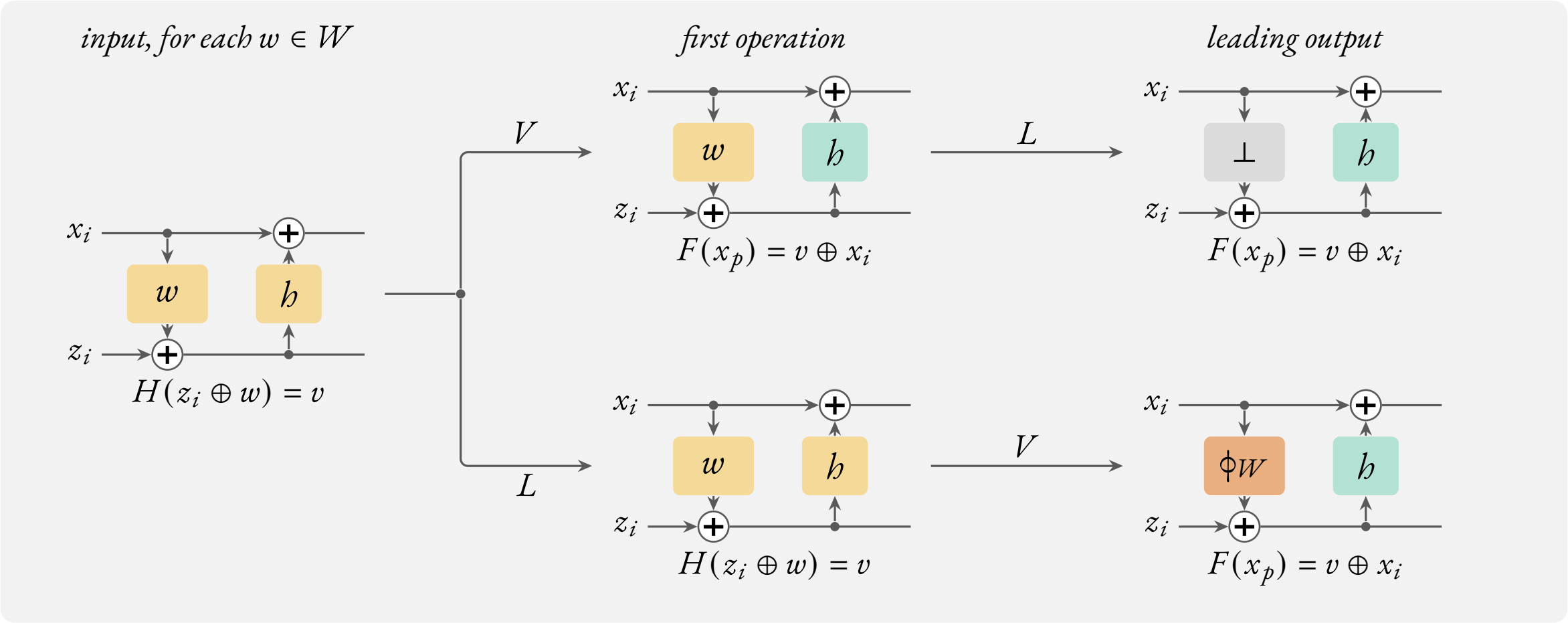
\begin{figure}[htbp]
  \centering
  \begin{tikzpicture}[sfig]
    \path[use as bounding box] (0,-.6) rectangle (\linewidth,5.55);
    \fill[panel] (0,-.6) rectangle (\linewidth,5.55);
    \newcommand{\frag}[7]{\begin{scope}[shift={#2}]
        \node[anchor=east,lab] at (0,1.2) {$x_i$};
        \node[anchor=east,lab] at (0,0) {$z_i$};
        \node[dot] (#1d) at (.65,1.2) {};
        \node[func,#4,minimum width=8mm] (#1k) at (.65,.6) {#3};
        \node[add] (#1a) at (.65,0) {\plus};
        \node[dot] (#1hd) at (1.85,0) {};
        \node[func,#6] (#1h) at (1.85,.6) {#5};
        \node[add] (#1ha) at (1.85,1.2) {\plus};
        \draw[wire] (0,1.2) -- (#1ha);
        \draw[line] (#1ha) -- (2.6,1.2);
        \draw[wire] (0,0) -- (#1a);
        \draw[line] (#1a) -- (2.6,0);
        \draw[wire] (#1d) -- (#1k);
        \draw[wire] (#1k) -- (#1a);
        \draw[wire] (#1hd) -- (#1h);
        \draw[wire] (#1h) -- (#1ha);
        \node[ann,below=2mm] at (1.25,0) {#7};
        \coordinate (#1in) at (-.55,.6);
        \coordinate (#1out) at (2.8,.6);\end{scope}}
    \node[lab,font=\footnotesize\itshape] at (2.15,5.15) {input, for each $w\in W$};
    \node[lab,font=\footnotesize\itshape] at (7.55,5.15) {first operation};
    \node[lab,font=\footnotesize\itshape] at (12.8,5.15) {leading output};
    \frag{s}{(1.0,2.05)}{$w$}{}{$h$}{}{$H(z_i\oplus w)=v$}
    \frag{a}{(6.4,3.45)}{$w$}{}{$h$}{ideal}{$F(x_p)=v\oplus x_i$}
    \frag{b}{(6.4,.35)}{$w$}{}{$h$}{}{$H(z_i\oplus w)=v$}
    \frag{c}{(11.65,3.45)}{$\bot$}{view}{$h$}{ideal}{$F(x_p)=v\oplus x_i$}
    \frag{d}{(11.65,.35)}{$\phi_W$}{hilite}{$h$}{ideal}{$F(x_p)=v\oplus x_i$}
    \node[dot] (fs) at (4.55,2.65) {};
    \draw[line] (sout) -- (fs);
    \draw[wire] (fs) |- node[lab,above,pos=.75] {$V$} (ain);
    \draw[wire] (fs) |- node[lab,below,pos=.75] {$L$} (bin);
    \draw[wire] (aout) -- node[lab,above] {$L$} (cin);
    \draw[wire] (bout) -- node[lab,above] {$V$} (din);
  \end{tikzpicture}
  \caption[Two orders of the relabelling and the compression]{The two orders in \cref{prop:acmt-l76}, on the cell $K'(x_i)$ and the output record of the round from $x_p$. The common record $K(x_p)$ and the input address are suppressed. The input is a uniform superposition over $w\in W$. In the top row the relabelling $V$ acts first and moves every output record to the same ideal record $F(x_p)$; the compression $L$ then sends the nearly uniform value of $K'(x_i)$ close to blank. In the bottom row $L$ acts first, while the output records still distinguish the values $w$, and after $V$ the leading term holds the almost uniform state $\ket{\phi_W}$ (highlighted).}\label{fig:orders}
\end{figure}

\Cref{fig:orders} shows how the two orders differ on the uniform superposition of these inputs.
\begin{proposition}\label{prop:acmt-l76}
  Let $\ket\psi\defeq|W|^{-1/2}\sum_{w\in W}\ket{x_i}_X\ket K_K\ket{K'_w}_{K'}\ket{H_w}_H$. Then $\Pi^1_{KK'H}\Pi^{\mathrm{rg}}_{KK'}\ket\psi=\ket\psi$ and
  \[
    \bigl\|[V_{KK'H},L_{XK'}]\ket\psi\bigr\|\ge\sqrt2\bigl(1-\Ncap^{-1/2}-|E|\Ncap^{-1}\bigr)=\sqrt2-O\bigl(2^{-c/2}+b2^{-c}+2^{-r}\bigr).
  \]
  At $t=1$ and $r=c$ tending to infinity the lower bound tends to $\sqrt2$, whereas the upper bound in Lemma~VII.6 of \cite{ACMT25} tends to zero.
\end{proposition}

The proof is in \cref{app:prop:acmt-l76}. It computes the two orders on $\ket\psi$. In the order $L_{XK'}V$, the map $V$ first moves the records $H_w$ to the common record $F_0$, by \eqref{eq:acmt-V}. The value register of $x_i$ in $K'$ is then in the state $\ket{\phi_W}$, which has overlap $\alpha$ with the uniform state $\ket\phi$. So $L$ maps its component $\alpha\ket\phi$ to $\alpha\ket\bot$. In the order $VL_{XK'}$, the compression $L$ acts while the records $H_w$ are present. These records are orthonormal, so by \eqref{eq:acmt-L} the compression changes $\ket\psi$ only by a vector of norm $\sqrt2\,\Ncap^{-1/2}$, and $V$ then gives $\ket{\phi_W}$ in the value register. The two results differ by $\alpha(\ket\phi-\ket\bot)$ in this register, up to the small vector, so the norm of the commutator is at least $\sqrt2(\alpha-\Ncap^{-1/2})$.

The same vector, with the response register of the query attached, is a counterexample to the step estimate of Lemma~VII.8. The query is $\cO=L\Rd L$, and here the error terms come from its two compressions. The next proposition states the bound.

\begin{proposition}\label{prop:acmt-l78}
  Let $\ket\xi\defeq|W|^{-1/2}\sum_{w\in W}\ket{x_i}_X\ket{z_i\oplus w}_Y\ket K_K\ket{K'_w}_{K'}\ket{H_w}_H$, with input register $X$ and response register $Y$ of the query. Then $\Pi^1_{HKK'}\ket\xi=\ket\xi$, and for the operators $O^I,O^R$ of Lemma~VII.8,
  \[
    \bigl\|(O^I-O^R)\ket\xi\bigr\|\ge\sqrt2\bigl(1-3\Ncap^{-1/2}-(|E|/\Ncap)^{1/2}\bigr)=\sqrt2-O\bigl(\sqrt b\,2^{-c/2}+2^{-r/2}\bigr).
  \]
  At $t=1$ and sufficiently large $r=c$ this contradicts Lemma~VII.8 of \cite{ACMT25}.
\end{proposition}

The proof is in \cref{app:prop:acmt-l78}. In $\ket\xi$ the response register holds $z_i\oplus w$, so the read of $K'$ at $x_i$ returns the response register to $z_i$ in every branch. In the real experiment the records $H_w$ are orthonormal, so each of the two compressions of the query changes the state only by a vector of norm $\sqrt2\,\Ncap^{-1/2}$. In the leading term the query leaves the records $K'_w$ in place, and $V$ then gives the state $\ket{\phi_W}$ in the value register of $x_i$. In the ideal experiment $V$ acts first and removes the records $H_w$. The response register and the value register are then in the state $\ket{\chi_W}$ of \cref{app:prop:acmt-l78}, which is close to the state after one compressed query to a blank cell. So the query returns the cell to $\ket\bot$, up to a vector of norm $\sqrt2(\Ncap^{-1/2}+(|E|/\Ncap)^{1/2})$. The leading terms $\ket{\phi_W}$ and $\ket\bot$ are orthogonal unit vectors, so the two results are at distance $\sqrt2$ up to the error terms.

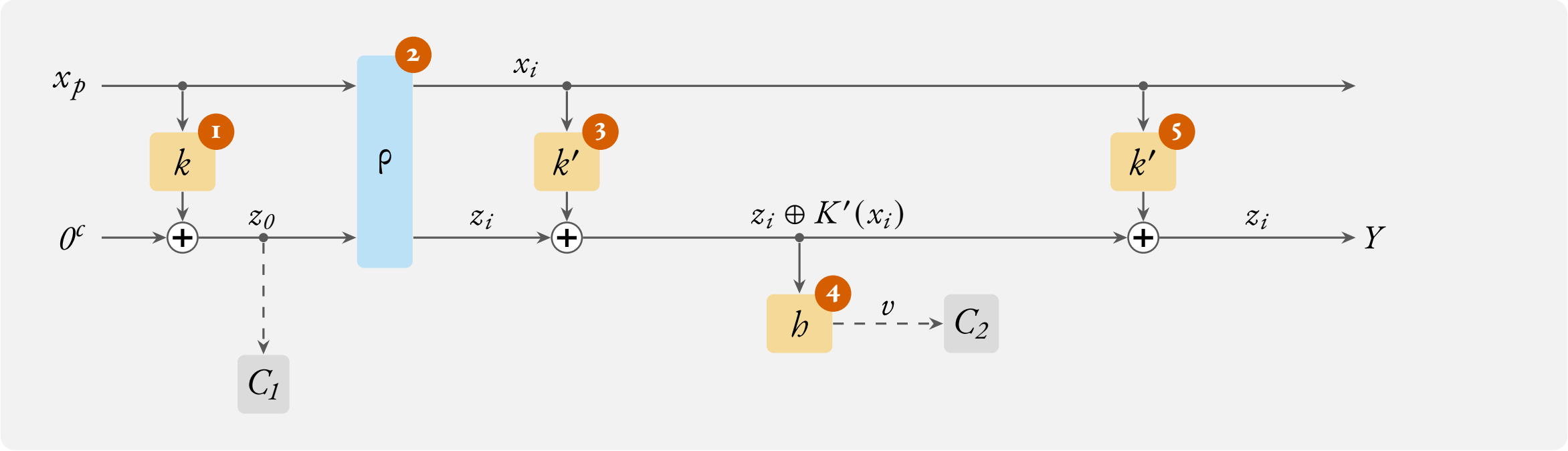
\begin{figure}[htbp]
  \centering
  \begin{tikzpicture}[sfig]
    \path[use as bounding box] (0,-2.1) rectangle (\linewidth,2.35);
    \fill[panel] (0,-2.1) rectangle (\linewidth,2.35);
    \def\yr{1.5}
    \node[anchor=east] at (1.0,\yr) {$x_p$};
    \node[anchor=east] at (1.0,0) {$0^c$};
    \node[dot] (kd) at (1.8,\yr) {};
    \node[func] (k) at (1.8,.75) {$k$};
    \node[add] (ka) at (1.8,0) {\plus};
    \draw[wire] (kd) -- (k);
    \draw[wire] (k) -- (ka);
    \node[num] at (k.north east) {1};
    \node[perm,minimum width=5.5mm,minimum height=21mm,inner sep=0pt] (r) at (3.8,.75) {$\rho$};
    \node[num] at (r.north east) {2};
    \draw[wire] (1.0,\yr) -- (r.west|-0,\yr);
    \draw[wire] (1.0,0) -- (ka);
    \draw[wire] (ka) -- node[lab,above,pos=.4] {$z_0$} (r.west|-0,0);
    \node[dot] (c1d) at (2.6,0) {};
    \node[view] (c1) at (2.6,-1.45) {$C_1$};
    \draw[wire,dashed] (c1d) -- (c1);
    \node[dot] (k1d) at (5.6,\yr) {};
    \node[func] (k1) at (5.6,.75) {$k'$};
    \node[add] (k1a) at (5.6,0) {\plus};
    \draw[wire] (k1d) -- (k1);
    \draw[wire] (k1) -- (k1a);
    \node[num] at (k1.north east) {3};
    \draw[wire] (r.east|-0,0) -- node[lab,above] {$z_i$} (k1a);
    \node[dot] (hd) at (7.9,0) {};
    \node[func] (h) at (7.9,-.85) {$h$};
    \draw[wire] (hd) -- (h);
    \node[num] at (h.north east) {4};
    \node[view] (c2) at (9.6,-.85) {$C_2$};
    \draw[wire,dashed] (h) -- node[lab,above] {$v$} (c2);
    \node[dot] (k2d) at (11.3,\yr) {};
    \node[func] (k2) at (11.3,.75) {$k'$};
    \node[add] (k2a) at (11.3,0) {\plus};
    \draw[wire] (k2d) -- (k2);
    \draw[wire] (k2) -- (k2a);
    \node[num] at (k2.north east) {5};
    \draw[wire] (r.east|-0,\yr) -- node[lab,above,pos=.12] {$x_i$} (13.4,\yr);
    \draw[wire] (k1a) -- node[lab,above,pos=.45] {$z_i\oplus K'(x_i)$} (k2a);
    \draw[wire] (k2a) -- node[lab,above] {$z_i$} (13.4,0);
    \node[lab,right] at (13.4,0) {$Y$};
  \end{tikzpicture}
  \caption[Query sequence for the final-state comparison]{The distinguisher $\mathcal A_0$ of \cref{prop:acmt-invariant}, drawn on the round from $x_p$; the bottom wire is the capacity register $Y$. It queries $k$ at $x_p$ and copies the response $z_0$ into $C_1$ (1), evaluates $\rho$ (2), adds $k'(x_i)$ to $Y$ (3), queries $h$ at the resulting capacity and copies the answer $v$ into $C_2$ (4), and adds $k'(x_i)$ to $Y$ again (5). In the leading term after step $5$, the register $Y$ holds $z_i$, while the record of $K'(x_i)$ stays tied to the output record of step 4.}\label{fig:acmt-adversary}
\end{figure}

Immediately before its final query, the following distinguisher $\mathcal A_0$ in the real experiment of Theorem~VII.10 produces, up to a small error, a coherent sum of vectors $\ket{\xi_{z_0,v}}$ with the other registers attached. Each vector is the $\ket\xi$ of \cref{prop:acmt-l78} for the indicated pair of answers. The norm estimate in \cref{app:prop:acmt-invariant} is on the joint state. $\mathcal A_0$ has the oracles $\rho^{\pm1},k,k',h$ of the theorem, measures nothing, and copies two responses into fresh registers $C_1$ and $C_2$ with controlled additions:
\begin{enumerate}
  \item query $k$ at $x_p$ with response register $\ket{0^c}$, and copy the response $z_0$ into $C_1$;
  \item query $\rho$ at $x_p\Vert z_0$ to obtain $x_i\Vert z_i$, and prepare a response register $Y$ holding $z_i$;
  \item query $k'$ at $x_i$ on $Y$, which now holds $z_i\oplus K'(x_i)$;
  \item query $h$ with $Y$ as input and a fresh response register $\ket{0^r}$, and copy the response $v$ into $C_2$;
  \item query $k'$ at $x_i$ on $Y$ again.
\end{enumerate}
\Cref{fig:acmt-adversary} shows the five queries on the round from $x_p$. Using dummy XOR calls with uniform answer registers, $\mathcal A_0$ alternates queries to $k,k',h$ as the proof assumes, and it makes $q=O(1)$ queries. The objects $x_i,z_i,E,W,K,K'_w,H_w,F_0$ and $\ket\xi$ of \cref{sec:acmt-counter} depend on $z_0$ and $v$; when needed we write $\ket{\xi_{z_0,v}}$, and similarly for the others. The size bound $|E|\le1+\kappa_\rho$ holds for every $z_0$ and $v$ because $\rho$ is good.

\begin{proposition}\label{prop:acmt-invariant}
  For the distinguisher $\mathcal A_0$ and fixed good $\rho$, the final states of the proof of Theorem~VII.10 satisfy
  \[
    \bigl\|\ket{\psi^I}-V_{KK'H}\ket{\psi^R}\bigr\|\ge\sqrt2-O\bigl(\sqrt b\,2^{-c/2}+2^{-r/2}\bigr).
  \]
  Thus \eqref{eq:acmt-invariant} fails at $q=O(1)$.
\end{proposition}

The proof is in \cref{app:prop:acmt-invariant}. It follows the five queries of $\mathcal A_0$ in both experiments and writes the state after each query as a leading term plus an error vector. Each step is a unitary, so the errors of the steps add. In every step the branches carry distinct values in registers that the step does not touch, such as the copies in $C_1$ and $C_2$. Within each step the corrections indexed by those untouched labels are orthogonal, and the error of a step is at most the largest correction of one branch. The proof does not condition a state on an answer. The leading terms after the last query are the vectors $\ket{\Lambda^R}$ and $\ket{\Lambda^I}$ of \eqref{eq:acmt-leading}. In each branch, $V\ket{\Lambda^R}$ has $\ket{\phi_W}$ in the value register of $x_i$ and $\ket{\Lambda^I}$ has $\ket\bot$, as in \cref{prop:acmt-l78}. So $\norm{\ket{\Lambda^I}-V\ket{\Lambda^R}}=\sqrt2$.

The inequality \eqref{eq:acmt-invariant} is the only conclusion of the query-by-query comparison that the proof of Theorem~VII.10 passes to Lemma~III.6. \Cref{prop:acmt-invariant} shows that it is false for a distinguisher with $O(1)$ queries, so the proof does not establish Theorem~VII.10. This does not give $\mathcal A_0$ constant distinguishing advantage. In \eqref{eq:acmt-leading}, the branch of $(z_0,v)$ has the same weight $1/NM$ and the same distinguisher state $\ket{a_{z_0,v}}$ in both experiments, and the database parts of distinct branches are orthogonal in each experiment, since unequal $z_0$ give distinct $K$ records and, at fixed $z_0$, unequal $v$ give distinct output values in $H$ or $F$. The reduced states of the distinguisher's registers are therefore the same mixture of the $\ket{a_{z_0,v}}$ up to $O(\delta)$ in trace distance, and the advantage of $\mathcal A_0$ is $O(\sqrt b\,2^{-c/2}+2^{-r/2})$. Thus the example separates the two purifications under this map, not the two visible states.

\subsection{Why simple repairs fail}\label{sec:acmt-repairs}

The final states in \cref{prop:acmt-invariant} are far apart under the proposed map, even though the distinguisher's views are close. We consider whether the same proof could still give a weaker bound, whether a test could remove the offending part of the state, and whether changing the assignment of basis databases would suffice.

\paragraph{Weaker estimates and tests.} Along $r=c$ tending to infinity the errors in \cref{prop:acmt-l76,prop:acmt-l78,prop:acmt-invariant} are at least $\sqrt2-o(1)$ at one record per database and at $q=O(1)$. Every bound of the form $\mathrm{poly}(t)\,2^{-\Omega(\min(r,c))}$, or $\mathrm{poly}(q)\,2^{-\Omega(\min(r,c))}$ for the query-by-query comparison, is violated, whatever the polynomial and the exponent.

\Cref{prop:acmt-invariant} compares the exact final states. Inserting a test in a proof cannot make \eqref{eq:acmt-invariant} true for these states. We can also quantify the effect of a test just before the last query to $k'$. Write $\psi_{\rm pre}$ for the actual real state and $\Xi$ for the coherent sum of the leading vectors $\xi_{z_0,v}$ with all the other registers attached. By \cref{app:prop:acmt-invariant}, $\norm{\psi_{\rm pre}-\Xi}=O(\delta)$, where $\delta=O(\sqrt b\,2^{-c/2}+2^{-r/2})$ uniformly in the copied answers.

Let $D=O^I-O^R$ for Lemma~VII.8. The copied registers $C_1,C_2$ are untouched by both operators. Thus \cref{prop:acmt-l78} gives $\norm{D\Xi}\ge\sqrt2-O(\delta)$ by summing squared norms over these copies. If a projector $\Pi_P$ satisfies $\norm{(I-\Pi_P)\psi_{\rm pre}}\le\sqrt\epsilon$, the bound $\norm D\le2$ gives
\begin{align*}
  \norm{D\Pi_P\psi_{\rm pre}}
  &\ge \norm{D\Xi}-2\norm{\psi_{\rm pre}-\Xi}-2\norm{(I-\Pi_P)\psi_{\rm pre}}\\
  &\ge \sqrt2-O(\delta+\sqrt\epsilon).
\end{align*}
This argument applies to the actual input of the query comparison. It does not require a claim that every vector in the local compression counterexample is reachable.

The vector $\xi$ in \cref{prop:acmt-l78} is not exactly valid in the sense of \cite[Def.~IV.5]{ACMT25}. Its $K(x_p)$ register contains $\ket{z_0}$ and $\braket{\phi|z_0}=\Ncap^{-1/2}$. In contrast, $\psi_{\rm pre}$ is valid because the real experiment reads the databases only by compressed queries~\cite[Cor.~IV.6]{ACMT25}. We can therefore take $\Pi_P=\Pi^v$ and $\epsilon=0$ in the last display. Restricting the query comparison to valid inputs still leaves a constant error. The record count and real goodness of the displayed witnesses are separate properties of their basis support.

\paragraph{Basis maps.} Keep the two experiments and their purifications fixed. Even if the database map is free to relabel every basis state, the following obstruction remains:

\begin{proposition}\label{prop:acmt-nogo}
  Let $V'\colon\mathcal H_{HKK'}\to\mathcal H_{HKK'F}$ be any isometry that maps computational basis states of the database registers to computational basis states. Then the final states of $\mathcal A_0$ satisfy $\bigl\|\ket{\psi^I}-V'\ket{\psi^R}\bigr\|\ge\sqrt2-O(\sqrt b\,2^{-c/2}+2^{-r/2})$.
\end{proposition}

The proof is in \cref{app:prop:acmt-nogo}. By \eqref{eq:acmt-leading} it suffices to compare the leading terms. In the branch of $(z_0,v)$ the real leading term is a uniform superposition of the $|W|$ distinct basis databases $(K,K'_w,H_w)$. The isometry $V'$ maps them to distinct basis states, and at most one of these is the ideal database $\ket{K,\emptyset,\emptyset,F_0}$. So the overlap of the two leading terms in this branch is at most $|W|^{-1/2}$, and their squared distance is at least $2-2|W|^{-1/2}$.

The proposition restricts the action of a successful comparison on the final superposition, rather than on every component separately. Our map first relabels the $H$ record. In the leading term this leaves the $K'$ value in $\ket{\phi_W}$. The rotation $R_{x_p}$ of \cref{def:sp-rp} applies $L$ there. Since $L\ket\phi=\ket\bot$, the distance of the resulting value from blank is $\sqrt{2-2\alpha}$. This is the change of representation that a mere relabelling cannot make. \Cref{lem:sp-k-intertwine,lem:sp-h-intertwine} bound its cost on subsequent queries.

The sum of the diagonal contributions to the squared norm in \cref{prop:acmt-l76} is $O(1/\Ncap)$, since the input is normalised and each single-block error is $O(\Ncap^{-1/2})$. The constant lower bound must therefore come from the mixed terms across blocks.

\paragraph{Restricted distinguishers.} The distinguisher $\mathcal A_0$ queries $k,k',h$ directly, which Theorem~VII.10 allows. The proof of Theorem~VII.22 also applies Theorems~VII.10 and~VII.21 to the overwrite sponge ``in the model where both the simulator and the adversary query a truly random permutation $\pi$, and the simulator provides oracles for random functions $h,k,k'$'', and invokes \cite[Lemma~V.3]{ACMT25} to return to the public permutation interface. The change from overwrite to ordinary absorption uses Lemma~V.6. A proof that covers only distinguishers whose queries to $k,k',h$ come in the triples of a permutation evaluation would need new analysis: either a reduction from the sponge that produces only such distinguishers, or a specialisation of the oracle-composition reduction of \cite{ACMT25} to the distinguishers it induces, and, if retaining the same comparison, a justification for the restricted set of reachable states. Neither is in \cite{ACMT25}, and we have not examined whether such a restriction helps.

\subsection{Effect on the indifferentiability claim}\label{sec:acmt-effect}

The comparison that fails is a statement about private registers. To see its effect on the claim about the distinguisher's view, return to the two distances in \cref{fig:acmt-chain}. The proof of \cite[Theorem~VII.22]{ACMT25} adds the bounds of Theorems~VII.10 and~VII.21 by Lemma~III.12. The consistency bound alone controls only the second distance. The subsequent changes of interface use Lemma~V.3 for the public permutation, Lemma~V.6 for ordinary absorption and Claim~III.15 for padding and further squeezing. They still require the first distance to be bounded. Thus the argument does not establish the stated bound
\[
  O\Bigl(l^2\sqrt{q^92^{-\min(r,c)}}+l^3\sqrt[4]{q^52^{-\min(r,c)}}\Bigr)
\]
of Theorem~VII.22. Theorem~II.3 gives this same two-term expression; Theorem~I.2 is an informal summary with a different expression. The constant lower bound for the final comparison also excludes obtaining a vanishing guarantee by merely weakening its query exponent. The collision and preimage bounds of \cite[\S VI]{ACMT25} do not use $V$ and are not affected. Theorem~VII.21 does not use $V$ either; the exponent in its proof is discussed in \cref{rem:acmt-invalid}.

Our \cref{thm:sp-single} gives quantum indifferentiability of the sponge independently of these statements. It uses the decomposition and the overwrite sponge reduction of \cite{ACMT25}, but a simulator whose tail selection differs (\cref{def:sp-tail-selection}) and a comparison isometry that does not map basis states to basis states (\cref{def:sp-J}). In particular this does not prove Theorem~VII.10 for their simulator. The comparisons with the bound of \cite{ACMT25} in \cref{sec:intro,sec:conclusions} are comparisons with the stated bound.

\subsection{Further remarks}\label{sec:acmt-minor}
The preceding conclusion would be the same even if the consistency bound were available in full. We have a separate question about how the proof of that bound accumulates errors. We discuss it first, then record two typographical points and explain why the example for $k'$ does not settle the corresponding question for $k$.

\begin{remark}\label{rem:acmt-invalid}
  Put $\epsilon=2^{-\min(r,c)}$. Equations~(47) and~(48) in the proof of \cite[Theorem~VII.21]{ACMT25} bound the ideal-bad and invalid norms by $\tilde O(\sqrt{t^5\epsilon})$ and $\tilde O(\sqrt{t^7\epsilon})$, respectively. The explanation of (48) cites Lemma~VII.18 and observes that ``only $O(t)$ calls to find-tail are made to reach $\ket{\psi^I_t}$''. Lemma~VII.18 assumes a valid input. With bad norm $\beta$ it gives the upper bound $\tilde O(t\beta+\sqrt{t^5\epsilon})$ for one call. Substituting the order in (47) gives $\tilde O(\sqrt{t^7\epsilon})$ for one call, not an estimate smaller by a factor of $t$. This is an upper bound, not evidence that a call incurs this much error.

  Later inputs are not known to be exactly valid. If $\gamma=\norm{(I-\Pi^v)\psi}$, a direct application to the valid component uses $\norm{\Pi^{\neg\mathrm{ig}}\Pi^v\psi}\le\norm{\Pi^{\neg\mathrm{ig}}\psi}+\gamma$. Thus simply projecting before applying the lemma can introduce a term of order $t\gamma$ in the estimate. We do not see how (48) follows from the stated argument. Lemma~VII.20 uses the invalid norm in the hash-query comparison (49), so the issue affects the stated derivation of Theorem~VII.21. We do not assert that (48) is false or propose a corrected exponent.
\end{remark}

\begin{remark}\label{rem:acmt-typos}
  In the recorded case of the proof of Lemma~VII.6 \cite[App.~A]{ACMT25}, the bound on the set $B$ of bad completions is written $O(t^3n+t^32^{r-c})$, where Lemma~V.18 gives $O(t^3n+t^32^{c-r})$, and a set of size at most $2^c$ is written as a set of size at most $2^{-c}$. These appear to be typographical: the later counts use $2^{c-r}$ and the displayed bound on the sum of absolute amplitudes uses $2^{c/2}$. They are separate from the orthogonality issue.
\end{remark}

\begin{remark}\label{rem:acmt-l75}
  The proof of Lemma~VII.5, for queries to $k$, likewise invokes Lemma~III.7 to fix $H$. The construction above does not transfer directly: a tail through a $K$-record at $x$ needs a $K'$-record at the rate $\rho(x\Vert z\oplus K(x))$, which depends on the value $K(x)$, and at most $t$ such records exist. We have not determined whether Lemma~VII.5 holds as stated. The proof of Theorem~VII.10 uses the corresponding query estimate, Lemma~VII.7, at the $k$ steps.
\end{remark}

\section{Discussion and conclusions}\label{sec:conclusions}\label{sec:comparison}
Consider again the two sessions that start with the same block $A$. In the transcript experiment, the first output must agree in the answers to both $AB$ and $AC$. We obtain it while computing the second output and erase the work before the query ends. In the online experiment, the caller can see the first output before choosing $B$ or $C$. We keep the path work across calls and count a shared cell only once when changing its representation. This difference explains why the two Duplex results have different length dependence.

All our bounds are cubic in the number of queries for the same reason. Each elementary step costs $O(t^2\deltasp)$, where $t$ bounds the number of records. For a query to $k$ or $k'$ this comes from counting $O(t^3\alpha_{\rm sp})$ exceptional values of one record. For a query to $h$ it comes from at most $2t$ rotations, each of which costs $O(t\deltasp)$. Summing over $O(t)$ steps gives $O(t^3\deltasp)$. For the overwrite sponge $t=O(\ell q)$, which gives $\ell^3q^3$, and the sponge makes $O(\ell)$ overwrite queries for each of its queries, which gives $\ell^6q^3$. Write $m=\min(r,c)$. In the bound stated by Alagic et al.~\cite[Theorem~VII.22]{ACMT25}, the two terms have query exponents $m/9$ and $m/5$ at constant scale, ignoring polynomial factors. The first therefore limits the stated guarantee. Our corresponding exponent is $m/6$. Their length factors are $\ell^2$ and $\ell^3$, against $\ell^6$ here. This comparison of exponential scales does not order the bounds for every choice of parameters.

To see the effect of length, compare the two bounds when the maximum transcript depth grows with the total number of calls. A transcript of depth $\ell$ costs at most $2\ell$ overwrite queries (\cref{lem:vector}). For example, if $\ell=p+a=q$, the transcript bound has $\ell^3=q^3$ and $p+2\ell a=O(q^2)$, so the advantage is $O(q^9\deltasp+2^{-b})$, whereas \cref{thm:online} gives $O(q^3\deltasp+2^{-b})$ in the same regime. The difference lies in the access model: a fixed copy of a classical input is part of a classical channel, while a copy of a coherent input can change interference. As in the classical bound of Degabriele et al.~\cite[Theorem~6.1]{DFG23}, an initialisation or an update costs one construction call. Their bound is quadratic in the number of calls and depends on the capacity alone, while ours is cubic and depends on both the rate and the capacity.

\paragraph{Open problems.} The computation of earlier prefixes and the treatment of private session state leave the following questions open:
\begin{itemize}[nosep]
  \item a comparison for transcripts that does not evaluate the overwrite function from the root at each depth, which could also reduce the dependence of the sponge bound on the input length;
  \item a better exponent in the number of queries, and quantum distinguishers that show how far the bounds are from optimal;
  \item a reversible private session interface for online Duplex, and the ideal access with which the public permutation can then be simulated; our online simulator has quantum access to the labels of explicit histories;
  \item a composition theorem for protocols that use the online interface together with other interfaces;
  \item the consistency bound of Alagic et al.\ with a complete proof (\cref{rem:acmt-invalid}), and the status of their Lemma~VII.5 (\cref{rem:acmt-l75}).
\end{itemize}

\clearpage\phantomsection\addcontentsline{toc}{section}{References}
\bibliographystyle{alpha}
\bibliography{files/references}

@article{EPRINT:CPZ24,
  author  = {Joseph Carolan and Alexander Poremba and Mark Zhandry},
  title   = {(Quantum) Indifferentiability and Pre-Computation},
  journal = {{IACR} Communications in Cryptology},
  volume  = {3},
  number  = {2},
  year    = {2026},
  doi     = {10.62056/ak-4c3tw9},
  note    = {Full version: Cryptology ePrint Archive, Paper 2024/1727}
}

@inproceedings{ACMT25,
  author    = {Gorjan Alagic and Joseph Carolan and Christian Majenz and Saliha Tokat},
  title     = {The Sponge is Quantum Indifferentiable},
  booktitle = {2025 {IEEE} 66th Annual Symposium on Foundations of Computer Science ({FOCS})},
  pages     = {2591--2630},
  publisher = {{IEEE}},
  year      = {2025},
  doi       = {10.1109/FOCS63196.2025.00135},
  note      = {Full version: Cryptology ePrint Archive, Paper 2025/731, and arXiv:2504.16887}
}

@inproceedings{EPRINT:Hosoyamada26,
  author    = {Akinori Hosoyamada},
  title     = {The Impossibility of Post-quantum Public Indifferentiability for {M}erkle-{D}amg{\aa}rd},
  booktitle = {Advances in Cryptology -- {CRYPTO} 2026, Part {V}},
  series    = {Lecture Notes in Computer Science},
  volume    = {16804},
  pages     = {532--564},
  publisher = {Springer},
  year      = {2026},
  doi       = {10.1007/978-3-032-35409-9_18},
  note      = {Full version: Cryptology ePrint Archive, Paper 2026/128}
}

@misc{CM26,
  author       = {Joseph Carolan and Christian Majenz},
  title        = {Compressed Permutation Oracles Revisited},
  howpublished = {arXiv:2609.28469 [quant-ph]},
  year         = {2026},
  url          = {https://arxiv.org/abs/2609.28469},
  note         = {Version 1, 23 September 2026}
}

@inproceedings{C:Zhandry19,
  author    = {Mark Zhandry},
  title     = {How to Record Quantum Queries, and Applications to Quantum Indifferentiability},
  booktitle = {Advances in Cryptology -- {CRYPTO} 2019, Part {II}},
  series    = {Lecture Notes in Computer Science},
  volume    = {11693},
  pages     = {239--268},
  publisher = {Springer},
  year      = {2019},
  doi       = {10.1007/978-3-030-26951-7_9},
  note      = {Full version: Cryptology ePrint Archive, Paper 2018/276}
}

@inproceedings{C:ChungEtAl21,
  author    = {Kai-Min Chung and Serge Fehr and Yu-Hsuan Huang and Tai-Ning Liao},
  title     = {On the Compressed-Oracle Technique, and Post-Quantum Security of Proofs of Sequential Work},
  booktitle = {Advances in Cryptology -- {EUROCRYPT} 2021, Part {II}},
  series    = {Lecture Notes in Computer Science},
  volume    = {12697},
  pages     = {598--629},
  publisher = {Springer},
  year      = {2021},
  doi       = {10.1007/978-3-030-77886-6_21},
  note      = {Full version: Cryptology ePrint Archive, Paper 2020/1305}
}

@inproceedings{MaHuang,
  author    = {Fermi Ma and Hsin-Yuan Huang},
  title     = {How to Construct Random Unitaries},
  booktitle = {Proceedings of the 57th Annual {ACM} Symposium on Theory of Computing ({STOC})},
  pages     = {806--809},
  publisher = {{ACM}},
  year      = {2025},
  doi       = {10.1145/3717823.3718254},
  note      = {Full version: arXiv:2410.10116}
}

@inproceedings{TCC:MRH04,
  author    = {Ueli Maurer and Renato Renner and Clemens Holenstein},
  title     = {Indifferentiability, Impossibility Results on Reductions, and Applications to the Random Oracle Methodology},
  booktitle = {Theory of Cryptography Conference, {TCC} 2004},
  series    = {Lecture Notes in Computer Science},
  volume    = {2951},
  pages     = {21--39},
  publisher = {Springer},
  year      = {2004},
  doi       = {10.1007/978-3-540-24638-1_2}
}

@misc{Unr21,
  author       = {Dominique Unruh},
  title        = {Compressed Permutation Oracles (And the Collision-Resistance of Sponge/{SHA3})},
  howpublished = {Cryptology ePrint Archive, Paper 2021/062},
  year         = {2021}
}

@inproceedings{Unr23,
  author    = {Dominique Unruh},
  title     = {Towards Compressed Permutation Oracles},
  booktitle = {Advances in Cryptology -- {ASIACRYPT} 2023, Part {IV}},
  series    = {Lecture Notes in Computer Science},
  volume    = {14441},
  pages     = {369--400},
  publisher = {Springer},
  year      = {2023},
  doi       = {10.1007/978-981-99-8730-6_12}
}

@inproceedings{MMW24,
  author    = {Christian Majenz and Giulio Malavolta and Michael Walter},
  title     = {Permutation Superposition Oracles for Quantum Query Lower Bounds},
  booktitle = {Proceedings of the 57th Annual {ACM} Symposium on Theory of Computing ({STOC})},
  pages     = {1508--1519},
  publisher = {{ACM}},
  year      = {2025},
  doi       = {10.1145/3717823.3718266},
  note      = {Full version: Cryptology ePrint Archive, Paper 2024/1140}
}

@inproceedings{Car25,
  author    = {Joseph Carolan},
  title     = {Compressed Permutation Oracles},
  booktitle = {Proceedings of the 58th Annual {ACM} Symposium on Theory of Computing ({STOC})},
  pages     = {150--161},
  publisher = {{ACM}},
  year      = {2026},
  doi       = {10.1145/3798129.3800736},
  note      = {Full version: arXiv:2509.18586}
}

@misc{CG21,
  author       = {Jan Czajkowski and Alex B. Grilo},
  title        = {On-State Commutativity of Measurements and Joint Distributions of Their Outcomes},
  howpublished = {arXiv:2101.08313 [quant-ph]},
  year         = {2021},
  url          = {https://arxiv.org/abs/2101.08313}
}

@misc{CETU18,
  author       = {Tore Vincent Carstens and Ehsan Ebrahimi and Gelo Noel Tabia and Dominique Unruh},
  title        = {On Quantum Indifferentiability},
  howpublished = {Cryptology ePrint Archive, Paper 2018/257},
  year         = {2018}
}

@inproceedings{Zha21,
  author    = {Mark Zhandry},
  title     = {Redeeming Reset Indifferentiability and Applications to Post-quantum Security},
  booktitle = {Advances in Cryptology -- {ASIACRYPT} 2021, Part {I}},
  series    = {Lecture Notes in Computer Science},
  volume    = {13090},
  pages     = {518--548},
  publisher = {Springer},
  year      = {2021},
  doi       = {10.1007/978-3-030-92062-3_18},
  note      = {Full version: Cryptology ePrint Archive, Paper 2021/288, titled ``Redeeming Reset Indifferentiability and Post-Quantum Groups''}
}

@inproceedings{CGHSU18,
  author    = {Jan Czajkowski and Leon Groot Bruinderink and Andreas H{\"u}lsing and Christian Schaffner and Dominique Unruh},
  title     = {Post-quantum Security of the Sponge Construction},
  booktitle = {Post-Quantum Cryptography -- 9th International Conference, {PQCrypto} 2018},
  series    = {Lecture Notes in Computer Science},
  volume    = {10786},
  pages     = {185--204},
  publisher = {Springer},
  year      = {2018},
  doi       = {10.1007/978-3-319-79063-3_9},
  note      = {Full version: Cryptology ePrint Archive, Paper 2017/771}
}

@inproceedings{CHS19,
  author    = {Jan Czajkowski and Andreas H{\"u}lsing and Christian Schaffner},
  title     = {Quantum Indistinguishability of Random Sponges},
  booktitle = {Advances in Cryptology -- {CRYPTO} 2019, Part {II}},
  series    = {Lecture Notes in Computer Science},
  volume    = {11693},
  pages     = {296--325},
  publisher = {Springer},
  year      = {2019},
  doi       = {10.1007/978-3-030-26951-7_11},
  note      = {Full version: Cryptology ePrint Archive, Paper 2019/069}
}

@misc{CMSZ19,
  author       = {Jan Czajkowski and Christian Majenz and Christian Schaffner and Sebastian Zur},
  title        = {Quantum Lazy Sampling and Game-Playing Proofs for Quantum Indifferentiability},
  howpublished = {Cryptology ePrint Archive, Paper 2019/428; arXiv:1904.11477},
  year         = {2019}
}

@inproceedings{CP24,
  author    = {Joseph Carolan and Alexander Poremba},
  title     = {Quantum One-Wayness of the Single-Round Sponge with Invertible Permutations},
  booktitle = {Advances in Cryptology -- {CRYPTO} 2024, Part {VI}},
  series    = {Lecture Notes in Computer Science},
  volume    = {14925},
  pages     = {218--252},
  publisher = {Springer},
  year      = {2024},
  doi       = {10.1007/978-3-031-68391-6_7},
  note      = {Full version: Cryptology ePrint Archive, Paper 2024/414}
}

@misc{BDPV07,
  author       = {Guido Bertoni and Joan Daemen and Micha{\"e}l Peeters and Gilles {Van Assche}},
  title        = {Sponge Functions},
  howpublished = {{ECRYPT} Hash Workshop},
  month        = may,
  year         = {2007},
  url          = {https://keccak.team/files/SpongeFunctions.pdf}
}

@inproceedings{BDPV08,
  author    = {Guido Bertoni and Joan Daemen and Micha{\"e}l Peeters and Gilles {Van Assche}},
  title     = {On the Indifferentiability of the Sponge Construction},
  booktitle = {Advances in Cryptology -- {EUROCRYPT} 2008},
  series    = {Lecture Notes in Computer Science},
  volume    = {4965},
  pages     = {181--197},
  publisher = {Springer},
  year      = {2008},
  doi       = {10.1007/978-3-540-78967-3_11}
}

@techreport{FIPS202,
  author      = {{National Institute of Standards and Technology}},
  title       = {{SHA-3} Standard: Permutation-Based Hash and Extendable-Output Functions},
  institution = {National Institute of Standards and Technology},
  type        = {Federal Information Processing Standards Publication},
  number      = {{FIPS} 202},
  month       = aug,
  year        = {2015},
  doi         = {10.6028/NIST.FIPS.202}
}

@inproceedings{LM22,
  author    = {Charlotte Lefevre and Bart Mennink},
  title     = {Tight Preimage Resistance of the Sponge Construction},
  booktitle = {Advances in Cryptology -- {CRYPTO} 2022, Part {IV}},
  series    = {Lecture Notes in Computer Science},
  volume    = {13510},
  pages     = {185--204},
  publisher = {Springer},
  year      = {2022},
  doi       = {10.1007/978-3-031-15985-5_7},
  note      = {Full version: Cryptology ePrint Archive, Paper 2022/734}
}

@misc{GG26,
  author       = {Xiaoning Guo and Chun Guo},
  title        = {Revisiting the Quantum Indifferentiability of {M}erkle-{D}amg{\aa}rd: Proof Limitations and Optimal Consistency},
  howpublished = {Cryptology ePrint Archive, Paper 2026/1347},
  year         = {2026}
}

@misc{HHMRS26,
  author       = {Yu-Hsuan Huang and Andreas H{\"u}lsing and Varun Maram and Silvia Ritsch and Abishanka Saha},
  title        = {{F}eistel Tools: Reprogramming and Query-Recording for {QRP}s},
  howpublished = {Cryptology ePrint Archive, Paper 2026/146},
  year         = {2026}
}

@misc{FLMNW26,
  author       = {Ben Foxman and Alex Lombardi and Fermi Ma and Barak Nehoran and John Wright},
  title        = {Quantum Lazy Sampling and Path Recording for Any Group},
  howpublished = {arXiv:2606.30281},
  year         = {2026}
}

@inproceedings{DFG23,
  author    = {Jean Paul Degabriele and Marc Fischlin and J{\'e}r{\^o}me Govinden},
  title     = {The Indifferentiability of the {Duplex} and Its Practical Applications},
  booktitle = {Advances in Cryptology -- ASIACRYPT 2023},
  year      = {2023},
  pages     = {237--269},
  doi       = {10.1007/978-981-99-8742-9_8},
  note      = {Full version: Cryptology ePrint Archive, Paper 2026/1275}
}

@inproceedings{Duplex12,
  author    = {Guido Bertoni and Joan Daemen and Micha{\"e}l Peeters and Gilles Van Assche},
  title     = {Duplexing the Sponge: Single-Pass Authenticated Encryption and Other Applications},
  booktitle = {Selected Areas in Cryptography},
  year      = {2012},
  pages     = {320--337},
  doi       = {10.1007/978-3-642-28496-0_19}
}

@misc{CSF11,
  author = {Guido Bertoni and Joan Daemen and Micha{\"e}l Peeters and Gilles Van Assche},
  title  = {Cryptographic sponge functions},
  year   = {2011},
  note   = {Version 0.1, 14 January 2011. \url{https://keccak.team/files/CSF-0.1.pdf}}
}
\clearpage\renewcommand{\theHtable}{index.\arabic{page}}\phantomsection\section*{Index of notation}\addcontentsline{toc}{section}{Index of notation}
\paragraph{Conventions.} Lower-case letters denote blocks, addresses and counts. Capitals denote registers, tables and operators. We use Greek letters for states, permutations and error parameters. In \cref{sec:sp-main} the counting parameter is $\alpha_{\rm sp}$ and the size of the rate alphabet is $2^r$. In the Duplex results $a$ counts transcript queries or online calls and $\RO$ is the shared label function. In the example of \cref{sec:online} the italic letters $A,B$ are blocks, not the experiments $\mathsf A,\mathsf B$. A subscript on $b$, as in $b_R,b_I,b_*$, marks a bad norm and not the width. In \cref{sec:acmt} we use the local notation of the quoted statements.
\begingroup\renewcommand{\arraystretch}{1.22}
\begin{longtable}{@{}p{.22\linewidth}p{.46\linewidth}p{.245\linewidth}@{}}
  \toprule\emph{Symbol}&\emph{Meaning}&\emph{Defined in}\\\midrule\endhead
  \multicolumn{3}{@{}l}{\bfseries Queries and states (\cref{sec:prelim})}\\[2pt]
  $O_f,\mathsf{Add}_Y^v$&XOR query and addition of $v$&\cref{def:additive-oracle}, \cpageref{def:additive-oracle}\\
  $\Dist,\Sim$&Distinguisher and simulator&\cref{def:q2}, \cpageref{def:q2}\\
  $\ket\bot,\ket\phi$&Blank and uniform defined values&\cref{def:cfo}, \cpageref{def:cfo}\\
  $L,L_x$&Compression reflection at one cell&\cref{def:cfo}, \cpageref{def:cfo}\\
  $\Rd_x,\cO_x$&Plain and compressed value reads&\cref{def:cfo}, \cpageref{def:cfo}\\
  $M$&Number of defined values of a register&\cref{lem:small-set}, \cpageref{lem:small-set}\\
  $\Pi_{\mathrm{val},x},\Pi_{\mathrm{val}}$&Local and full validity tests&\cref{def:sp-valid}, \cpageref{def:sp-valid}\\
  $J_i,d_i$&Comparison map and state distance&\cref{sec:prelim:hybrid}, \cpageref{sec:prelim:hybrid}\\
  $M_i,O_i$&Reference step and target step&\cref{def:comparison-isometry}, \cpageref{def:comparison-isometry}\\
  $\mathsf E_0,\mathsf E_1,\mathsf E_2$&Real, simulated and ideal experiments&\cref{sec:overview-distances}, \cpageref{sec:overview-distances}\\
  \multicolumn{3}{@{}l}{\bfseries Parameters and results (\cref{sec:main-results})}\\[2pt]
  $b,r,c,m$&Width, rate, capacity, smaller part&\cref{eq:sp-params}, \cpageref{eq:sp-params}\\
  $\Ncap,\deltasp,\alpha_{\rm sp}$&Alphabet size, error scale and count&\cref{eq:sp-params}, \cpageref{eq:sp-params}\\
  $S_i,v_i,\Sp$&State, output and sponge&\cref{def:sp}, \cpageref{def:sp}\\
  $q,\ell$&Query and input length bounds&\cref{thm:sp-single}, \cpageref{thm:sp-single}\\
  $\PAD,\bar\ell,s$&Padding, extended depth, output limit&\cref{thm:sp-xof}, \cpageref{thm:sp-xof}\\
  $\Dup,\Hist^{\RO}$&Real and ideal transcript oracles&\cref{def:dup}, \cpageref{def:dup}\\
  $p,a,\ell$&Primitive queries, transcript queries, depth&\cref{thm:transcript}, \cpageref{thm:transcript}\\
  $\ORO^{\RO}$&Session service with shared labels&\cref{def:sessions}, \cpageref{def:sessions}\\
  \multicolumn{3}{@{}l}{\bfseries Overwrite paths (\cref{sec:sp-main})}\\[2pt]
  $\pi,\rho$&Public and auxiliary permutations&\cref{def:sp-decomp}, \cpageref{def:sp-decomp}\\
  $k,k',h$&Capacity masks and rate mask&\cref{def:sp-decomp}, \cpageref{def:sp-decomp}\\
  $\MSp,\sigma$&Overwrite sponge and its input&\cref{def:sp-msp}, \cpageref{def:sp-msp}\\
  $x_i,w_i,z_i$&Intermediate pair and new capacity&\cref{eq:sp-msp}, \cpageref{eq:sp-msp}\\
  $K,K',H,F$&Function and ideal databases&\cref{def:sp-tail}, \cpageref{def:sp-tail}\\
  $G_R,G_I,G_W$&Real, ideal and weak goodness&\cref{def:sp-goodness}, \cpageref{def:sp-goodness}\\
  $S_z$&Simulated answer at capacity $z$&\cref{def:sp-simulator}, \cpageref{def:sp-simulator}\\
  \multicolumn{3}{@{}l}{\bfseries Comparison and estimates (\cref{sec:sp-main})}\\[2pt]
  $\beta,\lambda$&Rate and shifted-collision counts&\cref{def:sp-beta-lambda}, \cpageref{def:sp-beta-lambda}\\
  $n^{\mathrm R}_t,n^{\mathrm I}_t,n^{\mathrm{tl}}_t$&Exceptional assignment counts&\cref{lem:sp-counts}, \cpageref{lem:sp-counts}\\
  $\kappa_t$&Transition from good to bad&\cref{eq:sp-kappa}, \cpageref{eq:sp-kappa}\\
  $\eta_t$&Validity loss relative to bad norm&\cref{eq:sp-eta}, \cpageref{eq:sp-eta}\\
  $V$&Record relabelling&\cref{def:sp-V}, \cpageref{def:sp-V}\\
  $\mathcal C$&Complete-state subspace&\cref{def:sp-complete}, \cpageref{def:sp-complete}\\
  $\Pi_{p,x},R_p$&Target test and rotation for prefix $p$&\cref{def:sp-rp}, \cpageref{def:sp-rp}\\
  $U,J$&Rotation product and isometry&\cref{def:sp-J}, \cpageref{def:sp-J}\\
  $F_0$&Set of occupied inputs of $F$&\cref{def:sp-J}, \cpageref{def:sp-J}\\
  $n^{\mathrm W}_t,\nu_t$&Weak-goodness count and rotation error&\cref{eq:sp-nu}, \cpageref{eq:sp-nu}\\
  $P,Q,\widehat R$&Path test, skip test, protected rotation&\cref{def:sp-protect}, \cpageref{def:sp-protect}\\
  $A_z$&Product protecting a queried path&\cref{def:sp-Az}, \cpageref{def:sp-Az}\\
  $P_R,P_I$&Ordered tests for the two experiments&\cref{def:sp-projected}, \cpageref{def:sp-projected}\\
  $\gamma_t$&Fresh validity loss at a query to $h$&\cref{eq:sp-epsilon}, \cpageref{eq:sp-epsilon}\\
  $b_R$&Real-bad norm of a state&\cref{lem:sp-h-validity}, \cpageref{lem:sp-h-validity}\\
  $U_{\rm path}$&Retained path evaluation&\cref{def:sp-onehash-ops}, \cpageref{def:sp-onehash-ops}\\
  $O_R,O_I$&Induced and ideal construction queries&\cref{def:sp-onehash-ops}, \cpageref{def:sp-onehash-ops}\\
  $b_I$&Ideal-bad norm of a state&\cref{lem:sp-onehash}, \cpageref{lem:sp-onehash}\\
  $b_*$&Bad norm of the current trajectory vector&\cref{eq:sp-B}, \cpageref{eq:sp-B}\\
  $T(g)$&Ordinary table from overwrite table&\cref{def:sp-triangular}, \cpageref{def:sp-triangular}\\
  \multicolumn{3}{@{}l}{\bfseries Online comparison (\cref{sec:online})}\\[2pt]
  $\mathsf A,\mathsf B$&Induced computation and ideal service&\cref{def:online-worlds}, \cpageref{def:online-worlds}\\
  $\Lambda,w$&Session log and path work&\cref{def:log}, \cpageref{def:log}\\
  $\pin(w)$&Distinct pinned cells&\cref{def:pins}, \cpageref{def:pins}\\
  $\mathcal P_\Lambda,\mathcal A_\Lambda$&Visited prefixes and block values&\cref{lem:alias}, \cpageref{lem:alias}\\
  $\Vf$&Validity on unpinned cells&\cref{def:mixed}, \cpageref{def:mixed}\\
  $\zeta_j,\theta_j$&Reference and discarded vector&\cref{eq:mixed}, \cpageref{eq:mixed}\\
  $\keepmap_j,\erasemap_j$&Maps keeping and erasing work&\cref{def:maps}, \cpageref{def:maps}\\
  $U_\Lambda$&Fixed schedule of rotations&\cref{lem:fixed}, \cpageref{lem:fixed}\\
  \multicolumn{3}{@{}l}{\bfseries Earlier comparison (\cref{sec:acmt})}\\[2pt]
  $V_c$&Basis map of Alagic et al.&\cref{sec:acmt-setting}, \cpageref{sec:acmt-setting}\\
  $E,W,\phi_W$&Excluded set, complement, uniform state&\cref{sec:acmt-counter}, \cpageref{sec:acmt-counter}\\
  $\psi,\xi$&Compression and query witnesses&\cref{sec:acmt-counter}, \cpageref{sec:acmt-counter}\\
  \bottomrule\end{longtable}\addtocounter{table}{-1}
\endgroup

\clearpage\renewcommand{\theHtable}{glossary.\arabic{page}}\phantomsection\section*{Glossary of terms}\addcontentsline{toc}{section}{Glossary of terms}
\begingroup\renewcommand{\arraystretch}{1.12}
\begin{longtable}{@{}p{.25\linewidth}p{.46\linewidth}p{.215\linewidth}@{}}
  \toprule\emph{Term}&\emph{Meaning}&\emph{Defined in}\\\midrule\endhead
  Absorption&Add a block to the rate and apply $\pi$.&\cref{def:sp}, \cpageref{def:sp}\\
  Address&Content of an address register: the input at which a query reads.&\cref{def:cfo}, \cpageref{def:cfo}\\
  Capacity&Part unchanged by block addition.&\cref{def:sp}, \cpageref{def:sp}\\
  Cell&Value register of one input of a database.&\cref{def:sp-valid}, \cpageref{def:sp-valid}\\
  Clean circuit&Circuit that returns its workspace to zero.&\cref{sec:prelim-clean}, \cpageref{sec:prelim-clean}\\
  Comparison isometry&Isometry acting on private registers.&\cref{def:comparison-isometry}, \cpageref{def:comparison-isometry}\\
  Complete state&Every occupied input of $F$ has a recorded path.&\cref{def:sp-complete}, \cpageref{def:sp-complete}\\
  Compressed query&Read between two local reflections.&\cref{def:cfo}, \cpageref{def:cfo}\\
  Consistency distance&Simulated construction against the ideal function.&\cref{sec:overview-distances}, \cpageref{sec:overview-distances}\\
  Database&Partial table in the computational basis.&\cref{def:bg-database}, \cpageref{def:bg-database}\\
  Defect&Error of one step of a comparison, $\norm{(OJ-JM)\zeta}$.&\cref{def:comparison-isometry}, \cpageref{def:comparison-isometry}\\
  Deletion&Remove one specified record.&\cref{def:sp-deletion}, \cpageref{def:sp-deletion}\\
  Duplex transcript&Rate responses along one input path.&\cref{def:dup}, \cpageref{def:dup}\\
  Elementary step&Primitive query or step of a construction circuit.&\cref{sec:overview-steps}, \cpageref{sec:overview-steps}\\
  Erasing map&Map erasing the copies of the mixed reference.&\cref{def:maps}, \cpageref{def:maps}\\
  Exceptional value&Value of a cell that makes the database bad.&\cref{lem:sp-counts}, \cpageref{lem:sp-counts}\\
  External query&Query made by the distinguisher.&\cref{sec:overview-steps}, \cpageref{sec:overview-steps}\\
  Free cell&Cell outside the set of pins.&\cref{def:pins}, \cpageref{def:pins}\\
  Head&Last intermediate rate of a tail.&\cref{def:sp-tail}, \cpageref{def:sp-tail}\\
  Ideal goodness&Real goodness, no $H$ record at a tailed capacity.&\cref{def:sp-goodness}, \cpageref{def:sp-goodness}\\
  Intermediate pair&Inner permutation output on a path.&\cref{def:sp-intermediate}, \cpageref{def:sp-intermediate}\\
  Internal query&Query made by a circuit of the experiment.&\cref{sec:overview-steps}, \cpageref{sec:overview-steps}\\
  Keeping map&Map compressing the pinned cells, keeping the copies.&\cref{def:maps}, \cpageref{def:maps}\\
  Mixed reference&Reference with decompressed path cells.&\cref{def:mixed}, \cpageref{def:mixed}\\
  Online experiment&Classical calls to the session service.&\cref{def:online-game}, \cpageref{def:online-game}\\
  Online random oracle&Sessions sharing random history labels.&\cref{def:sessions}, \cpageref{def:sessions}\\
  Overwrite function&Function of the inputs of the overwrite sponge, such as $\MSp$ or $F$.&\cref{sec:overview-overwrite}, \cpageref{sec:overview-overwrite}\\
  Overwrite sponge&Replace the rate by the next block in each round.&\cref{def:sp-msp}, \cpageref{def:sp-msp}\\
  Path&Cells read by the rounds of an overwrite input.&\cref{def:sp-msp}, \cpageref{def:sp-msp}\\
  Path work&Workspace retained by a path circuit: addresses, responses and intermediate states.&\cref{def:sp-onehash-ops}, \cpageref{def:sp-onehash-ops}\\
  Pinned cell&Cell read by a session path and left decompressed.&\cref{def:pins}, \cpageref{def:pins}\\
  Prefix rotation&The operator $R_p$: the reflection $L$ at the last $K'$ cell of the prefix $p$.&\cref{def:sp-rp}, \cpageref{def:sp-rp}\\
  Primitive distance&Real functions against the simulator.&\cref{sec:overview-distances}, \cpageref{sec:overview-distances}\\
  Protected product&Rotations, skipping targets on the queried path.&\cref{def:sp-Az}, \cpageref{def:sp-Az}\\
  Protected rotation&Rotation skipped on the queried path.&\cref{def:sp-protect}, \cpageref{def:sp-protect}\\
  Real goodness&Unique tails, distinct intermediate rates.&\cref{def:sp-goodness}, \cpageref{def:sp-goodness}\\
  Record&An occupied input and its value.&\cref{def:sp-valid}, \cpageref{def:sp-valid}\\
  Reference, target&The two experiments of a comparison, with states $\zeta_i$ and $\psi_i$.&\cref{def:comparison-isometry}, \cpageref{def:comparison-isometry}\\
  Relabelling&Move each tailed $H$-record to the input of $F$ given by its tail.&\cref{def:sp-V}, \cpageref{def:sp-V}\\
  Round&Computation for one block of an overwrite input.&\cref{def:sp-msp}, \cpageref{def:sp-msp}\\
  Selector&The operator $S_z$ that answers a simulated query to $h$.&\cref{def:sp-simulator}, \cpageref{def:sp-simulator}\\
  Session log&Ordered private copy of classical calls.&\cref{def:log}, \cpageref{def:log}\\
  Tail&Overwrite input whose path is recorded and ends at a capacity.&\cref{def:sp-tail}, \cpageref{def:sp-tail}\\
  Triangular transformation&Relabel a path using earlier outputs.&\cref{def:sp-triangular}, \cpageref{def:sp-triangular}\\
  Uniform record bound&Bound $t$ on the records per function along a trajectory.&\cref{def:sp-projected}, \cpageref{def:sp-projected}\\
  Validity&Orthogonal to the uniform value state.&\cref{def:sp-valid}, \cpageref{def:sp-valid}\\
  Weak goodness&Unique tails, one pair per occupied $K'$ input.&\cref{def:sp-goodness}, \cpageref{def:sp-goodness}\\
  \bottomrule\end{longtable}\addtocounter{table}{-1}
\endgroup

\clearpage\phantomsection\addcontentsline{toc}{section}{List of figures}\renewcommand{\listfigurename}{List of figures}%
{\hypersetup{linkcolor=pagefg}\listoffigures}
\clearpage\phantomsection\section*{Appendix}\addcontentsline{toc}{section}{Appendix}
{\it
  The appendix has the following four sections containing deferred material from the main body:
  \begin{itemize}
    \item \Cref{app:background} gives the facts about reduced states and compression used in \cref{sec:prelim};
    \item \Cref{app:sponge-proofs} gives the path counts, rotation estimates and query comparisons used in \cref{sec:sp-main};
    \item \Cref{app:online} proves the estimates for retained and erased paths in \cref{sec:online};
    \item \Cref{app:acmt} gives the calculations behind the counterexamples in \cref{sec:acmt}.
  \end{itemize}
}
\appendix\crefalias{section}{appendix}
\section{Mathematical and quantum background}\label{app:background}

The proofs compare states that include the private registers of the oracles, although the distinguisher sees only its own registers. We first justify this way of bounding the advantage. We then show that replacing a full function table by a compressed database preserves the distinguisher's state, and derive the small-set estimate used in \cref{sec:sp-proof-comparison}.

\subsection{Quantum information}\label{app:bg-quantum}

All Hilbert spaces are finite-dimensional. A vector is written $\ket\psi$, its conjugate-transpose $\bra\psi$, and the inner product $\braket{\phi|\psi}$, linear in the second argument. The operator $\ket\psi\!\bra\phi$ maps $\ket\chi$ to $\braket{\phi|\chi}\ket\psi$; in particular $\ket\psi\!\bra\psi$ is the orthogonal projector onto $\ket\psi$ when $\norm{\ket\psi}=1$.

\begin{definition}[Registers and states]\label{def:bg-register}
  A \emph{register} with classical alphabet $X$ is the space $\mathcal H(X)=\CC^X$ with orthonormal \emph{computational basis} $\{\ket x:x\in X\}$. Several registers together form the tensor product, with basis $\ket x\ket y=\ket x\otimes\ket y$. A \emph{pure state} is a unit vector. An operator $X$ is \emph{Hermitian} if $X=X^\dagger$, a \emph{projector} if in addition $X^2=X$, and we write $X\le Y$ when $Y-X$ is positive semidefinite. A general (mixed) state is a \emph{density operator} $\varrho\ge0$ with $\operatorname{Tr}\varrho=1$; the pure state $\ket\psi$ has density operator $\ket\psi\!\bra\psi$.
\end{definition}

\begin{definition}[Partial trace and purification]\label{def:bg-partial-trace}
  For registers $\mathcal A\otimes\mathcal B$, the \emph{partial trace} $\operatorname{Tr}_{\mathcal B}$ is the linear map with $\operatorname{Tr}_{\mathcal B}(X\otimes Y)=(\operatorname{Tr}Y)\,X$, and $\varrho_{\mathcal A}\defeq\operatorname{Tr}_{\mathcal B}\varrho$ is the \emph{reduced state} of $\varrho$ on $\mathcal A$. A \emph{purification} of a state $\varrho$ on $\mathcal A$ is a unit vector on $\mathcal A\otimes\mathcal B$ whose reduced state is $\varrho$.
\end{definition}
\noindent The partial trace describes what remains when $\mathcal B$ is discarded: for every operator $E$ on $\mathcal A$, $\operatorname{Tr}(E\varrho_{\mathcal A})=\operatorname{Tr}((E\otimes I)\varrho)$. Concretely, write a vector on $\mathcal A\otimes\mathcal B$ as $\ket\psi=\sum_i\ket{a_i}\otimes\ket{\beta_i}$ for an orthonormal basis $\{\ket{a_i}\}$ of $\mathcal A$ and arbitrary vectors $\ket{\beta_i}\in\mathcal B$. Then its reduced state on $\mathcal A$ is
\begin{equation}\label{eq:bg-reduced}
  \varrho_{\mathcal A}=\operatorname{Tr}_{\mathcal B}\ket\psi\!\bra\psi=\sum_{i,j}\braket{\beta_j|\beta_i}\,\ket{a_i}\!\bra{a_j}.
\end{equation}
So the reduced state depends on the $\mathcal B$ parts only through their inner products. If $\varrho=\sum_k\lambda_k\ket{e_k}\!\bra{e_k}$ is a spectral decomposition, then $\sum_k\sqrt{\lambda_k}\ket{e_k}\ket k$ is a purification of $\varrho$. In the same way a random function $F$ with distribution $\mu$ is purified as $\sum_F\sqrt{\mu(F)}\ket F$. If every later operation is controlled on $\ket F$ and leaves it unchanged, the final state is $\sum_F\sqrt{\mu(F)}\ket F\otimes\ket{\psi_F}$, where $\ket{\psi_F}$ is the state of the experiment run with the fixed function $F$, and by \eqref{eq:bg-reduced} its reduced state is $\sum_F\mu(F)\ket{\psi_F}\!\bra{\psi_F}$: exactly the experiment in which $F$ is sampled classically from $\mu$.

\begin{definition}[Isometry]\label{def:bg-isometry}
  A linear map $V\colon\mathcal H\to\mathcal H'$ is an \emph{isometry} if $V^\dagger V=I$, that is, if it preserves inner products. A \emph{unitary} is a surjective isometry.
\end{definition}
\noindent The comparison maps of this paper are isometries between oracle registers, and they are harmless for the distinguisher for the following reason.

\begin{fact}\label{fact:isometry-reduced}
  Let $\ket\psi$ be a vector on $\mathcal A\otimes\mathcal O$ and $V\colon\mathcal O\to\mathcal O'$ an isometry. Then $(I\otimes V)\ket\psi$ and $\ket\psi$ have the same reduced state on $\mathcal A$.
\end{fact}

\begin{proof}
  Write $\ket\psi=\sum_i\ket{a_i}\otimes\ket{\beta_i}$, so that $(I\otimes V)\ket\psi=\sum_i\ket{a_i}\otimes V\ket{\beta_i}$. Since $\braket{V\beta_j|V\beta_i}=\braket{\beta_j|\beta_i}$, formula \eqref{eq:bg-reduced} gives the same operator in both cases.
\end{proof}

\begin{definition}[Trace distance]\label{def:bg-trace-distance}
  The \emph{trace norm} $\norm X_1$ of a Hermitian operator $X$ is the sum of the absolute values of its eigenvalues, and the \emph{trace distance} of two states $\varrho,\varrho'$ is $\tracedist\varrho{\varrho'}$.
\end{definition}
\noindent Write $\Delta=\varrho-\varrho'=\Delta_+-\Delta_-$ with $\Delta_\pm\ge0$ supported on the positive and the negative eigenspaces of $\Delta$. Since $\operatorname{Tr}\Delta=0$, we have $\operatorname{Tr}\Delta_+=\operatorname{Tr}\Delta_-=\tracedist\varrho{\varrho'}$.

\begin{fact}\label{fact:td-measure}
  For every operator $0\le E\le I$, $|\operatorname{Tr}(E(\varrho-\varrho'))|\le\tracedist\varrho{\varrho'}$, with equality when $E$ is the projector onto the positive eigenspace of $\varrho-\varrho'$. Consequently, if a distinguisher outputs $1$ by applying a two-outcome measurement to a register in state $\varrho$ or $\varrho'$, its advantage is at most $\tracedist\varrho{\varrho'}$.
\end{fact}

\begin{proof}
  $\operatorname{Tr}(E\Delta)=\operatorname{Tr}(E\Delta_+)-\operatorname{Tr}(E\Delta_-)$, and $0\le\operatorname{Tr}(E\Delta_\pm)\le\operatorname{Tr}\Delta_\pm$ because $0\le E\le I$. Hence $-\operatorname{Tr}\Delta_-\le\operatorname{Tr}(E\Delta)\le\operatorname{Tr}\Delta_+$, and both bounds equal $\tracedist\varrho{\varrho'}$ in absolute value. The projector onto the positive eigenspace gives $\operatorname{Tr}(E\Delta)=\operatorname{Tr}\Delta_+$. A two-outcome measurement outputs $1$ with probability $\operatorname{Tr}(E\varrho)$ for some $0\le E\le I$, which gives the last claim.
\end{proof}

\begin{fact}\label{fact:partial-trace}
  For states $\varrho,\varrho'$ on $\mathcal A\otimes\mathcal B$, $\tracedist{\operatorname{Tr}_{\mathcal B}\varrho}{\operatorname{Tr}_{\mathcal B}\varrho'}\le\tracedist\varrho{\varrho'}$.
\end{fact}

\begin{proof}
  Let $E$ be the projector of \cref{fact:td-measure} for the reduced states. Then $\tracedist{\varrho_{\mathcal A}}{\varrho'_{\mathcal A}}=\operatorname{Tr}(E(\varrho_{\mathcal A}-\varrho'_{\mathcal A}))=\operatorname{Tr}((E\otimes I)(\varrho-\varrho'))\le\tracedist\varrho{\varrho'}$, by \cref{fact:td-measure} applied to $E\otimes I$.
\end{proof}

So discarding a register can only make two states harder to tell apart. For pure states the trace distance has a closed form, and it is controlled by the Euclidean distance of the vectors. This is the inequality that ends every comparison of experiments in the paper.

\begin{fact}\label{fact:pure-td}
  For unit vectors $\ket\Psi,\ket\Phi$,
  \[
    \tracedist{\ket\Psi\!\bra\Psi}{\ket\Phi\!\bra\Phi}=\sqrt{1-|\braket{\Psi|\Phi}|^2}\le\norm{\ket\Psi-\ket\Phi}.
  \]
  If $\ket\Psi,\ket\Phi$ live on $\mathcal A\otimes\mathcal B$ and $\varrho_\Psi,\varrho_\Phi$ are their reduced states on $\mathcal A$, then $\tracedist{\varrho_\Psi}{\varrho_\Phi}\le\norm{\ket\Psi-\ket\Phi}$.
\end{fact}

\begin{proof}
  Let $a=|\braket{\Psi|\Phi}|$ and $\Delta=\ket\Psi\!\bra\Psi-\ket\Phi\!\bra\Phi$. The operator $\Delta$ is Hermitian, acts on the span of $\ket\Psi$ and $\ket\Phi$, and has trace $0$, so its nonzero eigenvalues are $\lambda$ and $-\lambda$ for some $\lambda\ge0$, and the trace distance is $\lambda$. Now $\operatorname{Tr}\Delta^2=2\lambda^2$, and expanding the square gives $\operatorname{Tr}\Delta^2=1+1-2a^2$. Hence $\lambda=\sqrt{1-a^2}$. On the other side, $\norm{\ket\Psi-\ket\Phi}^2=2-2\operatorname{Re}\braket{\Psi|\Phi}\ge2-2a$, and $2-2a-(1-a^2)=(1-a)^2\ge0$. So $1-a^2\le\norm{\ket\Psi-\ket\Phi}^2$. The statement for reduced states follows from \cref{fact:partial-trace}.
\end{proof}

\paragraph{Comparing experiments.}
Put together, these facts give the reduction used in \cref{sec:prelim:hybrid}. Let $\phi$ and $\psi$ be the final purified states of the real and the ideal experiment and $M$ an isometry on the oracle registers. The distinguisher's output is a measurement of its registers $\mathcal A$, so by \cref{fact:td-measure} its advantage is at most the trace distance of the reduced states of $\psi$ and $\phi$ on $\mathcal A$. By \cref{fact:isometry-reduced} the reduced state of $\phi$ equals that of $M\phi$, and by \cref{fact:pure-td} the advantage is at most $\norm{\psi-M\phi}$, which \eqref{eq:telescope} bounds query by query.

\subsection{Compressed function oracles}\label{app:bg-cfo}

We now apply the invariance of the reduced state to a change of basis on a function table. We use the construction of Zhandry~\cite{C:Zhandry19} for a uniformly random function $F\colon X\to Y$, where $Y$ is a finite abelian group of size $M$, in the notation of \cref{def:cfo}, and prove the statements made there.

Purify $F$ with one value register for each input $x$, with basis $Y$, in the product state $\bigotimes_x\ket\phi_x$. This is $\sum_F M^{-|X|/2}\ket F$, the purification of the uniform distribution. The purified query is $\Rd=\sum_x\ket x\!\bra x\otimes \Rd_x$, where $\Rd_x$ adds the content of register $x$ to the response: $\Rd_x\ket r\ket u_x=\ket{r+u}\ket u_x$. Enlarge each value register to the basis $Y\cup\{\bot\}$, and let $\Rd_x$ act as the identity when register $x$ holds $\bot$. Since the purified experiment never leaves the span of $Y$, the enlargement changes nothing.

\paragraph{Compression.}
Let $L_x$ be the reflection $L$ of \cref{def:cfo} on register $x$, and $C=\prod_xL_x$. The factors act on different registers, so they commute, and $C^2=I$ because $L^2=I$. Here $X^v$ denotes addition in the response group. The compressed oracle is $\cO=\sum_x\ket x\!\bra x\otimes\cO_x$ with $\cO_x=L_x\Rd_xL_x$, and its database starts in $\bigotimes_x\ket\bot_x$.

\begin{fact}\label{fact:cfo-exact}
  $C\bigotimes_x\ket\phi_x=\bigotimes_x\ket\bot_x$ and $C\Rd C=\cO$. Consequently, for every distinguisher the state of the compressed experiment after each step is $(I\otimes C)$ applied to the state of the purified experiment, and the two experiments give the distinguisher the same reduced state. In particular the compressed oracle is a perfect simulation of a uniformly random function.
\end{fact}

\begin{proof}
  $L\ket\phi=\ket\bot$ on every register, which gives the first identity. For the second, $C$ commutes with the input projectors $\ket x\!\bra x$, and $L_{x'}$ commutes with $\Rd_x$ for $x'\ne x$ because they act on different registers; so $C\Rd_xC=L_x\Rd_xL_x\prod_{x'\ne x}L_{x'}^2=L_x\Rd_xL_x$. Distinguisher operations act on other registers and commute with $C$. By induction on the steps, the compressed state is $(I\otimes C)$ times the purified state, and \cref{fact:isometry-reduced} applies to the unitary $C$. The last claim follows by tracing out the table.
\end{proof}

\begin{definition}[Database]\label{def:bg-database}
  A computational basis state of the enlarged registers is a \emph{database}: a partial function $D$ from $X$ to $Y$, where $D(x)=u$ if register $x$ holds $u\in Y$ and $x\notin\operatorname{dom}D$ if it holds $\bot$. Its \emph{size} is $|D|=|\operatorname{dom}D|$, and an input $x$ is \emph{recorded} in $D$ if $x\in\operatorname{dom}D$.
\end{definition}
\paragraph{Proof of \cref{lem:small-set}.}
Let $\mathcal B$ denote the other database registers of \cref{lem:small-set}. In this proof write $b$ for their basis label $D_0$. Decompose the state along the basis of $\mathcal B$ as $\psi=\sum_b\ket b\otimes\psi_b$, where $\psi_b$ lies on the value register and the remaining registers. The reflection $L$ acts on the value register only, and $\Pi_{\mathcal S}$ acts on the block of $b$ as $\Pi_{\mathcal S_b}\otimes I$, where $\Pi_{\mathcal S_b}$ projects onto $\operatorname{span}\{\ket u:u\in \mathcal S_b\}$. Both operators therefore preserve the orthogonal blocks $\ket b\otimes(\cdot)$, and it suffices to prove the two bounds in one block with $|\mathcal S_b|\le s$, and then to sum the squares over $b$.

For the first bound, write $\Pi_{\mathcal S_b}\psi_b=\sum_{u\in \mathcal S_b}\ket u\otimes a_u$ with vectors $a_u$ on the remaining registers. By the action of $L$ on defined values, $(L-I)\ket u=M^{-1/2}(\ket\bot-\ket\phi)=\sqrt{2/M}\,\ket e$ for every $u\in Y$. Hence
\[
  (L-I)\Pi_{\mathcal S_b}\psi_b=\sqrt{2/M}\,\ket e\otimes\sum_{u\in \mathcal S_b}a_u,\qquad
  \Bigl\lVert\sum_{u\in \mathcal S_b}a_u\Bigr\rVert\le\sqrt{|\mathcal S_b|}\Bigl(\sum_{u\in \mathcal S_b}\norm{a_u}^2\Bigr)^{1/2}=\sqrt{|\mathcal S_b|}\,\norm{\Pi_{\mathcal S_b}\psi_b},
\]
where the inequality is the Cauchy--Schwarz inequality for vector-valued sums. Together with $|\mathcal S_b|\le s$ this gives $\norm{(L-I)\Pi_{\mathcal S_b}\psi_b}\le\sqrt{2s/M}\,\norm{\Pi_{\mathcal S_b}\psi_b}$.

For the second bound, $\Pi_{\mathcal S_b}L\psi_b=\Pi_{\mathcal S_b}\psi_b+\Pi_{\mathcal S_b}(L-I)\psi_b$ and $L-I=-2\ket e\!\bra e$. So $\Pi_{\mathcal S_b}(L-I)\psi_b=-2\,\Pi_{\mathcal S_b}\ket e\otimes w_b$ with $w_b=(\bra e\otimes I)\psi_b$ and $\norm{w_b}\le\norm{\psi_b}$. Since $\mathcal S_b\subseteq Y$, $\Pi_{\mathcal S_b}\ket\bot=0$ and $\Pi_{\mathcal S_b}\ket e=-(2M)^{-1/2}\sum_{u\in \mathcal S_b}\ket u$, whose norm is $\sqrt{|\mathcal S_b|/2M}\le\sqrt{s/2M}$. Hence $\norm{\Pi_{\mathcal S_b}(L-I)\psi_b}\le\sqrt{2s/M}\,\norm{\psi_b}$.

Summing the squares of the block bounds gives
\[
  \norm{(L-I)\Pi_{\mathcal S}\psi}\le\sqrt{2s/M}\,\norm{\Pi_{\mathcal S}\psi},\qquad
  \norm{\Pi_{\mathcal S}(L-I)\psi}\le\sqrt{2s/M}\,\norm\psi,
\]
and the triangle inequality gives the second claim of the lemma. The last claim is the first with $s=|\mathcal S|$. \qed

\section{Deferred sponge proofs}\label{app:sponge-proofs}

We prove the counting and rotation estimates used to compare primitive queries. We then bound the two distances for the overwrite sponge. Except in \cref{app:sp-perm-proof}, we fix a permutation satisfying $\beta,\lambda\le C_0\alpha_{\rm sp}$ as in \cref{lem:sp-perm}.

\subsection{Permutation event}\label{app:sp-perm-proof}

A new intermediate rate can coincide with a prescribed rate or with another rate that depends on the same new value. The first event is counted by $\beta$, the second by $\lambda$. We need bounds that hold simultaneously for all choices of the rows and shifts, since the queries can depend on $\rho$.
\begin{proof}[Proof of \cref{lem:sp-perm}]
  Write $(n)_m=n(n-1)\cdots(n-m+1)$ and put $\beta_{\max}=\lceil16(b+\Ncap/2^r)\rceil$. We bound $\beta$ and $\lambda$ separately with this threshold.
  For the fibre counts, fix an input row $u$ and an output rate $v$. The probability that $\beta_{\max}$ specified
  row elements all map into that rate fibre is
  \[
    (\Ncap)_{\beta_{\max}}/(2^r\Ncap)_{\beta_{\max}}\le 2^{-r\beta_{\max}}.
  \]
  For $\beta_{\max}>\Ncap$ the bound $\beta\le \beta_{\max}$ is automatic. Otherwise a union bound over the choices of those
  elements gives
  \[
    \Pr[\text{fibre count}\ge \beta_{\max}]
    \le\binom{\Ncap}{\beta_{\max}}2^{-r\beta_{\max}}
    \le\bigl(e\Ncap/2^r\beta_{\max}\bigr)^{\beta_{\max}}\le(e/16)^{\beta_{\max}}\le2^{-\beta_{\max}}.
  \]
  There are $2^{2r}$ choices of row and fibre, so the failure probability is at most $2^{2b-\beta_{\max}}$.

  For the collision counts of \eqref{eq:sp-lambda}, fix $(u,v,\Delta)$. If $u\ne v$, the $\Ncap$ paired
  inputs $(u,z),(v,z\oplus \Delta)$ are disjoint. If $u=v$ and $\Delta\ne0$, there are $\Ncap/2$ disjoint
  unordered pairs, each counted twice in \eqref{eq:sp-lambda}. For $\beta_{\max}$ selected disjoint pairs, expose
  the images sequentially. Conditional on the previous images and on the first image of the current
  pair, at most $\Ncap-1$ remaining outputs share its rate part, and at least $2^r\Ncap-2\beta_{\max}+1$ outputs
  remain for its partner. In every nontrivial case this denominator is at least $2^r\Ncap/2$: for
  distinct rows use $\beta_{\max}\le\Ncap$ and $2^r\ge4$; for the same row use $\beta_{\max}\le\Ncap/2$ and $2^r\ge2$. When $2^r=2$
  and the rows differ, $\beta_{\max}>\Ncap$ and the bound is trivial. Thus the probability that all selected pairs
  collide is at most $(2^{1-r})^{\beta_{\max}}$, and the probability of $\beta_{\max}$ colliding pairs is at most
  \[
    \binom{\Ncap}{\beta_{\max}}(2^{1-r})^{\beta_{\max}}\le\bigl(2e\Ncap/2^r\beta_{\max}\bigr)^{\beta_{\max}}\le(e/8)^{\beta_{\max}}\le2^{-\beta_{\max}}.
  \]
  There are at most $2^{2r}\Ncap\le2^{2b}$ triples. With probability at least $1-2^{2b-\beta_{\max}}$ all their
  counts are at most $2\beta_{\max}$, the factor $2$ accounting for the double counting for equal rows. Combining
  the two bounds proves the lemma.
\end{proof}

\subsection{Local path counts}\label{app:sp-counts-proof}

An insertion can change the set of reachable capacities. To count the values that do so, we look at the first new round that the insertion completes. Everything preceding that round was already present in the deletion database.
\begin{proof}[Proof of \cref{lem:sp-counts}]
  Consider first the real-bad assignments of a $K$ insertion at $x$. Exclude the assignments for
  which a new pair from an old tail has its rate in the old intermediate-rate set or in
  $\operatorname{dom}(K')$. There are at most
  \[
    (t+1)\bigl(t(t+1)+t\bigr)\beta
  \]
  such assignments. Also exclude collisions between two new pairs from distinct old capacities $v,w$.
  For each unordered pair the collision count is at most $\lambda$ by \eqref{eq:sp-lambda}, with equal
  input rows $x$ and nonzero shift $v\oplus w$. This adds at most $\binom{t+1}{2}\lambda$. Outside the
  exclusions no new pair attaches to $K'$, so there is no new tail, and all intermediate rate parts
  remain distinct.

  For a $K'$ insertion at $x$ there is at most one old intermediate pair $(x,w)$. If there is none, no
  first new round is possible. Otherwise the direct new endpoint is $v=w\oplus u$, where $u$ is the
  assigned value. We exclude three sets of values:
  \begin{enumerate}[label=(\roman*)]
    \item $v$ already tailed (at most $t+1$ values);
    \item a new pair out of $v$ whose rate lies in the old intermediate-rate set or in
          $\operatorname{dom}(K')\cup\{x\}$ (at most $t\bigl(t(t+1)+t+1\bigr)\beta$ values);
    \item collisions between two new pairs out of $v$ (at most $\binom t2\lambda$ values).
  \end{enumerate}
  The last count uses distinct input rows and the shift between their fixed $K$ values. Outside these
  sets exactly one new tail appears, no round out of it completes, and intermediate rate parts are
  unique.

  These counts are $O(t^3\beta+t^2\lambda+t)=O(t^3\alpha_{\rm sp})$. The excluded sets are supersets of the bad
  assignments: every assignment that makes the database bad lies in them, but an attachment or
  completion counted in them need not produce a real-bad database.

  For ideal goodness and tail selection, note that outside the same excluded sets a $K$ insertion
  creates no tail and a $K'$ insertion creates only the tail of $v$. At most $t$ additional values put
  $v$ in $\operatorname{dom}(H)$. For tail selection, outside the excluded sets an existing unique tail
  and head are unchanged; if $z$ had no tail, a $K'$ insertion can give it one only through $v=z$,
  which costs one further assignment. The fallback of \cref{sec:sp-simulator-def} on weakly bad databases can differ
  from a good deletion answer only inside the already excluded real-bad assignments.
\end{proof}

\subsection{Validity and goodness}\label{app:sp-valid-good-proof}

Applying the goodness test to a valid state may leave a nonzero component in the uniform direction at a cell. We express this component in terms of the values removed by the test. This is why the bound is proportional to the discarded norm.
\begin{proof}[Proof of \cref{lem:sp-valid-good}]
  By \eqref{eq:sp-proj}, square the left side and sum the local invalidities. Fix a local value
  register $x$ and all other database labels. Since $\omega$ is valid, its defined-value amplitudes sum to
  zero, so under $\bra\phi_x$ we may replace $G_I$ by $-(I-G_I)$.

  If deleting $x$ leaves a bad database, all values are bad, and the zero sum makes this contribution
  vanish. At an $H$ input whose deletion is good, either all defined values are forbidden ($z$ tailed)
  or none are; again the contribution vanishes. $F$ has no effect on goodness. At a $K$ or $K'$ input
  with good deletion, there are at most $n^{\mathrm I}_t$ bad defined values. By Cauchy--Schwarz, the squared local
  contribution is at most $n^{\mathrm I}_t/\Ncap$ times the squared norm on bad databases in which $x$ is occupied
  and its deletion is good. A basis database has at most $2t$ occupied $K$ and $K'$ inputs, so summing
  these squared norms over $x$ gives at most $2t\norm{(I-G_I)\omega}^2$. This proves \eqref{eq:sp-eta}. The real
  version omits the $H$ restrictions and is otherwise identical.
\end{proof}

\subsection{Rotation estimates}\label{app:sp-rotation-proofs}

For a rotation we only have to preserve uniqueness at occupied $K'$ locations. Thus a collision at an unoccupied rate need not be counted. We first count the assignments under this weaker requirement and then use the count for one rotation and for the full product.
\begin{proof}[Proof of \cref{lem:sp-wcounts}]
  For $K$, exclude attachment from each old tailed capacity (at most $t+1$) to each occupied $K'$ input
  (at most $t$). Outside these exclusions no first new round occurs, and all new intermediate pairs
  have rates absent from $K'$, which are irrelevant to $G_W$.

  For $K'$, if there is no incoming pair no first new round is possible. Otherwise let $(x,w)$ be that
  pair and $v=w\oplus u$ the new endpoint. Exclude $v$ already tailed (at most $t+1$ values), and any
  subsequent attachment from $v$ through one of the $t$ $K$-inputs into
  $\operatorname{dom}(K')\cup\{x\}$ (at most $t(t+1)\beta$ values). Outside these sets $v$ is the only
  new tail and all new intermediate pairs have rates absent from $K'$. To exclude a tail at a fixed $z$,
  add the one value $v=z$.
\end{proof}

\begin{proof}[Proof of \cref{lem:sp-leak}]
  Fix all other database labels. Deleting the target leaves a weakly good $D_0$. At a $K'$ target the
  condition of at most one incoming pair holds, since the input target was occupied and weakly good and
  deletion only removes intermediate pairs. By \cref{lem:sp-wcounts}, the forbidden output values form
  an exceptional set of size at most $n^{\mathrm W}_t$; $\bot$ is not forbidden. On defined input support,
  \eqref{eq:sp-comp-action} gives
  \[
    L-I=\bigl(\ket\bot-\ket\phi\bigr)\bra\phi.
  \]
  Thus the forbidden part is $-\Pi_{\mathrm{bad}}\ket\phi\braket{\phi|\chi}$, of norm at most
  $\nu_t\norm{\chi}$. Sum squares over the unchanged blocks of the remaining registers. For $R_p$, use
  the mutually orthogonal address sectors $\Pi_{p,x}$, each invariant under its $L_x$ and under the
  diagonal goodness projectors.
\end{proof}

\begin{proof}[Proof of \cref{lem:sp-notail}]
  Fix the $F$-input occupancy and write $U=R_n\cdots R_1$ with $n\le2t$, where the factors include the
  $K$ reflections of the second part. Set $P=G_W\Pi_z^{\mathrm{untailed}}$, and let $a_0=\varphi$,
  $a_j=PR_ja_{j-1}$ and $e_j=(I-P)R_ja_{j-1}$. By \cref{lem:sp-support}, all active targets are defined
  even after these diagonal projections, so $\norm{e_j}\le\nu_t\norm{\varphi}$ by \cref{lem:sp-leak}.
  Telescoping gives
  \[
    U\varphi-a_n=\sum_jR_n\cdots R_{j+1}e_j.
  \]
  The sum has norm at most $n\nu_t\norm{\varphi}$, and $a_n$ is untailed. Different $F$-input sectors
  remain orthogonal under all operators involved, so their squared bounds add.
\end{proof}

\subsection{Protected rotation}\label{app:sp-protect-proof}

There are two costs to protecting a tail. On its path we skip the intended reflection. Off its path we perform the reflection but remove the part that fails the test. We also need to check that the retained output of the second operation cannot overlap the first.
\begin{proof}[Proof of \cref{lem:sp-protect}]
  Consider first the on-path targets. In a fixed address/rest block, deleting an on-path target
  destroys the unique tail of $z$. For $K$, an assignment restoring a tail must attach from an old tail
  to an occupied $K'$ input, which allows at most $t(t+1)\beta$ choices. For $K'$, its first use has the
  unique incoming pair $(x,w)$. Restoration either ends immediately at $z$ (one choice) or admits
  another completed round (at most $t(t+1)\beta$ choices). The deletion is weakly good, and its
  incoming-pair uniqueness follows as in \cref{lem:sp-leak}. Thus the defined target support has
  multiplicity at most $n^{\mathrm W}_t$, and \eqref{eq:sp-small1} gives
  \begin{equation}\label{eq:sp-onpath}
    \norm{(R-I)Q\chi}\le\sqrt2\,\nu_t\norm{Q\chi}.
  \end{equation}
  This holds for coherent addresses, since their sectors are orthogonal and invariant.

  On an off-path basis component, changing the target cannot destroy the queried path or its head. If
  the output is retained by $P$, uniqueness makes the surviving path the selected path, and its target
  is still off-path; for $R_p$ this uses invariance of the active-address sector. Therefore
  \begin{equation}\label{eq:sp-orthog}
    QPR(P-Q)=0.
  \end{equation}
  The on-path identity output and the retained off-path output are orthogonal, so
  \[
    \norm{\widehat R\chi}^2=\norm{Q\chi}^2+\norm{PR(P-Q)\chi}^2\le\norm{\chi}^2.
  \]
  This proves contraction and preservation of tail and head. Finally,
  \[
    (R-\widehat R)\chi=(R-I)Q\chi+(I-P)R(P-Q)\chi.
  \]
  The second term removes only failure of $G_W$, because the off-path replacement always retains the old
  tail. \Cref{lem:sp-leak} bounds it by $\nu_t\norm{(P-Q)\chi}$. Combining this with
  \eqref{eq:sp-onpath} proves \eqref{eq:sp-protect-error}.
\end{proof}

\subsection{Validity loss of a simulator \texorpdfstring{$h$}{h}-query}\label{app:sp-h-validity-proof}

The selector is controlled by $K,K'$. It preserves the basis labels of these registers, but the answer can depend on their values. To test validity at one cell we separate the part of the answer common to all values from the part that depends on the cell.
\begin{proof}[Proof of \cref{lem:sp-h-validity}]
  Local invalidity of $H$ and $F$ stays zero under $S_z$ (\cref{sec:sp-simulator-def}). Fix a target
  $x$ in $K$ or $K'$, and let $\Pi_x^{\mathrm{bad}}$ project onto the rest blocks whose deletion database is real-bad.
  This test ignores the value at $x$, so both $\Pi_x^{\mathrm{bad}}\psi$ and $(I-\Pi_x^{\mathrm{bad}})\psi$ are valid at $x$. On the bad
  rest $\Pi_x^{\mathrm{bad}}\psi$, $S_z$ preserves the target value, and $\braket{\phi|\bot}=0$; hence
  \[
    \norm{\bra\phi_xS_z\Pi_x^{\mathrm{bad}}\psi}\le\norm{\Pi_x^{\mathrm{bad}}\Pi_{x\ne\bot}\psi}.
  \]

  For the good rest, let $\chi$ be the component of $\psi$ in a good-rest block, and write its target
  amplitudes as auxiliary vectors $v_u$. Validity says $\sum_uv_u=0$, the sum running over defined
  $u$. Let $U_u$ denote the answer unitary chosen by the selector on that block. By
  \cref{lem:sp-counts}, $U_u$ differs from $U_\bot$ for at most $n^{\mathrm{tl}}_t$ values of $u$; let $E$ be the
  set of these values. Here an unchanged tail implies an unchanged head, since the old path avoids $x$.
  Since $\braket{\phi|\bot}=0$ and $\sum_uv_u=0$, we may subtract $U_\bot\sum_uv_u$, and the terms
  with $u\notin E$ vanish. Therefore
  \[
    \bra\phi_xS_z\chi=\Ncap^{-1/2}\sum_{u\in E}(U_u-U_\bot)v_u,
  \]
  whose norm is at most $2\sqrt{n^{\mathrm{tl}}_t/\Ncap}\,\bigl(\sum_{u\in E}\norm{v_u}^2\bigr)^{1/2}$.

  Rest blocks stay orthogonal, because $S_z$ does not change $K,K'$. Combining the good and bad rest
  parts with $(a+b)^2\le2a^2+2b^2$ gives the squared local bound
  \[
    2\norm{\Pi_x^{\mathrm{bad}}\Pi_{x\ne\bot}\psi}^2+8\,(n^{\mathrm{tl}}_t/\Ncap)\norm{\Pi_{x\ne\bot}\psi}^2.
  \]
  Sum over $x$ using \eqref{eq:sp-proj}. A database has at most $2t$ occupied inputs in $K$ and $K'$,
  and by monotonicity a bad deletion implies that the whole database is bad. Hence the two sums are at
  most $2tb_R^2$ and $2t\norm{\psi}^2$ respectively. This proves \eqref{eq:sp-hvalid}.
\end{proof}

\subsection{Order of the rotations}\label{app:lem:sp-support}
To locate a rotation target we may have to read other cells on the same path. We show in \cref{lem:sp-support} that the order of the rotations keeps these earlier cells available until the target has been found.
\begin{proof}
  The unique prefix and depth of occupied $K'$ inputs (\cref{sec:sp-tails}) inject the distinct prefixes into
  the occupied $K'$ records, and every $F$-block belongs to $\operatorname{dom}(K)$. A previously processed
  deeper prefix, or a different prefix of equal length, has a target not on the strict path of the next prefix,
  so its modifications cannot change that next path or its target. The next target is therefore its original,
  not yet modified, occupied record. The second part of $U$ treats each original $K$-block once. This proves
  \eqref{eq:sp-support}.

  The same argument is a support induction with an original $D$ as witness. A diagonal projection only
  discards components; a skipped rotation changes nothing; an unskipped rotation changes only its original
  target, to a value or to $\bot$. None of these can alter an unprocessed strict prefix, so each witness
  support remains within the original sets of occupied inputs. Taking the union over original $D$ proves the
  claim for coherent inputs, without assuming that the witness labels remain orthogonal after rotation.
\end{proof}

\subsection{Queries to the two capacity functions}\label{app:lem:sp-k-intertwine}
In \cref{lem:sp-k-intertwine} a query can change which output records are moved. We separate the values for which a moved record uses the queried cell from those for which we can compare with the action at a blank. The second comparison must also account for amplitude that enters the exceptional set during the query.
\begin{proof}
  Fix the query input $x$. Let $X$ be its value register, $Y$ the answer register, and $D_0$ everything else. A
  query is $L_X\Rd L_X$ and preserves $D_0$. For a real-good deletion block $D_0$, let $E(D_0)$ consist of the values $u$ for which some tail ending at a
  recorded real $H$-input reads $x$. If $x$ is a $K$ input, its first use starts from one of at most $t+1$ old
  tails and must reach one of at most $t$ occupied $K'$ inputs, so $\abs E\le t(t+1)\beta$. For a $K'$ input, if there is no incoming pair at the deletion, $E$ is empty. Otherwise the first use has a unique old incoming pair $(x,w)$, and its new endpoint $w\oplus u$ either is one of
  at most $t$ $H$-inputs or starts another completed round into $\operatorname{dom}(K')\cup\{x\}$; therefore
  $\abs E\le t+t(t+1)\beta$. These are first-use arguments and remain valid for assignments that produce bad
  databases.

  Let $B(D_0)$ be the set of real-bad assignments, so $\abs B\le n^{\mathrm R}_t$, and let $\mathcal S=E\cup B$, with
  $\abs{\mathcal S}\le s_t\defeq n^{\mathrm R}_t+t+t(t+1)\beta=O(t^3\alpha_{\rm sp})$. On the real-good input, split
  \begin{equation}\label{eq:sp-split}
    \psi=\psi_a+\psi_b,\qquad\psi_a=(I-\Pi_{\mathcal S})\psi,\quad\psi_b=\Pi_E\psi.
  \end{equation}
  The two vectors are orthogonal, and bad values have zero input amplitude.

  \paragraph{Values outside $\mathcal S$.} For $u\notin \mathcal S$, including $u=\bot$, no moved $H$-record has a path reading $x$. Hence the action of $V$ away
  from $X$ is independent of $u$. The occupied $F$-paths also avoid $X$, so \eqref{eq:sp-support} implies
  \begin{equation}\label{eq:sp-factor}
    J\ket{u,y,D_0}=\ket{u,y}\ket{\chi_{D_0}}
  \end{equation}
  with $\chi_{D_0}$ independent of $u,y$. The map $W_0\colon\ket{u,y,D_0}\mapsto\ket{u,y}\ket{\chi_{D_0}}$
  is an isometry on all good-deletion blocks, since the vectors $\chi_{D_0}$ are orthonormal, as one sees by
  applying the isometry $J$ to the inputs with $X=\bot$. $W_0$ commutes with $L_X$, $\Rd$ and $\cO$. Therefore
  \[
    (J\cO-\cO J)\psi_a=(J-W_0)\Pi_{\mathcal S}\cO\psi_a.
  \]
  Applying \eqref{eq:sp-small2} twice, with $\Pi_{\mathcal S}\psi_a=0$ and $[\Pi_{\mathcal S},\Rd]=0$, bounds its norm by
  $4\sqrt{2s_t/\Ncap}\,\norm{\psi_a}$.

  \paragraph{Values in $E$.} For a good basis component with $u\in E$, some occupied $F$-path reads $X$, and \eqref{eq:sp-support} places
  $L_X\ket u$ at $X$. Since $L_X^2=I$, $\cO J$ equals $J\Rd$ exactly on this component, and by linearity
  $\cO J\psi_b=J\Rd\psi_b$. Consequently
  \[
    (J\cO-\cO J)\psi_b=J(L_X\Rd L_X-\Rd)\psi_b.
  \]
  Both $\psi_b$ and $\Rd\psi_b$ have defined-value support of multiplicity at most $s_t$ in each $D_0$ block.
  Use the identity
  \[
    L\Rd L-\Rd=L\Rd(L-I)+(L-I)\Rd.
  \]
  By \eqref{eq:sp-small1}, each term on $\psi_b$ costs at most $\sqrt{2s_t/\Ncap}\,\norm{\psi_b}$ since $L\Rd$ is unitary and $\Rd$ preserves the target support. In particular the sum is at most $4\sqrt{2s_t/\Ncap}\,\norm{\psi_b}$, the same bound as on the first part.
  Finally $\norm{\psi_a}+\norm{\psi_b}\le\sqrt2\norm{\psi}$. This proves \eqref{eq:sp-kbound}; coherent query
  inputs are handled by their orthogonal invariant input sectors.
\end{proof}

\subsection{Occupancy of the queried input of \texorpdfstring{$F$}{F}}\label{app:lem:sp-occupancy}
A simulated answer can create a record at the queried input of $F$. That changes the list of rotations. To prove \cref{lem:sp-occupancy} we compare the two lists and identify the steps that disappear when the path is protected.
\begin{proof}
  Compare the $F$-input sets $F_0$ and $F_0\cup\{\tau\}$. The additional prefix steps, if any, are prefixes
  of $\tau$, and the additional $K$ steps are blocks of $\tau$. Every protected intermediate state stays in
  the same tail/head sector. An extra prefix has a defined on-path target, and by the prefix/depth property
  of $G_W$ it cannot visit that target earlier. Thus $Q=P$ on this sector and its protected step is the
  identity. An extra $K$ step is likewise the identity. All intervening projections $P$ act identically,
  because the current state already lies in $P$. Since prefixes and blocks are processed in a fixed order,
  deleting these identity insertions leaves exactly the other schedule.

  The definition does not depend on defined $F$ values anywhere. Therefore, on this sector, $A_z$ is the
  identity on the entire value space of $F(\tau)$, including $\bot$, tensored with an operator on the
  remaining registers. It preserves the sector and acts trivially on $Y$, so it commutes with
  $\cO_{F,\tau}$ and $\mathsf{Add}_Y^{\bar x}$. Summing over the invariant tail/head sectors gives \eqref{eq:sp-occupancy}.
\end{proof}

\subsection{Cost of protecting a path}\label{app:lem:sp-protected-error}
The estimate for a single skipped rotation requires a defined target. To apply it throughout the product in \cref{lem:sp-protected-error}, we follow the state produced by the protected steps, rather than the state produced by the full rotations.
\begin{proof}
  Run the protected contraction trajectory $a_j=\widehat R_ja_{j-1}$. Its operations are diagonal skips, scheduled
  rotations and diagonal projections, so \cref{lem:sp-support} supplies defined targets and the record
  bound throughout. Telescoping with the unitary unprotected suffixes gives
  \[
    U\varphi-A_z\varphi=\sum_jR_n\cdots R_{j+1}(R_j-\widehat R_j)a_{j-1}.
  \]
  There are at most $2t$ terms, each of norm at most $(1+\sqrt2)\,\nu_t\norm{\varphi}$ by
  \cref{lem:sp-protect}. Sum over the orthogonal $F$-input sectors.
\end{proof}

\subsection{Queries at a capacity}\label{app:lem:sp-h-intertwine}
The simulator reads $H$ if it finds no tail, and $F$ otherwise. Accordingly, the two contributions to \cref{lem:sp-h-intertwine} come from creating a tail where there was none and from changing a path that was already present.
\begin{proof}
  Fix $z$ and split $\psi=\psi_{\mathrm{ut}}+\psi_{\mathrm{tl}}$ into its untailed and tailed sectors. These
  diagonal projectors preserve $H$-validity. On the untailed sector, $V$ maps $H(z)$ identically to $H^{\mathrm I}(z)$, and neither the rest
  of its action nor $U$ depends on this value register. Thus
  $J\cO_H\psi_{\mathrm{ut}}=\cO_{H^{\mathrm I},z}J\psi_{\mathrm{ut}}$. The query $\cO_{H^{\mathrm I},z}$ differs
  from $S_z$ only on ideal tailed components, with operator-norm difference at most $2$. Applying
  \cref{lem:sp-notail} to $V\psi_{\mathrm{ut}}$ gives
  \begin{equation}\label{eq:sp-no-tail-h}
    \norm{(J\cO_H-S_zJ)\psi_{\mathrm{ut}}}\le4t\nu_t\norm{\psi_{\mathrm{ut}}}.
  \end{equation}

  On the tailed sector, $V$ relabels the value $v$ of $H(z)$ to $F(\tau)=v\oplus \bar x$, with $\bot$
  retained as $\bot$. This relabelling fixes $\ket\phi$ and $\ket\bot$ and commutes with compression. The
  conjugated plain XOR query differs from XORing $F(\tau)$ followed by the head mask only on the value
  $\bot$. After compression the difference is
  \begin{equation}\label{eq:sp-blankdiff}
    L_F\bigl(\ket\bot\!\bra\bot_F\otimes(I-\mathsf{Add}_Y^{\bar x})\bigr)L_F.
  \end{equation}
  It annihilates $V\psi_{\mathrm{tl}}$, because $\bra\bot L_F=\bra\phi$ and, in each fixed block of $K,K'$,
  validity of $H(z)$ is carried to $F(\tau)$. Hence the exact identity
  \begin{equation}\label{eq:sp-VQ}
    V\cO_H\psi_{\mathrm{tl}}=B_zV\psi_{\mathrm{tl}}
  \end{equation}
  holds. Put $\varphi=V\psi_{\mathrm{tl}}$. Both $\varphi$ and $B_z\varphi$ lie in $C\cap\operatorname{range}(P)$,
  since $B_z$ can only add, delete or change the $F$-record at the existing tail $\tau$, without changing
  $K,K'$. Their prefix counts remain at most $t$, even if the number of $F$-records increases. Inserting
  $A_z$,
  \[
    UB_z\varphi-S_zU\varphi
    =(U-A_z)B_z\varphi+(A_zB_z-S_zA_z)\varphi+S_z(A_z-U)\varphi.
  \]
  The middle term vanishes by \eqref{eq:sp-occupancy}, and each of the other two terms has norm at most
  $2t(1+\sqrt2)\,\nu_t\norm{\varphi}$ by \eqref{eq:sp-Et}. The error on the tailed sector is therefore at most
  $4t(1+\sqrt2)\,\nu_t\norm{\psi_{\mathrm{tl}}}$. Combine with \eqref{eq:sp-no-tail-h}, use
  $\norm{\psi_{\mathrm{ut}}}+\norm{\psi_{\mathrm{tl}}}\le\sqrt2\norm{\psi}$ and $\nu_t=O(t\deltasp)$, and take
  the orthogonal direct sum over $z$.
\end{proof}

\subsection{Cost of primitive queries}\label{app:prop:sp-primitive}
The estimates for individual primitive queries require good inputs. In \cref{prop:sp-primitive} we keep a filtered copy of the real computation for applying these estimates, and charge the difference from the actual computation separately.
\begin{proof}
  Take the uniform record bound $t=\max(1,n)$, and let $\zeta$ and $\theta$ be the projected trajectory of the
  real process for $P=P_R$ (\cref{def:sp-projected}), whose projected steps are the $K$ and $K'$
  queries. The projection is not inserted inside any query, nor after queries to $h$. Every $\zeta$ is valid,
  has norm at most $1$, and has at most $t$ records per function.

  \paragraph{Projected real trajectory.} Let $b_*=\norm{(I-G_R)\zeta}$, and let $\kappa_t=O(t^{3/2}\deltasp)$
  and $\eta_t=O(t^2\deltasp)$ be as in \cref{eq:sp-kappa,eq:sp-eta}. A $K$ or $K'$
  query preserves validity and gives bad norm at most $\kappa_t+b_*$ before projection.
  \Cref{lem:sp-valid-good} yields
  \begin{equation}\label{eq:sp-recurrence}
    \norm{\theta}\le(1+\eta_t)(\kappa_t+b_*),\qquad b_*'\le\eta_t(\kappa_t+b_*).
  \end{equation}
  The second bound follows from $(I-G_R)\zeta'=-(I-G_R)(I-\Pi_{\mathrm{val}})G_RO\zeta$. The other steps preserve
  validity and commute with $G_R$. If $\eta_t\le1/4$, induction gives $b_*\le2\eta_t\kappa_t$ and
  $\norm{\theta}\le3\kappa_t$. If $\eta_t>1/4$, then $Cn^3\deltasp\ge1$ for a sufficiently large absolute constant
  $C$, and the proposition is trivial. The exact unprojected real state has the decomposition
  \begin{equation}\label{eq:sp-block-decomp}
    \psi_s=\zeta_s+\sum_{j\le s}O_s\cdots O_{j+1}\theta_j,
  \end{equation}
  by induction from \eqref{eq:sp-project}. Therefore $\norm{\psi_n-\zeta_n}\le3n\kappa_t$.

  \paragraph{Comparison with the simulator.} Run the ideal simulator exactly, with state $\varphi_s$.
  The empty databases satisfy $J\psi_0=\varphi_0$. Let $D_s=\norm{J\zeta_s-\varphi_s}$. At each step,
  \begin{equation}\label{eq:sp-Drec}
    D_s\le D_{s-1}+\norm{\theta_s}+\norm{(JO_s-S_sJ)\zeta_{s-1}}.
  \end{equation}
  The bad part of $\zeta$ costs at most $2b_*$. On its real-good part, queries to $K$ and $K'$ cost
  $O(t^{3/2}\deltasp)$ by \cref{lem:sp-k-intertwine}, and queries to $h$ cost $O(t^2\deltasp)$ by
  \cref{lem:sp-h-intertwine}. Since $G_R$ does not read $H$, this good part retains all required
  $H$-validity. Distinguisher unitaries commute with $J$ exactly. Summing gives $D_n\le Cnt^2\deltasp$. Adding
  the real penalties,
  \[
    \norm{J\psi_n-\varphi_n}\le Cn^3\deltasp.
  \]
  $J$ is an isometry acting only on non-distinguisher registers, so it leaves the reduced state of the real
  distinguisher unchanged. The trace distance of pure states is bounded by their Euclidean distance, and partial
  trace does not increase trace distance. This proves \eqref{eq:sp-IQ}.
\end{proof}

\subsection{One construction query}\label{app:lem:sp-onehash}
The path circuit and the ideal function can be compared just before the answer is added. At that moment the work still contains every response used to compute the path. We use those copies in \cref{lem:sp-onehash} to check whether the compressed database records the same path.
\begin{proof}
  Put $\psi'=U_{\mathrm{path}}A\psi$. We compare the two answer operators on $\psi'$.

  \paragraph{Step $1$: recorded responses.} Fully decompress $K$ and $K'$. Validity makes them ordinary
  function tables, and conjugation of the compressed queries turns $U_{\mathrm{path}}$ into the
  deterministic coherent path computation on these tables. In every fixed block of input and path work
  $w$, the distinct queried cells $S(w)$, of cardinality $k\le d$, are pinned to definite values
  $a_x$; inconsistent repeated responses have zero amplitude. The decompressed state factors as
  $\ket{a_{S(w)}}\otimes\xi_w$, with arbitrary auxiliary entanglement in $\xi_w$.

  Recompression produces $\bigotimes_{x\in S(w)}L_x\ket{a_x}\otimes\mathrm{Cmp}_{\mathrm{rest}}\xi_w$.
  A recorded value stays exactly $a_x$ with amplitude $1-1/\Ncap$. Consequently, if
  $\Pi_{\mathrm{rec}}$ checks that every retained response agrees with its compressed database value,
  then
  \begin{equation}\label{eq:sp-rec}
    \begin{aligned}
      \norm{(I-\Pi_{\mathrm{rec}})\psi'}^2
      &\le\max_{k\le d}\bigl\{1-(1-1/\Ncap)^{2k}\bigr\}\norm{\psi}^2\\
      &\le(2d/\Ncap)\norm{\psi}^2.
    \end{aligned}
  \end{equation}
  Different values of the path work stay orthogonal, because compression does not change their external labels.

  \paragraph{Step $2$: goodness along the path.} During $U_{\mathrm{path}}$ only the $d$ queries can
  change ideal goodness, and by \eqref{eq:sp-kappa} each of them increases the bad norm by at most
  $\kappa_{t_{\mathrm{rec}}}$ times the input norm. Therefore
  \begin{equation}\label{eq:sp-badpath}
    \norm{(I-G_I)\psi'}\le b_I+d\kappa_{t_{\mathrm{rec}}}\norm{\psi}.
  \end{equation}

  \paragraph{Step $3$: comparing the answer operators.} $\Pi_{\mathrm{rec}}$ and $G_I$ are diagonal and
  commute. On their intersection, \emph{within the support of $\psi'$}, the stored workspace is an
  actual computation path with input $X$ and head $\mathrm{Hd}$. This path is fully recorded, and real
  goodness makes it the unique tail of $Z$. Hence $S_Z=\mathsf{Add}_Y^{\mathrm{Hd}}\cO_{F,X,Y}$ there. Both answer
  operators have norm $1$, so their difference on $\psi'$ is at most twice the sum of two terms: the
  square root of the bound in \eqref{eq:sp-rec}, and the bound in \eqref{eq:sp-badpath}. Finally,
  $U_{\mathrm{path}}$ commutes with $\cO_{F,X,Y}$: it preserves $X$ and never touches $Y$ or $F$, and
  the ideal query does not change $X$. Applying $U_{\mathrm{path}}^{\dagger}$ therefore gives
  \eqref{eq:sp-onehashbound}.
\end{proof}

\subsection{Accumulating the consistency error}\label{app:prop:sp-consistency}
A single query in \cref{lem:sp-onehash} starts from a valid state. To use the estimate again after an intervening simulator call, we restore validity and bound the bad component this can reintroduce. In \cref{prop:sp-consistency} we distinguish that component from the accumulated distance between the experiments.
\begin{proof}
  Choose a uniform record bound $t=C_4\ell q$ large enough to cover all elementary queries in either
  complete experiment and in the auxiliary trajectories of the construction queries used below. The main trajectory is the
  projected trajectory for $P=P_I$ (\cref{def:sp-projected}) whose projected steps are the ends of
  each complete query to $K$ or $K'$ and of each \emph{complete} simulated query to $h$. No projection is placed
  between a tail computation and the answer controlled by that computed tail. Ordinary queries to $F$ and
  workspace or distinguisher operations need no projection: they preserve validity and commute with $G_I$.

  \paragraph{Per-step recurrence.} Let $\zeta$ be valid, with $\norm{\zeta}\le1$ and ideal-bad norm $b_*$.
  For a $K$/$K'$ step, the calculation of
  \cref{app:prop:sp-primitive} gives
  \begin{equation}\label{eq:sp-recK}
    \norm{\theta}\le(1+\eta_t)(\kappa_t+b_*),\qquad b_*'\le\eta_t(\kappa_t+b_*).
  \end{equation}
  For a completed $S_z$ step, exact commutation of $S_z$ with $G_I$ makes the preprojection bad norm
  equal to $b_*$. Let $\xi=\Pi_{\mathrm{val}}G_I\zeta$ be the valid part of $G_I\zeta$, so that
  $G_I\zeta-\xi=(I-\Pi_{\mathrm{val}})G_I\zeta$. By \cref{lem:sp-valid-good}, $\norm{G_I\zeta-\xi}\le\eta_t b_*$, $\norm{\xi}\le1$ and
  $\norm{(I-G_I)\xi}\le\eta_t b_*$. Applying \cref{lem:sp-h-validity} to $\xi$ gives
  \[
    a_*\defeq\norm{(I-\Pi_{\mathrm{val}})S_zG_I\zeta}\le\gamma_t+(1+2\sqrt t)\,\eta_t b_*.
  \]
  Thus
  \begin{equation}\label{eq:sp-recH}
    \norm{\theta}\le b_*+a_*,\qquad b_*'\le a_*.
  \end{equation}
  Under \eqref{eq:filter-range}, induction yields
  \begin{equation}\label{eq:sp-B}
    b_*\le2(\kappa_t+\gamma_t),\qquad \norm{\theta}\le4(\kappa_t+\gamma_t)
  \end{equation}
  at every step. The same induction holds on a projected auxiliary trajectory starting from any valid
  state of norm at most $1$ with bad norm at most $2(\kappa_t+\gamma_t)$. The complementary parameter regime is trivial:
  failure of these conditions forces a constant lower bound on $t^{5/2}\deltasp$, hence on
  $t^3\deltasp$, which is the asserted bound up to constants.

  \paragraph{Telescoping over the queries.} Identity \eqref{eq:sp-block-decomp} gives a penalty
  $O(\ell q(\kappa_t+\gamma_t))$ for each experiment's exact state against its main trajectory. At external steps other than construction
  queries the two main trajectories apply the same contractions, so their distance does not increase.
  At a construction query, write $P(O_R)$ for the projected real composite. For the states of the two main trajectories before the query, $\zeta_R,\zeta_I$, write $D=\norm{\zeta_R-\zeta_I}$. Insert $P(O_R)\zeta_I$ and $O_R\zeta_I$. Contractivity gives $\norm{P(O_R)(\zeta_R-\zeta_I)}\le D$, so the new distance is at most
  \begin{equation}\label{eq:sp-hashdist}
    D+\norm{P(O_R)\zeta_I-O_R\zeta_I}+\norm{(O_R-O_I)\zeta_I}.
  \end{equation}
  The first extra term is a telescoped sum of $O(\ell)$ penalties, bounded by $O(\ell(\kappa_t+\gamma_t))$
  using the auxiliary-trajectory invariant. By \cref{lem:sp-onehash}, with the uniform record bound
  chosen large enough, the second is at most
  \[
    4(\kappa_t+\gamma_t)+O(\ell\kappa_t)+O\bigl(\sqrt{\ell/\Ncap}\bigr).
  \]
  There are at most $q$ construction queries. Including the penalties of both experiments, the total is
  \[
    O\bigl(\ell q(\kappa_t+\gamma_t)+q(\kappa_t+\gamma_t)+q\ell\kappa_t+q\sqrt{\ell/\Ncap}\bigr).
  \]
  Here $\kappa_t=O(t^{3/2}\deltasp)$, $\gamma_t=O(t^2\deltasp)$ and $t=O(\ell q)$. The leading term is
  $O(\ell^3q^3\deltasp)$, and $q\sqrt{\ell/\Ncap}$ is bounded by it because $\deltasp\ge\Ncap^{-1/2}$ and
  $\ell,q\ge1$. This proves \eqref{eq:sp-consistency}. All discarded workspace is kept in the purified
  comparison, so the distinguisher's advantage is no greater.
\end{proof}

\section{Deferred proofs for online Duplex}\label{app:online}
The two comparisons in \cref{sec:online} start from the same recorded visits. We first show which cells these visits fix and how to test the remaining cells for validity. We then compare a single step with and without the saved work. Finally, we explain how the comparison changes when the caller chooses a new block or switches sessions.

Throughout this appendix $\rho$ is fixed and good until the last permutation replacement. The estimates $\kappa_t,\eta_t,\gamma_t$ of \cref{eq:sp-kappa,eq:sp-eta,eq:sp-epsilon} are taken at the common cutoff $t$. The work describing a visit to an address is retained even if another session made the same visit.
\subsection{Repeated visits}\label{app:paths}
The two tables play different roles. Equal blocks always use a common $K$ cell, whereas equality of the $K'$ cells also identifies the predecessor on weakly good support.
\begin{proof}[Proof of \cref{lem:alias}]
  Let the prefixes be $us$ and $u's'$, with last blocks $s,s'$. Identical prefixes follow identical paths because all their retained responses agree with the pinned values. Conversely, let their last $K'$ cell be $x$. It is occupied. By $G_W$ there is only one intermediate pair with rate $x$. Inverting $\rho$ on that pair gives
  \[
    (s,z_u\oplus K(s))=(s',z_{u'}\oplus K(s')).
  \]
  Thus $s=s'$ and $z_u=z_{u'}$. Uniqueness of the tail at this capacity gives $u=u'$, also when the predecessor is empty. The distinct $K'$ pins are therefore indexed by the visited prefixes. Distinct $K$ pins are indexed by the distinct blocks. Each new call introduces at most one of each. Off $G_W$ the count follows from the two reads per block. If distinct prefixes reach an already pinned $K'$ cell, use its retained value also in this case. The completed alias belongs to the bad part of the state.
\end{proof}
\subsection{Free-cell validity}\label{app:free}
The free mask depends on the retained addresses. It can therefore vary across a superposition. What matters for the local estimates is that the controls are retained during each read and validity test.
\begin{proof}[Proof of \cref{lem:mixed-loss}]
  At fixed $w$ the free validity factors commute. For a cell $x$ let $B_x$ be the projector onto its uniform defined-value direction on sectors where $x$ is free and zero elsewhere. In formulas, if $x$ ranges over the typed cells of all four tables, then
  \[
    B_x=\sum_{w:x\notin\pin(w)}\ket w\!\bra w\otimes\ket{\phi_x}\!\bra{\phi_x},\qquad \Vf=\prod_x(I-B_x).
  \]
  The $B_x$ commute even on a superposition of work labels, as they have a common diagonal control. Thus $\norm{(I-\Vf)\omega}^2\le\sum_x\norm{B_x\omega}^2$ by \eqref{eq:sp-proj}.

  \paragraph{Goodness followed by free validity.} For $\Vf \omega=\omega$, fix the work, one free $K$ or $K'$ cell and all other database labels. The amplitudes $v_u$ on defined values sum to zero. A bad deletion has no good extension. Otherwise the sum on the good values is minus the sum over at most $n^{\mathrm I}_t$ bad values by \cref{lem:sp-counts}. Cauchy--Schwarz bounds the squared local invalidity after $G_I$ by $n^{\mathrm I}_t/\Ncap$ times the squared norm on bad terms with this cell occupied. There are at most $2t$ occupied cells in the two tables. For $H$ the test retains all or none of the defined values at any one cell. It ignores $F$. Summing over cells and then over unchanged work labels gives
  \begin{equation}\label{eq:free-good}
    \norm{(I-\Vf)G_I\omega}\le\eta_t\norm{(I-G_I)\omega}.
  \end{equation}
  For clarity, let $\omega$ be the full state just before the projection and $a_*=\norm{(I-\Vf)G_I\omega}$. The two discarded parts need not be orthogonal. We use
  \[
    \norm{\theta_j}\le\norm{(I-G_I)\omega}+a_*,\qquad \norm{(I-G_I)\zeta_j}=\norm{(I-G_I)(\Vf-I)G_I\omega}\le a_*.
  \]
  The product $\Vf G_I$ is a contraction. Applying $\Vf$ can restore some bad norm, but cannot change an occupied cell into a blank or change the value of a pin.

  \paragraph{Reading a cell.} At a first visit, $\bra\bot L_x=\bra\phi$ annihilates the incoming valid state at that cell. The ordinary XOR into fresh work therefore copies a defined value and the cell is excluded from the new mask. All other free validity factors are preserved. At a repeat the plain read changes only the answer. An external read of a free cell is the ordinary compressed query, preserving validity. These cases form a direct sum on the old work and retained address. The leakage from good to bad costs at most $\kappa_t$ by \cref{eq:sp-small2,eq:sp-kappa}, since the first visit uses one reflection and a free external query uses two. This bound on the good component uses no assumption of validity after $G_I$. For the full state $\omega$ after the read we do have validity under the new mask. With $b_*=\norm{(I-G_I)\zeta}$ the preceding bad norm, \eqref{eq:free-good} gives
  \[
    b_*'\le\eta_t(b_*+\kappa_t),\qquad \norm{\theta_j}\le(1+\eta_t)(b_*+\kappa_t).
  \]
  The first bound uses $(I-G_I)\Vf G_I\omega=-(I-G_I)(I-\Vf)G_I\omega$. All steps preserve consistency, since no change of a free value can affect any earlier read.

  \paragraph{Answering a capacity query.} In the proof of \cref{lem:sp-h-validity}, restrict the sum to free cells at each fixed work label. The subtraction of the deletion answer uses the zero sum only at the chosen target. The selector leaves the work and both path tables unchanged. The bad deletion contribution is bounded using at most $2t$ occupied cells, exactly as for \eqref{eq:sp-hvalid}. Thus for a free-valid $\xi$,
  \[
    \norm{(I-\Vf)S_z \xi}\le 2\sqrt t\norm{(I-G_I)\xi}+\gamma_t\norm \xi.
  \]
  Put $\xi=\Vf G_I\zeta$. By \eqref{eq:free-good}, both $\norm{G_I\zeta-\xi}$ and $\norm{(I-G_I)\xi}$ are at most $\eta_t b_*$. Since $S_z$ commutes with $G_I$, we obtain
  \[
    a_*=\norm{(I-\Vf)G_IS_z\zeta}\le\gamma_t+(1+2\sqrt t)\eta_t b_*,\qquad b_*'\le a_*,\qquad \norm{\theta_j}\le b_*+a_*.
  \]
  Indeed, $(I-G_I)\xi=(I-G_I)(\xi-G_I\zeta)$ and $G_I\zeta-\xi=(I-\Vf)G_I\zeta$. The invalid norm of $S_zG_I\zeta$ is bounded by the invalid norm of $S_z\xi$ plus $\norm{G_I\zeta-\xi}$, since $S_z$ preserves norms. In particular we apply the validity estimate to $\xi$, not to $G_I\zeta$. The address $z$ is preserved, so the same estimate holds in superposition.

  When $\eta_t\le1/4$ and $(1+2\sqrt t)\eta_t\le1/2$, substitution of $b_*\le2(\kappa_t+\gamma_t)$ into both recurrences gives the stated bounds. For a cell read the new bad norm is at most $(3\kappa_t+2\gamma_t)/4$ and the discarded norm at most $5(3\kappa_t+2\gamma_t)/4$. For a query to $h$ the corresponding quantities are at most $\kappa_t+2\gamma_t$ and $3\kappa_t+4\gamma_t$. These are at most $2(\kappa_t+\gamma_t)$ and $4(\kappa_t+\gamma_t)$, respectively. The initial bad norm is zero. The ideal answer preserves validity and commutes with $G_I$. The induction includes an idle branch by taking zero fresh leakage there and applying the same contraction to the entire step. Squared norms add on the retained controls, and the triangle inequality is applied to the resulting vectors, without normalising the branches.
\end{proof}
\subsection{Retaining the work}\label{app:keeper}
In $\mathsf A$ a query ends by recompressing the cell. The mixed reference leaves a newly visited cell decompressed. For the first visit the missing reflection is supplied by the keeping map after the query. On later visits that reflection is present in the map on both sides.
\begin{proof}[Proof of \cref{lem:keep}]
  At a first visit the new $L_x$ in $\keepmap_j$ changes $\Rd_xL_x$ to $L_x\Rd_xL_x$. At a repeated visit $(L_x\Rd_xL_x)L_x=L_x\Rd_x$. An external read on a free cell commutes with every pin reflection. For an external read of a pin use the repeated-visit identity. These equalities hold at fixed old work and address and hence on their direct sum.

  At fixed work $w$ the $k$ pinned cells are a tensor product of the recorded values. By \eqref{eq:sp-comp-action} the squared change on that sector is $2(1-(1-1/\Ncap)^k)$ times its squared norm. Since $k\le2a$, summing over the unchanged labels gives $\norm{(\keepmap-I)\zeta}\le\sqrt{4a/\Ncap}$. The same estimate holds after a mixed selector or ideal answer. Insert the identity instead of the keeper on both sides of the query. An external query to $h$ then agrees exactly. For a session answer, on $G_I$ the selected tail is the stored overwritten history with head $x_i$. The two additions of $x_i$ cancel, giving the ideal label. On the remaining component the difference of the two unitaries costs at most $4(\kappa_t+\gamma_t)$.
\end{proof}
\subsection{Erasing the work}\label{app:eraser}
A database need not keep the original values of its free cells for the work to be reproducible. The order of the session visits is part of the log, even when several histories coincide. Two initialisations with the same input and one initialisation with that input have the same set of prefixes. The log distinguishes them, as it must to erase the correct number of work slots.
\begin{proof}[Proof of \cref{lem:erase}]
  At fixed $\Lambda$ take a consistent basis database $D=(K,K')$ and work $w$. Any $D'$ agreeing on $\pin(w)$ reproduces $w$. Indeed, up to the first different response the earlier reads determine the same next address. The corresponding cell is pinned in $D$ and its value agrees in $D'$. There can therefore be no first difference. This argument includes partially completed calls and does not use goodness.

  Every term of $L_{\rm free}\ket{D,w}$ still agrees on the pins. Thus $C_\Lambda^\dagger$ clears the work on all those terms. Applying $L_{\rm all}$ cancels the free factors, so
  \begin{equation}\label{eq:clear}
    \erasemap\ket{D,w}=L_{\pin(w)}\ket D\ket0.
  \end{equation}
  This is a basis identity for one global unitary and extends by linearity. In particular two different work labels in a fixed log must disagree on some first retained response at the same address. The two local factors after erasure are $L\ket u,L\ket v$ with $u\ne v$ and are orthogonal. In more detail, the first different responses $u,v$ occur at an address shared by both witnesses, since all earlier responses coincide. Both outputs in \eqref{eq:clear} contain the reflection at this address. Their inner product contains the factor $\braket{u|L^\dagger L|v}=0$. This does not imply orthogonality of errors of different operator orderings.

  In fully decompressed coordinates an external query to $K$ or $K'$ is a plain table read. It commutes with clearing the work. For an online extension a first read uses the reflection previously supplied by $L_{\rm free}$, so the longer eraser cancels the new plain read into blank work. On a repeat the cell is already decompressed. The same cancellation holds for appended arithmetic registers. Queries to $F$ use inputs in the log and do not depend on the work. No record bound is applied to the temporarily decompressed tables.

  At a completed boundary on $G_I$, deleting the deterministic work labels defines an isometry $J_0$ on the consistent subspace. By \cref{lem:alias}, the targets of distinct visited prefixes are distinct within each original witness. In decreasing order of length, earlier rotations cannot affect the strict ancestors needed to locate the next target. After the prefix list, reflect each distinct $K$ cell once. This implements the right side of \eqref{eq:clear}, so the eraser on this subspace is $U_\Lambda J_0$ with blank work appended. The argument also holds after an application of $S_z$ in the mixed reference, which leaves $K,K'$ unchanged.
\end{proof}
\subsection{Fixed histories and superposed capacities}\label{app:fixed}
After the work has been erased, a public query to $h$ can involve a path shared by several sessions or a path visited by none of them. We must protect the path selected by the query, even though it is the sessions that determine which rotations are scheduled. Here the actual occupied inputs of $F$ need not have complete paths. For the support induction of \cref{lem:sp-support}, take a separate list of inputs consisting of exactly the logged prefixes. The actual $F$ is a spectator for this induction. The proof uses only uniqueness at occupied $K'$ inputs, hence works under $G_W$.
\begin{proof}[Proof of \cref{lem:fixed}]
  Fix the log and capacity $z$. Split $\chi=\chi_{\mathrm{ut}}+\chi_{\mathrm{tl}}$ according to whether $z$ has no tail or a tail. Each rotation still has a defined active target on a trajectory with diagonal projections and skipped rotations. Indeed an earlier target cannot be on a strict prefix of the next one, and a projection only removes terms. Every surviving term has some original witness. We need no orthogonality between the descendants of those witnesses.

  On $\chi_{\mathrm{ut}}$, the answer is the plain query on $H(z)$, commuting with the fixed product. Insert $G_W\Pi_z^{\mathrm{untailed}}$ after each rotation. By \cref{lem:sp-leak} the norm lost per step is at most $\nu_t\norm{\chi_{\mathrm{ut}}}$. The projected output is untailed. Telescoping as in \cref{lem:sp-notail} therefore bounds the commutator by $2n\nu_t\norm{\chi_{\mathrm{ut}}}$.

  On $\chi_{\mathrm{tl}}$ let $A_z$ be the product of \cref{def:sp-protect} in the fixed schedule, initially projecting onto the weakly good tailed sector. Skip any typed target on the queried path. This includes a shared $K$ block even if the histories have different first blocks. The path at $z$ need not be logged. Every retained term preserves the tail and its head. Since the schedule and the tests act on $K,K'$ alone, the product commutes with the selected answer on that sector. By \cref{lem:sp-protect}, approximating $U_\Lambda$ by $A_z$ costs $n(1+\sqrt2)\nu_t$ times the input norm, both on $\chi_{\mathrm{tl}}$ and on $S_z\chi_{\mathrm{tl}}$. Insert $A_z$ on both sides to obtain twice this bound. For the empty tail there are no path targets to skip.

  Combine the two defects by triangle inequality and Cauchy--Schwarz. For a superposition $\sum_z\ket z\chi_z$, both orderings preserve $z$. Thus the squared norm of the total defect is $\sum_z\norm{[U_\Lambda,S_z]\chi_z}^2$. The same holds for different retained log labels. At a fixed $z$ we have made no such assertion about different tails. Finally apply \cref{lem:erase} to the good part before and after the query. The remaining component costs at most $4(\kappa_t+\gamma_t)$ by unitarity of the full eraser and selector. Since $n\le2a$ and $\nu_t=O(t\deltasp)$ this proves the external defect estimate.
\end{proof}
\subsection{Carrying the classical transcript across calls}\label{app:transport}
The previous comparisons held the earlier calls fixed. To apply them to an adaptive caller, we must specify when a new call changes the maps and which registers retain the old controls. On receiving a call we append its classical block and session identifier. We then compute the overwritten block from the previous rate. Both operations retain the old controls. No new cell is pinned yet. During a path extension we change the step index of the eraser whenever another deterministic work register is filled. Finally, we compare the two raw rate answers before copying the new answer into the log. The just completed path was computed without this answer. So appending the answer leaves the cache function for that path unchanged. It can affect the next path through the next overwrite input.

For example, let $C_{\rm out}$ copy the returned rate into a fresh environment slot and let $J_j$ be either embedding just before this copy. On the states at this boundary we have
\[
  J_{j+1} C_{\rm out}= C_{\rm out} J_j.
\]
Indeed, the old log determines all pinned cells together with the path work, and both maps leave the raw answer register unchanged. When two possible answers differ, their new log sectors are orthogonal. No step assumes that the transcripts in the two exact experiments agree. The log controlling the maps is private. Its copies implement the dephasing in \cref{def:online-game}, including on inputs entangled with the distinguisher.

For adaptive scheduling reserve $q$ groups of a constant number of elementary slots. In each group use disjoint slots for the component operations of an external query and for a path extension. At an inactive slot apply the identity, with the old free mask. At a projected step apply the contraction on the entire reference, including the inactive part. For a controlled query, retain the address and routing information until the estimate has been applied. The inequalities for idle sectors have zero new leakage. Taking the Euclidean norm over sectors and using its triangle inequality gives the same bounds as in \cref{app:free}. External queries are made only between completed session operations. In particular the fixed-list commutator is applied at a completed path boundary.

For the exact target states $\psi_{\mathsf A},\psi_{\mathsf B}$ and final reference $\zeta$, the reduced states of $\keepmap \zeta$ and $\erasemap \zeta$ on visible registers agree. Both maps act only on the private registers, including the private log copy. For a unit vector $u$ and $\norm v\le1$,
\[
  \norm{\ket u\!\bra u-\ket v\!\bra v}_1\le(\norm u+\norm v)\norm{u-v}.
\]
This follows by inserting $\ket u\!\bra v$ and taking the trace norms of the two rank-one differences. Apply this inequality to each embedding and trace out the private registers. Write $\varrho_{\mathrm{ref}}$ for the common reduced reference operator and $\varrho_{\mathsf A},\varrho_{\mathsf B}$ for the visible states. We obtain
\begin{align*}
  \tfrac12\norm{\varrho_{\mathsf A}-\varrho_{\mathsf B}}_1
  &\le \tfrac12\norm{\varrho_{\mathsf A}-\varrho_{\mathrm{ref}}}_1+\tfrac12\norm{\varrho_{\mathsf B}-\varrho_{\mathrm{ref}}}_1\\
  &\le \norm{\psi_{\mathsf A}-\keepmap \zeta}+\norm{\psi_{\mathsf B}-\erasemap \zeta}.
\end{align*}
This use of the triangle inequality is on the visible registers. We need no estimate on the distance between the two purifications of $\varrho_{\mathrm{ref}}$.
\subsection{Cost of the online simulator}\label{app:online-efficiency}
The comparison uses a record bound that counts the caller's session blocks as well as its permutation queries. The final simulator has a smaller budget to account for. Only the $p$ permutation queries invoke it, but each one can require the simulator to reconstruct a history from its own records.

The inverse of \cref{def:sp-triangular} recovers ordinary input blocks from an overwrite input using the preceding labels, queries its final label and reverses the prefix work. A depth-$j$ input costs $O(j+1)$ label queries. The simulator receives only $p$ primitive queries. Hence the size of each path database is $O(p)$ and the maximum selected depth is $O(p+1)$ by \cref{sec:sp-tails}. Pad the circuit of \eqref{eq:sp-inverse} to this depth. Supply any deeper-than-exposed ordinary labels privately and independently before inversion. The empty overwrite input is a separate private uniform value. The total number of queries to the shared label function is $O(p(p+1))$.

Each external permutation query uses the four layers in \cref{def:sp-decomp}, copies the output and reverses the evaluation. For inverse access use the layers in reverse order with $\rho^{-1}$. The selector exploration in \cref{sec:sp-simulator-def} and its reversal use $O((p+1)^2)$ auxiliary queries per primitive query. Use bounded loops, fixed addresses on inactive slots and a fixed reversible extension on unused work labels. For instance, implement the selector as $A^\dagger B A$, with $A$ the bounded exploration and $B$ a unitary answer controlled by its work. Use isolated workspace, the literal adjoint for reversal and a fixed circuit for all queries. Keep the auxiliary permutation memory separate from the path tables. The exploration must be defined on all work labels, with bounded indices, a deterministic failure answer and masked queries on inactive slots where necessary. Reuse a fixed private exploration register with the same circuit on every invocation. For the true auxiliary permutation its scratch returns to zero. After replacement compare the entire circuit, including its memory, without assuming a classical exploration transcript or perfect cleanup.

The permutation of Carolan and Majenz~\cite[Defs.~3.1, 3.6]{CM26} uses a swap with a blank symbol. Apply the swap to a blank, add the result to the XOR target and apply the same swap again. Their orthogonal value projectors make this a clean conversion, with the blank outcome acting trivially. Inactive XOR queries can be routed to uniform targets. With $P_\rho=O(p(p+1)^2)$ swap queries and $D=2^b$, \cite[Cor.~4.3]{CM26} gives the following cost for $3P_\rho-1\le D$:
\[
  \frac{120P_\rho}{\sqrt{D-P_\rho+1}}+\frac{P_\rho(P_\rho+1)}{D-2P_\rho+1}.
\]
This is an unconditional replacement. We have already averaged the structural comparison over the original uniform distribution of $\rho$, charging its exceptional probability once. For this reduction we may fix the independent label table, but not the resulting transcript. The algorithm includes the whole adaptive interaction. In the nontrivial regime $q^3\deltasp$ is smaller than a sufficiently small absolute constant. Thus $P_\rho/\sqrt D=O(q^3\deltasp)$, the size condition holds and the second term is absorbed as well. Else use the trivial cap. With a finite gate set, approximating each swap within $2^{-b}/(1+P_\rho)$ adds at most $2^{-b}$ by telescoping. The number of precision bits is $O(b+\log(p+1))$. In particular the oracle replacement applies to the entire computation, not separately to a new permutation at each session. Only the $p$ external permutation queries invoke this simulator. The idle slots in the proof do not require running a permutation evaluation when the distinguisher submits a session block.

\section{Calculations for the comparison in Alagic et al.}\label{app:acmt}
We first compare the two orders of relabelling and compressing one cell. We then put this compression back into a complete query and follow the resulting states through the experiment of \cref{sec:acmt-counter}. For the last calculation we keep those same final states and allow the basis assignment to vary.

\subsection{Local compression}\label{app:prop:acmt-l76}
In \cref{prop:acmt-l76} the output records distinguish the values $w$ before relabelling. After relabelling only the queried cell distinguishes them. We compare the action of $L$ in these two situations.
\begin{proof}
  Every database in $\ket\psi$ has one record, and $(K,K'_w)$ is real-good for $w\in W$, so $\ket\psi$ is fixed by both projectors. Write $\ket{\phi_W}=\alpha\ket\phi+\ket{\phi_W^\perp}$, where $\ket{\phi_W^\perp}$ is orthogonal to $\ket\phi$ and $\ket\bot$ and is therefore fixed by $L$. By \eqref{eq:acmt-V}, $V\ket\psi=\ket{x_i}\ket K\ket{\phi_W}\ket\emptyset\ket{F_0}$, where $\ket{\phi_W}$ is the value register of $x_i$ in $K'$. By \eqref{eq:acmt-L},
  \[
    L_{XK'}V\ket\psi=\ket{x_i}\ket K\bigl(\alpha\ket\bot+\ket{\phi_W^\perp}\bigr)\ket\emptyset\ket{F_0}.
  \]
  In the other order, \eqref{eq:acmt-L} and \eqref{eq:acmt-V} give $VL_{XK'}\ket\psi=\ket{x_i}\ket K\ket{\phi_W}\ket\emptyset\ket{F_0}+\ket R$ with
  \[
    \ket R\defeq|W|^{-1/2}\Ncap^{-1/2}\sum_{w\in W}V\bigl(\ket{x_i}\ket K(\ket\bot-\ket\phi)\ket{H_w}\bigr).
  \]
  The vectors $\ket{H_w}$ are orthonormal and $V$ is an isometry, so $\|\ket R\|=\sqrt2\,\Ncap^{-1/2}$. Hence
  \[
    [V_{KK'H},L_{XK'}]\ket\psi=\alpha\ket{x_i}\ket K\bigl(\ket\phi-\ket\bot\bigr)\ket\emptyset\ket{F_0}+\ket R,
  \]
  whose norm is at least $\sqrt2(\alpha-\Ncap^{-1/2})$. The bound $\alpha\ge1-|E|/\Ncap$ and $|E|\le1+O(b+2^{c-r})$ give the claim.
\end{proof}

\subsection{Complete query}\label{app:prop:acmt-l78}
A complete query contains two reflections separated by a read. In \cref{prop:acmt-l78} the read removes the dependence of the response on $w$. We track which other register still distinguishes the values when the second reflection acts.
\begin{proof}
  Write $\ket{\psi'}\defeq|W|^{-1/2}\sum_{w\in W}\ket{x_i}\ket K\ket{K'_w}\ket{H_w}$, so that $\ket\xi$ is $\ket{\psi'}$ with the response $z_i\oplus w$ attached to each branch. By \eqref{eq:acmt-L}, $L\ket\xi=\ket\xi+\ket\eta$ with $\|\ket\eta\|=\sqrt2\,\Ncap^{-1/2}$, since the vectors $\ket{z_i\oplus w}\ket{H_w}$ are orthonormal. The query $\Rd$ maps $\ket\xi$ to $\ket{z_i}_Y\ket{\psi'}$, and $L$ maps $\ket{z_i}\ket{\psi'}$ to itself up to a vector of norm $\sqrt2\,\Ncap^{-1/2}$. As $L$ and $\Rd$ are unitary,
  \[
    \cO_{AK'}\ket\xi=\ket{z_i}\ket{\psi'}+\ket{R_1},\qquad\|\ket{R_1}\|\le2\sqrt2\,\Ncap^{-1/2}.
  \]
  The state $\ket{z_i}\ket{\psi'}$ is real-good, and \eqref{eq:acmt-V} gives $O^R\ket\xi=\ket{x_i}\ket{z_i}\ket K\ket{\phi_W}\ket\emptyset\ket{F_0}+\ket{R_1'}$, with $\|\ket{R_1'}\|\le\|\ket{R_1}\|$.

  On the ideal side,
  \[
    V\Pi^{\mathrm{rg}}\ket\xi=\ket{x_i}\ket K\ket{\chi_W}\ket\emptyset\ket{F_0},\qquad
    \ket{\chi_W}\defeq|W|^{-1/2}\sum_{w\in W}\ket{z_i\oplus w}_Y\ket w_{K'(x_i)},
  \]
  and the simulator answers with the compressed oracle on $K'$. Let $\ket\chi\defeq\cO(\ket{z_i}_Y\ket\bot)$ be the state after one compressed query at $x_i$ with response register $\ket{z_i}$. Since $L$ and $\Rd$ are involutions, $\cO\ket\chi=\ket{z_i}\ket\bot$. Expanding $\ket\chi=L\,\Ncap^{-1/2}\sum_u\ket{z_i\oplus u}\ket u$ with \eqref{eq:acmt-L}, $\ket\chi$ differs from $\Ncap^{-1/2}\sum_u\ket{z_i\oplus u}\ket u$ by a vector of norm $\sqrt2\,\Ncap^{-1/2}$. The latter differs from $\ket{\chi_W}$ by a vector of norm $(2-2\alpha)^{1/2}\le(2|E|/\Ncap)^{1/2}$. Hence
  \[
    O^I\ket\xi=\ket{x_i}\ket{z_i}\ket K\ket\bot\ket\emptyset\ket{F_0}+\ket{R_2},\qquad\|\ket{R_2}\|\le\sqrt2\bigl(\Ncap^{-1/2}+(|E|/\Ncap)^{1/2}\bigr).
  \]
  The two leading vectors differ only in the value register of $x_i$ in $K'$, which is $\ket{\phi_W}$ in one and $\ket\bot$ in the other. These are orthogonal unit vectors, so the leading terms are at distance $\sqrt2$, and the claim follows from the triangle inequality.
\end{proof}

\subsection{Reachable final states}\label{app:prop:acmt-invariant}
The preceding calculation fixed the responses $z_0$ and $v$. In the experiment of \cref{prop:acmt-invariant} both responses are in superposition. We keep their copies in the state and estimate the error of each step on the whole vector.
\begin{proof}
  Write $N=\Ncap$ and $M=2^r$. The excluded set in \cref{sec:acmt-counter} depends on $z_0$. Write $E(z_0)$ and $W(z_0)$ when we need to show this dependence. We use one error scale for the whole state:
  \[
    \delta=N^{-1/2}+\sqrt{(1+\kappa_\rho)/N}+M^{-1/2}
    =O(\sqrt b\,2^{-c/2}+2^{-r/2}).
  \]
  In a summand indexed by $z_0$ we abbreviate $E(z_0),W(z_0)$ to $E,W$. For $z_0\in\{0,1\}^c$ and $v\in\{0,1\}^r$ let $\ket{a_{z_0,v}}$ be the basis state of the distinguisher's registers at the end of the experiment: $x_p$ and $z_0$ from step $1$, $z_0$ in $C_1$, $x_i\Vert z_i$ from step $2$, $x_i$ in $X$, $z_i$ in $Y$, and $v$ in the response register of step $4$ and in $C_2$. These vectors are orthonormal, and they are the same in both experiments. We claim that
  \begin{equation}\label{eq:acmt-leading}
    \begin{gathered}
      \ket{\psi^R}=\ket{\Lambda^R}+O(\delta),\qquad
      \ket{\psi^I}=\ket{\Lambda^I}+O(\delta),\qquad\text{where}\\
      \ket{\Lambda^R}\defeq\frac1{\sqrt{NM}}\sum_{z_0,v}\ket{a_{z_0,v}}\frac1{\sqrt{|W|}}\sum_{w\in W}\ket{K,K'_w,H_w},\qquad
      \ket{\Lambda^I}\defeq\frac1{\sqrt{NM}}\sum_{z_0,v}\ket{a_{z_0,v}}\ket{K,\emptyset,\emptyset,F_0},
    \end{gathered}
  \end{equation}
  and $O(\delta)$ stands for a vector of norm $O(\delta)$. Given the claim, the proposition follows: $V$ acts on the database registers only, so by \eqref{eq:acmt-V} and the orthonormality of the $\ket{a_{z_0,v}}$,
  \[
    \bigl\|\ket{\Lambda^I}-V\ket{\Lambda^R}\bigr\|^2=\frac1{NM}\sum_{z_0,v}\bigl\|\ket{K,\emptyset,\emptyset,F_0}-\ket K\ket{\phi_W}\ket\emptyset\ket{F_0}\bigr\|^2=2.
  \]
  Each summand before averaging is $2$ because the blank cell is orthogonal to every $\ket{\phi_{W(z_0)}}$. The triangle inequality gives $\|\ket{\psi^I}-V\ket{\psi^R}\|\ge\sqrt2-O(\delta)$.

  To prove the claim we follow the five steps and write the state after each step as a leading term plus an error vector. Each step is a unitary on the joint state, so it preserves the norm of the previous error, and the errors add. In every step the leading term is a superposition of branch vectors that carry distinct values in registers the step does not touch ($C_1$ after step $1$, and $C_1$ together with $Y$ or $C_2$ later), so the corrections created in distinct branches are orthogonal, and the error of a step is at most the largest correction of a single branch. No conditioning on a branch is involved.

  \emph{Step $1$.} A compressed query at $x_p$ to the empty $K$, has response register $\ket{0^c}$. Suppressing the fixed input, we obtain from \eqref{eq:acmt-L}
  \[
    \cO\ket{0^c}\ket\emptyset=\frac1{\sqrt N}\sum_{z_0}\ket{z_0}\ket{z_0}_{K(x_p)}+\frac1{\sqrt N}\ket\phi\bigl(\ket\bot-\ket\phi\bigr)_{K(x_p)},
  \]
  with a correction of norm $\sqrt2N^{-1/2}$. Copying the response into $C_1$ preserves the norm of this correction. The leading term is the superposition over $z_0$ of the branch vectors with $K=\{(x_p,z_0)\}$ and $z_0$ in $C_1$. Both experiments answer $k$ with the compressed oracle, so this holds in both.

  \emph{Step 2} is exact: in the branch of $z_0$, the distinguisher obtains $x_i\Vert z_i=\rho(x_p\Vert z_0)$ and prepares $\ket{x_i}_X\ket{z_i}_Y$.

  \emph{Step $3$.} In the branch of $z_0$, a compressed query at $x_i$ to the empty $K'$ with response register $\ket{z_i}$ gives, by the same computation, $N^{-1/2}\sum_w\ket{z_i\oplus w}_Y\ket w_{K'(x_i)}$ up to $\sqrt2N^{-1/2}$. Dropping the terms with $w\in E$ and renormalising changes this by at most $(|E|/N)^{1/2}+(1-\alpha)\le2(|E|/N)^{1/2}$. The leading term is now the superposition over $z_0$ of $|W|^{-1/2}\sum_{w\in W}\ket{x_i}\ket{z_i\oplus w}_Y\ket K\ket{K'_w}\ket\emptyset_H$. Both experiments answer $k'$ with the compressed oracle.

  \emph{Step 4, real experiment.} In the branch of $(z_0,w)$, the query is a compressed query at $z_i\oplus w$ to the empty $H$ with response register $\ket{0^r}$, which gives $M^{-1/2}\sum_v\ket v\ket{(z_i\oplus w,v)}_H$ up to $\sqrt2M^{-1/2}$. After the copy into $C_2$, the leading term is $(NM)^{-1/2}\sum_{z_0,v}$ of the branch vectors $\ket{\xi_{z_0,v}}$ of \cref{prop:acmt-l78}, with the distinguisher's other registers attached.

  \emph{Step 4, ideal experiment.} In the branch of $(z_0,w)$ with $w\in W$, the databases are $K$, $K'_w$ and $H=\emptyset$, and $z_i\oplus w$ has the unique tail $x_p$ with head $x_i$ (\cref{sec:acmt-counter}). The simulator computes this tail exactly, since find-tail acts classically on basis states of $K,K'$; it then makes a compressed query at $x_p$ to the empty $F$, which gives $M^{-1/2}\sum_u\ket u\ket{(x_p,u)}_F$ up to $\sqrt2M^{-1/2}$, adds the head $x_i$ to the response, and uncomputes the tail. The response $v=u\oplus x_i$ comes with the record $F_0=\{(x_p,v\oplus x_i)\}$, and $H$ is not touched. After the copy into $C_2$, the leading term is $(NM)^{-1/2}\sum_{z_0,v}$ of $|W|^{-1/2}\sum_{w\in W}\ket{x_i}\ket{z_i\oplus w}_Y\ket K\ket{K'_w}\ket\emptyset\ket{F_0}=\ket{x_i}\ket K\ket{\chi_W}\ket\emptyset\ket{F_0}$, in the notation of the proof of \cref{prop:acmt-l78}.

  \emph{Step $5$.} In the branch of $(z_0,v)$, the proof of \cref{prop:acmt-l78} shows that $\cO_{AK'}$ maps $\ket{\xi_{z_0,v}}$ to $\ket{z_i}_Y\ket{\psi'}$ up to $2\sqrt2N^{-1/2}$ in the real experiment, and $\ket{\chi_W}$ to $\ket{z_i}_Y\ket\bot$ up to $\sqrt2(N^{-1/2}+(|E|/N)^{1/2})$ in the ideal experiment. The leading terms are now $\ket{\Lambda^R}$ and $\ket{\Lambda^I}$, and the errors accumulated over the five steps are $O(\delta)$ in both experiments.
\end{proof}

\subsection{Basis-preserving maps}\label{app:prop:acmt-nogo}
For \cref{prop:acmt-nogo} we can use the same leading states. What matters now is how many distinct real basis databases can be sent to the single ideal database in a fixed copied-answer sector.
\begin{proof}
  By \eqref{eq:acmt-leading}, with $N,M,\delta$ as in the proof of \cref{prop:acmt-invariant}, the final states are within $O(\delta)$ of $\ket{\Lambda^R}$ and $\ket{\Lambda^I}$. $V'$ acts on the database registers only and the $\ket{a_{z_0,v}}$ are orthonormal, so
  \[
    \bigl\|\ket{\Lambda^I}-V'\ket{\Lambda^R}\bigr\|^2=\frac1{NM}\sum_{z_0,v}\Bigl\|\ket{K,\emptyset,\emptyset,F_0}-V'|W|^{-1/2}\sum_{w\in W}\ket{K,K'_w,H_w}\Bigr\|^2.
  \]
  In each term the databases $(K,K'_w,H_w)$, $w\in W$, are distinct, so $V'$ maps them to distinct, hence orthogonal, basis states, and at most one of these is $\ket{K,\emptyset,\emptyset,F_0}$. The overlap in each term is at most $|W|^{-1/2}$, so each squared distance is at least $2-2|W|^{-1/2}$. Along the balanced family we have $|W|\ge N-1-\kappa_\rho\ge N/2$ for all sufficiently large parameters. More generally, if $1+\kappa_\rho>N/2$ the claimed estimate is trivial after increasing the absolute constant. Otherwise the overlap is at most $\sqrt{2/N}$ uniformly. Averaging and using the triangle inequality proves the claim.
\end{proof}

\end{document}